\documentclass[11pt]{book}

\usepackage[T1]{fontenc}
\usepackage[utf8]{inputenc}
\usepackage[toc,page]{appendix}

\usepackage{amsmath,amssymb,amsfonts}
\usepackage{amsthm}
\usepackage{bm}

\usepackage{graphicx}
\usepackage{booktabs}
\usepackage{multirow}
\usepackage{caption}
\usepackage{float} 
\usepackage{setspace}

\usepackage{xcolor}
\usepackage[hidelinks]{hyperref}

\usepackage[a4paper,margin=1in]{geometry}
\usepackage{enumitem}

\setlist{
    itemsep=2pt,
    topsep=4pt,
    parsep=0pt,
    partopsep=0pt
}

\usepackage{physics}
\usepackage{braket}
\usepackage{tikz}
\usepackage{quantikz}

\numberwithin{equation}{chapter}

\graphicspath{{figures/}}

\begin{document}

\frontmatter

\title{\LARGE\textit{Lecture Notes on}\\
\vspace{1cm}
\LARGE\textbf{Quantum Technology with Solid State Qubits:}\\
\LARGE\textbf{Fundamentals \& Applications}\\
\vspace{5cm}}


\author{
    {\LARGE\textbf{\href{https://sites.google.com/smail.iitm.ac.in/spins-photons-yet-more}{Siddharth Dhomkar}}}\\[0.5em]
    \textit{Department of Physics,}\\
    \textit{Indian Institute of Technology Madras, Chennai 600036, India}\\
    \textit{Center for Quantum Information, Communication and Computing,}\\
    \textit{Indian Institute of Technology Madras, Chennai 600036, India}\\
    \textit{London Centre for Nanotechnology,}\\
    \textit{University College London, London WC1H 0AH, United Kingdom}\\[0.5em]
    \texttt{sdhomkar@physics.iitm.ac.in}
}

\date{}

\maketitle

\chapter*{A Penny for My Thoughts}
\addcontentsline{toc}{chapter}{A Penny for My Thoughts}

Quantum technology has attracted tremendous attention from scientists, engineers, and technology companies in recent years. This interest stems from the fundamentally different ways in which quantum systems behave compared to their classical counterparts, and the possibility of harnessing these unique properties to develop technologies that could transform fields ranging from metrology and sensing to communication and computation. Concepts such as superposition, entanglement, and quantum coherence, which once appeared primarily in the realm of fundamental physics, are now being explored as resources for developing practical technologies.


For anyone aspiring to enter this rapidly evolving field, however, the learning curve can be daunting. A comprehensive understanding of quantum technology requires familiarity with a broad range of subjects, including quantum mechanics, solid-state physics, materials science, electrical engineering, and experimental techniques. Furthermore, several different physical platforms are being explored, each with its own advantages, limitations, and technological challenges. Understanding these platforms requires not only knowledge of the underlying physics but also an appreciation of how quantum systems are designed, fabricated, controlled, and measured in practice. 
These notes are an attempt to bring some of these ideas together in one place, hopefully making the journey a little less confusing.

Thus, the aim of these lecture notes is to provide an introduction to the fundamental concepts and practical aspects of some of the most promising solid-state platforms for quantum technology. Starting from the basic principles of quantum mechanics, the material progresses towards the physical realisation of quantum systems, their control and measurement, and their applications. 
The notes cover semiconductor quantum dots, defect-based qubits, and superconducting circuits, along with discussions of quantum control, measurement, metrology, and selected quantum information processing protocols. Several appendices complement the main text with discussions of experimental hardware, device fabrication, cryogenic systems, and numerical quantum simulations.

A few words about the scope and limitations of the material are perhaps in order. In my view, some mathematical derivations, particularly those that are rather tedious and do not substantially enhance the physical understanding, need not always be presented in full. In such cases, qualitative arguments are used to establish the essential physics and arrive at the relevant results without getting lost in the algebra. The physics of superconductors, for instance, is discussed only superficially. It is an enormous subject in its own right, and a proper treatment would require considerably more space and would take us rather far from the central theme of these notes. Similarly, the sections on quantum computation and error correction are intentionally kept relatively short. There is already an excellent collection of books and lecture notes devoted to these subjects, and I do not pretend to have anything particularly original to add to that literature. Quantum communication has also received very little attention. A meaningful discussion of this subject would require an understanding of optical qubits, single-photon sources, photonic circuits, and the associated experimental framework, which lies beyond the scope of the present material.
The emphasis on readout and metrology is deliberate. These are areas where the connection between fundamental quantum mechanics and experimental implementation becomes particularly tangible. More broadly, the notes reflect my own interests, expertise, and experience, rather than an attempt to provide a comprehensive account of every aspect of quantum technology. The field is simply too vast for that. Even within solid-state systems, there are numerous topics and developments that have necessarily been left out.

Quantum technology is, of course, much broader than solid-state systems. Platforms such as trapped ions and neutral atoms have demonstrated remarkable capabilities and continue to advance rapidly. The decision to focus on solid-state systems reflects my background and understanding of the field, rather than any assertion that these platforms are necessarily superior to other approaches. More broadly, although these notes focus on quantum technology, I hope they also encourage a deeper appreciation of science itself. 
By the time you reach the end, I hope you begin to see the world a little differently. Perhaps not quite like \textit{Neo} in \textit{The Matrix}, dodging bullets and seeing everything as streams of code, but maybe recognising the Hamiltonian underlying a physical system and visualising the experimental apparatus needed to probe and manipulate it.
If these notes manage to spark that curiosity and encourage you to explore the connections between mathematical physics and its experimental implementation, I would consider that a rather satisfying outcome!

These notes are very much a work in progress. I intend to keep updating them as the field evolves, incorporating interesting developments and useful material while resisting the temptation to make them unnecessarily long. I fully appreciate that, in their present form, they are not quite \textit{an offer that you cannot refuse}. Nevertheless, I hope they will prove useful, and I welcome suggestions, corrections, and feedback that might make them better.

I would also like to thank everyone who has crossed my path, bumped into me, and taken the time to interact about these topics. These exchanges have kept me deeply entangled with physics, even amidst the noise and distractions of the world around us. In many ways, these notes are a reflection of that collective interaction; of course, some decoherence is unavoidable!

\vspace{1cm}
\begin{flushright}
-- \textit{Siddharth}
\end{flushright}

\tableofcontents

\mainmatter

\chapter{Quantum Mechanics Essentials}

\section{Introduction}

One of the fundamental departures of quantum mechanics from classical mechanics is the recognition that microscopic particles, such as electrons, atoms and photons, exhibit both particle-like and wave-like properties. In classical mechanics, a particle is described by its position and momentum at any instant of time. In quantum mechanics, however, the state of a particle is described by a wavefunction, which contains information about the probabilities of different measurement outcomes.
The wave nature of matter was first proposed by Louis de Broglie, who suggested that particles with momentum should be associated with a characteristic wavelength. This idea, together with the experimental observations of interference and diffraction of electrons, established that wave-particle duality is a fundamental feature of nature rather than a property exclusive to electromagnetic radiation.

\paragraph{de Broglie wavelength.}
The wave nature of matter is characterized by the de Broglie wavelength, which relates the wavelength of a particle to its linear momentum. For a particle with momentum $\mathbf{p}$, the de Broglie wavelength is
\begin{equation}
    \lambda=\frac{h}{|\mathbf{p}|},
\end{equation}
where $h$ is Planck's constant.
To understand this relation, consider a plane wave characterized by the wave vector $\mathbf{k}$. The momentum associated with this wave is
\begin{equation}
    \mathbf{p}=\hbar\mathbf{k}.
\end{equation}
Since the magnitude of the wave vector is related to the wavelength through $|\mathbf{k}|=2\pi/\lambda$, we obtain
\begin{equation}
    |\mathbf{p}|=\hbar\frac{2\pi}{\lambda}
    =\frac{h}{\lambda},
\end{equation}
which gives the de Broglie relation.
For a non-relativistic particle of mass $m$ moving with velocity $\mathbf{v}$, the momentum is $\mathbf{p}=m\mathbf{v}$. The corresponding wavelength is therefore
\begin{equation}
    \lambda=\frac{h}{mv}.
\end{equation}
The de Broglie wavelength provides a useful criterion for determining whether quantum wave effects are important in a physical system. When the wavelength is comparable to characteristic length scales in the system, wave-like phenomena such as interference and diffraction become significant. For example, electrons accelerated through a suitable potential difference can have wavelengths comparable to interatomic spacings in a crystal, allowing them to undergo diffraction from the crystal lattice.
For macroscopic objects, the momentum is generally very large compared with that of microscopic particles, resulting in an extremely small de Broglie wavelength. This is one of the reasons why wave-like behaviour is not ordinarily apparent in our everyday experience.

\paragraph{Wave packets and physical meaning.}
A plane wave of the form
\begin{equation}
    \psi(x)=Ae^{ikx}=Ae^{ipx/\hbar}
\end{equation}
has a well-defined wavelength and, consequently, a well-defined momentum. However, such a wave extends uniformly throughout space. Its probability density $|\psi(x)|^2=|A|^2$ is independent of position and therefore provides no information about where the particle is likely to be found. Strictly speaking, a plane wave is also not normalizable over an infinite spatial domain and must be understood as an idealised state.
A physically localised particle must instead be described by a wave packet, constructed by superposing plane waves with different wave vectors (and therefore different momenta). In one dimension, such a wave packet can be written as
\begin{equation}
    \psi(x)=\frac{1}{\sqrt{2\pi\hbar}}
    \int_{-\infty}^{\infty}
    \phi(p)e^{ipx/\hbar}\,dp,
\end{equation}
where $\phi(p)$ represents the probability amplitude associated with each momentum component. The wave packet is therefore a superposition of waves with different wavelengths.
The spatial localisation of the wave packet depends on the range of momenta participating in the superposition. A narrow distribution of momenta produces a spatially extended wave packet, whereas a broad distribution allows the particle to be more tightly localised. This relationship is a manifestation of the Heisenberg uncertainty relation:
\begin{equation}
    \boxed{\Delta x\,\Delta p\geq\frac{\hbar}{2}},
\end{equation}
where $\Delta x$ and $\Delta p$ denote the standard deviations of position and momentum, respectively.
The uncertainty relation is not a consequence of imperfect measurement instruments or experimental limitations. It is an intrinsic property of quantum states. A quantum particle therefore cannot simultaneously possess arbitrarily well-defined position and momentum. Increasing the localisation of a particle necessarily increases the uncertainty in its momentum.

\paragraph{The Schrödinger equation.}
The wavefunction provides a mathematical description of a quantum state, but we also need an equation that determines how this state evolves in space and time. This role is played by the Schrödinger equation.
A useful way to motivate its mathematical form is to consider the classical energy of a non-relativistic particle moving in a potential $V(x)$:
\begin{equation}
    E=\frac{p^2}{2m}+V(x).
\end{equation}
In quantum mechanics, physical observables are represented by operators acting on the wavefunction. In particular, the energy and momentum are associated with the operators
\begin{equation}
    E\longrightarrow i\hbar\frac{\partial}{\partial t},
    \qquad
    p\longrightarrow -i\hbar\frac{\partial}{\partial x}.
\end{equation}
These operator correspondences can be motivated by considering a space-time plane wave,
\begin{equation}
    \psi(x,t)=Ae^{\frac{i}{\hbar}(px-Et)}.
\end{equation}
Differentiating with respect to time gives
\begin{equation}
    i\hbar\frac{\partial\psi}{\partial t}=E\psi,
\end{equation}
while differentiation with respect to position gives
\begin{equation}
    -i\hbar\frac{\partial\psi}{\partial x}=p\psi.
\end{equation}
Thus, the energy and momentum operators naturally emerge as differential operators acting on the corresponding wavefunction.
Applying these operator correspondences to the classical energy expression gives
\begin{equation}
    i\hbar\frac{\partial}{\partial t}\psi(x,t)
    =
    \left[
    -\frac{\hbar^2}{2m}\frac{\partial^2}{\partial x^2}
    +V(x)
    \right]\psi(x,t).
\end{equation}
This is the one-dimensional, time-dependent Schrödinger equation. It is important to note that the operator substitution rule provides a useful motivation for the Schrödinger equation rather than a complete derivation from classical mechanics. The Schrödinger equation is a fundamental postulate of non-relativistic quantum mechanics, and its predictions are tested against experimental observations.
In the following section, we will examine the solutions of the Schrödinger equation for time-independent potentials. This will allow us to identify the allowed energies of a quantum system and understand how general quantum states evolve in time.


\section{Time-Independent 1D Schrödinger Equation}

The Schrödinger equation introduced in the previous section describes the evolution of a quantum state in time. An important class of physical systems is characterized by potentials that do not explicitly depend on time. For such systems, the Schrödinger equation can be separated into spatial and temporal parts, allowing us to identify the energy eigenstates and their corresponding eigenvalues. These solutions provide a convenient basis for describing both stationary states and the time evolution of more general quantum states.

Consider a particle of mass $m$ moving in one dimension under the influence of a potential $V(x)$ that is independent of time. The time-dependent Schrödinger equation is
\begin{equation}
i\hbar\frac{\partial\psi(x,t)}{\partial t}
=
-\frac{\hbar^2}{2m}\frac{\partial^2\psi(x,t)}{\partial x^2}
+V(x)\psi(x,t).
\end{equation}

Since the potential is time-independent, we can look for solutions in which the spatial and temporal dependences are separable. We therefore write
\begin{equation}
\psi(x,t)=\psi(x)T(t),
\end{equation}
where $\psi(x)$ describes the spatial dependence and $T(t)$ describes the temporal evolution.
Substituting this expression into the time-dependent Schrödinger equation gives
\begin{equation}
i\hbar\psi(x)\frac{dT(t)}{dt}
=
-\frac{\hbar^2}{2m}T(t)\frac{d^2\psi(x)}{dx^2}
+V(x)\psi(x)T(t).
\end{equation}

Dividing both sides by $\psi(x)T(t)$, we obtain
\begin{equation}
i\hbar\frac{1}{T(t)}\frac{dT(t)}{dt}
=
-\frac{\hbar^2}{2m}\frac{1}{\psi(x)}
\frac{d^2\psi(x)}{dx^2}+V(x).
\end{equation}

The left-hand side depends only on time, whereas the right-hand side depends only on position. Since the equality must hold for all positions and times, both sides must be equal to the same constant, which we denote by $E$. Thus,
\begin{align}
i\hbar\frac{1}{T(t)}\frac{dT(t)}{dt} &= E,\\
-\frac{\hbar^2}{2m}\frac{1}{\psi(x)}
\frac{d^2\psi(x)}{dx^2}+V(x) &= E.
\end{align}

The temporal equation has the solution
\begin{equation}
T(t)=e^{-iEt/\hbar},
\end{equation}
where an overall constant has been absorbed into the spatial wavefunction.
The spatial equation becomes
\begin{equation}
-\frac{\hbar^2}{2m}\frac{d^2\psi(x)}{dx^2}
+V(x)\psi(x)=E\psi(x),
\end{equation}
or, equivalently,
\begin{equation}
\boxed{
\frac{d^2\psi(x)}{dx^2}
+\frac{2m}{\hbar^2}\bigl(E-V(x)\bigr)\psi(x)=0.
}
\end{equation}

This is the \textbf{time-independent Schrödinger equation}. It is an eigenvalue equation whose solutions determine the allowed spatial wavefunctions and their corresponding energies. Once the spatial solutions are known, their time evolution follows directly from the factor $e^{-iEt/\hbar}$.

\paragraph{Quantum Mechanical Operators and the Hamiltonian.}

In quantum mechanics, physical observables are represented by linear operators acting on the wavefunction. In the position representation, the position operator acts through multiplication by the coordinate, whereas the momentum operator is represented by a spatial derivative.

For a one-dimensional particle, the relevant operators are
\begin{align}
\text{Position:}\quad
&\hat{x}=x,\\
\text{Linear momentum:}\quad
&\hat{p}=-i\hbar\frac{\partial}{\partial x}.
\end{align}

The kinetic energy of a non-relativistic particle is $p^2/2m$. Its corresponding operator is therefore
\begin{equation}
\hat{T}=\frac{\hat{p}^{\,2}}{2m}
=-\frac{\hbar^2}{2m}\frac{\partial^2}{\partial x^2}.
\end{equation}

The potential energy is represented by the operator
\begin{equation}
\hat{V}=V(x),
\end{equation}
which acts on the wavefunction through multiplication by the
position-dependent potential.

The total energy of the system is the sum of its kinetic and potential energies. The corresponding operator is called the
\textbf{Hamiltonian operator}, denoted by $\hat{H}$:
\begin{equation}
\boxed{
\hat{H}=\hat{T}+\hat{V}
=-\frac{\hbar^2}{2m}\frac{\partial^2}{\partial x^2}+V(x).
}
\end{equation}

The Hamiltonian is one of the most important operators in quantum mechanics. It represents the total energy of the system and determines its time evolution. The time-dependent Schrödinger equation can therefore be written in terms of the Hamiltonian as
\begin{equation}
i\hbar\frac{\partial\psi(x,t)}{\partial t}
=\hat{H}\psi(x,t).
\end{equation}
For a time-independent Hamiltonian, the time-independent Schrödinger equation takes the compact form
\begin{equation}
\boxed{
\hat{H}\psi_n(x)=E_n\psi_n(x).
}
\end{equation}

This is an eigenvalue equation. The functions $\psi_n(x)$ are called the \textbf{energy eigenfunctions} or \textbf{energy eigenstates}, while $E_n$ are the corresponding \textbf{energy eigenvalues}. The subscript $n$ labels the different solutions of the eigenvalue equation.
The physical significance of this equation is that a measurement of the energy of a system prepared in an energy eigenstate $\psi_n(x)$ always yields the corresponding eigenvalue $E_n$. Thus, the possible outcomes of an energy measurement are determined by the eigenvalues of the Hamiltonian.

The eigenvalues need not always form a discrete set. For example, particles confined by a potential well generally have discrete bound energy levels, whereas a free particle can have a continuous range of energies. The nature of the energy spectrum depends on the potential and the boundary conditions of the physical system.

\paragraph{Stationary States.}

For an energy eigenstate, the complete time-dependent wavefunction is
\begin{equation}
\psi_n(x,t)=\psi_n(x)e^{-iE_nt/\hbar}.
\end{equation}

Although the wavefunction acquires a time-dependent complex phase, its probability density is
\begin{align}
|\psi_n(x,t)|^2
&=\psi_n^*(x)e^{iE_nt/\hbar}
  \psi_n(x)e^{-iE_nt/\hbar}\\
&=|\psi_n(x)|^2.
\end{align}

Thus, the probability density does not change with time. Such states are called \textbf{stationary states}.

It is important to distinguish between a stationary wavefunction and a time-independent wavefunction. The wavefunction itself generally depends on time through its complex phase, but its probability density and the expectation values of time-independent observables remain constant.

\paragraph{Orthonormality and Completeness.}

For a Hermitian Hamiltonian, eigenfunctions corresponding to distinct energy eigenvalues are orthogonal. Within a degenerate eigenspace, the eigenfunctions can also be chosen to form an orthonormal set. For a system with a purely discrete spectrum, a complete set of normalizable energy eigenfunctions provides a basis in which any normalizable state can be expanded.
\begin{equation}
\int_{-\infty}^{\infty}
\psi_n^*(x)\psi_m(x)\,dx
=
\delta_{nm}
=
\begin{cases}
1, & n=m,\\
0, & n\neq m.
\end{cases}
\end{equation}

Here, $\delta_{nm}$ is the Kronecker delta. The condition states that each eigenfunction is normalized and that eigenfunctions corresponding to different energy eigenvalues are orthogonal. 
When the eigenfunctions form a complete discrete basis, an arbitrary normalizable wavefunction can be expressed as a linear combination of these eigenfunctions:
\begin{equation}
\psi(x)=\sum_n c_n\psi_n(x),
\end{equation}
where $c_n$ are complex expansion coefficients.
Using the orthonormality condition, the coefficients can be obtained from
\begin{equation}
c_n=\int_{-\infty}^{\infty}
\psi_n^*(x)\psi(x)\,dx.
\end{equation}

The completeness of the eigenfunctions means that they provide a
sufficient set of basis functions to represent any physically
allowed state within the Hilbert space of the system.

\paragraph{Time Evolution of a General State.}

Although energy eigenstates are particularly simple because their probability distributions do not change with time, they do not represent the most general quantum state. A system can be prepared in a superposition of several energy eigenstates. The ability to express an arbitrary state in terms of energy eigenstates is a consequence of the completeness of the eigenfunctions and is central to understanding quantum dynamics:
\begin{equation}
\psi(x)=\sum_n c_n\psi_n(x).
\end{equation}

Since each energy eigenstate evolves independently with its own
phase factor, the time-dependent wavefunction becomes
\begin{equation}
\boxed{
\psi(x,t)=\sum_n c_n\psi_n(x)e^{-iE_nt/\hbar}.
}
\end{equation}

The probability density is now
\begin{align}
|\psi(x,t)|^2
&=
\sum_{n,m}c_n^*c_m\,
\psi_n^*(x)\psi_m(x)
e^{i(E_n-E_m)t/\hbar}.
\end{align}

Unlike the probability density of an individual energy eigenstate, this expression generally depends on time because of the relative phases accumulated between different energy eigenstates.

Consequently, a superposition of energy eigenstates is generally
not stationary. The time evolution of the relative phases can lead to observable changes in the probability distribution, even though the individual energy eigenstates remain stationary.

For systems with a continuous energy spectrum, the summation over discrete eigenstates is supplemented by an integration over the continuous energy eigenvalues.

\paragraph{Momentum Representation.}

So far, we have described quantum states using their wavefunctions in position space. However, the same physical state can also be represented in momentum space. The two representations are related through a Fourier transform.

The momentum operator in the position representation is
\begin{equation}
\hat{p}=-i\hbar\frac{\partial}{\partial x}.
\end{equation}

Its eigenfunctions satisfy
\begin{equation}
-i\hbar\frac{\partial}{\partial x}\psi_p(x)
=p\psi_p(x),
\end{equation}
with solutions of the form
\begin{equation}
\psi_p(x)=\frac{1}{\sqrt{2\pi\hbar}}e^{ipx/\hbar}.
\end{equation}

These are plane-wave states with well-defined momentum. They form a continuous set of momentum eigenstates.

An arbitrary wavefunction can be expressed as a superposition of
these plane waves:
\begin{equation}
\boxed{
\psi(x)=\frac{1}{\sqrt{2\pi\hbar}}
\int_{-\infty}^{\infty}
\phi(p)e^{ipx/\hbar}\,dp,
}
\end{equation}
where $\phi(p)$ is the wavefunction in momentum space. The inverse Fourier transform is
\begin{equation}
\phi(p)=\frac{1}{\sqrt{2\pi\hbar}}
\int_{-\infty}^{\infty}
\psi(x)e^{-ipx/\hbar}\,dx.
\end{equation}

The quantity $|\phi(p)|^2$ gives the probability density for
measuring the momentum of the particle. Thus, the position-space
and momentum-space wavefunctions provide two complementary
representations of the same quantum state.

\paragraph{Expectation Values and Normalization.}

Quantum mechanics generally does not predict a definite outcome
for every measurement performed on a system prepared in an arbitrary state. Instead, it provides the probabilities of obtaining different measurement outcomes.
While the wavefunction determines the probability distribution associated with a measurement, expectation values provide a convenient way to characterize the statistical properties of measurement outcomes.

The \textbf{expectation value} of an observable is the statistical average of the results obtained from many measurements on identically prepared systems. It does not necessarily correspond to an outcome that can be obtained in an individual measurement.
For an observable represented by the Hermitian operator $\hat{G}$,
its expectation value in a state $\psi(x,t)$ is
\begin{equation}
\boxed{
\langle \hat{G}\rangle
=
\int_{-\infty}^{\infty}
\psi^*(x,t)\hat{G}\psi(x,t)\,dx.
}
\end{equation}

For example, the expectation value of position is
\begin{equation}
\langle x\rangle
=
\int_{-\infty}^{\infty}
\psi^*(x,t)x\psi(x,t)\,dx,
\end{equation}
while the expectation value of momentum is
\begin{equation}
\langle p\rangle
=
\int_{-\infty}^{\infty}
\psi^*(x,t)
\left(-i\hbar\frac{\partial}{\partial x}\right)
\psi(x,t)\,dx.
\end{equation}

The wavefunction must also satisfy the normalization condition
\begin{equation}
\boxed{
\int_{-\infty}^{\infty}|\psi(x,t)|^2\,dx=1.
}
\end{equation}

This condition expresses the fact that the particle must be found somewhere in space. The quantity $|\psi(x,t)|^2dx$ represents the probability of finding the particle within the interval
$[x,x+dx]$.

For a normalized state, the expansion coefficients in a complete
discrete energy eigenbasis satisfy
\begin{equation}
\sum_n |c_n|^2=1.
\end{equation}
According to the Born rule, $|c_n|^2$ is the probability of
obtaining the energy eigenvalue $E_n$ when measuring the energy
of the system.

The normalization condition is preserved during time evolution
under a Hermitian, time-independent Hamiltonian. This ensures that the total probability of finding the particle remains unity.


\section{Bra-Ket Formalism}

In the previous sections, we described the state of a quantum particle using a wavefunction $\psi(x)$ in the position representation. While this description is particularly useful for studying the motion of particles, it is not always the most convenient way to formulate
quantum mechanics. For example, the description of a spin-$1/2$
particle does not necessarily involve a spatial wavefunction, and the mathematical treatment of composite quantum systems can become rather cumbersome when expressed entirely in terms of wavefunctions.

A more general formulation of quantum mechanics represents the state of a physical system as a vector in an abstract complex vector space called a \textbf{Hilbert space}. This representation is known as the \textbf{Dirac bra-ket formalism}, named after Paul Dirac. It provides a unified mathematical language for describing quantum states,
observables, measurements and time evolution, independently of the physical system under consideration.

The state of a quantum system is represented by a ket vector
$\ket{\psi}$ belonging to a Hilbert space $\mathcal{H}$. A Hilbert space is a complete complex vector space equipped with an inner product. The inner product allows us to define the length of a vector, the orthogonality of two vectors and the probability amplitudes associated with different measurement outcomes.

The state vector contains all the information necessary to predict the outcomes of measurements performed on the system. Different representations of the same state, such as the position and momentum representations introduced earlier, correspond to different choices of basis in the Hilbert space.

\paragraph{Ket as a Column Vector.}

A ket is the mathematical representation of a quantum state. In a finite-dimensional Hilbert space, it can be expressed as a column vector in a chosen basis.

Consider a three-dimensional Hilbert space spanned by three
orthonormal basis vectors
$\{\ket{a_1},\ket{a_2},\ket{a_3}\}$. An arbitrary state in this
space can be written as
\begin{equation}
\ket{\psi}
=
\alpha_1\ket{a_1}
+\alpha_2\ket{a_2}
+\alpha_3\ket{a_3},
\end{equation}
where $\alpha_1,\alpha_2,\alpha_3$ are complex numbers called
probability amplitudes.

In the chosen basis, the state can be represented by the column vector
\begin{equation}
\ket{\psi}
=
\begin{pmatrix}
\alpha_1\\
\alpha_2\\
\alpha_3
\end{pmatrix}.
\end{equation}

The coefficients $\alpha_i$ determine the amplitudes associated
with the corresponding basis states. If the state is normalized,
they satisfy
\begin{equation}
|\alpha_1|^2+|\alpha_2|^2+|\alpha_3|^2=1.
\end{equation}

According to the Born rule, $|\alpha_i|^2$ gives the probability
of obtaining the outcome associated with the basis state
$\ket{a_i}$ when the system is measured in this basis.

\paragraph{Bra as a Row Vector.}

Associated with every ket vector is a corresponding bra vector.
The bra is defined as the Hermitian conjugate of the ket, which
involves taking the complex conjugate of every component and
transposing the vector.

For the state considered above,
\begin{equation}
\bra{\psi}=\ket{\psi}^{\dagger}.
\end{equation}

Explicitly,
\begin{equation}
\bra{\psi}
=
\begin{pmatrix}
\alpha_1^*&
\alpha_2^*&
\alpha_3^*
\end{pmatrix}.
\end{equation}

Here, the superscript $*$ denotes complex conjugation, while
$\dagger$ denotes the Hermitian conjugate.

The distinction between a transpose and a Hermitian conjugate
is important in quantum mechanics because the components of
quantum states and operators are generally complex.

\paragraph{Inner Product.}

The inner product between two quantum states $\ket{\psi}$ and
$\ket{\phi}$ is represented by $\braket{\phi|\psi}$. It is obtained by multiplying the bra corresponding to $\ket{\phi}$ with the ket $\ket{\psi}$.

For two states represented in the same orthonormal basis,
\begin{equation}
\ket{\psi}
=
\begin{pmatrix}
\psi_1\\
\psi_2\\
\vdots\\
\psi_N
\end{pmatrix},
\qquad
\ket{\phi}
=
\begin{pmatrix}
\phi_1\\
\phi_2\\
\vdots\\
\phi_N
\end{pmatrix},
\end{equation}
their inner product is
\begin{equation}
\boxed{
\braket{\phi|\psi}
=
\sum_{i=1}^{N}\phi_i^*\psi_i.
}
\end{equation}

The inner product is generally a complex number and provides
a measure of the overlap between two quantum states.

Several important properties follow from this definition:
\begin{align}
\braket{\phi|\psi}
&=\braket{\psi|\phi}^*,\\
\braket{\psi|\psi}
&\geq 0,\\
\braket{\psi|\psi}
&=0 \quad \text{only if } \ket{\psi}=0.
\end{align}

The inner product of a state with itself is called its squared norm.
A physically allowed state is conventionally normalized such that
\begin{equation}
\boxed{
\braket{\psi|\psi}=1.
}
\end{equation}

Two states are said to be orthogonal if their inner product vanishes:
\begin{equation}
\braket{\phi|\psi}=0.
\end{equation}

Orthogonality plays an important role in quantum measurements.
For example, two orthogonal states can be perfectly distinguished through an appropriately chosen projective measurement.

It is also useful to distinguish between orthogonal state vectors and physically equivalent state vectors. Multiplying a normalised state by an overall phase factor $e^{i\theta}$ does not change any measurement probabilities. Thus, $\ket{\psi}$ and
$e^{i\theta}\ket{\psi}$ represent the same physical state.

\paragraph{Operators in Bra-Ket Formalism.}

Physical observables and quantum operations are represented by
linear operators acting on state vectors. An operator $\hat{A}$
maps a state vector into another vector in the Hilbert space:
\begin{equation}
\hat{A}\ket{\psi}=\ket{\phi}.
\end{equation}

An operator is linear if it satisfies
\begin{equation}
\hat{A}\left(
\alpha\ket{\psi}+\beta\ket{\phi}
\right)
=
\alpha\hat{A}\ket{\psi}
+\beta\hat{A}\ket{\phi},
\end{equation}
where $\alpha$ and $\beta$ are arbitrary complex numbers.

In a finite-dimensional Hilbert space, an operator can be represented
by a matrix. For example, if
\begin{equation}
\ket{\psi}
=
\begin{pmatrix}
\psi_1\\
\psi_2
\end{pmatrix},
\qquad
\hat{A}
=
\begin{pmatrix}
A_{11}&A_{12}\\
A_{21}&A_{22}
\end{pmatrix},
\end{equation}
then
\begin{equation}
\hat{A}\ket{\psi}
=
\begin{pmatrix}
A_{11}\psi_1+A_{12}\psi_2\\
A_{21}\psi_1+A_{22}\psi_2
\end{pmatrix}.
\end{equation}

The matrix representation depends on the choice of basis, but the
physical operator itself does not.

The Hermitian conjugate of an operator is obtained by taking the
transpose and complex conjugate of its matrix representation.
An operator is called Hermitian if
\begin{equation}
\hat{A}^{\dagger}=\hat{A}.
\end{equation}

Hermitian operators are particularly important because they represent physical observables and have real eigenvalues.

\subsection{An Observable}

An observable is a measurable physical quantity, such as position, momentum, energy or angular momentum. In quantum mechanics, an observable is represented by a Hermitian operator.

The Hermiticity condition ensures that the eigenvalues of the
operator, which correspond to the possible outcomes of an ideal
projective measurement, are real.

Consider an observable represented by the operator $\hat{A}$.
Its eigenvalue equation is
\begin{equation}
\boxed{
\hat{A}\ket{a_i}=a_i\ket{a_i},
}
\end{equation}
where $a_i$ is an eigenvalue and $\ket{a_i}$ is the corresponding
eigenstate.

If a quantum system is prepared in an eigenstate $\ket{a_i}$,
a measurement of the observable $\hat{A}$ yields the value $a_i$
with certainty.
For a Hermitian observable, eigenstates corresponding to different eigenvalues are orthogonal. Within a degenerate eigenspace, an orthonormal basis can always be chosen. Thus, the eigenstates $\ket{a_i}$ can be chosen to form an orthonormal basis:
\begin{equation}
\braket{a_i|a_j}=\delta_{ij}.
\end{equation}
An arbitrary normalized state can therefore be expanded as
\begin{equation}
\ket{\psi}=\sum_i c_i\ket{a_i},
\end{equation}
where
\begin{equation}
c_i=\braket{a_i|\psi}.
\end{equation}
According to the Born rule, the probability of obtaining the measurement outcome $a_i$ is
\begin{equation}
\boxed{
P(a_i)=|\braket{a_i|\psi}|^2=|c_i|^2.
}
\end{equation}
The expectation value of an observable $\hat{A}$ in a normalized state $\ket{\psi}$ is
\begin{equation}
\boxed{
\langle A\rangle=\bra{\psi}\hat{A}\ket{\psi}.
}
\end{equation}

Using the expansion in the eigenbasis of $\hat{A}$, we obtain
\begin{align}
\langle A\rangle
&=
\left(\sum_i c_i^*\bra{a_i}\right)
\hat{A}
\left(\sum_j c_j\ket{a_j}\right)\\
&=
\sum_{i,j}c_i^*c_j
\bra{a_i}\hat{A}\ket{a_j}\\
&=
\sum_{i,j}c_i^*c_j a_j
\braket{a_i|a_j}\\
&=
\sum_i |c_i|^2a_i.
\end{align}

Thus, the expectation value is the probability-weighted average
of the possible measurement outcomes. It represents the statistical average obtained from a large number of measurements on identically prepared systems.


\subsection{Identity Operator}

The identity operator $\hat{I}$ is an operator that leaves every
state vector unchanged:
\begin{equation}
\hat{I}\ket{\psi}=\ket{\psi}.
\end{equation}

In a finite-dimensional Hilbert space, the identity operator is
represented by the identity matrix. For example, in a
three-dimensional space,
\begin{equation}
\hat{I}
=
\begin{pmatrix}
1&0&0\\
0&1&0\\
0&0&1
\end{pmatrix}.
\end{equation}

The identity operator can also be expressed in terms of a complete
orthonormal basis $\{\ket{a_i}\}$:
\begin{equation}
\boxed{
\hat{I}=\sum_{i=1}^{N}\ket{a_i}\bra{a_i}.
}
\end{equation}

This expression is known as the \textbf{completeness relation}.
To understand its significance, consider its action on an arbitrary
state $\ket{\psi}$:
\begin{align}
\hat{I}\ket{\psi}
&=
\sum_i\ket{a_i}\bra{a_i}\ket{\psi}\\
&=
\sum_i\braket{a_i|\psi}\ket{a_i}\\
&=\ket{\psi}.
\end{align}

Thus, any state can be reconstructed from its projections onto
the members of a complete orthonormal basis.
The completeness relation is extremely useful because it allows
us to insert a resolution of the identity at different stages of
a calculation. It also provides the mathematical foundation for
expanding arbitrary quantum states in a chosen basis.
For a continuous basis, such as the position basis, the summation
is replaced by an integral:
\begin{equation}
\hat{I}
=
\int_{-\infty}^{\infty}
\ket{x}\bra{x}\,dx.
\end{equation}

\subsection{State After Measurement}

Quantum measurement is fundamentally different from classical
measurement. In classical mechanics, an ideal measurement is
generally assumed to reveal a pre-existing value of a physical
quantity without changing the state of the system. In quantum
mechanics, however, a measurement can alter the state of the
system.

Consider a projective measurement of an observable $\hat{A}$
whose orthonormal eigenstates are $\{\ket{a_i}\}$. An arbitrary
normalized state can be expressed as
\begin{equation}
\ket{\psi}=\sum_i c_i\ket{a_i},
\end{equation}
where $c_i=\braket{a_i|\psi}$.

The measurement yields one of the eigenvalues $a_i$, with
probability
\begin{equation}
\boxed{
P(a_i)=|\braket{a_i|\psi}|^2.
}
\end{equation}

If the measurement produces the outcome $a_i$, the state is
projected onto the corresponding eigenstate $\ket{a_i}$.

This process can be described using the projection operator
\begin{equation}
\hat{P}_i=\ket{a_i}\bra{a_i}.
\end{equation}

Applying this operator to the initial state gives
\begin{equation}
\hat{P}_i\ket{\psi}
=
\ket{a_i}\braket{a_i|\psi}.
\end{equation}

The resulting state is generally not normalized. Its norm is
\begin{align}
\left\|
\hat{P}_i\ket{\psi}
\right\|^2
&=
\bra{\psi}\hat{P}_i^\dagger\hat{P}_i\ket{\psi}\\
&=
\bra{\psi}\hat{P}_i\ket{\psi}\\
&=
|\braket{a_i|\psi}|^2\\
&=P(a_i).
\end{align}

Here, we have used the properties
$\hat{P}_i^\dagger=\hat{P}_i$ and
$\hat{P}_i^2=\hat{P}_i$.

To obtain a normalized post-measurement state, we divide by
the square root of the probability:
\begin{equation}
\boxed{
\ket{\psi}
\longrightarrow
\frac{\hat{P}_i\ket{\psi}}{\sqrt{P(a_i)}}
=
\frac{\ket{a_i}\braket{a_i|\psi}}
{\sqrt{P(a_i)}}.
}
\end{equation}

For a non-degenerate projective measurement, this reduces to
the eigenstate $\ket{a_i}$, apart from an overall phase factor
that has no physical significance.

An important feature of quantum measurement is that the
measurement outcome is probabilistic when the initial state
is a superposition of different eigenstates. Once an outcome
is obtained, however, an immediate repetition of the same
ideal measurement yields the same result with certainty.

\paragraph{Measurement and linearity.}

The unnormalized projection
$\hat{P}_i\ket{\psi}$ is a linear operation. However, the
normalized state-update rule involves division by
$\sqrt{P(a_i)}$, which depends on the initial state.
Consequently, the normalized state-update rule for a
measurement with a specified outcome is nonlinear.
This is an important distinction between quantum measurement
and unitary evolution. Unitary transformations preserve
superpositions and evolve quantum states linearly, whereas
the normalized state-update rule describes the conditional
state following a particular measurement outcome.
The measurement postulate provides the connection between
the mathematical description of a quantum state and the
probabilistic outcomes observed in experiments.


\section{An Example: Quantum Coin Toss}

To develop an intuition for quantum superposition and measurement,
consider a simple two-outcome system analogous to tossing a coin.
A classical coin can produce one of two outcomes: Heads or Tails.
We represent these two possibilities by the orthonormal basis states
\begin{equation}
\{ \ket{H}, \ket{T} \},
\end{equation}
which span a two-dimensional Hilbert space.
In this description, $\ket{H}$ represents the state corresponding
to Heads, while $\ket{T}$ represents the state corresponding to
Tails. These states are orthogonal:
\begin{equation}
\braket{H|T}=0,
\qquad
\braket{H|H}=\braket{T|T}=1.
\end{equation}

A general quantum state in this two-dimensional Hilbert space can
be expressed as a linear superposition of the two basis states:
\begin{equation}
\boxed{
\ket{\psi}
=
\alpha\ket{H}
+
\beta\ket{T},
}
\end{equation}
where $\alpha$ and $\beta$ are complex probability amplitudes.
The normalization condition requires
\begin{equation}
|\alpha|^2+|\beta|^2=1.
\end{equation}

In the basis $\{\ket{H},\ket{T}\}$, the state can equivalently
be represented as a column vector:
\begin{equation}
\ket{\psi}
=
\begin{pmatrix}
\alpha\\
\beta
\end{pmatrix}.
\end{equation}

Unlike a classical coin, which is described by a probability
distribution over Heads and Tails, a quantum coin can exist in
a superposition of the two basis states. The coefficients
$\alpha$ and $\beta$ are amplitudes rather than probabilities.
Their squared magnitudes determine the probabilities of
different measurement outcomes.

\paragraph{Global and Relative Phase.}

The probability amplitudes are generally complex numbers.
Consequently, a quantum state can contain phase information
in addition to the probabilities associated with its basis states.

Consider multiplying the entire state by a complex phase factor
$e^{i\theta}$:
\begin{equation}
\ket{\psi}
=
\alpha\ket{H}+\beta\ket{T}
\quad\longrightarrow\quad
e^{i\theta}\ket{\psi}.
\end{equation}

The resulting state is
\begin{equation}
\ket{\psi'}
=
e^{i\theta}\alpha\ket{H}
+
e^{i\theta}\beta\ket{T}.
\end{equation}

Since the overall phase factor has unit magnitude, it does not
affect the probability of any measurement outcome. In particular,
\begin{equation}
|\braket{H|\psi'}|^2
=
|\braket{H|\psi}|^2,
\end{equation}
and similarly for the Tails outcome.

Therefore, the states
\begin{equation}
\ket{\psi}
\quad\text{and}\quad
e^{i\theta}\ket{\psi}
\end{equation}
represent the same physical state. Such a phase is called a
\textbf{global phase} and has no observable consequences.

The situation is different when the phase is introduced between
the two components of a superposition. Consider
\begin{equation}
\ket{\psi}
=
\alpha\ket{H}+\beta\ket{T}
\end{equation}
and
\begin{equation}
\ket{\psi'}
=
\alpha\ket{H}+e^{i\theta}\beta\ket{T}.
\end{equation}

In general, these two states are physically distinguishable.
The phase difference between the two components is called the
\textbf{relative phase}.
The physical significance of relative phase becomes apparent
when measurements are performed in a basis different from
$\{\ket{H},\ket{T}\}$.

\paragraph{Born Rule.}

According to the Born rule, the probability of obtaining a
particular measurement outcome is given by the squared modulus
of the probability amplitude associated with that outcome.
For a measurement in the $\{\ket{H},\ket{T}\}$ basis, the
probabilities are
\begin{align}
P(H)
&=
|\braket{H|\psi}|^2
=
|\alpha|^2,
\\
P(T)
&=
|\braket{T|\psi}|^2
=
|\beta|^2.
\end{align}

These probabilities satisfy
\begin{equation}
P(H)+P(T)=1.
\end{equation}

For example, consider the state
\begin{equation}
\ket{\psi}
=
\frac{1}{\sqrt{2}}
\left(\ket{H}+\ket{T}\right).
\end{equation}

The probabilities of obtaining Heads and Tails are
\begin{equation}
P(H)=P(T)=\frac{1}{2}.
\end{equation}

Thus, a measurement in this basis produces Heads or Tails
with equal probability.

\paragraph{Projection Operators.}
The measurement of a quantum coin in the $\{\ket{H},\ket{T}\}$ basis can be described using projection operators. The projectors corresponding to the two possible outcomes are
\begin{align}
\hat{P}_H &= \ket{H}\bra{H},\\
\hat{P}_T &= \ket{T}\bra{T}.
\end{align}
Using the matrix representations
\begin{equation}
\ket{H}=\begin{pmatrix}1\\0\end{pmatrix},
\qquad
\ket{T}=\begin{pmatrix}0\\1\end{pmatrix},
\end{equation}
the corresponding projection operators are
\begin{equation}
\hat{P}_H=
\begin{pmatrix}
1&0\\
0&0
\end{pmatrix},
\qquad
\hat{P}_T=
\begin{pmatrix}
0&0\\
0&1
\end{pmatrix}.
\end{equation}
Consider an arbitrary normalized state
\begin{equation}
\ket{\psi}=\alpha\ket{H}+\beta\ket{T}
=\begin{pmatrix}\alpha\\\beta\end{pmatrix}.
\end{equation}
The action of the projectors on this state gives
\begin{align}
\hat{P}_H\ket{\psi}
&=\alpha\ket{H},\\
\hat{P}_T\ket{\psi}
&=\beta\ket{T}.
\end{align}
The probabilities of obtaining Heads and Tails are given by the squared norms of the corresponding projected states:
\begin{align}
P(H)&=\bra{\psi}\hat{P}_H\ket{\psi}=|\alpha|^2,\\
P(T)&=\bra{\psi}\hat{P}_T\ket{\psi}=|\beta|^2.
\end{align}
These expressions reproduce the Born rule. Furthermore, the projectors satisfy
\begin{equation}
\hat{P}_H+\hat{P}_T=\hat{I},
\qquad
\hat{P}_H\hat{P}_T=0,
\qquad
\hat{P}_H^2=\hat{P}_H,
\qquad
\hat{P}_T^2=\hat{P}_T.
\end{equation}
The first relation expresses the completeness of the measurement outcomes, while the second indicates that the two outcomes are mutually exclusive. The idempotency of the projectors ensures that a repeated application of the same projector does not change the projected state.
If the measurement yields Heads, the post-measurement state is obtained by normalizing the projected state:
\begin{equation}
\ket{\psi_H}
=\frac{\hat{P}_H\ket{\psi}}{\sqrt{P(H)}}
=\frac{\alpha}{|\alpha|}\ket{H}.
\end{equation}
Apart from an overall phase, this is simply $\ket{H}$. Similarly, obtaining Tails leaves the system in the state $\ket{T}$, apart from an overall phase. Thus, projection operators provide a compact mathematical description of both the probability of a measurement outcome and the corresponding state update.

\paragraph{Relative Phase and Measurement Basis.}
To understand why relative phase matters, consider the two states
\begin{align}
\ket{\psi_+}
&=\frac{1}{\sqrt{2}}\left(\ket{H}+\ket{T}\right),\\
\ket{\psi_-}
&=\frac{1}{\sqrt{2}}\left(\ket{H}-\ket{T}\right).
\end{align}
Both states produce identical measurement probabilities in the Heads-Tails basis, with equal probabilities of obtaining either outcome. However, consider a different measurement basis defined by
\begin{align}
\ket{+}
&=\frac{1}{\sqrt{2}}\left(\ket{H}+\ket{T}\right),\\
\ket{-}
&=\frac{1}{\sqrt{2}}\left(\ket{H}-\ket{T}\right).
\end{align}
These two states are orthonormal and therefore form another valid measurement basis. The corresponding projection operators are
\begin{align}
\hat{P}_+ &= \ket{+}\bra{+}
=\frac{1}{2}
\begin{pmatrix}
1&1\\
1&1
\end{pmatrix},\\
\hat{P}_- &= \ket{-}\bra{-}
=\frac{1}{2}
\begin{pmatrix}
1&-1\\
-1&1
\end{pmatrix},
\end{align}
where the matrices are expressed in the $\{\ket{H},\ket{T}\}$ basis. If the system is prepared in $\ket{\psi_+}$, the action of these projectors gives
\begin{align}
\hat{P}_+\ket{\psi_+}&=\ket{\psi_+},\\
\hat{P}_-\ket{\psi_+}&=0.
\end{align}
The corresponding measurement probabilities are therefore
\begin{align}
P(+)&=\bra{\psi_+}\hat{P}_+\ket{\psi_+}=1,\\
P(-)&=\bra{\psi_+}\hat{P}_-\ket{\psi_+}=0.
\end{align}
The outcome is therefore always $+$. On the other hand, if the system is prepared in $\ket{\psi_-}$, we obtain
\begin{align}
\hat{P}_+\ket{\psi_-}&=0,\\
\hat{P}_-\ket{\psi_-}&=\ket{\psi_-},
\end{align}
giving
\begin{align}
P(+)&=\bra{\psi_-}\hat{P}_+\ket{\psi_-}=0,\\
P(-)&=\bra{\psi_-}\hat{P}_-\ket{\psi_-}=1.
\end{align}
The outcome is now always $-$. Thus, although the two states are indistinguishable through measurements in the Heads-Tails basis, they can be perfectly distinguished by measurements in the $\{\ket{+},\ket{-}\}$ basis.
This example illustrates a fundamental feature of quantum mechanics: the relative phase between the components of a superposition is physically meaningful, even when it does not affect the probabilities associated with the original basis. The choice of measurement basis determines how this phase information manifests itself in the measurement outcomes.

\paragraph{Quantum Superposition versus Classical Randomness.}

It is useful to compare a coherent quantum superposition with
a classical probabilistic mixture.
Consider a classical coin that has a probability of $1/2$ of
being Heads and $1/2$ of being Tails. The coin is always in
one of the two classical configurations, but we may not know
which one. This is an example of classical uncertainty.

A quantum system in the state
\begin{equation}
\ket{\psi_+}
=
\frac{1}{\sqrt{2}}
\left(\ket{H}+\ket{T}\right)
\end{equation}
is fundamentally different. The system is in a coherent
superposition of the two basis states, and the relative phase
between them can be revealed through an appropriately chosen
measurement.
In particular, a measurement in the
$\{\ket{+},\ket{-}\}$ basis always gives the outcome $+$ for
this coherent superposition. A classical 50:50 mixture of
Heads and Tails, on the other hand, gives either outcome
with equal probability when measured in the same basis.
This distinction is central to quantum mechanics. Quantum
superposition involves probability amplitudes that can
interfere with one another, whereas classical probabilities
are combined directly.
We will revisit this distinction when introducing density
matrices and mixed quantum states later in this chapter.

\paragraph{Measurement Outcome and State Update.}

Although a quantum system can exist in a superposition of
different measurement eigenstates before measurement, an
individual measurement produces a definite outcome.

For a measurement in the Heads-Tails basis, the system is
found either in the state $\ket{H}$ or in the state
$\ket{T}$ after measurement.
For example, if the initial state is
\begin{equation}
\ket{\psi}
=
\alpha\ket{H}+\beta\ket{T},
\end{equation}
then obtaining the outcome Heads leaves the system in the
state $\ket{H}$, while obtaining Tails leaves it in the
state $\ket{T}$.
If the same ideal measurement is performed immediately
again, the same outcome is obtained with certainty.
The transition from a superposition to a definite
measurement outcome is described by the quantum measurement
postulate introduced in the previous section.
This raises an important conceptual question: the
Schrödinger equation describes a continuous and deterministic
evolution of the quantum state, whereas a measurement
produces a single outcome probabilistically. Understanding
the relationship between these two descriptions is one
aspect of the \textbf{measurement problem} in quantum
mechanics.
The significance of this distinction will become clearer
when we study quantum time evolution and measurement in
greater detail.


\section{Time Evolution}

The state of a quantum system generally changes with time. The equation
governing this evolution is the time-dependent Schrödinger equation,
\begin{equation}
i\hbar \frac{d}{dt}\ket{\psi(t)}
=
\hat{H}(t)\ket{\psi(t)},
\end{equation}
where $\hat{H}(t)$ is the Hamiltonian operator. The Hamiltonian is a
Hermitian operator and represents the total energy of the system. It
therefore plays the role of the generator of time evolution, in much the
same way that momentum generates spatial translations.

We will first consider a time-independent Hamiltonian, for which the
evolution can be expressed particularly simply. We will then generalize
the discussion to Hamiltonians that depend explicitly on time.

\paragraph{Time-independent Hamiltonian.}

Consider a system described by a Hamiltonian $\hat{H}$ that does not
explicitly depend on time. Its energy eigenstates satisfy
\begin{equation}
\hat{H}\ket{E_n}=E_n\ket{E_n},
\end{equation}
where $E_n$ is the energy eigenvalue corresponding to the eigenstate
$\ket{E_n}$.

Since the energy eigenstates form a complete basis, an arbitrary initial
state can be expanded in this basis:
\begin{equation}
\ket{\psi(0)}
=
\sum_n c_n\ket{E_n},
\end{equation}
where the complex coefficients $c_n$ determine the initial state.

To determine how this state evolves, we substitute the expansion into
the time-dependent Schrödinger equation. Since each energy eigenstate
evolves independently under a time-independent Hamiltonian, the
coefficient of $\ket{E_n}$ acquires a time-dependent phase factor:
\begin{equation}
\boxed{
\ket{\psi(t)}
=
\sum_n c_n e^{-iE_n t/\hbar}\ket{E_n}.
}
\label{eq:time_evolution_energy_basis}
\end{equation}

Thus, each energy eigenstate evolves with a phase that depends on its
energy and the elapsed time.

\paragraph{Evolution of an energy eigenstate.}

Suppose the system is initially prepared in a single energy eigenstate
$\ket{E_n}$. Its subsequent evolution is
\begin{equation}
\ket{\psi(t)}
=
e^{-iE_n t/\hbar}\ket{E_n}.
\end{equation}

The time dependence appears only as an overall phase factor. Since a
global phase has no observable consequences, the physical state remains
unchanged. Such a state is called a \emph{stationary state}.

This does not mean that the wavefunction is independent of time. Rather,
its time dependence is such that the probability density and the
expectation values of observables remain constant.

\paragraph{Evolution of a superposition.}

The situation is different when the initial state is a superposition of
two or more energy eigenstates. Consider, for example,
\begin{equation}
\ket{\psi(0)}
=
c_1\ket{E_1}+c_2\ket{E_2}.
\end{equation}
At a later time, the state becomes
\begin{equation}
\ket{\psi(t)}
=
c_1 e^{-iE_1t/\hbar}\ket{E_1}
+
c_2 e^{-iE_2t/\hbar}\ket{E_2}.
\end{equation}

The relative phase between the two components evolves as
\begin{equation}
e^{-i(E_1-E_2)t/\hbar}.
\end{equation}
Unlike a global phase, this relative phase can have observable
consequences.

For example, the expectation value of an observable $\hat{A}$ is
\begin{equation}
\langle A\rangle_t
=
\bra{\psi(t)}\hat{A}\ket{\psi(t)}.
\end{equation}
Using the general expansion in the energy eigenbasis, we obtain
\begin{equation}
\langle A\rangle_t
=
\sum_{m,n}
c_m^*c_n
e^{i(E_m-E_n)t/\hbar}
\bra{E_m}\hat{A}\ket{E_n}.
\label{eq:expectation_time_evolution}
\end{equation}

The terms with $m\neq n$ contain oscillating phase factors. Consequently,
the expectation value of an observable can change with time even though
the Hamiltonian itself is time-independent.

If $\hat{A}$ commutes with the Hamiltonian, its expectation value is
constant in time. In particular, the energy expectation value is
conserved for a time-independent Hamiltonian.

\paragraph{Example: A two-level system.}

Consider a system initially prepared in an equal superposition of two
energy eigenstates:
\begin{equation}
\ket{\psi(0)}
=
\frac{1}{\sqrt{2}}
\left(\ket{E_1}+\ket{E_2}\right).
\end{equation}
Its time evolution is
\begin{equation}
\ket{\psi(t)}
=
\frac{1}{\sqrt{2}}
\left(
e^{-iE_1t/\hbar}\ket{E_1}
+
e^{-iE_2t/\hbar}\ket{E_2}
\right).
\end{equation}

Removing an overall phase, which has no physical significance, gives
\begin{equation}
\ket{\psi(t)}
=
\frac{1}{\sqrt{2}}
\left(
\ket{E_1}
+
e^{-i\Delta E t/\hbar}\ket{E_2}
\right),
\end{equation}
where $\Delta E=E_2-E_1$.

The relative phase therefore evolves at an angular frequency
\begin{equation}
\omega = \frac{\Delta E}{\hbar}.
\end{equation}

This phase evolution can be detected by measuring an observable whose
eigenstates are superpositions of $\ket{E_1}$ and $\ket{E_2}$. The
measurement probabilities can then oscillate in time, with a period
\begin{equation}
T = \frac{2\pi\hbar}{|\Delta E|}.
\end{equation}

This simple example illustrates an important principle: even when the
Hamiltonian is time-independent, a quantum system can exhibit
nontrivial dynamics because the relative phases between energy
eigenstates evolve with time.

\paragraph{The time-evolution operator.}

The evolution of a quantum state can be expressed more generally using
an operator that acts on the initial state. For a time-independent
Hamiltonian, Eq.~\eqref{eq:time_evolution_energy_basis} can be written as
\begin{equation}
\ket{\psi(t)}
=
\hat{U}(t)\ket{\psi(0)},
\end{equation}
where
\begin{equation}
\boxed{
\hat{U}(t)
=
e^{-i\hat{H}t/\hbar}.
}
\label{eq:time_evolution_operator}
\end{equation}

The operator $\hat{U}(t)$ is called the \emph{time-evolution operator}.
It describes how an arbitrary initial state evolves over a time interval
$t$.

For a time-independent Hamiltonian, the exponential can be expanded as
\begin{equation}
\hat{U}(t)
=
I-\frac{i}{\hbar}\hat{H}t
-\frac{1}{2!}\left(\frac{\hat{H}t}{\hbar}\right)^2
+\cdots.
\end{equation}

The time-evolution operator is unitary:
\begin{equation}
\hat{U}^{\dagger}(t)\hat{U}(t)=I.
\end{equation}
This follows from the Hermiticity of the Hamiltonian,
$\hat{H}^{\dagger}=\hat{H}$:
\begin{equation}
\hat{U}^{\dagger}(t)\hat{U}(t)
=
e^{i\hat{H}t/\hbar}e^{-i\hat{H}t/\hbar}
=
I.
\end{equation}

Unitarity ensures that the normalization of the quantum state is
preserved during time evolution:
\begin{equation}
\braket{\psi(t)|\psi(t)}
=
\braket{\psi(0)|\hat{U}^{\dagger}(t)\hat{U}(t)|\psi(0)}
=
1.
\end{equation}

Thus, the evolution of an isolated quantum system is reversible and
preserves the total probability.

\paragraph{Time-dependent Hamiltonian.}

We now consider the more general situation in which the Hamiltonian
depends explicitly on time. The Schrödinger equation becomes
\begin{equation}
i\hbar \frac{d}{dt}\ket{\psi(t)}
=
\hat{H}(t)\ket{\psi(t)}.
\label{eq:tdse_time_dependent}
\end{equation}

Examples include a spin subjected to a time-dependent magnetic field,
an atom interacting with a time-dependent electromagnetic field, or a
quantum system driven by an external control pulse.

For an infinitesimal time interval $dt$, we can approximate
\begin{equation}
\ket{\psi(t+dt)}
=
\ket{\psi(t)}
+
\frac{d}{dt}\ket{\psi(t)}dt.
\end{equation}
Using the Schrödinger equation, this becomes
\begin{equation}
\ket{\psi(t+dt)}
=
\left(
I-\frac{i}{\hbar}\hat{H}(t)dt
\right)\ket{\psi(t)}
+
\mathcal{O}(dt^2).
\end{equation}

To first order in $dt$, this can equivalently be written as
\begin{equation}
\boxed{
\ket{\psi(t+dt)}
=
e^{-i\hat{H}(t)dt/\hbar}\ket{\psi(t)}
+
\mathcal{O}(dt^2).
}
\end{equation}

This expression shows that the Hamiltonian at each instant generates
the evolution over the corresponding infinitesimal time interval.

\paragraph{Finite-time evolution.}

For a finite time interval, we define the time-evolution operator
$\hat{U}(t_2,t_1)$ through
\begin{equation}
\ket{\psi(t_2)}
=
\hat{U}(t_2,t_1)\ket{\psi(t_1)}.
\end{equation}

The operator satisfies the differential equation
\begin{equation}
i\hbar\frac{\partial}{\partial t_2}
\hat{U}(t_2,t_1)
=
\hat{H}(t_2)\hat{U}(t_2,t_1),
\end{equation}
with the initial condition
\begin{equation}
\hat{U}(t_1,t_1)=I.
\end{equation}

As in the time-independent case, the evolution operator is unitary:
\begin{equation}
\hat{U}^{\dagger}(t_2,t_1)\hat{U}(t_2,t_1)=I.
\end{equation}

It also satisfies the composition property
\begin{equation}
\boxed{
\hat{U}(t_3,t_1)
=
\hat{U}(t_3,t_2)\hat{U}(t_2,t_1).
}
\end{equation}
This expresses the fact that evolving a state from $t_1$ to $t_3$ is
equivalent to first evolving it from $t_1$ to $t_2$, and then from
$t_2$ to $t_3$.

\paragraph{Time ordering.}

For a time-independent Hamiltonian, the finite-time evolution operator
is simply an exponential. It is tempting to write the corresponding
expression for a time-dependent Hamiltonian as
\begin{equation}
\hat{U}(t_2,t_1)
\overset{?}{=}
\exp\left[
-\frac{i}{\hbar}
\int_{t_1}^{t_2}\hat{H}(t)\,dt
\right].
\end{equation}
However, this expression is not generally correct because Hamiltonians
at different times need not commute:
\begin{equation}
[\hat{H}(t),\hat{H}(t')]
=
\hat{H}(t)\hat{H}(t')
-
\hat{H}(t')\hat{H}(t)
\neq 0.
\end{equation}

To understand the issue, consider two successive infinitesimal
evolution steps. Their combined evolution is
\begin{equation}
\hat{U}(t+2dt,t)
=
e^{-i\hat{H}(t+dt)dt/\hbar}
e^{-i\hat{H}(t)dt/\hbar}.
\end{equation}
The order of the operators matters when they do not commute. In
particular, the evolution generated at an earlier time acts before the
evolution generated at a later time.

The correct general expression is therefore the
\emph{time-ordered exponential}:
\begin{equation}
\boxed{
\hat{U}(t_2,t_1)
=
\mathcal{T}
\exp\left[
-\frac{i}{\hbar}
\int_{t_1}^{t_2}\hat{H}(t)\,dt
\right],
}
\label{eq:time_ordered_exponential}
\end{equation}
where $\mathcal{T}$ is the time-ordering operator. It ensures that
operators corresponding to later times appear to the left of those
corresponding to earlier times.

If the Hamiltonian commutes with itself at all pairs of times,
\begin{equation}
[\hat{H}(t),\hat{H}(t')]=0
\qquad \text{for all } t,t',
\end{equation}
the time-ordering operation is unnecessary, and the evolution operator
reduces to the ordinary exponential:
\begin{equation}
\hat{U}(t_2,t_1)
=
\exp\left[
-\frac{i}{\hbar}
\int_{t_1}^{t_2}\hat{H}(t)\,dt
\right].
\end{equation}

The time-evolution operator provides a compact and powerful description
of quantum dynamics. It will be particularly useful when studying
driven quantum systems, spin rotations, quantum gates, and the
interaction of quantum systems with external fields.


\section{Quantum Harmonic Oscillator}

The harmonic oscillator is one of the most important models in physics.
It describes systems undergoing small oscillations about a stable
equilibrium position. Examples range from mechanical vibrations and
electrical circuits to electromagnetic fields confined inside optical
and microwave cavities.

The harmonic oscillator is particularly important in quantum mechanics
because it provides an exactly solvable model that illustrates several
fundamental features of quantum systems, including quantized energy
levels, zero-point energy, and the role of creation and annihilation
operators. Furthermore, the mathematical structure of the quantum
harmonic oscillator appears repeatedly in the description of photons,
phonons, and other quantized excitations.

\subsection{The Classical Harmonic Oscillator}

Consider a particle of mass $m$ moving in a potential
\begin{equation}
V(x)=\frac{1}{2}m\omega^2x^2,
\end{equation}
where $\omega$ is the angular frequency of oscillation.

The corresponding classical Hamiltonian is
\begin{equation}
H=\frac{p^2}{2m}+\frac{1}{2}m\omega^2x^2,
\end{equation}
where $x$ and $p$ denote the position and momentum of the particle,
respectively.

Hamilton's equations of motion are
\begin{align}
\dot{x} &= \frac{\partial H}{\partial p}=\frac{p}{m},\\
\dot{p} &= -\frac{\partial H}{\partial x}=-m\omega^2x.
\end{align}
Combining these equations gives
\begin{equation}
\boxed{
\ddot{x}+\omega^2x=0.
}
\end{equation}

The general solution is
\begin{equation}
x(t)=A\cos(\omega t+\phi),
\end{equation}
where $A$ and $\phi$ are determined by the initial conditions.

The total energy is conserved and can be expressed as
\begin{equation}
E=\frac{1}{2}m\dot{x}^2+\frac{1}{2}m\omega^2x^2.
\end{equation}

In classical mechanics, the energy can take any non-negative value,
depending on the initial amplitude of oscillation. We will see that
quantization changes this picture fundamentally.

\paragraph{Why is the harmonic oscillator so important?}

The harmonic oscillator is not restricted to systems whose potential
is exactly quadratic. In fact, it provides an approximation to the
dynamics of almost any system close to a stable equilibrium.
Suppose a particle moves in a potential $V(x)$ with a minimum at
$x=x_0$. Expanding the potential around this equilibrium position gives
\begin{equation}
V(x)
=
V(x_0)
+
\left.\frac{dV}{dx}\right|_{x_0}(x-x_0)
+
\frac{1}{2}
\left.\frac{d^2V}{dx^2}\right|_{x_0}(x-x_0)^2
+\cdots.
\end{equation}
At the minimum,
\begin{equation}
\left.\frac{dV}{dx}\right|_{x_0}=0.
\end{equation}
Keeping only the leading non-constant term, we obtain
\begin{equation}
V(x)\approx V(x_0)+\frac{1}{2}m\omega^2(x-x_0)^2,
\end{equation}
where
\begin{equation}
m\omega^2=
\left.\frac{d^2V}{dx^2}\right|_{x_0}.
\end{equation}

Thus, sufficiently close to a stable equilibrium, the dynamics of a
system can often be approximated by a harmonic oscillator. This is
why the harmonic oscillator appears so frequently in physics.

\subsection{The Quantum Harmonic Oscillator}

We now consider the quantum description of the same system. Using the
usual correspondence between classical variables and quantum operators,
the position and momentum become operators $\hat{x}$ and $\hat{p}$,
satisfying the canonical commutation relation
\begin{equation}
[\hat{x},\hat{p}]=i\hbar.
\end{equation}

The Hamiltonian operator is
\begin{equation}
\boxed{
\hat{H}
=
\frac{\hat{p}^2}{2m}
+
\frac{1}{2}m\omega^2\hat{x}^2.
}
\label{eq:quantum_ho_hamiltonian}
\end{equation}

In the position representation, the momentum operator is
$\hat{p}=-i\hbar\,d/dx$, and the time-independent Schrödinger equation
becomes
\begin{equation}
\left[
-\frac{\hbar^2}{2m}\frac{d^2}{dx^2}
+
\frac{1}{2}m\omega^2x^2
\right]\psi(x)
=
E\psi(x).
\end{equation}

Unlike the classical oscillator, the quantum oscillator does not
possess a continuous range of allowed energies. Its energy eigenvalues
are discrete:
\begin{equation}
\boxed{
E_n=\hbar\omega\left(n+\frac{1}{2}\right),
\qquad n=0,1,2,\ldots
}
\label{eq:ho_energy_spectrum}
\end{equation}

We will derive this result using an elegant algebraic approach based
on ladder operators.

\paragraph{Zero-point energy.}

The lowest possible energy of the oscillator corresponds to $n=0$:
\begin{equation}
E_0=\frac{1}{2}\hbar\omega.
\end{equation}
This is called the \emph{zero-point energy}. Even in its ground state,
the oscillator possesses a non-zero energy.

This result can also be understood from the uncertainty principle.
A particle confined in the oscillator potential cannot have both
exactly zero position and exactly zero momentum uncertainty. In
particular, it cannot remain at rest precisely at the minimum of the
potential. Consequently, its ground-state energy must be non-zero.

\subsection{Ladder Operators}

Instead of solving the Schrödinger equation directly, we can obtain
the energy spectrum using an algebraic method. We introduce two
operators, called the annihilation and creation operators:
\begin{align}
\hat{a}
&=
\sqrt{\frac{m\omega}{2\hbar}}\,\hat{x}
+
\frac{i}{\sqrt{2m\hbar\omega}}\,\hat{p},
\\
\hat{a}^{\dagger}
&=
\sqrt{\frac{m\omega}{2\hbar}}\,\hat{x}
-
\frac{i}{\sqrt{2m\hbar\omega}}\,\hat{p}.
\end{align}

These operators are Hermitian conjugates of one another. They are
dimensionless and are particularly useful because they allow the
Hamiltonian to be expressed in a compact form.

\paragraph{Commutation relation.}

Using the canonical commutation relation
$[\hat{x},\hat{p}]=i\hbar$, we can calculate
\begin{equation}
[\hat{a},\hat{a}^{\dagger}]=1.
\end{equation}

To see this explicitly, define
\begin{equation}
\alpha=\sqrt{\frac{m\omega}{2\hbar}},
\qquad
\beta=\frac{1}{\sqrt{2m\hbar\omega}}.
\end{equation}
Then
\begin{align}
[\hat{a},\hat{a}^{\dagger}]
&=
[\alpha\hat{x}+i\beta\hat{p},
 \alpha\hat{x}-i\beta\hat{p}]
\\
&=
-i\alpha\beta[\hat{x},\hat{p}]
+i\alpha\beta[\hat{p},\hat{x}]
\\
&=
2\alpha\beta\hbar
\\
&=1.
\end{align}

Thus,
\begin{equation}
\boxed{
[\hat{a},\hat{a}^{\dagger}]=1.
}
\label{eq:ladder_commutator}
\end{equation}

\paragraph{Hamiltonian in terms of ladder operators.}

From the definitions of the ladder operators, we obtain
\begin{align}
\hat{a}^{\dagger}\hat{a}
&=
\frac{m\omega}{2\hbar}\hat{x}^2
+
\frac{1}{2m\hbar\omega}\hat{p}^2
+
\frac{i}{2\hbar}
(\hat{x}\hat{p}-\hat{p}\hat{x})
\\
&=
\frac{m\omega}{2\hbar}\hat{x}^2
+
\frac{1}{2m\hbar\omega}\hat{p}^2
-\frac{1}{2}.
\end{align}

Rearranging gives
\begin{equation}
\hat{H}
=
\hbar\omega
\left(
\hat{a}^{\dagger}\hat{a}+\frac{1}{2}
\right).
\end{equation}

Defining the number operator
\begin{equation}
\hat{N}=\hat{a}^{\dagger}\hat{a},
\end{equation}
we can write
\begin{equation}
\boxed{
\hat{H}=\hbar\omega\left(\hat{N}+\frac{1}{2}\right).
}
\label{eq:ho_number_hamiltonian}
\end{equation}

The number operator is Hermitian and has non-negative eigenvalues.
We will now see how this leads directly to the quantized energy spectrum.

\subsection{Energy Eigenstates and the Ladder Structure}

Let $\ket{n}$ be an eigenstate of the number operator:
\begin{equation}
\hat{N}\ket{n}=n\ket{n}.
\end{equation}
Since the Hamiltonian is related to the number operator by
Eq.~\eqref{eq:ho_number_hamiltonian}, these states are also energy
eigenstates:
\begin{equation}
\hat{H}\ket{n}
=
\hbar\omega\left(n+\frac{1}{2}\right)\ket{n}.
\end{equation}

To understand the action of the ladder operators, we first calculate
their commutators with the number operator:
\begin{align}
[\hat{N},\hat{a}]
&=
[\hat{a}^{\dagger}\hat{a},\hat{a}]
=-\hat{a},
\\
[\hat{N},\hat{a}^{\dagger}]
&=
[\hat{a}^{\dagger}\hat{a},\hat{a}^{\dagger}]
=\hat{a}^{\dagger}.
\end{align}

Using these relations, we find
\begin{align}
\hat{N}(\hat{a}\ket{n})
&=
(\hat{a}\hat{N}-\hat{a})\ket{n}
\\
&=
(n-1)\hat{a}\ket{n},
\end{align}
and similarly,
\begin{equation}
\hat{N}(\hat{a}^{\dagger}\ket{n})
=
(n+1)\hat{a}^{\dagger}\ket{n}.
\end{equation}

Therefore, $\hat{a}$ lowers the eigenvalue of the number operator by
one, while $\hat{a}^{\dagger}$ raises it by one. This is why they are
called the annihilation and creation operators, respectively.

Their action on normalized number states is
\begin{align}
\boxed{
\hat{a}\ket{n}=\sqrt{n}\ket{n-1},
}
\\
\boxed{
\hat{a}^{\dagger}\ket{n}
=
\sqrt{n+1}\ket{n+1}.
}
\end{align}

The numerical factors follow from normalization. For example,
\begin{align}
\|\hat{a}\ket{n}\|^2
&=
\bra{n}\hat{a}^{\dagger}\hat{a}\ket{n}
\\
&=
\bra{n}\hat{N}\ket{n}
=n.
\end{align}
Hence, the normalized state obtained after applying $\hat{a}$ is
$\sqrt{n}\ket{n-1}$. The corresponding result for
$\hat{a}^{\dagger}$ follows in the same way.

\paragraph{The ground state.}

The number operator is positive semidefinite because
\begin{equation}
\bra{\psi}\hat{N}\ket{\psi}
=
\|\hat{a}\ket{\psi}\|^2\geq 0.
\end{equation}
Therefore, its eigenvalues cannot be negative.
Since the annihilation operator lowers the eigenvalue by one, repeated
application must eventually reach a lowest state. We call this state
the ground state $\ket{0}$, and it satisfies
\begin{equation}
\boxed{
\hat{a}\ket{0}=0.
}
\end{equation}

The energy of this state is
\begin{equation}
\hat{H}\ket{0}
=
\frac{1}{2}\hbar\omega\ket{0}.
\end{equation}

All higher energy eigenstates can be generated by repeatedly applying
the creation operator:
\begin{equation}
\boxed{
\ket{n}
=
\frac{(\hat{a}^{\dagger})^n}{\sqrt{n!}}\ket{0}.
}
\end{equation}

We have therefore obtained the complete energy spectrum:
\begin{equation}
\boxed{
E_n=\hbar\omega\left(n+\frac{1}{2}\right),
\qquad n=0,1,2,\ldots.
}
\end{equation}


\begin{figure}[ht]
    \centering
    \includegraphics[width=0.75\textwidth]
    {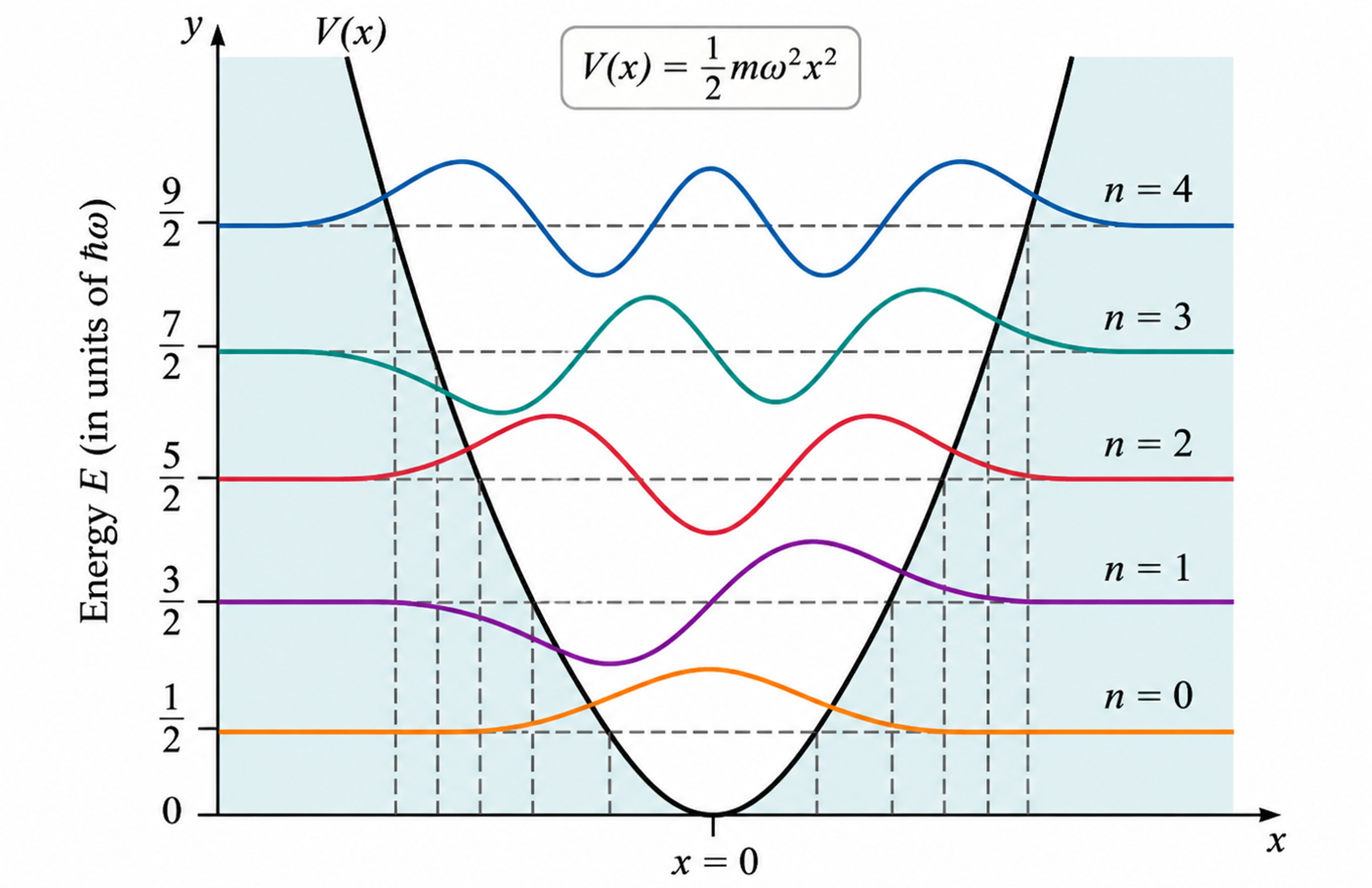}
    \caption{
    Energy eigenstates of the quantum harmonic oscillator.
    The black curve represents the parabolic potential
    $V(x)=\frac{1}{2}m\omega^2x^2$. The coloured curves show
    the first five stationary-state wavefunctions
    $\psi_n(x)$, for $n=0,1,2,3,4$, vertically shifted
    to their corresponding energy eigenvalues
    $E_n=(n+\frac{1}{2})\hbar\omega$ (horizontal dashed lines).
    Each eigenfunction has $n$ nodes. The vertical dashed
    lines indicate the classical turning points for the
    corresponding energy levels. The equally spaced energy
    spectrum and the non-zero ground-state energy
    $E_0=\frac{1}{2}\hbar\omega$ are characteristic features
    of the quantum harmonic oscillator.
    }
    \label{fig:quantum_harmonic_oscillator}
\end{figure}

\subsection{Physical Realisations of the Quantum Harmonic Oscillator}

The mathematical structure developed above is remarkably general.
Different physical systems can be described by the same Hamiltonian
and therefore possess the same ladder-operator structure.

\paragraph{1. Mechanical oscillators.}

Consider a mechanical oscillator, such as a vibrating mass attached to
a spring. Its Hamiltonian is
\begin{equation}
\hat{H}
=
\frac{\hat{p}^2}{2m}
+
\frac{1}{2}m\omega^2\hat{x}^2.
\end{equation}

Upon quantization, its energy is restricted to discrete values:
\begin{equation}
E_n=\hbar\omega\left(n+\frac{1}{2}\right).
\end{equation}
The excitation quantum of a mechanical vibration is called a
\emph{phonon}. The creation operator adds one vibrational quantum,
whereas the annihilation operator removes one.
This description is useful for understanding quantized mechanical
resonators, lattice vibrations, and mechanical modes coupled to
quantum systems.

\paragraph{2. Electrical LC circuits.}

An ideal LC circuit consists of an inductor $L$ and a capacitor $C$.
It supports oscillations of charge and current at the resonant
frequency
\begin{equation}
\omega=\frac{1}{\sqrt{LC}}.
\end{equation}

If $Q$ denotes the charge on the capacitor and $\Phi$ the magnetic
flux associated with the inductor, the classical Hamiltonian is
\begin{equation}
H
=
\frac{Q^2}{2C}
+
\frac{\Phi^2}{2L}.
\end{equation}

This has exactly the same mathematical form as the Hamiltonian of a
mechanical harmonic oscillator, with the correspondence
\begin{equation}
x\longleftrightarrow \Phi,
\qquad
p\longleftrightarrow Q,
\qquad
m\longleftrightarrow C.
\end{equation}

The corresponding quantum circuit is therefore described by a
quantum harmonic oscillator. This provides the starting point for understanding superconducting quantum circuits and resonators.

\paragraph{3. Electromagnetic cavity modes.}

An electromagnetic field confined inside a cavity can be decomposed into a set of independent normal modes. Each mode behaves mathematically like a harmonic oscillator.
For a single cavity mode of frequency $\omega$, the Hamiltonian is
\begin{equation}
\boxed{
\hat{H}
=
\hbar\omega
\left(
\hat{a}^{\dagger}\hat{a}+\frac{1}{2}
\right).
}
\end{equation}

Here, $\hat{a}^{\dagger}$ and $\hat{a}$ are the photon creation and annihilation operators. The number operator $\hat{N}=\hat{a}^{\dagger}\hat{a}$ counts the number of photons in the cavity mode.
The energy eigenstates are called \emph{Fock states} or photon-number states:
\begin{equation}
\ket{0},\ket{1},\ket{2},\ldots,
\end{equation}
where $\ket{n}$ represents a state containing $n$ photons.
The energy of an $n$-photon state is
\begin{equation}
E_n=\hbar\omega\left(n+\frac{1}{2}\right).
\end{equation}

For a cavity supporting multiple independent modes, the total
Hamiltonian is
\begin{equation}
\boxed{
\hat{H}
=
\sum_k
\hbar\omega_k
\left(
\hat{a}_k^{\dagger}\hat{a}_k+\frac{1}{2}
\right),
}
\end{equation}
where $\omega_k$ is the frequency of the $k$-th mode.
This description forms the basis for quantum optics and cavity
quantum electrodynamics. In later sections, we will use this
formalism to describe the interaction between a quantum system
and a quantized electromagnetic field.
We will study these systems in greater depth in the subsequent chapters.

\section{Qubits}

A qubit, or quantum bit, is the simplest quantum system that can
exhibit the essential features of quantum mechanics, including
superposition, interference, and measurement. It is described by a
two-dimensional complex Hilbert space $\mathcal{H}$:
\begin{equation}
\dim(\mathcal{H}) = 2.
\end{equation}

A convenient choice of orthonormal basis is the computational basis
$\{\ket{0},\ket{1}\}$. These basis states may represent the two states
of any physical two-level system. For example, for a spin-$\tfrac{1}{2}$
particle, they can be identified with the spin-up and spin-down states
along a chosen quantization axis:
\begin{equation}
\mathcal{H}
=
\mathrm{span}\{\ket{0},\ket{1}\}
=
\mathrm{span}\{\ket{\uparrow},\ket{\downarrow}\}.
\end{equation}

Unlike a classical bit, which can only take the value $0$ or $1$, a
qubit can exist in a coherent superposition of its two basis states.
This is the central feature that distinguishes a qubit from a
classical bit.

\subsection{State Representation}

An arbitrary pure state of a qubit can be written as
\begin{equation}
\ket{\psi}
=
\alpha\ket{0}+\beta\ket{1},
\qquad
\alpha,\beta\in\mathbb{C},
\end{equation}
where normalization requires
\begin{equation}
|\alpha|^2+|\beta|^2=1.
\end{equation}

In the computational basis, the state vectors are represented as
\begin{equation}
\ket{0}
=
\begin{pmatrix}
1\\
0
\end{pmatrix},
\qquad
\ket{1}
=
\begin{pmatrix}
0\\
1
\end{pmatrix}.
\end{equation}
Consequently, a general qubit state is represented by the column vector
\begin{equation}
\ket{\psi}
=
\begin{pmatrix}
\alpha\\
\beta
\end{pmatrix}.
\end{equation}

The Born rule tells us that a measurement in the computational basis
gives the outcome $0$ with probability $|\alpha|^2$ and the outcome
$1$ with probability $|\beta|^2$. Thus, the complex amplitudes
$\alpha$ and $\beta$ determine the measurement statistics.
Their relative phase can influence measurement outcomes in a different basis, even when the probabilities in the computational basis remain unchanged.
For example, consider the states
\begin{equation}
\ket{+}
=
\frac{\ket{0}+\ket{1}}{\sqrt{2}},
\qquad
\ket{-}
=
\frac{\ket{0}-\ket{1}}{\sqrt{2}}.
\end{equation}
Both states give equal probabilities for the outcomes $0$ and $1$
when measured in the computational basis. However, they are physically
distinguishable by measurements in a different basis, as we shall see
below.

\paragraph{Global and relative phase.}
Multiplying a state by an overall phase does not change the physical
state:
\begin{equation}
\ket{\psi}
\quad\text{and}\quad
e^{i\chi}\ket{\psi}
\end{equation}
represent the same physical state. This is known as the global phase.

In contrast, the relative phase between the amplitudes of the basis
states is physically meaningful. For example,
\begin{equation}
\ket{\psi_1}
=
\frac{\ket{0}+\ket{1}}{\sqrt{2}},
\qquad
\ket{\psi_2}
=
\frac{\ket{0}+e^{i\phi}\ket{1}}{\sqrt{2}}
\end{equation}
are generally different physical states when $\phi\neq 0$ modulo
$2\pi$. Their distinction becomes apparent when measurements are
performed in a basis other than the computational basis.

\paragraph{The Pauli operators.}
The space of linear operators acting on a qubit is four-dimensional.
A convenient basis for this space is given by the identity operator
and the three Pauli matrices:
\begin{equation}
\{I,\sigma_x,\sigma_y,\sigma_z\}.
\end{equation}
Their matrix representations are
\begin{align}
I &=
\begin{pmatrix}
1 & 0\\
0 & 1
\end{pmatrix},
&
\sigma_x &=
\begin{pmatrix}
0 & 1\\
1 & 0
\end{pmatrix},
\\[8pt]
\sigma_y &=
\begin{pmatrix}
0 & -i\\
i & 0
\end{pmatrix},
&
\sigma_z &=
\begin{pmatrix}
1 & 0\\
0 & -1
\end{pmatrix}.
\end{align}

Any Hermitian operator acting on a qubit can be expressed as
\begin{equation}
A
=
a_0 I+a_x\sigma_x+a_y\sigma_y+a_z\sigma_z,
\qquad
a_\mu\in\mathbb{R}.
\end{equation}
In particular, this applies to any single-qubit observable or
Hamiltonian.
The Pauli operators satisfy the algebra
\begin{equation}
\sigma_i\sigma_j
=
\delta_{ij}I
+i\sum_k\epsilon_{ijk}\sigma_k,
\end{equation}
where $\epsilon_{ijk}$ is the Levi-Civita symbol. Equivalently,
\begin{equation}
[\sigma_i,\sigma_j]
=
2i\sum_k\epsilon_{ijk}\sigma_k,
\qquad
\{\sigma_i,\sigma_j\}
=
2\delta_{ij}I.
\end{equation}
These relations will be useful when describing rotations and
the dynamics of a qubit.

\subsection{Worked Example: Eigenvalues and Eigenvectors of $\sigma_x$}

Let us explicitly calculate the eigenvalues and eigenvectors of
the Pauli-$X$ operator:
\begin{equation}
\sigma_x
=
\begin{pmatrix}
0 & 1\\
1 & 0
\end{pmatrix}.
\end{equation}

The eigenvalue equation is
\begin{equation}
\sigma_x\ket{\psi}
=
\lambda\ket{\psi}.
\end{equation}
Writing the eigenvector in the computational basis as
\begin{equation}
\ket{\psi}
=
\begin{pmatrix}
a\\
b
\end{pmatrix},
\end{equation}
we obtain
\begin{equation}
\begin{pmatrix}
0 & 1\\
1 & 0
\end{pmatrix}
\begin{pmatrix}
a\\
b
\end{pmatrix}
=
\begin{pmatrix}
b\\
a
\end{pmatrix}
=
\lambda
\begin{pmatrix}
a\\
b
\end{pmatrix}.
\end{equation}

This gives the two equations
\begin{align}
b &= \lambda a,\\
a &= \lambda b.
\end{align}
Substituting the first equation into the second gives
\begin{equation}
a=\lambda^2 a.
\end{equation}
For a non-zero eigenvector, we therefore require
\begin{equation}
\lambda^2=1,
\end{equation}
so the eigenvalues are
\begin{equation}
\lambda=\pm 1.
\end{equation}

For $\lambda=+1$, we have $b=a$. Choosing the normalization
$|a|^2+|b|^2=1$, the corresponding eigenstate is
\begin{equation}
\ket{+}
=
\frac{1}{\sqrt{2}}
\begin{pmatrix}
1\\
1
\end{pmatrix}
=
\frac{\ket{0}+\ket{1}}{\sqrt{2}}.
\end{equation}

Similarly, for $\lambda=-1$, we have $b=-a$, giving
\begin{equation}
\ket{-}
=
\frac{1}{\sqrt{2}}
\begin{pmatrix}
1\\
-1
\end{pmatrix}
=
\frac{\ket{0}-\ket{1}}{\sqrt{2}}.
\end{equation}

Thus,
\begin{equation}
\sigma_x\ket{+}=+\ket{+},
\qquad
\sigma_x\ket{-}=-\ket{-}.
\end{equation}
The two eigenstates are orthogonal and form an alternative
orthonormal basis for the qubit Hilbert space.
By carrying out a similar calculation for $\sigma_y$, we obtain
\begin{equation}
\ket{+i}
=
\frac{\ket{0}+i\ket{1}}{\sqrt{2}},
\qquad
\ket{-i}
=
\frac{\ket{0}-i\ket{1}}{\sqrt{2}},
\end{equation}
with eigenvalues $+1$ and $-1$, respectively.
The eigenstates of the three Pauli operators are therefore
\begin{align}
\sigma_x &: \quad \ket{+},\ket{-},\\
\sigma_y &: \quad \ket{+i},\ket{-i},\\
\sigma_z &: \quad \ket{0},\ket{1}.
\end{align}
These six states will appear repeatedly when discussing qubit
measurements and control.

\subsection{Bloch Sphere Representation}

The general pure state of a qubit contains two complex amplitudes.
However, normalization imposes one real constraint, and the
physically irrelevant global phase removes another real parameter.
Consequently, a pure qubit state can be described by just two
independent real parameters.
A convenient parametrization is
\begin{equation}
\boxed{
\ket{\psi}
=
\cos\frac{\theta}{2}\ket{0}
+
e^{i\phi}\sin\frac{\theta}{2}\ket{1}
}
\end{equation}
where
\begin{equation}
0\leq\theta\leq\pi,
\qquad
0\leq\phi<2\pi.
\end{equation}

This parametrization allows us to represent every pure qubit state
as a point on the surface of a unit sphere, known as the
\textbf{Bloch sphere}. The corresponding unit vector is
\begin{equation}
\bm{r}
=
\begin{pmatrix}
\sin\theta\cos\phi\\
\sin\theta\sin\phi\\
\cos\theta
\end{pmatrix}.
\end{equation}

The polar angle $\theta$ and azimuthal angle $\phi$ specify the
position of the state on the sphere. The computational basis states
lie at the north and south poles:
\begin{equation}
\ket{0}:\quad \theta=0,
\qquad
\ket{1}:\quad \theta=\pi.
\end{equation}
The eigenstates of $\sigma_x$ and $\sigma_y$ lie along the other
two pairs of principal axes:
\begin{align}
\ket{\pm} &: \quad \pm x,\\
\ket{\pm i} &: \quad \pm y.
\end{align}

\begin{figure}[H]
    \centering
    \includegraphics[width=0.45\textwidth]{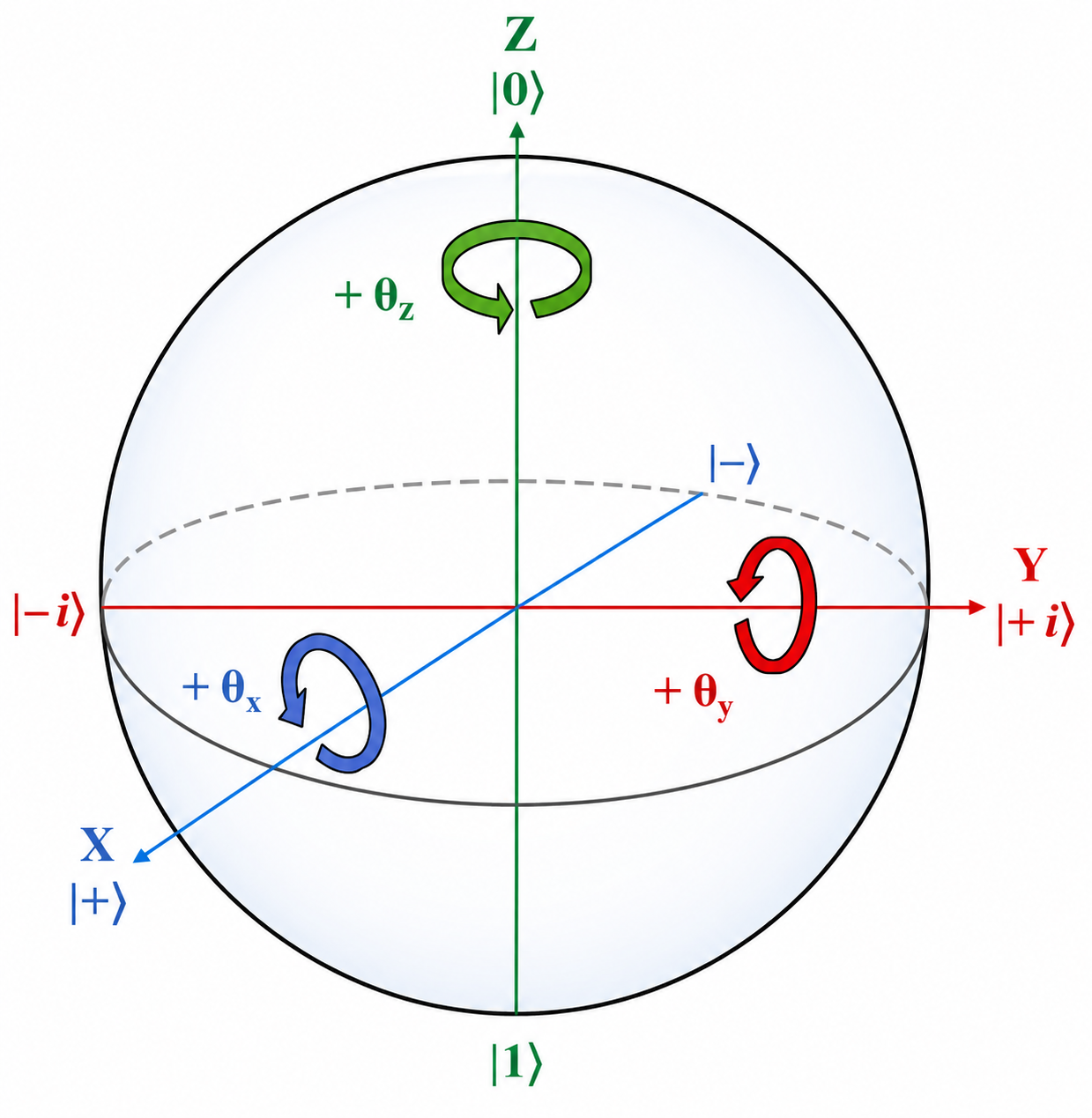}
    \caption{
    Bloch sphere representation of a single-qubit pure state.
    The state is represented by a unit vector whose polar and
    azimuthal angles are $\theta$ and $\phi$, respectively.
    The states $\ket{0}$ and $\ket{1}$ lie along the positive
    and negative $z$-axes, while $\ket{\pm}$ and $\ket{\pm i}$
    lie along the positive and negative $x$- and $y$-axes.
    }
    \label{fig:bloch_sphere}
\end{figure}

\paragraph{Expectation values and the Bloch vector.}
The expectation values of the Pauli operators are
\begin{align}
\langle \sigma_x\rangle
&=
\bra{\psi}\sigma_x\ket{\psi}
=
\sin\theta\cos\phi,
\\
\langle \sigma_y\rangle
&=
\bra{\psi}\sigma_y\ket{\psi}
=
\sin\theta\sin\phi,
\\
\langle \sigma_z\rangle
&=
\bra{\psi}\sigma_z\ket{\psi}
=
\cos\theta.
\end{align}

These three expectation values define the Bloch vector:
\begin{equation}
\bm{r}
=
\bigl(
\langle\sigma_x\rangle,
\langle\sigma_y\rangle,
\langle\sigma_z\rangle
\bigr).
\end{equation}
For a pure state,
\begin{equation}
|\bm{r}|=1.
\end{equation}

The Bloch sphere also provides a useful geometric interpretation
of mixed states. A mixed state is represented by a point inside
the sphere, with
\begin{equation}
|\bm{r}|<1.
\end{equation}
The completely mixed state lies at the centre, where
$\bm{r}=0$. We will develop the mathematical description of
mixed states using density matrices in a later section.

\subsection{The Measurement}
The Bloch sphere provides a geometrical interpretation of quantum measurement. A measurement of a Pauli operator corresponds to measuring the qubit along the associated axis. As discussed earlier, measurement probabilities can be calculated using projection operators, with each projector corresponding to a possible measurement outcome.
Consider a general pure qubit state
\begin{equation}
\ket{\psi}
=
\cos\frac{\theta}{2}\ket{0}
+
e^{i\phi}\sin\frac{\theta}{2}\ket{1},
\end{equation}
whose corresponding Bloch vector is
\begin{equation}
\bm{r}
=
\begin{pmatrix}
\sin\theta\cos\phi\\
\sin\theta\sin\phi\\
\cos\theta
\end{pmatrix}.
\end{equation}
A projective measurement along a unit vector $\hat{\bm{n}}$ is described by the observable
\begin{equation}
\hat{\sigma}_{\hat{\bm{n}}}
=
\hat{\bm{n}}\cdot\bm{\sigma}
=
n_x\sigma_x+n_y\sigma_y+n_z\sigma_z,
\end{equation}
where $\bm{\sigma}=(\sigma_x,\sigma_y,\sigma_z)$ denotes the vector of Pauli operators. The eigenvalues of this observable are $+1$ and $-1$. The corresponding projection operators are
\begin{equation}
\boxed{
\hat{P}_{\pm}
=
\frac{1}{2}\left(I\pm\hat{\bm{n}}\cdot\bm{\sigma}\right).
}
\end{equation}
These projectors satisfy
\begin{equation}
\hat{P}_+ + \hat{P}_-=I,
\qquad
\hat{P}_+\hat{P}_-=0,
\qquad
\hat{P}_{\pm}^2=\hat{P}_{\pm}.
\end{equation}
The probability of obtaining either measurement outcome is given by the expectation value of the corresponding projection operator:
\begin{equation}
P(\pm)
=
\bra{\psi}\hat{P}_{\pm}\ket{\psi}
=
\frac{1}{2}
\left(1\pm\hat{\bm{n}}\cdot\bm{r}\right).
\end{equation}
Thus, the measurement probabilities are determined by the projection of the Bloch vector onto the measurement axis.
For measurements along the three Cartesian axes, the corresponding observables are $\sigma_x$, $\sigma_y$ and $\sigma_z$. Their projectors are
\begin{align}
\hat{P}_{0}&=\frac{1}{2}(I+\sigma_z),
&
\hat{P}_{1}&=\frac{1}{2}(I-\sigma_z),
\\
\hat{P}_{+}&=\frac{1}{2}(I+\sigma_x),
&
\hat{P}_{-}&=\frac{1}{2}(I-\sigma_x),
\\
\hat{P}_{+i}&=\frac{1}{2}(I+\sigma_y),
&
\hat{P}_{-i}&=\frac{1}{2}(I-\sigma_y).
\end{align}
Here, $\{\ket{0},\ket{1}\}$, $\{\ket{+},\ket{-}\}$ and $\{\ket{+i},\ket{-i}\}$ are the eigenbases of $\sigma_z$, $\sigma_x$ and $\sigma_y$, respectively. The probabilities of the corresponding outcomes follow directly from the general expression above. For example, a measurement along the $z$-axis gives
\begin{align}
P(0)&=\bra{\psi}\hat{P}_0\ket{\psi}
=\frac{1}{2}(1+r_z)
=\cos^2\frac{\theta}{2},
\\
P(1)&=\bra{\psi}\hat{P}_1\ket{\psi}
=\frac{1}{2}(1-r_z)
=\sin^2\frac{\theta}{2}.
\end{align}
Similarly, measurements along the $x$- and $y$-axes give probabilities determined by $r_x$ and $r_y$, respectively.
\paragraph{Expectation Values of Observables.}
The expectation value of an observable is obtained by averaging its possible eigenvalues weighted by their corresponding measurement probabilities. For a measurement of $\hat{\sigma}_{\hat{\bm{n}}}$, the expectation value is
\begin{align}
\langle\hat{\sigma}_{\hat{\bm{n}}}\rangle
&= (+1)P(+)+(-1)P(-)\\
&=P(+)-P(-)\\
&=\bra{\psi}(\hat{P}_+-\hat{P}_-)\ket{\psi}\\
&=\bra{\psi}\hat{\bm{n}}\cdot\bm{\sigma}\ket{\psi}\\
&=\hat{\bm{n}}\cdot\bm{r}.
\end{align}
In particular, the expectation values of the three Pauli operators are
\begin{equation}
\boxed{
\langle\sigma_x\rangle=r_x,\qquad
\langle\sigma_y\rangle=r_y,\qquad
\langle\sigma_z\rangle=r_z.
}
\end{equation}
Thus, the components of the Bloch vector are precisely the expectation values of the corresponding Pauli operators. This provides a direct connection between the geometrical representation of a qubit state and the statistical outcomes of quantum measurements.
\paragraph{Post-measurement State.}
If a measurement outcome associated with projector $\hat{P}_n$ is obtained, the corresponding post-measurement state is
\begin{equation}
\boxed{
\ket{\psi_n}
=
\frac{\hat{P}_n\ket{\psi}}
{\sqrt{\bra{\psi}\hat{P}_n\ket{\psi}}}
}
\end{equation}
provided the outcome has non-zero probability. The denominator ensures that the resulting state is normalized. The measurement therefore not only determines an outcome probabilistically but also changes the state of the system.
For example, consider a measurement of $\sigma_x$ on a qubit initially prepared in $\ket{0}$. The projectors are
\begin{align}
\hat{P}_+
&=
\frac{1}{2}
\begin{pmatrix}
1&1\\
1&1
\end{pmatrix},
&
\hat{P}_-
&=
\frac{1}{2}
\begin{pmatrix}
1&-1\\
-1&1
\end{pmatrix}.
\end{align}
The probabilities of obtaining the two outcomes are
\begin{equation}
P(+)=\bra{0}\hat{P}_+\ket{0}=\frac{1}{2},
\qquad
P(-)=\bra{0}\hat{P}_-\ket{0}=\frac{1}{2}.
\end{equation}
If the outcome is $+$, the post-measurement state becomes
\begin{equation}
\ket{\psi_+}
=
\frac{\hat{P}_+\ket{0}}{\sqrt{P(+)}}
=
\ket{+}.
\end{equation}
Similarly, obtaining the outcome $-$ leaves the system in the state $\ket{-}$. Although the initial state $\ket{0}$ is an eigenstate of $\sigma_z$, it is an equal superposition of the eigenstates of $\sigma_x$. Consequently, a measurement of $\sigma_x$ gives either outcome with equal probability, and the final state depends on the measurement result.
\paragraph{Expectation Values versus Single Measurements.}
An expectation value represents the statistical average obtained from many repeated measurements performed on identically prepared systems. For example, a measurement of $\sigma_z$ yields either $+1$ or $-1$, with probabilities $P(0)$ and $P(1)$, respectively. The expectation value is
\begin{equation}
\langle\sigma_z\rangle
=
P(0)-P(1).
\end{equation}
A single projective measurement, however, always yields one of the eigenvalues, $+1$ or $-1$. It never directly yields the expectation value as an intermediate outcome. The expectation value emerges only as the statistical average over an ensemble of measurements.

\subsection{Single-Qubit Gates}

A quantum gate is a unitary operation that transforms the state
of a quantum system. For a single qubit, a gate is represented
by a $2\times2$ unitary matrix $U$, satisfying
\begin{equation}
U^\dagger U=UU^\dagger=I.
\end{equation}
If the initial state is $\ket{\psi}$, its state after applying
the gate is
\begin{equation}
\ket{\psi'}=U\ket{\psi}.
\end{equation}
Unitarity ensures that the normalization of the state is preserved.

A particularly useful family of gates corresponds to rotations
of the Bloch vector. A rotation by an angle $\theta$ about the
unit vector
\begin{equation}
\hat{\bm{n}}=(n_x,n_y,n_z)
\end{equation}
is generated by the Pauli operators:
\begin{equation}
\boxed{
R_{\hat{\bm{n}}}(\theta)
=
\exp\left(
-i\frac{\theta}{2}
\hat{\bm{n}}\cdot\bm{\sigma}
\right)
}
\end{equation}
where
\begin{equation}
\hat{\bm{n}}\cdot\bm{\sigma}
=
n_x\sigma_x+n_y\sigma_y+n_z\sigma_z.
\end{equation}

Using the identity
$(\hat{\bm{n}}\cdot\bm{\sigma})^2=I$, this can be written as
\begin{equation}
R_{\hat{\bm{n}}}(\theta)
=
\cos\frac{\theta}{2}I
-i\sin\frac{\theta}{2}
\hat{\bm{n}}\cdot\bm{\sigma}.
\end{equation}

The factor of $1/2$ in the exponent is important: the Pauli
operators have eigenvalues $\pm1$, while the corresponding
spin-$\tfrac12$ angular momentum operators are
$S_i=\frac{\hbar}{2}\sigma_i$.

\paragraph{Rotations about the principal axes.}
Rotations about the three Cartesian axes are defined as
\begin{align}
R_x(\theta)
&=
\exp\left(-i\frac{\theta}{2}\sigma_x\right),
\\
R_y(\theta)
&=
\exp\left(-i\frac{\theta}{2}\sigma_y\right),
\\
R_z(\theta)
&=
\exp\left(-i\frac{\theta}{2}\sigma_z\right).
\end{align}
Each operator rotates the Bloch vector through an angle
$\theta$ about the corresponding axis.

For example, a rotation about the $x$-axis is
\begin{equation}
R_x(\theta)
=
\begin{pmatrix}
\cos\frac{\theta}{2}
&
-i\sin\frac{\theta}{2}
\\
-i\sin\frac{\theta}{2}
&
\cos\frac{\theta}{2}
\end{pmatrix}.
\end{equation}

\paragraph{Pauli gates and the NOT operation.}
The Pauli matrices themselves are commonly used as single-qubit
quantum gates:
\begin{equation}
X=\sigma_x,
\qquad
Y=\sigma_y,
\qquad
Z=\sigma_z.
\end{equation}

The Pauli-$X$ gate is the quantum NOT gate. Its action on the
computational basis states is
\begin{equation}
X\ket{0}=\ket{1},
\qquad
X\ket{1}=\ket{0}.
\end{equation}
In matrix form,
\begin{equation}
X=
\begin{pmatrix}
0&1\\
1&0
\end{pmatrix}.
\end{equation}

The Pauli-$X$ gate is equivalent, up to an overall global phase,
to a rotation by $\pi$ about the $x$-axis:
\begin{equation}
R_x(\pi)
=
e^{-i\frac{\pi}{2}\sigma_x}
=
-iX.
\end{equation}
Since a global phase has no physical effect, $R_x(\pi)$ and
$X$ implement the same physical operation on an isolated qubit.
Similarly, the Pauli-$Y$ and Pauli-$Z$ gates correspond, up to
global phases, to rotations by $\pi$ about the $y$- and
$z$-axes, respectively.

\paragraph{Hadamard gate.}
Another important single-qubit gate is the Hadamard gate:
\begin{equation}
H
=
\frac{1}{\sqrt{2}}
\begin{pmatrix}
1&1\\
1&-1
\end{pmatrix}.
\end{equation}
It transforms the computational basis states into equal
superpositions:
\begin{align}
H\ket{0}
&=
\frac{\ket{0}+\ket{1}}{\sqrt{2}}
=
\ket{+},
\\
H\ket{1}
&=
\frac{\ket{0}-\ket{1}}{\sqrt{2}}
=
\ket{-}.
\end{align}
The Hadamard gate therefore provides a convenient way of
interconverting the computational basis and the eigenbasis
of $\sigma_x$.


\subsection{Raising and Lowering Operators}

The Pauli operators can also be combined to construct operators
that connect the two computational basis states. These are
known as the raising and lowering operators:
\begin{equation}
\sigma_+
=
\frac{1}{2}(\sigma_x+i\sigma_y),
\qquad
\sigma_-
=
\frac{1}{2}(\sigma_x-i\sigma_y).
\end{equation}

Using the matrix representations of the Pauli operators, we find
\begin{equation}
\sigma_+
=
\begin{pmatrix}
0&1\\
0&0
\end{pmatrix},
\qquad
\sigma_-
=
\begin{pmatrix}
0&0\\
1&0
\end{pmatrix}.
\end{equation}

Their action on the computational basis states is
\begin{align}
\sigma_+\ket{0}&=0,
&
\sigma_+\ket{1}&=\ket{0},
\\
\sigma_-\ket{0}&=\ket{1},
&
\sigma_-\ket{1}&=0.
\end{align}

Thus, with the convention that $\ket{0}$ represents the
spin-up state and $\ket{1}$ the spin-down state along the
quantization axis, $\sigma_+$ raises the spin projection
and $\sigma_-$ lowers it.
These operators are useful for describing transitions between
the two states of a qubit. They naturally appear in the
interaction of a spin with oscillating electromagnetic fields,
where transitions between the two energy levels correspond
to absorption and emission processes.

\subsection{Worked Example: Electron Spin}

A particularly important physical realization of a qubit is
the spin of an electron. An electron is a spin-$\tfrac12$
particle and therefore has two possible spin projections
along any chosen quantization axis.
In the absence of an external magnetic field, the two spin
states are degenerate. We choose the computational basis
such that
\begin{equation}
\ket{0}=\ket{\uparrow},
\qquad
\ket{1}=\ket{\downarrow},
\end{equation}
where the arrows refer to the spin projection along the
$z$-axis.

A useful initial state is an equal superposition:
\begin{equation}
\ket{\psi(0)}
=
\frac{1}{\sqrt{2}}
(\ket{0}+\ket{1})
=
\ket{+}.
\end{equation}
This state has its Bloch vector along the positive $x$-axis.

\paragraph{Zeeman interaction.}
Consider applying a static magnetic field along the $z$-axis:
\begin{equation}
\bm{B}=B_z\hat{\bm{z}}.
\end{equation}
The magnetic moment of an electron is related to its spin
angular momentum by
\begin{equation}
\bm{\mu}=\gamma\bm{S},
\end{equation}
where $\gamma$ is the gyromagnetic ratio, including its sign.
The interaction Hamiltonian is
\begin{equation}
\hat{H}
=
-\bm{\mu}\cdot\bm{B}
=
-\gamma B_z\hat{S}_z.
\end{equation}
Since
\begin{equation}
\hat{S}_z=\frac{\hbar}{2}\sigma_z,
\end{equation}
the Hamiltonian becomes
\begin{equation}
\boxed{
\hat{H}
=
-\frac{\gamma\hbar B_z}{2}\sigma_z.
}
\end{equation}

The computational basis states are eigenstates of this
Hamiltonian. Their energies are
\begin{align}
E_0&=-\frac{\hbar\omega}{2},
\\
E_1&=+\frac{\hbar\omega}{2},
\end{align}
where
\begin{equation}
\omega=\gamma B_z.
\end{equation}
Here, the sign of $\omega$ is determined by the convention
for $\gamma$ and the direction of the magnetic field.
The energy splitting has magnitude
\begin{equation}
|\Delta E|=\hbar|\omega|.
\end{equation}

This splitting is known as the Zeeman splitting. It sets the
resonance frequency for transitions between the two spin states
and is directly measurable in electron spin resonance (ESR)
experiments.

\paragraph{Time evolution of a superposition.}
Since the Hamiltonian is time-independent, the time evolution
operator is
\begin{equation}
U(t)
=
e^{-i\hat{H}t/\hbar}
=
\exp\left(
i\frac{\gamma B_z t}{2}\sigma_z
\right).
\end{equation}

The computational basis states evolve as
\begin{align}
\ket{0(t)}
&=
e^{+i\omega t/2}\ket{0},
\\
\ket{1(t)}
&=
e^{-i\omega t/2}\ket{1}.
\end{align}

Starting from the initial superposition
\begin{equation}
\ket{\psi(0)}
=
\frac{1}{\sqrt{2}}
(\ket{0}+\ket{1}),
\end{equation}
the state at time $t$ is therefore
\begin{equation}
\boxed{
\ket{\psi(t)}
=
\frac{1}{\sqrt{2}}
\left(
e^{i\omega t/2}\ket{0}
+
e^{-i\omega t/2}\ket{1}
\right).
}
\end{equation}

An overall phase can be factored out without changing the
physical state. In particular,
\begin{equation}
\ket{\psi(t)}
\sim
\frac{1}{\sqrt{2}}
\left(
\ket{0}+e^{-i\omega t}\ket{1}
\right),
\end{equation}
where $\sim$ denotes equality up to a global phase.
The relative phase between the two basis states evolves
at angular frequency $|\omega|$.

\paragraph{Connection to the Bloch sphere.}
The initial state $\ket{+}$ lies along the positive $x$-axis
of the Bloch sphere. Under the Zeeman Hamiltonian, the
relative phase between $\ket{0}$ and $\ket{1}$ changes
continuously. Geometrically, this corresponds to the
precession of the Bloch vector about the $z$-axis. The state remains on the equator of the Bloch sphere, with $\theta=\pi/2$, while its azimuthal angle changes with time.
This is the quantum-mechanical description of spin precession
in a static magnetic field.

\paragraph{Phase accumulation as a sensing signal.}
The accumulated relative phase is
\begin{equation}
\phi(t)=-\omega t
\end{equation}
for the state convention used above. Its magnitude is
proportional to the magnetic field and the evolution time.
Consequently, measuring the relative phase allows us to
infer the magnetic field. This is the basic principle
underlying quantum magnetometry.

For example, when
\begin{equation}
\omega t=\frac{\pi}{2},
\end{equation}
the state becomes
\begin{equation}
\ket{\psi(t)}
=
\frac{1}{\sqrt{2}}
\left(
e^{i\pi/4}\ket{0}
+
e^{-i\pi/4}\ket{1}
\right)
\sim
\frac{1}{\sqrt{2}}
(\ket{0}-i\ket{1})
=
\ket{-i}.
\end{equation}
Thus, the Bloch vector has rotated from the positive
$x$-direction to the negative $y$-direction.

\paragraph{Control fields.}
In experiments, the magnetic field is often time-dependent.
A transverse oscillating field can drive transitions between
the two spin states. By controlling the amplitude, frequency,
phase, and duration of the applied field, one can implement
desired rotations of the Bloch vector. Such controlled rotations are the physical basis of single-qubit gates and form an essential ingredient in quantum computing and quantum sensing.


\section{The Case for Quantum Computing and Composite Quantum Systems}

Quantum systems are extremely difficult to simulate using classical computers. This is particularly true when several quantum systems interact and become correlated. The reason is that the state space of a composite quantum system grows exponentially with the number of constituent subsystems.
Quantum mechanics, on the other hand, provides the natural framework for describing such systems. Indeed, classical physics can be viewed as an appropriate limiting description of quantum mechanics in suitable regimes. The possibility of using quantum systems to simulate and process information is therefore one of the central motivations for quantum computing.

\paragraph{Exponential growth of Hilbert space.}

A single qubit is described by a two-dimensional Hilbert space.
For a system containing $N$ qubits, the dimension of the total
Hilbert space is
\begin{equation}
\boxed{
\dim(\mathcal{H})=2^N.
}
\end{equation}
Consequently, a general pure state of $N$ qubits requires $2^N$ complex amplitudes for its description, subject to normalization and an irrelevant global phase.
This exponential scaling is one of the fundamental reasons why the classical simulation of generic quantum systems becomes challenging as the number of qubits increases. A quantum computer
uses the physical quantum system itself to represent and manipulate this large state space.

\paragraph{Measurement as an information bottleneck.}

There is, however, another important aspect of quantum information.
Although a quantum state may be described by exponentially many complex amplitudes, a single measurement does not reveal all these amplitudes. Instead, a measurement produces only one
classical outcome, sampled according to the probabilities predicted by the Born rule.
Repeated measurements on identically prepared systems are therefore required to reconstruct the properties of a quantum state statistically. This limitation is sometimes referred to as the measurement bottleneck: the information encoded in a quantum state cannot be extracted in its entirety through a single measurement.

The challenge and opportunity of quantum computing therefore
come together. A quantum system can represent and process
states in a Hilbert space whose dimension grows exponentially,
but accessing the information encoded in that state requires
carefully designed measurements and quantum operations.

\subsection{Motivation for Multi-Qubit Systems}

Let us now consider a system consisting of two qubits. Each
qubit has two computational basis states, $\ket{0}$ and $\ket{1}$.
The combined system can therefore occupy four basis states:
\begin{equation}
\ket{00},\qquad
\ket{01},\qquad
\ket{10},\qquad
\ket{11}.
\end{equation}

A general state of two qubits can be written as
\begin{equation}
\boxed{
\ket{\psi}
=
\alpha\ket{00}
+\beta\ket{01}
+\gamma\ket{10}
+\delta\ket{11},
}
\end{equation}
where
\begin{equation}
|\alpha|^2+|\beta|^2+|\gamma|^2+|\delta|^2=1.
\end{equation}

In the computational basis, this state is represented by
the column vector
\begin{equation}
\ket{\psi}
=
\begin{pmatrix}
\alpha\\
\beta\\
\gamma\\
\delta
\end{pmatrix}.
\end{equation}

The four amplitudes describe the state of the two-qubit system
as a whole. An important question is whether this general state
can always be described in terms of two independent single-qubit
states. We will return to this question after introducing the
mathematical structure of composite systems.

\subsection{Tensor Product of Hilbert Spaces}

For a composite system consisting of subsystems $A$ and $B$,
the total Hilbert space is constructed using the tensor product:
\begin{equation}
\boxed{
\mathcal{H}_{AB}
=
\mathcal{H}_A\otimes\mathcal{H}_B.
}
\end{equation}
If the dimensions of the individual Hilbert spaces are $d_A$
and $d_B$, the dimension of the composite Hilbert space is
\begin{equation}
d_{AB}=d_A d_B.
\end{equation}

Suppose $\{\ket{a_i}\}$ and $\{\ket{b_j}\}$ are orthonormal
bases for the two subsystems. An orthonormal basis for the
composite system is formed by all possible tensor products:
\begin{equation}
\left\{
\ket{a_i}_A\otimes\ket{b_j}_B
\right\}.
\end{equation}
For convenience, we will often use the shorthand notation
\begin{equation}
\ket{a_i}_A\otimes\ket{b_j}_B
\equiv
\ket{a_i b_j}.
\end{equation}

\paragraph{Example: Two quantum coins.}

Consider two two-level systems, which we may think of as
quantum coins. Let their respective bases be
\begin{equation}
\{\ket{H_1},\ket{T_1}\},
\qquad
\{\ket{H_2},\ket{T_2}\}.
\end{equation}
The composite system has four basis states:
\begin{equation}
\ket{H_1H_2},\quad
\ket{H_1T_2},\quad
\ket{T_1H_2},\quad
\ket{T_1T_2}.
\end{equation}

A general state of the composite system can be written as
\begin{equation}
\ket{\psi}
=
a\ket{H_1H_2}
+b\ket{H_1T_2}
+c\ket{T_1H_2}
+d\ket{T_1T_2},
\end{equation}
where
\begin{equation}
|a|^2+|b|^2+|c|^2+|d|^2=1.
\end{equation}
Equivalently, in the chosen basis,
\begin{equation}
\ket{\psi}
=
\begin{pmatrix}
a\\
b\\
c\\
d
\end{pmatrix}.
\end{equation}

This example illustrates how the tensor product combines
the state spaces of two individual systems into a larger
state space.

\subsection{Operators Acting on Composite Systems}

The tensor-product construction also applies to operators.
Suppose an operator $A$ acts only on subsystem $A$, while
subsystem $B$ remains unaffected. The corresponding operator
on the composite Hilbert space is
\begin{equation}
A\otimes I_B,
\end{equation}
where $I_B$ is the identity operator on subsystem $B$.

Similarly, an operator acting only on subsystem $B$ is
represented by
\begin{equation}
I_A\otimes B.
\end{equation}




For example, the Pauli-$X$ operator acting on the first qubit of a two-qubit system is represented by
\begin{align}
\sigma_x\otimes I
&=
\begin{pmatrix}
0&1\\
1&0
\end{pmatrix}
\otimes
\begin{pmatrix}
1&0\\
0&1
\end{pmatrix}
\\
&=
\begin{pmatrix}
0&0&1&0\\
0&0&0&1\\
1&0&0&0\\
0&1&0&0
\end{pmatrix}.
\end{align}
Its action on the computational basis is
\begin{align}
(\sigma_x\otimes I)\ket{00}&=\ket{10},\\
(\sigma_x\otimes I)\ket{01}&=\ket{11},\\
(\sigma_x\otimes I)\ket{10}&=\ket{00},\\
(\sigma_x\otimes I)\ket{11}&=\ket{01}.
\end{align}
Thus, $\sigma_x\otimes I$ flips the state of the first qubit while leaving the second qubit unaffected. Similarly, the Pauli-$X$ operator acting on the second qubit is represented by
\begin{equation}
I\otimes\sigma_x
=
\begin{pmatrix}
0&1&0&0\\
1&0&0&0\\
0&0&0&1\\
0&0&1&0
\end{pmatrix}.
\end{equation}

\paragraph{Hamiltonian of a composite system.}

If two subsystems are independent and do not interact, their
total Hamiltonian is the sum of their individual Hamiltonians:
\begin{equation}
H_{AB}
=
H_A\otimes I_B
+
I_A\otimes H_B.
\end{equation}

If the two subsystems interact, an additional interaction
Hamiltonian must be included:
\begin{equation}
\boxed{
H_{AB}
=
H_A\otimes I_B
+
I_A\otimes H_B
+
H_{\mathrm{int}}.
}
\end{equation}
Here, $H_{\mathrm{int}}$ describes the interaction between
the subsystems. Such interactions play an important role in
the dynamics of composite quantum systems and in the generation
of quantum correlations.

\subsection{Measurement of One Qubit}

An important feature of a composite system is that we can
perform measurements on only one of its subsystems. Consider
the general two-qubit state
\begin{equation}
\ket{\psi}
=
\alpha\ket{00}
+\beta\ket{01}
+\gamma\ket{10}
+\delta\ket{11}.
\end{equation}

Suppose we measure the first qubit in the computational basis.
The measurement operators acting on the composite system are
\begin{equation}
P_0
=
\ket{0}\bra{0}\otimes I,
\qquad
P_1
=
\ket{1}\bra{1}\otimes I.
\end{equation}

If the measurement outcome is $0$, the probability of obtaining
this result is
\begin{equation}
P(0)=|\alpha|^2+|\beta|^2.
\end{equation}

The unnormalized post-measurement state is
\begin{equation}
P_0\ket{\psi}
=
\alpha\ket{00}+\beta\ket{01}.
\end{equation}
After normalization, the state becomes
\begin{equation}
\boxed{
\ket{\psi_0}
=
\ket{0}_A\otimes
\frac{
\alpha\ket{0}_B+\beta\ket{1}_B
}{
\sqrt{|\alpha|^2+|\beta|^2}
}.
}
\end{equation}

Similarly, if the measurement outcome is $1$, the probability
is
\begin{equation}
P(1)=|\gamma|^2+|\delta|^2,
\end{equation}
and the normalized post-measurement state is
\begin{equation}
\boxed{
\ket{\psi_1}
=
\ket{1}_A\otimes
\frac{
\gamma\ket{0}_B+\delta\ket{1}_B
}{
\sqrt{|\gamma|^2+|\delta|^2}
}.
}
\end{equation}

The state of the second qubit is therefore conditioned on
the measurement outcome obtained for the first qubit.
In general, the two qubits need not have independent states.
This conditional dependence is particularly important when
the subsystems are entangled.

\subsection{Generalization to $N$ Qubits}

The tensor-product construction can be extended directly to
a system containing $N$ qubits. The total Hilbert space is
\begin{equation}
\mathcal{H}
=
\mathcal{H}_1\otimes\mathcal{H}_2\otimes\cdots
\otimes\mathcal{H}_N.
\end{equation}

Since each qubit has a two-dimensional Hilbert space, the
dimension of the composite system is
\begin{equation}
\boxed{
\dim(\mathcal{H})=2^N.
}
\end{equation}

A computational basis for this system consists of all
possible bit strings of length $N$:
\begin{equation}
\ket{00\cdots0},
\ket{00\cdots1},
\ldots,
\ket{11\cdots1}.
\end{equation}

A general pure state can therefore be written as
\begin{equation}
\ket{\psi}
=
\sum_{i_1,i_2,\ldots,i_N\in\{0,1\}}
c_{i_1i_2\cdots i_N}
\ket{i_1i_2\cdots i_N},
\end{equation}
where
\begin{equation}
\sum_{i_1,i_2,\ldots,i_N}
|c_{i_1i_2\cdots i_N}|^2=1.
\end{equation}

Thus, the number of complex amplitudes required to describe
a generic pure state grows exponentially with the number
of qubits. This is the origin of both the computational
potential and the classical simulation challenge associated
with multi-qubit quantum systems.

\subsection{Quantum Gates for Multi-Qubit Systems}

In the previous section, we introduced single-qubit gates,
which correspond to unitary transformations acting on the
two-dimensional Hilbert space of an individual qubit.
For a multi-qubit system, we can apply such gates to
individual subsystems. For example, a gate $U$ acting on
the first qubit of a two-qubit system is represented by
\begin{equation}
U\otimes I.
\end{equation}

Similarly, a gate $V$ acting on the second qubit is represented
by
\begin{equation}
I\otimes V.
\end{equation}

However, applying independent single-qubit gates is not
sufficient to implement arbitrary operations on a composite
system. We also need gates that act jointly on two or more
qubits. Such gates can correlate the states of different
qubits and, in particular, can generate entanglement.

\paragraph{Controlled-NOT (CNOT) gate.}

The controlled-NOT gate is one of the most important
two-qubit gates. It consists of a control qubit and a
target qubit. The target qubit is flipped if and only if
the control qubit is in the state $\ket{1}$.

Its action on the computational basis is
\begin{align}
\ket{00}&\longrightarrow\ket{00},\\
\ket{01}&\longrightarrow\ket{01},\\
\ket{10}&\longrightarrow\ket{11},\\
\ket{11}&\longrightarrow\ket{10}.
\end{align}

In the computational basis
$\{\ket{00},\ket{01},\ket{10},\ket{11}\}$, its matrix
representation is
\begin{equation}
U_{\mathrm{CNOT}}
=
\begin{pmatrix}
1&0&0&0\\
0&1&0&0\\
0&0&0&1\\
0&0&1&0
\end{pmatrix}.
\end{equation}

The CNOT gate is a conditional operation: the action on
the target qubit depends on the state of the control qubit.
When the control qubit is in a superposition, this operation
can produce a state in which the two qubits are correlated
in a way that cannot be described by independent single-qubit
states. We will use this property to understand the generation
of entanglement.

\paragraph{SWAP gate.}

The SWAP gate exchanges the states of two qubits:
\begin{align}
\ket{00}&\longrightarrow\ket{00},\\
\ket{01}&\longleftrightarrow\ket{10},\\
\ket{11}&\longrightarrow\ket{11}.
\end{align}

Its matrix representation is
\begin{equation}
U_{\mathrm{SWAP}}
=
\begin{pmatrix}
1&0&0&0\\
0&0&1&0\\
0&1&0&0\\
0&0&0&1
\end{pmatrix}.
\end{equation}

The SWAP gate is useful in quantum circuits for exchanging
quantum information between different qubits. In physical
architectures, it is often used to effectively move quantum
information between qubits that are not directly connected.

\begin{figure}[H]
    \centering
    \includegraphics[width=0.75\textwidth]
    {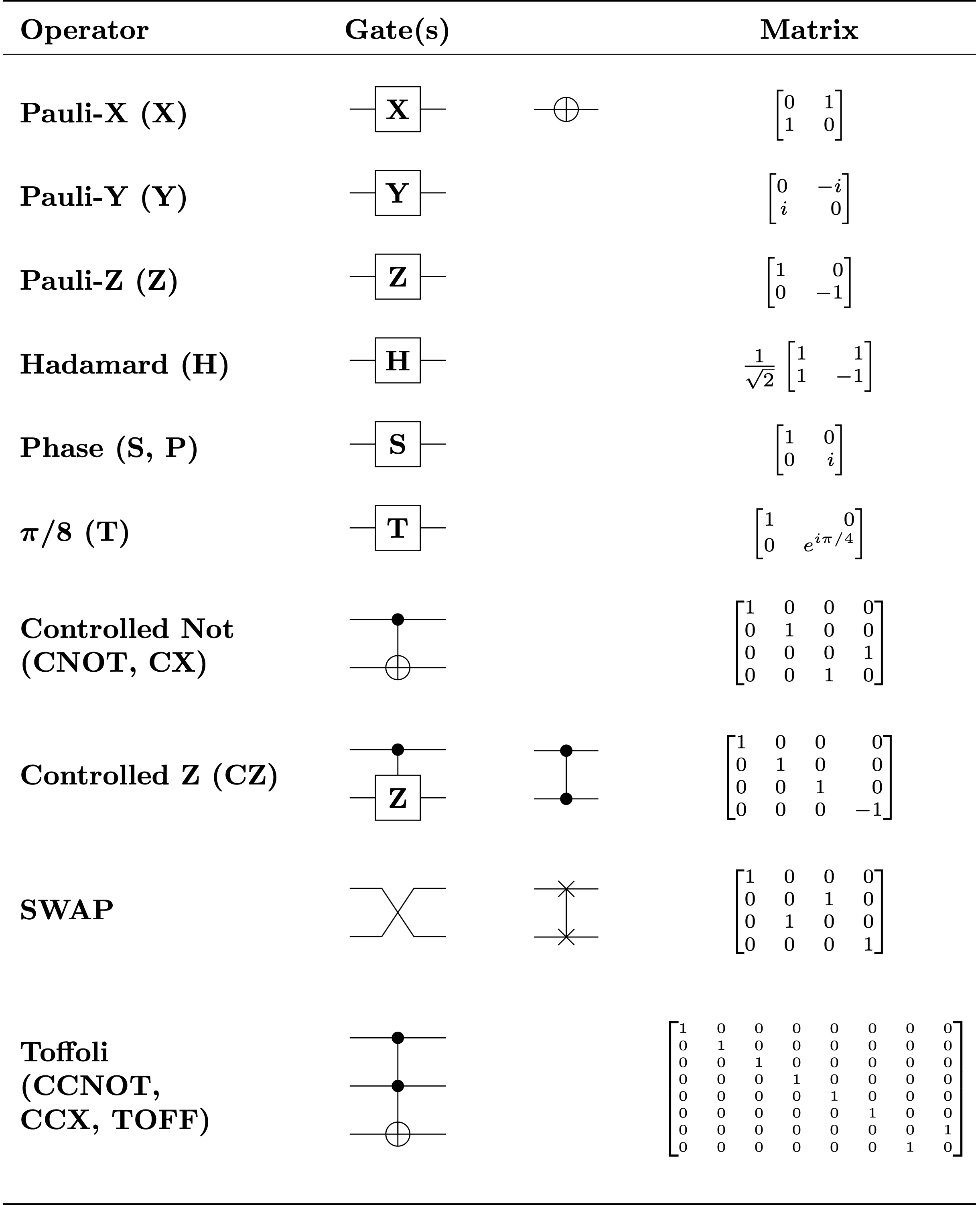}
    \caption{Summary of important single-qubit and multi-qubit
    quantum gates.}
    \label{fig:gate_summary}
\end{figure}

\paragraph{Controlled-$R_y(\theta)$ gate.}

A controlled rotation applies a single-qubit rotation to
the target qubit only when the control qubit is in the state
$\ket{1}$. As an example, consider a controlled-$R_y(\theta)$
gate, denoted by $\mathrm{CR}_y(\theta)$.

The single-qubit rotation is
\begin{equation}
R_y(\theta)
=
\exp\left(-i\frac{\theta}{2}\sigma_y\right)
=
\begin{pmatrix}
\cos(\theta/2)&-\sin(\theta/2)\\
\sin(\theta/2)&\cos(\theta/2)
\end{pmatrix}.
\end{equation}

Taking the first qubit as the control and the second as
the target, the controlled rotation is represented by
\begin{equation}
\mathrm{CR}_y(\theta)
=
\begin{pmatrix}
1&0&0&0\\
0&1&0&0\\
0&0&\cos(\theta/2)&-\sin(\theta/2)\\
0&0&\sin(\theta/2)&\cos(\theta/2)
\end{pmatrix}.
\end{equation}

This operation acts as the identity when the control qubit
is in $\ket{0}$, and applies $R_y(\theta)$ to the target
when the control qubit is in $\ket{1}$.

\paragraph{Universality of quantum gates.}

Single-qubit gates together with an appropriate entangling
two-qubit gate form a universal set for quantum computation:
any unitary operation on a finite number of qubits can be
decomposed into a sequence of such gates.
The ability to perform controlled operations is therefore
essential for quantum information processing. While
single-qubit gates manipulate the states of individual
qubits, two-qubit gates allow us to create correlations
between them.

\subsection{Product States and Entangled States}

We now arrive at one of the most important distinctions
in quantum mechanics: the distinction between product
states and entangled states.

\paragraph{Product states.}

A two-qubit pure state is called a product state if it can
be expressed as a tensor product of two individual qubit
states:
\begin{equation}
\boxed{
\ket{\psi}
=
\ket{\psi_A}\otimes\ket{\psi_B}.
}
\end{equation}

Let the individual qubit states be
\begin{align}
\ket{\psi_A}
&=
a\ket{0}+b\ket{1},
\\
\ket{\psi_B}
&=
c\ket{0}+d\ket{1}.
\end{align}
Their tensor product is
\begin{align}
\ket{\psi}
&=
(a\ket{0}+b\ket{1})
\otimes
(c\ket{0}+d\ket{1})
\\
&=
ac\ket{00}
+ad\ket{01}
+bc\ket{10}
+bd\ket{11}.
\end{align}

Comparing this expression with the general two-qubit state,
\begin{equation}
\ket{\psi}
=
\alpha\ket{00}
+\beta\ket{01}
+\gamma\ket{10}
+\delta\ket{11},
\end{equation}
we find that a product state must satisfy
\begin{equation}
\alpha=ac,\qquad
\beta=ad,\qquad
\gamma=bc,\qquad
\delta=bd.
\end{equation}

In particular, the coefficients obey
\begin{equation}
\boxed{
\alpha\delta-\beta\gamma=0.
}
\end{equation}
For a pure two-qubit state, this condition is both necessary
and sufficient for the state to be a product state.

For example, consider
\begin{equation}
\ket{\psi}
=
\frac{1}{2}
(\ket{00}+\ket{01}+\ket{10}+\ket{11}).
\end{equation}
This state can be factorized as
\begin{equation}
\ket{\psi}
=
\left(
\frac{\ket{0}+\ket{1}}{\sqrt{2}}
\right)
\otimes
\left(
\frac{\ket{0}+\ket{1}}{\sqrt{2}}
\right).
\end{equation}
It is therefore a product of two independent qubit states.

\paragraph{Entangled states.}

A pure state of a composite system is called entangled if
it cannot be expressed as a tensor product of states of
its individual subsystems.

Consider, for example, the normalized two-qubit state
\begin{equation}
\ket{\psi}
=
\frac{1}{\sqrt{3}}
\left(
\ket{00}+\ket{01}+\ket{10}
\right).
\end{equation}

For this state, the coefficients are
\begin{equation}
\alpha=\frac{1}{\sqrt{3}},
\qquad
\beta=\frac{1}{\sqrt{3}},
\qquad
\gamma=\frac{1}{\sqrt{3}},
\qquad
\delta=0.
\end{equation}
The product-state condition gives
\begin{equation}
\alpha\delta-\beta\gamma
=
-\frac{1}{3}\neq 0.
\end{equation}
Therefore, this state cannot be factorized into a tensor
product of two individual qubit states. It is an entangled
state.
The essential distinction is that a product state can be
described completely in terms of the states of its individual
subsystems, whereas an entangled state requires a description
of the composite system as a whole.


\section{Entanglement}

In the previous section, we introduced product states and entangled
states. A product state can be described completely in terms of the
states of its individual subsystems. An entangled state, on the other hand, cannot be expressed as a tensor product of states belonging to the individual subsystems.
Entanglement is one of the most remarkable features of quantum
mechanics. It gives rise to correlations between spatially separated quantum systems that cannot be explained by assigning independent quantum states to the individual particles. These correlations are not merely a mathematical curiosity; they are essential resources for several quantum information processing tasks.

\subsection{Bell States}

A Bell state is one of a specific set of four maximally entangled
two-qubit states. They are usually written as
\begin{align}
\ket{\Phi^+}
&=
\frac{1}{\sqrt{2}}
\left(\ket{00}+\ket{11}\right),
\\
\ket{\Phi^-}
&=
\frac{1}{\sqrt{2}}
\left(\ket{00}-\ket{11}\right),
\\
\ket{\Psi^+}
&=
\frac{1}{\sqrt{2}}
\left(\ket{01}+\ket{10}\right),
\\
\ket{\Psi^-}
&=
\frac{1}{\sqrt{2}}
\left(\ket{01}-\ket{10}\right).
\end{align}

These four states form an orthonormal basis for the
four-dimensional Hilbert space of two qubits. They are known
as the Bell basis.

Each Bell state is maximally entangled: neither qubit can be
assigned an independent pure state, even though the combined
two-qubit system is in a well-defined pure state.

Consider, for example,
\begin{equation}
\ket{\Phi^+}
=
\frac{1}{\sqrt{2}}
\left(\ket{00}+\ket{11}\right).
\end{equation}
This state cannot be written as
\begin{equation}
\ket{\Phi^+}
\neq
\ket{\psi_A}\otimes\ket{\psi_B}.
\end{equation}
Indeed, using the product-state condition derived in the
previous section, its coefficients are
\begin{equation}
\alpha=\frac{1}{\sqrt{2}},
\qquad
\beta=0,
\qquad
\gamma=0,
\qquad
\delta=\frac{1}{\sqrt{2}}.
\end{equation}
Consequently,
\begin{equation}
\alpha\delta-\beta\gamma
=
\frac{1}{2}\neq 0,
\end{equation}
confirming that the state is entangled.

\paragraph{Generating a Bell state.}

An important feature of entanglement is that it can be generated
by applying suitable quantum gates to initially unentangled
qubits. Consider two qubits initially prepared in the state
\begin{equation}
\ket{\psi_0}=\ket{00}.
\end{equation}

First, apply a Hadamard gate to the first qubit:
\begin{align}
(H\otimes I)\ket{00}
&=
\frac{1}{\sqrt{2}}
(\ket{0}+\ket{1})\otimes\ket{0}
\\
&=
\frac{1}{\sqrt{2}}
(\ket{00}+\ket{10}).
\end{align}

The resulting state is still a product state. Now apply a
CNOT gate, with the first qubit as the control and the second
as the target:
\begin{align}
U_{\mathrm{CNOT}}
\frac{1}{\sqrt{2}}
(\ket{00}+\ket{10})
&=
\frac{1}{\sqrt{2}}
(\ket{00}+\ket{11})
\\
&=
\ket{\Phi^+}.
\end{align}

We have therefore generated an entangled state using a
combination of single-qubit and two-qubit gates.

The corresponding quantum circuit is
\begin{center}
    \begin{quantikz}[row sep=0.8cm]
    \lstick{$\ket{0}$} & \gate{H} & \ctrl{1} & \rstick{$\phantom{\ket{0}}$} \\
    \lstick{$\ket{0}$} & \qw      & \targ{}  & \rstick{$\phantom{\ket{0}}$}
    \end{quantikz}
\end{center}

This simple example illustrates why two-qubit gates are essential
for quantum computation: they allow us to generate correlations
that cannot be produced by applying independent single-qubit
operations alone.

\subsection{Measurement and Correlations}

Let us examine the correlations between the two qubits in the
Bell state
\begin{equation}
\ket{\Phi^+}
=
\frac{1}{\sqrt{2}}
(\ket{00}+\ket{11}).
\end{equation}

Suppose Alice holds the first qubit and Bob holds the second.
They are spatially separated and each can perform measurements
on their respective qubit.
First, consider measurements in the computational basis
$\{\ket{0},\ket{1}\}$.
If Alice measures her qubit and obtains the outcome $\ket{0}$,
the joint state after measurement becomes
\begin{equation}
\ket{0}_A\otimes\ket{0}_B
=
\ket{00}.
\end{equation}
Bob's qubit is therefore in the state $\ket{0}$.
Similarly, if Alice obtains the outcome $\ket{1}$, the
post-measurement state becomes
\begin{equation}
\ket{1}_A\otimes\ket{1}_B
=
\ket{11},
\end{equation}
and Bob's qubit is in the state $\ket{1}$.

The two outcomes occur with equal probability:
\begin{equation}
P(0)=P(1)=\frac{1}{2}.
\end{equation}
However, the outcomes are perfectly correlated. Whenever Alice
obtains $0$, Bob obtains $0$ if he measures in the same basis;
whenever Alice obtains $1$, Bob obtains $1$.
This is already quite different from two independent qubits.
The individual measurement outcomes are random, but their
correlations are perfectly determined.

\paragraph{Correlations in another measurement basis.}

The interesting feature of entanglement is that these correlations
are not restricted to the computational basis.

Recall the eigenstates of $\sigma_x$:
\begin{equation}
\ket{+}
=
\frac{\ket{0}+\ket{1}}{\sqrt{2}},
\qquad
\ket{-}
=
\frac{\ket{0}-\ket{1}}{\sqrt{2}}.
\end{equation}

Using the inverse transformations
\begin{equation}
\ket{0}
=
\frac{\ket{+}+\ket{-}}{\sqrt{2}},
\qquad
\ket{1}
=
\frac{\ket{+}-\ket{-}}{\sqrt{2}},
\end{equation}
we can rewrite the Bell state as
\begin{align}
\ket{\Phi^+}
&=
\frac{1}{\sqrt{2}}
(\ket{00}+\ket{11})
\\
&=
\frac{1}{\sqrt{2}}
(\ket{++}+\ket{--}).
\end{align}

Thus, if both Alice and Bob measure their qubits in the
$\{\ket{+},\ket{-}\}$ basis, they again obtain perfectly
correlated outcomes.
The same Bell state therefore exhibits perfect correlations
in both the computational basis and the eigenbasis of
$\sigma_x$. This is a key feature of quantum entanglement:
the correlations are not simply a consequence of the qubits
having been assigned matching values in one particular basis.

\subsection{The Einstein--Podolsky--Rosen (EPR) Argument}

The unusual nature of quantum entanglement was famously
highlighted by Einstein, Podolsky and Rosen in 1935.
Their argument, commonly known as the EPR argument, questioned
whether quantum mechanics provides a complete description
of physical reality.

Let us consider the same two-qubit Bell state:
\begin{equation}
\ket{\Phi^+}
=
\frac{1}{\sqrt{2}}
(\ket{00}+\ket{11}).
\end{equation}

Imagine that Alice and Bob share this entangled pair and then
move far apart, each carrying one qubit. Alice can choose
which basis to measure her qubit in, while Bob performs a
measurement on his qubit.

\paragraph{Alice measures in the computational basis.}

If Alice measures in the basis $\{\ket{0},\ket{1}\}$, she
obtains either outcome with equal probability.

If she obtains $\ket{0}$, the joint state becomes
\begin{equation}
\ket{00}
=
\ket{0}_A\otimes\ket{0}_B,
\end{equation}
so Bob's qubit is conditionally described by $\ket{0}$.

If she obtains $\ket{1}$, the joint state becomes
\begin{equation}
\ket{11}
=
\ket{1}_A\otimes\ket{1}_B,
\end{equation}
and Bob's qubit is conditionally described by $\ket{1}$.

Thus, Alice can predict with certainty the outcome Bob will
obtain if he measures in the same basis.

\paragraph{What if Alice measures in a different basis?}

Now suppose Alice chooses to measure her qubit in the
$\{\ket{+},\ket{-}\}$ basis instead.
This can be understood by first applying a Hadamard gate
to Alice's qubit and then measuring in the computational
basis. Recall that
\begin{equation}
H\ket{0}=\ket{+},
\qquad
H\ket{1}=\ket{-}.
\end{equation}

Applying the Hadamard gate to Alice's qubit transforms the
initial Bell state as
\begin{align}
(H\otimes I)\ket{\Phi^+}
&=
\frac{1}{\sqrt{2}}
\left(
H\ket{0}\otimes\ket{0}
+
H\ket{1}\otimes\ket{1}
\right)
\\
&=
\frac{1}{2}
\left[
(\ket{0}+\ket{1})\otimes\ket{0}
+
(\ket{0}-\ket{1})\otimes\ket{1}
\right]
\\
&=
\frac{1}{2}
\left(
\ket{00}+\ket{01}
+\ket{10}-\ket{11}
\right).
\end{align}

We can group the terms according to Alice's measurement
outcome:
\begin{equation}
\boxed{
(H\otimes I)\ket{\Phi^+}
=
\frac{1}{\sqrt{2}}
\left(
\ket{0}\otimes\ket{+}
+
\ket{1}\otimes\ket{-}
\right).
}
\end{equation}

Now consider the two possible outcomes.
If Alice obtains $\ket{0}$, Bob's conditional state becomes
\begin{equation}
\frac{\ket{00}+\ket{01}}{\sqrt{2}}
=
\ket{0}\otimes
\frac{\ket{0}+\ket{1}}{\sqrt{2}}
=
\ket{0}\otimes\ket{+}.
\end{equation}
Thus, Bob's qubit is conditionally in the state $\ket{+}$.
Conversely, if Alice obtains $\ket{1}$, Bob's conditional
state becomes
\begin{equation}
\frac{\ket{10}-\ket{11}}{\sqrt{2}}
=
\ket{1}\otimes
\frac{\ket{0}-\ket{1}}{\sqrt{2}}
=
\ket{1}\otimes\ket{-}.
\end{equation}
Bob's qubit is then conditionally in the state $\ket{-}$.

Therefore, by choosing her measurement basis, Alice can
determine which basis Bob's conditional state is expressed
in. If Bob measures in the corresponding basis, the outcomes
are perfectly correlated.

\paragraph{The apparent paradox.}

The striking feature of this situation is that Alice and
Bob can be arbitrarily far apart. Nevertheless, the
measurement outcomes are correlated in a way that is
independent of their separation.
Einstein found this aspect of quantum mechanics deeply
unsettling and famously referred to it as ``spooky action
at a distance''. The EPR argument questioned whether the
quantum state provides a complete description of reality,
or whether additional variables are needed to explain
the observed correlations.
It is important, however, to distinguish conditional
state preparation from the transmission of information.
Alice's measurement outcome is random, and she cannot
choose whether to obtain $\ket{0}$ or $\ket{1}$.
Bob's outcomes, considered without knowing Alice's result,
remain random. In particular, Bob cannot determine which
measurement basis Alice selected merely by examining his
own measurement results.
Thus, entanglement does not permit faster-than-light
communication. The correlations become apparent when
Alice and Bob later compare their measurement outcomes
through classical communication.

The deeper question raised by EPR is whether these
correlations can be explained by any theory based on
local hidden variables. This question was subsequently
formulated quantitatively through Bell's inequalities,
which provide a way to distinguish quantum correlations
from those allowed by local hidden-variable theories. Although Bell's theorem and the various interpretations and extensions of quantum mechanics, including Bohmian mechanics, spontaneous collapse theories, and the Everettian many-worlds theory, raise fascinating and foundational questions about the nature of physical reality, I shall resist the temptation to delve into these topics, at least within the scope of these notes.

\section{The No-Cloning Theorem}

One of the fundamental differences between classical and quantum information is that an arbitrary unknown quantum state cannot be copied perfectly. In classical information processing, we can make identical copies of a bit without changing its value. For quantum states, however, such a universal copying operation is forbidden by the laws of quantum mechanics. This result is known as the \textit{no-cloning theorem}.

\subsection{Statement and Proof}

Consider an arbitrary qubit in the state
\begin{equation}
    |\psi\rangle = \alpha |0\rangle + \beta |1\rangle,
\end{equation}
where $|\alpha|^2+|\beta|^2=1$. Suppose we wish to copy this state onto a second qubit, initially prepared in a reference state $|0\rangle$. A perfect cloning operation would produce
\begin{equation}
    |\psi\rangle|0\rangle
    \longrightarrow
    |\psi\rangle|\psi\rangle.
\end{equation}
The question is whether such an operation can be implemented by a physical quantum operation that works for every possible input state.
Let us assume that there exists a unitary operator $U$ that performs this operation for any input state:
\begin{align}
    U|\psi\rangle|0\rangle &= |\psi\rangle|\psi\rangle,\\
    U|\phi\rangle|0\rangle &= |\phi\rangle|\phi\rangle,
\end{align}
where $|\psi\rangle$ and $|\phi\rangle$ are two arbitrary normalized quantum states.
A key property of unitary evolution is that it preserves inner products. Taking the inner product of the two input states and using unitarity, we obtain
\begin{equation}
    \langle\psi|\phi\rangle
    =
    \langle\psi|\langle 0|U^\dagger U|\phi\rangle|0\rangle.
\end{equation}
Since $U^\dagger U=I$, this becomes
\begin{equation}
    \langle\psi|\phi\rangle.
\end{equation}
On the other hand, using the assumed cloning transformation, the same inner product must equal the overlap of the two output states:
\begin{equation}
    \langle\psi|\langle\psi|\phi\rangle|\phi\rangle
    =
    \left(\langle\psi|\phi\rangle\right)^2.
\end{equation}
Consequently,
\begin{equation}
    \boxed{
    \langle\psi|\phi\rangle
    =
    \left(\langle\psi|\phi\rangle\right)^2
    }
\end{equation}
which implies that
\begin{equation}
    \langle\psi|\phi\rangle=0
    \qquad \text{or} \qquad
    \langle\psi|\phi\rangle=1.
\end{equation}

Thus, the assumed operation can copy two states only if they are orthogonal or identical. Since arbitrary quantum states need not satisfy either condition, no universal unitary operation can perfectly clone an arbitrary unknown quantum state.


\subsection{An Illustrative Example}

The restriction becomes particularly clear when we consider the CNOT gate introduced in the previous section. A CNOT gate can copy the computational basis states when the target qubit is initially in $|0\rangle$:
\begin{align}
    \mathrm{CNOT}|0\rangle|0\rangle &= |0\rangle|0\rangle,\\
    \mathrm{CNOT}|1\rangle|0\rangle &= |1\rangle|1\rangle.
\end{align}
It may therefore appear that the CNOT gate acts as a copying operation.

However, consider an input qubit prepared in the superposition state
\begin{equation}
    |+\rangle = \frac{1}{\sqrt{2}}(|0\rangle+|1\rangle).
\end{equation}
Applying the same CNOT operation gives
\begin{align}
    \mathrm{CNOT}|+\rangle|0\rangle
    &= \frac{1}{\sqrt{2}}
    \left(|00\rangle+|11\rangle\right)\\
    &= |\Phi^+\rangle.
\end{align}
This is an entangled Bell state, not the desired cloned state
\begin{equation}
    |+\rangle|+\rangle
    =
    \frac{1}{2}
    \left(|00\rangle+|01\rangle+|10\rangle+|11\rangle\right).
\end{equation}
The CNOT gate therefore copies the two computational basis states but does not copy their arbitrary superpositions. Instead, it generates entanglement between the two qubits.








\subsection{Significance for Quantum Technologies}

Entanglement and the no-cloning theorem are two fundamental features of quantum mechanics that play an important role in quantum information processing. Their implications extend across several emerging quantum technologies:

\begin{itemize}
    \item \textbf{Quantum teleportation:} Entanglement, together with classical communication, allows an unknown quantum state to be transferred from one location to another. The original state is destroyed during the process, in accordance with the no-cloning theorem.

    \item \textbf{Quantum communication and cryptography:} Entangled states can be used to establish correlations between distant parties for quantum communication protocols. Furthermore, the no-cloning theorem prevents an eavesdropper from making perfect copies of arbitrary unknown quantum states. In quantum key distribution, attempts to extract information by measuring transmitted states generally disturb them, introducing errors that can be detected by the communicating parties. This provides a fundamental physical basis for the security of protocols such as BB84.

    \item \textbf{Quantum error correction:} Quantum information cannot be protected by simply making multiple copies of an unknown state. Instead, quantum error correction encodes information collectively into entangled states of several physical qubits, allowing errors to be detected and corrected without directly measuring the encoded quantum information.

    \item \textbf{Quantum sensing and metrology:} Entangled states can exhibit correlations that allow measurements to achieve sensitivities beyond those possible with independent quantum probes. Such states are therefore important resources for precision measurements.

    \item \textbf{Quantum computing:} Entanglement is an essential resource in many quantum algorithms and computational protocols. It enables correlations between qubits that cannot be reproduced by classical product states and is central to understanding the computational capabilities of quantum systems.
\end{itemize}

Together, entanglement and the no-cloning theorem illustrate how quantum information differs fundamentally from classical information. They are not merely unusual features of quantum mechanics, but physical principles that both enable and constrain the design of quantum technologies.


\section{Density Matrices}

So far, we have primarily described quantum states using state vectors. This description is sufficient when a quantum system is known to be in a definite pure state. However, in many situations, we may not know exactly which state a system is in. For example, a system may be prepared in one of several possible states, with each state occurring with a certain probability. Furthermore, when we consider only a part of an entangled system, that subsystem may not be describable by a state vector alone.

The \textit{density matrix} (or density operator) provides a more general description of quantum states. It allows us to describe both pure states and statistical mixtures, and is particularly useful when studying entanglement, measurement, and open quantum systems.

\subsection{Density Matrix Representation}

\subsubsection{Pure States}

Consider a quantum system prepared in a normalized pure state
\begin{equation}
    |\psi\rangle = \sum_i \alpha_i |i\rangle,
\end{equation}
where $\{|i\rangle\}$ is an orthonormal basis and
$\sum_i |\alpha_i|^2=1$.

The density operator corresponding to this state is defined as
\begin{equation}
    \boxed{\rho = |\psi\rangle\langle\psi|.}
\end{equation}
This is the outer product of the state vector with its Hermitian conjugate. In matrix form,
\begin{equation}
    |\psi\rangle =
    \begin{pmatrix}
    \alpha_1\\
    \vdots\\
    \alpha_N
    \end{pmatrix},
    \qquad
    \langle\psi| =
    \begin{pmatrix}
    \alpha_1^* & \cdots & \alpha_N^*
    \end{pmatrix},
\end{equation}
and hence
\begin{equation}
    \rho =
    \begin{pmatrix}
    |\alpha_1|^2 & \alpha_1\alpha_2^* & \cdots & \alpha_1\alpha_N^*\\
    \alpha_2\alpha_1^* & |\alpha_2|^2 & \cdots & \alpha_2\alpha_N^*\\
    \vdots & \vdots & \ddots & \vdots\\
    \alpha_N\alpha_1^* & \alpha_N\alpha_2^* & \cdots & |\alpha_N|^2
    \end{pmatrix}.
\end{equation}

The diagonal elements give the probabilities of obtaining the corresponding basis states upon measurement in this basis. The off-diagonal elements are associated with quantum coherences between different basis states.

For example, consider a general qubit state on the Bloch sphere,
\begin{equation}
    |\psi\rangle =
    \cos\frac{\theta}{2}|0\rangle
    + e^{i\phi}\sin\frac{\theta}{2}|1\rangle.
\end{equation}
Its density matrix is
\begin{equation}
    \rho = |\psi\rangle\langle\psi|
    =
    \begin{pmatrix}
    \cos^2\frac{\theta}{2} &
    \frac{1}{2}\sin\theta\,e^{-i\phi}\\
    \frac{1}{2}\sin\theta\,e^{i\phi} &
    \sin^2\frac{\theta}{2}
    \end{pmatrix}.
\end{equation}

Equivalently, the density matrix can be expressed in terms of the Pauli operators as
\begin{equation}
    \boxed{
    \rho = \frac{1}{2}
    \left(I+\mathbf{r}\cdot\boldsymbol{\sigma}\right),
    }
\end{equation}
where $\boldsymbol{\sigma}=(\sigma_x,\sigma_y,\sigma_z)$ and
$\mathbf{r}=(r_x,r_y,r_z)$ is the Bloch vector. For the pure state above,
\begin{equation}
    \mathbf{r} =
    \begin{pmatrix}
    \sin\theta\cos\phi\\
    \sin\theta\sin\phi\\
    \cos\theta
    \end{pmatrix}.
\end{equation}
Thus, the density matrix provides an alternative description of the Bloch sphere representation introduced earlier.

\subsubsection{Properties of Density Matrices}

A valid density matrix satisfies the following properties:

\begin{enumerate}
    \item \textbf{Hermiticity:}
    \begin{equation}
        \rho=\rho^\dagger.
    \end{equation}
    This follows directly from the definition $\rho=|\psi\rangle\langle\psi|$.

    \item \textbf{Unit trace:}
    \begin{equation}
        \operatorname{Tr}(\rho)=1.
    \end{equation}
    For a pure state, this follows from
    $\operatorname{Tr}(|\psi\rangle\langle\psi|)
    =\langle\psi|\psi\rangle=1$.

    \item \textbf{Positive semidefiniteness:}
    \begin{equation}
        \langle\chi|\rho|\chi\rangle\geq 0
    \end{equation}
    for every state $|\chi\rangle$. This ensures that all measurement probabilities are non-negative.
\end{enumerate}

For a pure state, the density matrix also satisfies
\begin{equation}
    \rho^2=\rho,
\end{equation}
and consequently
\begin{equation}
    \operatorname{Tr}(\rho^2)=1.
\end{equation}
These relations provide a useful way of distinguishing pure states from mixed states, as we shall see shortly.

Some simple examples are
\begin{equation}
    |0\rangle\langle 0| =
    \begin{pmatrix}
    1&0\\
    0&0
    \end{pmatrix},
    \qquad
    |1\rangle\langle 1| =
    \begin{pmatrix}
    0&0\\
    0&1
    \end{pmatrix},
\end{equation}
and
\begin{equation}
    |+\rangle\langle+| =
    \frac{1}{2}
    \begin{pmatrix}
    1&1\\
    1&1
    \end{pmatrix},
    \qquad
    |-\rangle\langle-| =
    \frac{1}{2}
    \begin{pmatrix}
    1&-1\\
    -1&1
    \end{pmatrix}.
\end{equation}

\subsubsection{Expectation Values and Measurement}

The density matrix provides a compact way of calculating expectation values. For an observable represented by the operator $A$, the expectation value is
\begin{equation}
\boxed{
\langle A\rangle=\operatorname{Tr}(\rho A).
}
\end{equation}
For a pure state, this expression reduces to the familiar result $\langle A\rangle=\langle\psi|A|\psi\rangle$.

More generally, consider a projective measurement of an observable $A$ with eigenvalues $a_k$. The projector onto the eigenspace corresponding to the eigenvalue $a_k$ is
\begin{equation}
\Pi_k=\sum_{j:\,a_j=a_k}\ket{a_j}\bra{a_j}.
\end{equation}
As mentioned in the earlier sections, these projectors satisfy the completeness and orthogonality relations
\begin{equation}
\sum_k\Pi_k=I,\qquad \Pi_k\Pi_l=\delta_{kl}\Pi_k.
\end{equation}
The probability of obtaining the measurement outcome $a_k$ is given by
\begin{equation}
p(k)=\operatorname{Tr}(\rho\Pi_k).
\end{equation}
For a measurement yielding outcome $a_k$, the corresponding normalized post-measurement state is
\begin{equation}
\rho_k=
\frac{\Pi_k\rho\Pi_k}{\operatorname{Tr}(\Pi_k\rho\Pi_k)}.
\end{equation}
The denominator is the probability of obtaining that outcome.

\subsubsection{Unitary Transformations}

Under unitary time evolution, a pure state transforms as
\begin{equation}
    |\psi\rangle\longrightarrow U|\psi\rangle.
\end{equation}
The corresponding density matrix therefore transforms as
\begin{equation}
    \rho\longrightarrow
    U|\psi\rangle\langle\psi|U^\dagger
    =U\rho U^\dagger.
\end{equation}
Thus,
\begin{equation}
    \boxed{\rho(t)=U(t)\rho(0)U^\dagger(t).}
\end{equation}
This expression will also apply to mixed states, as discussed below.

\subsubsection{Mixed States}

A pure state describes a system whose quantum state is specified by a single state vector. In practice, however, we may encounter situations where the system is prepared in one of several possible states, but we do not know which preparation occurred. Such a situation is described by a \textit{statistical mixture}.
Suppose a system is prepared in the state $|\psi_i\rangle$ with probability $p_i$, where
$\sum_i p_i=1$. Its density matrix is then defined as
\begin{equation}
    \boxed{
    \rho=\sum_i p_i|\psi_i\rangle\langle\psi_i|.
    }
\end{equation}
This is a statistical average of the density matrices corresponding to the possible pure states.

Unlike a pure-state density matrix, a mixed-state density matrix does not generally satisfy $\rho^2=\rho$. Instead,
\begin{equation}
    \operatorname{Tr}(\rho^2)<1
\end{equation}
for a genuinely mixed state.

As a simple example, consider a qubit that is prepared in $|0\rangle$ with probability $1/2$ and in $|1\rangle$ with probability $1/2$. Its density matrix is
\begin{align}
    \rho &=
    \frac{1}{2}|0\rangle\langle0|
    +\frac{1}{2}|1\rangle\langle1|\\
    &=\frac{1}{2}
    \begin{pmatrix}
    1&0\\
    0&1
    \end{pmatrix}
    =\frac{I}{2}.
\end{align}
This is called the \textit{maximally mixed state} of a qubit. It has no preferred direction on the Bloch sphere and corresponds to the origin, $\mathbf{r}=0$.

For a general qubit density matrix,
\begin{equation}
    \rho=\frac{1}{2}
    \left(I+\mathbf{r}\cdot\boldsymbol{\sigma}\right),
\end{equation}
positivity requires $|\mathbf{r}|\leq1$. Pure states lie on the surface of the Bloch sphere, where $|\mathbf{r}|=1$, whereas mixed states lie inside it, where $|\mathbf{r}|<1$.

\paragraph{Coherent superposition versus statistical mixture.}

It is important to distinguish a coherent superposition from a statistical mixture, even when they give identical measurement probabilities in a particular basis.

Consider the pure state
\begin{equation}
    |+\rangle=\frac{1}{\sqrt{2}}(|0\rangle+|1\rangle).
\end{equation}
Its density matrix is
\begin{equation}
    \rho_+=|+\rangle\langle+|
    =\frac{1}{2}
    \begin{pmatrix}
    1&1\\
    1&1
    \end{pmatrix}.
\end{equation}
In contrast, the statistical mixture of $|0\rangle$ and $|1\rangle$, with equal probabilities, is
\begin{equation}
    \rho_{\mathrm{mix}}=
    \frac{1}{2}|0\rangle\langle0|
    +\frac{1}{2}|1\rangle\langle1|
    =\frac{1}{2}
    \begin{pmatrix}
    1&0\\
    0&1
    \end{pmatrix}.
\end{equation}

Both states give equal probabilities for outcomes $|0\rangle$ and $|1\rangle$ when measured in the computational basis. However, they are physically different. If measured in the $X$ basis $\{|+\rangle,|-\rangle\}$, the coherent superposition gives the outcome $|+\rangle$ with certainty, whereas the statistical mixture gives each outcome with probability $1/2$.
The difference is captured by the off-diagonal elements of the density matrix. They represent coherence between the basis states, and their disappearance in this example distinguishes the mixture from the coherent superposition.

\subsection{Revisiting EPR}

We now return to the EPR example discussed in the previous section. The density matrix formalism provides a particularly useful way to understand what happens when Alice and Bob share an entangled state and Alice performs a measurement on her qubit.

Consider the Bell state
\begin{equation}
    |\Phi^+\rangle =
    \frac{1}{\sqrt{2}}(|00\rangle+|11\rangle).
\end{equation}
Its density matrix is
\begin{equation}
    \rho_{\Phi^+}=|\Phi^+\rangle\langle\Phi^+|.
\end{equation}
Expanding this expression gives
\begin{align}
    \rho_{\Phi^+}
    =\frac{1}{2}\big(&|00\rangle\langle00|
    +|00\rangle\langle11|\\
    &+|11\rangle\langle00|
    +|11\rangle\langle11|\big).
\end{align}

In the computational basis ordered as
$\{|00\rangle,|01\rangle,|10\rangle,|11\rangle\}$, the density matrix is
\begin{equation}
    \rho_{\Phi^+}=\frac{1}{2}
    \begin{pmatrix}
    1&0&0&1\\
    0&0&0&0\\
    0&0&0&0\\
    1&0&0&1
    \end{pmatrix}.
\end{equation}

\subsubsection{Alice Measures in the Computational Basis}

Suppose Alice measures her qubit in the computational basis and obtains the outcome corresponding to $|0\rangle$. The projection operator acting on Alice's subsystem is
\begin{equation}
    \Pi_A=|0\rangle\langle0|
    =
    \begin{pmatrix}
    1&0\\
    0&0
    \end{pmatrix}.
\end{equation}
Since the complete system consists of Alice and Bob, the measurement operator acting on the joint Hilbert space is
\begin{equation}
    \Pi=\Pi_A\otimes I_B,
\end{equation}
where
\begin{equation}
    I_B=
    \begin{pmatrix}
    1&0\\
    0&1
    \end{pmatrix}.
\end{equation}
In the computational basis, this becomes
\begin{equation}
    \Pi=
    \begin{pmatrix}
    1&0&0&0\\
    0&1&0&0\\
    0&0&0&0\\
    0&0&0&0
    \end{pmatrix}.
\end{equation}

The unnormalized post-measurement density matrix, conditioned on this outcome, is
\begin{equation}
    \rho'_{\mathrm{unnorm}}
    =\Pi\rho_{\Phi^+}\Pi.
\end{equation}
Substituting the matrices gives
\begin{align}
    \rho'_{\mathrm{unnorm}}
    &=\frac{1}{2}
    \begin{pmatrix}
    1&0&0&0\\
    0&1&0&0\\
    0&0&0&0\\
    0&0&0&0
    \end{pmatrix}
    \begin{pmatrix}
    1&0&0&1\\
    0&0&0&0\\
    0&0&0&0\\
    1&0&0&1
    \end{pmatrix}
    \begin{pmatrix}
    1&0&0&0\\
    0&1&0&0\\
    0&0&0&0\\
    0&0&0&0
    \end{pmatrix}\\
    &=\frac{1}{2}
    \begin{pmatrix}
    1&0&0&0\\
    0&0&0&0\\
    0&0&0&0\\
    0&0&0&0
    \end{pmatrix}.
\end{align}

The probability of obtaining this measurement outcome is
\begin{equation}
    p(0)=\operatorname{Tr}(\Pi\rho_{\Phi^+}\Pi)
    =\frac{1}{2}.
\end{equation}
We therefore normalize the post-measurement density matrix:
\begin{align}
    \rho'
    &=\frac{\rho'_{\mathrm{unnorm}}}{p(0)}\\
    &=
    \begin{pmatrix}
    1&0&0&0\\
    0&0&0&0\\
    0&0&0&0\\
    0&0&0&0
    \end{pmatrix}.
\end{align}
This is the density matrix corresponding to the pure state
\begin{equation}
    \rho'=|00\rangle\langle00|
    =|0\rangle\langle0|_A\otimes|0\rangle\langle0|_B.
\end{equation}
Thus, after Alice obtains the outcome $|0\rangle$, Bob's qubit is also described by the state $|0\rangle$. Similarly, if Alice obtains $|1\rangle$, the joint state becomes $|11\rangle$.

\subsubsection{Reduced Density Matrix and Partial Trace}

So far, we have described the state of the joint Alice--Bob system. But what if Bob wants to describe his own qubit without having access to Alice's measurement result?

The density matrix describing only a subsystem is called the \textit{reduced density matrix}. It is obtained by taking the partial trace over the degrees of freedom of the subsystem that we wish to ignore.
For a bipartite system with density matrix $\rho_{AB}$, the reduced density matrix of Bob is
\begin{equation}
    \boxed{
    \rho_B=\operatorname{Tr}_A(\rho_{AB}).
    }
\end{equation}
In an orthonormal basis $\{|i\rangle_A\}$ for Alice's subsystem, this can be written as
\begin{equation}
    \rho_B=
    \sum_i
    (\langle i|_A\otimes I_B)\,
    \rho_{AB}\,
    (|i\rangle_A\otimes I_B).
\end{equation}

Let us first obtain Bob's reduced density matrix for the original Bell state. Using the computational basis for Alice,
\begin{align}
    \rho_B
    &=\operatorname{Tr}_A(\rho_{\Phi^+})\\
    &=\frac{1}{2}
    \left(
    \langle0|_A\rho_{\Phi^+}|0\rangle_A
    +
    \langle1|_A\rho_{\Phi^+}|1\rangle_A
    \right)\\
    &=\frac{1}{2}
    \left(
    |0\rangle\langle0|_B
    +
    |1\rangle\langle1|_B
    \right)\\
    &=\frac{I_B}{2}.
\end{align}
Thus, before Alice communicates her measurement result, Bob's reduced state is the maximally mixed state:
\begin{equation}
    \boxed{
    \rho_B=\frac{1}{2}
    \begin{pmatrix}
    1&0\\
    0&1
    \end{pmatrix}.
    }
\end{equation}

For completeness, consider the reduced state after Alice has measured and obtained $|0\rangle$. We have already found that the joint state is
\begin{equation}
    \rho'=|0\rangle\langle0|_A
    \otimes |0\rangle\langle0|_B.
\end{equation}
Taking the partial trace over Alice gives
\begin{align}
    \rho_B'
    &=\operatorname{Tr}_A(\rho')\\
    &=\langle0|0\rangle\langle0|0\rangle
    |0\rangle\langle0|_B\\
    &=|0\rangle\langle0|_B.
\end{align}
In this case, Bob's conditional state is pure. The important distinction is that this description assumes Alice's measurement result is known. If Bob does not know the result, he must average over all possible outcomes, as we discuss next.

\subsection{Coherence and Mixed States}

Suppose Alice measures her qubit but does not communicate the outcome to Bob. Bob must then describe his state as a statistical mixture of the possible post-measurement states, weighted by their respective probabilities.
We can verify that this description gives the same reduced density matrix regardless of the basis in which Alice performs her measurement.

\subsubsection{Alice Measures in the Computational Basis}

If Alice measures in the computational basis $\{|0\rangle,|1\rangle\}$, there are two possible outcomes:

\begin{itemize}
    \item If Alice obtains $|0\rangle$, the joint state becomes $|00\rangle$, and Bob's state is
    \begin{equation}
        \rho_B^{(0)}=|0\rangle\langle0|.
    \end{equation}

    \item If Alice obtains $|1\rangle$, the joint state becomes $|11\rangle$, and Bob's state is
    \begin{equation}
        \rho_B^{(1)}=|1\rangle\langle1|.
    \end{equation}
\end{itemize}

Each outcome occurs with probability $p(0)=p(1)=1/2$. Since Bob does not know which outcome occurred, he describes his qubit using the statistical mixture
\begin{equation}
    \rho_B=
    p(0)\rho_B^{(0)}
    +p(1)\rho_B^{(1)}.
\end{equation}
Substituting the density matrices gives
\begin{align}
    \rho_B
    &=\frac{1}{2}
    \begin{pmatrix}
    1&0\\
    0&0
    \end{pmatrix}
    +\frac{1}{2}
    \begin{pmatrix}
    0&0\\
    0&1
    \end{pmatrix}\\
    &=\frac{1}{2}
    \begin{pmatrix}
    1&0\\
    0&1
    \end{pmatrix}
    =\frac{I}{2}.
\end{align}

\subsubsection{Alice Measures in the $X$ Basis}

Now suppose Alice measures her qubit in the $X$ basis,
$\{|+\rangle,|-\rangle\}$.

Recall that the Bell state can also be written as
\begin{equation}
    |\Phi^+\rangle=
    \frac{1}{\sqrt{2}}
    \left(
    |+\rangle_A|+\rangle_B
    +
    |-\rangle_A|-\rangle_B
    \right).
\end{equation}

There are again two possible outcomes:

\begin{itemize}
    \item If Alice obtains $|+\rangle$, Bob's state becomes
    \begin{equation}
        \rho_B^{(+)}=|+\rangle\langle+|.
    \end{equation}

    \item If Alice obtains $|-\rangle$, Bob's state becomes
    \begin{equation}
        \rho_B^{(-)}=|-\rangle\langle-|.
    \end{equation}
\end{itemize}

Each outcome occurs with probability $1/2$. Thus, Bob's state, when the measurement result is unknown, is
\begin{equation}
    \rho_B=
    \frac{1}{2}\rho_B^{(+)}
    +\frac{1}{2}\rho_B^{(-)}.
\end{equation}
Using
\begin{equation}
    \rho_B^{(+)}=
    \frac{1}{2}
    \begin{pmatrix}
    1&1\\
    1&1
    \end{pmatrix},
    \qquad
    \rho_B^{(-)}=
    \frac{1}{2}
    \begin{pmatrix}
    1&-1\\
    -1&1
    \end{pmatrix},
\end{equation}
we obtain
\begin{align}
    \rho_B
    &=\frac{1}{2}
    \left[
    \frac{1}{2}
    \begin{pmatrix}
    1&1\\
    1&1
    \end{pmatrix}
    +
    \frac{1}{2}
    \begin{pmatrix}
    1&-1\\
    -1&1
    \end{pmatrix}
    \right]\\
    &=\frac{1}{2}
    \begin{pmatrix}
    1&0\\
    0&1
    \end{pmatrix}
    =\frac{I}{2}.
\end{align}
The off-diagonal terms cancel when we average over the two possible outcomes.

\subsubsection{Conclusion}

We have found that Bob's reduced density matrix is
\begin{equation}
    \boxed{\rho_B=\frac{I}{2}}
\end{equation}
regardless of whether Alice measures in the computational basis or the $X$ basis, provided Bob does not know her measurement outcome.
This is an important result. Although Alice's measurement determines the state that can be assigned to Bob's qubit conditional on her outcome, Bob's local statistics remain unchanged if that outcome is not communicated to him. In particular, Alice cannot use her choice of measurement basis to transmit information to Bob instantaneously.
The example also illustrates why the density matrix is essential for describing entangled systems. The joint Alice--Bob state is a pure Bell state, but the reduced state of either qubit is maximally mixed. A subsystem of a pure entangled state need not itself be in a pure state.

Finally, the off-diagonal elements of a density matrix describe coherence relative to a chosen basis. Their presence or absence helps distinguish coherent superpositions from statistical mixtures, as we saw earlier. The density matrix therefore provides a unified framework for describing pure states, mixed states, quantum coherence, and the behaviour of subsystems of entangled systems.

\chapter{Simulating Quantum Dynamics}

\section{Introduction: Coherent Control and Open Quantum Systems}

In the previous chapter, we developed the basic formalism of quantum mechanics and discussed how quantum states evolve under a given Hamiltonian. We also introduced qubits, quantum gates, superposition, and entanglement. These concepts provide the foundation for understanding quantum technologies. However, to use a quantum system for computation, communication, or sensing, we must be able to control its state and understand how it behaves in the presence of its surroundings.

In practice, quantum systems are manipulated using external fields such as microwave radiation, radio-frequency fields, and laser pulses. These fields can drive transitions between quantum states, create and manipulate superpositions, and control the relative phases of quantum amplitudes. At the same time, no physical quantum system is perfectly isolated. Interactions with the surrounding environment can cause energy relaxation and loss of quantum coherence, limiting the time over which quantum information can be stored and manipulated. These two aspects--\textit{coherent control} and \textit{dissipative dynamics}--form the central themes of this chapter.

\subsection{Driving a Quantum System: Coherent Control}

Consider a simple quantum system with two energy eigenstates, $|0\rangle$ and $|1\rangle$, having energies $E_0$ and $E_1$, respectively. The energy separation between the two levels is
\begin{equation}
    E_1-E_0=\hbar\omega_0,
\end{equation}
where $\omega_0$ is the transition angular frequency.

In the absence of any external perturbation, a system initially prepared in one of these energy eigenstates remains in that state under its free evolution, acquiring only a time-dependent phase. To induce transitions between the two levels, we apply an external oscillating field whose frequency is close to the transition frequency. For example, consider a spin-$1/2$ particle in a static magnetic field along the $z$-axis. Its energy levels are separated by an amount determined by the Zeeman interaction. If we additionally apply a transverse oscillating magnetic field, the interaction Hamiltonian becomes time-dependent and can couple the two spin states.

The physical situation can be represented schematically as
\begin{equation}
    \mathbf{B}(t)=B_0\hat{\mathbf{z}}+
    \mathbf{B}_1(t),
\end{equation}
where $B_0$ is the static magnetic field and $\mathbf{B}_1(t)$ is the time-dependent driving field in the transverse plane.

When the driving frequency is close to $\omega_0$, the field can efficiently transfer population between the two energy levels. Importantly, this process is coherent: the system evolves into a superposition of the two states, and the relative phase between their probability amplitudes is preserved during the ideal evolution. The resulting population transfer is not simply a one-way transition. Instead, the population oscillates periodically between the two levels. This phenomenon is known as \textbf{Rabi oscillation}. The frequency and amplitude of these oscillations depend on the strength and frequency of the applied field. By controlling the duration and amplitude of the driving pulse, we can therefore prepare and manipulate arbitrary superpositions of the two states. This is the basic principle behind coherent control of quantum systems and the implementation of single-qubit quantum gates.

\subsection{Beyond Ideal Evolution: The Need for Open Quantum Systems}

The description of Rabi oscillations assumes that the quantum system evolves coherently under a well-defined Hamiltonian. In this ideal picture, the system is isolated from its surroundings, and its evolution is unitary. In a real experiment, however, the quantum system is inevitably coupled to its environment. The environment may include lattice vibrations, fluctuating magnetic fields, electromagnetic radiation, or other nearby degrees of freedom. These interactions can modify the dynamics of the system in two important ways:

\begin{enumerate}
    \item \textbf{Energy relaxation:} The quantum system can exchange energy with its environment. For example, an excited state may decay to a lower-energy state by transferring energy to the surroundings. The characteristic timescale for this process is commonly denoted by $T_1$.

    \item \textbf{Dephasing:} Fluctuations in the environment can cause the relative phase between quantum states to become uncertain. Even when the populations of the energy levels remain unchanged, the coherence between them can decay. The timescale associated with pure dephasing is denoted by $T_\phi$.
\end{enumerate}

\begin{figure}[h]
    \centering
    \includegraphics[width=0.95\linewidth]{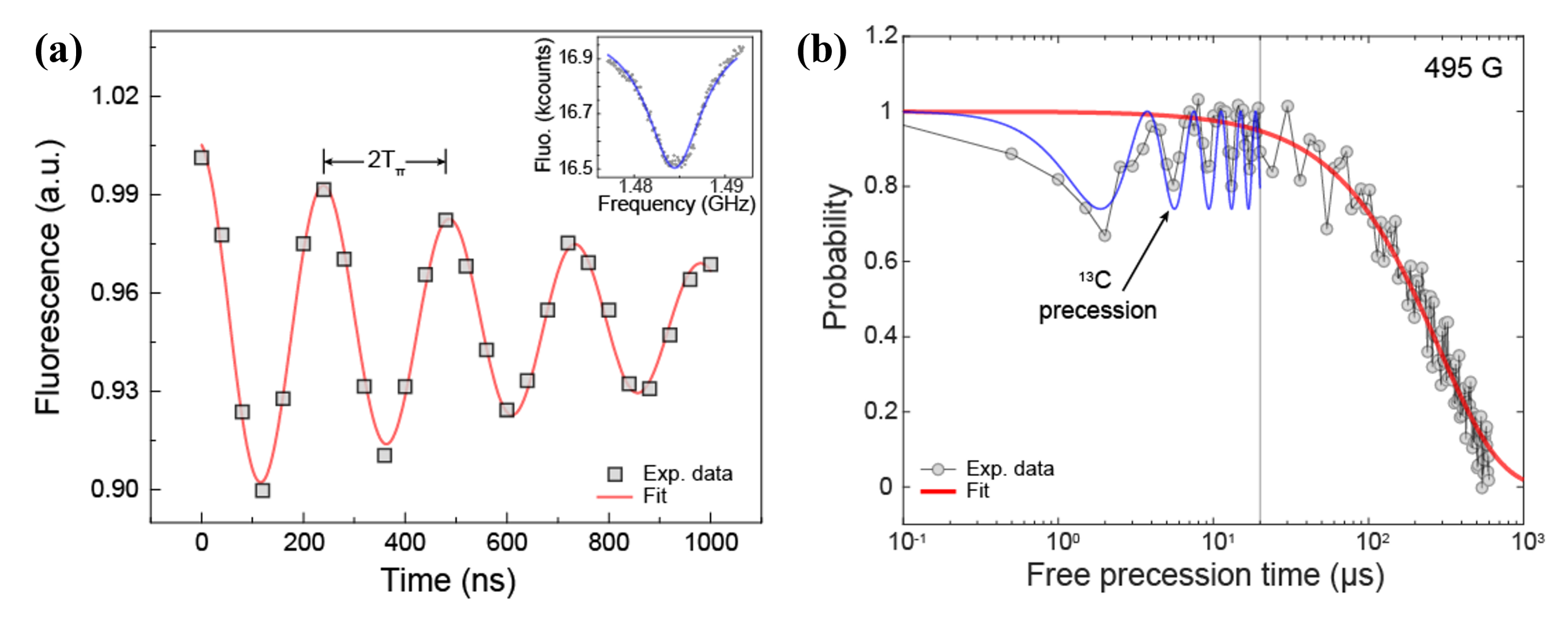}
    \caption{Experimental signatures of coherent spin dynamics and decoherence in a nitrogen-vacancy (NV) centre in diamond; adapted from Ref. \cite{Dhomkar2018}. (a) Measured Rabi oscillations in the fluorescence signal, showing the decay of the oscillation amplitude due to relaxation and decoherence. The inset shows an optically detected magnetic resonance (ODMR) spectrum with a characteristic resonance dip. (b) Spin-state probability as a function of free-precession time at a magnetic field of 495~G. The decay reflects decoherence due to interactions with the surrounding nuclear-spin bath, while the characteristic revivals arise from the precession of nearby $^{13}\mathrm{C}$ nuclear spins. NV centres, ODMR, and spin-echo techniques such as the Hahn-echo sequence will be discussed in detail in later chapters.}
    \label{fig:coherent_dynamics_decoherence}
\end{figure}

The consequences of these processes are directly visible in experiments. For example, Rabi oscillations that would continue indefinitely in an ideal isolated system gradually lose their amplitude due to relaxation and decoherence, as illustrated in Fig.~\ref{fig:coherent_dynamics_decoherence}(a). Similarly, interactions with the surrounding environment can cause a quantum superposition to lose its well-defined relative phase. Figure~\ref{fig:coherent_dynamics_decoherence}(b) illustrates this effect for a spin interacting with a bath of nearby nuclear spins. The resulting decoherence is accompanied by oscillatory behaviour arising from the precession of nearby $^{13}\mathrm{C}$ nuclear spins.

To describe such dynamics, we need a framework that goes beyond the Schrödinger equation for an isolated system. The density matrix formalism introduced in the previous unit provides the appropriate language. By considering the quantum system together with its environment, and then describing only the system of interest, we can account for the effects of environmental interactions. This leads to the theory of \textbf{open quantum systems}. In the final part of this unit, we will introduce the Lindblad master equation, which provides a general framework for describing the non-unitary evolution of a quantum system due to relaxation and decoherence.

Thus, the two central questions of this unit are how to coherently drive a quantum system and how to describe its dynamics when it interacts with its environment.

\section{Rabi Oscillations}

In the previous section, we discussed how an external oscillating field can drive transitions between the energy levels of a quantum system. We now develop this idea quantitatively by considering a spin-$1/2$ particle subjected to a static magnetic field and a rotating transverse magnetic field.

The Hamiltonian for a static magnetic field $\mathbf{B}=B_0\hat{\mathbf{z}}$ and a clockwise rotating magnetic field in the transverse plane is given by
\begin{equation}
H = -\gamma \frac{\hbar}{2}
\left(
\sigma_z B_0
+\sigma_x B_1\cos(\omega t)
-\sigma_y B_1\sin(\omega t)
\right),
\end{equation}
where $\gamma$ is the gyromagnetic ratio, $\sigma_x,\sigma_y,\sigma_z$ are the Pauli matrices, $B_0$ is the static magnetic field, and $B_1$ and $\omega$ are the amplitude and angular frequency of the rotating field, respectively.

The first term in the Hamiltonian describes the Zeeman interaction with the static magnetic field. The remaining terms describe the interaction with the rotating transverse field. Since the direction of this field changes with time, the Hamiltonian is explicitly time-dependent.

Using the Pauli matrices,
\begin{equation}
\sigma_x =
\begin{pmatrix}
0&1\\
1&0
\end{pmatrix},
\qquad
\sigma_y =
\begin{pmatrix}
0&-i\\
i&0
\end{pmatrix},
\qquad
\sigma_z =
\begin{pmatrix}
1&0\\
0&-1
\end{pmatrix},
\end{equation}
we can write the Hamiltonian in matrix form as
\begin{equation}
\boxed{
H = -\gamma \frac{\hbar}{2}
\begin{pmatrix}
B_0 & B_1 e^{i\omega t}\\
B_1 e^{-i\omega t} & -B_0
\end{pmatrix}.
}
\end{equation}

The time-dependent off-diagonal terms couple the two spin states. These terms are responsible for transitions between the eigenstates of $\sigma_z$.

\subsection{Rotating Wave Approximation}

Before solving the Schrödinger equation, it is useful to introduce the rotating wave approximation (RWA), which allows us to simplify the description of an oscillating interaction.

Consider a cosine-like oscillating field. Using Euler's identity,
\begin{equation}
2\cos\theta=e^{i\theta}+e^{-i\theta}
=e^{i\theta}\left(1+e^{-2i\theta}\right).
\end{equation}
When the field interacts with a quantum system near resonance, one of these terms can be viewed as rotating in the same sense as the transition, while the other rotates in the opposite sense. In the appropriate rotating frame, the latter term oscillates rapidly and its net contribution averages to approximately zero over the timescale of interest. We can therefore make the approximation
\begin{equation}
2\cos\theta \approx e^{i\theta}.
\end{equation}

The underlying idea is that rapidly oscillating terms have a small time-averaged contribution. For example,
\begin{equation}
\int e^{\pm in\theta}\,d\theta
=
\frac{e^{\pm in\theta}}{\pm in},
\end{equation}
whose contribution becomes small for large $n$ when averaged over a suitable time interval.

Thus, the rotating wave approximation consists of neglecting rapidly oscillating terms while retaining the slowly varying terms that dominate the dynamics near resonance. This approximation is particularly useful when the driving frequency is close to the transition frequency and the driving strength is much smaller than the transition frequency.

\subsection{Rotating Frame Transformation}

We now return to the original problem. Let the quantum state be written as
\begin{equation}
|\psi(t)\rangle =
\begin{pmatrix}
a_1(t)\\
a_2(t)
\end{pmatrix}.
\end{equation}

Using the notations
\begin{equation}
\omega_0=\gamma B_0
\qquad\text{and}\qquad
\omega_1=\gamma B_1,
\end{equation}
where $\omega_0$ is the transition frequency and $\omega_1$ is the Rabi frequency, the Hamiltonian becomes
\begin{equation}
H=-\frac{\hbar}{2}
\begin{pmatrix}
\omega_0 & \omega_1e^{i\omega t}\\
\omega_1e^{-i\omega t} & -\omega_0
\end{pmatrix}.
\end{equation}

The Schrödinger equation is
\begin{equation}
i\hbar\frac{d}{dt}
\begin{pmatrix}
a_1(t)\\
a_2(t)
\end{pmatrix}
=
H
\begin{pmatrix}
a_1(t)\\
a_2(t)
\end{pmatrix}.
\end{equation}
Equivalently,
\begin{equation}
\frac{d}{dt}
\begin{pmatrix}
a_1(t)\\
a_2(t)
\end{pmatrix}
=
-\frac{i}{2}
\begin{pmatrix}
\omega_0 & \omega_1e^{i\omega t}\\
\omega_1e^{-i\omega t} & -\omega_0
\end{pmatrix}
\begin{pmatrix}
a_1(t)\\
a_2(t)
\end{pmatrix}.
\end{equation}

It is instructive to first consider the case when the driving field is absent, i.e. $\omega_1=0$. The two equations then decouple, giving
\begin{equation}
a_1(t)=a_1(0)e^{i\frac{\omega_0t}{2}},
\qquad
a_2(t)=a_2(0)e^{-i\frac{\omega_0t}{2}}.
\end{equation}
The two amplitudes acquire opposite time-dependent phases due to the energy separation between the two states.

When $\omega_1\neq0$, the two states are coupled by the driving field. To simplify the time dependence, we move to a rotating frame. The idea is to choose a reference frame that rotates at the same angular frequency as the driving field. In this frame, the explicit time dependence associated with the rotation of the field can be eliminated.

For a rotation around the $z$-axis by an angle $\phi=\omega t$, the unitary transformation is
\begin{equation}
\hat{U}(t)=\hat{R}
=
\exp\left(-\frac{i}{2}\omega t\hat{\sigma}_z\right)
=
\begin{pmatrix}
e^{-\frac{i}{2}\omega t}&0\\
0&e^{\frac{i}{2}\omega t}
\end{pmatrix}.
\end{equation}

We now change the basis and work in this rotating frame. The transformed state is
\begin{equation}
\begin{pmatrix}
b_1(t)\\
b_2(t)
\end{pmatrix}
=
\begin{pmatrix}
e^{-\frac{i}{2}\omega t}&0\\
0&e^{\frac{i}{2}\omega t}
\end{pmatrix}
\begin{pmatrix}
a_1(t)\\
a_2(t)
\end{pmatrix}.
\end{equation}
Thus,
\begin{equation}
a_1(t)=b_1(t)e^{i\frac{\omega t}{2}},
\qquad
a_2(t)=b_2(t)e^{-i\frac{\omega t}{2}}.
\end{equation}

Differentiating these expressions with respect to time gives
\begin{align}
\frac{da_1(t)}{dt}
&=
\frac{1}{2}e^{\frac{i\omega t}{2}}
\left[
i\omega b_1(t)+2\frac{db_1(t)}{dt}
\right],\\
\frac{da_2(t)}{dt}
&=
\frac{1}{2}e^{-\frac{i\omega t}{2}}
\left[
-i\omega b_2(t)+2\frac{db_2(t)}{dt}
\right].
\end{align}

Substituting these expressions into the Schrödinger equation and simplifying, we obtain
\begin{equation}
\begin{pmatrix}
\cfrac{db_1}{dt}\\[4pt]
\cfrac{db_2}{dt}
\end{pmatrix}
=
\begin{pmatrix}
\cfrac{i}{2}(\omega_0-\omega)&\cfrac{i}{2}\omega_1\\[4pt]
\cfrac{i}{2}\omega_1&-\cfrac{i}{2}(\omega_0-\omega)
\end{pmatrix}
\begin{pmatrix}
b_1\\
b_2
\end{pmatrix}.
\end{equation}

The important result is that the explicit time dependence has disappeared. The dynamics in the rotating frame are therefore governed by a time-independent Hamiltonian.

For simplicity, we define the detuning as
\begin{equation}
\boxed{
\Delta\omega=\omega_0-\omega.
}
\end{equation}
The Schrödinger equation can now be rewritten as
\begin{equation}
i\hbar
\begin{pmatrix}
\cfrac{db_1}{dt}\\[4pt]
\cfrac{db_2}{dt}
\end{pmatrix}
=
\frac{\hbar}{2}
\begin{pmatrix}
\Delta\omega&\omega_1\\
\omega_1&-\Delta\omega
\end{pmatrix}
\begin{pmatrix}
b_1\\
b_2
\end{pmatrix}.
\end{equation}

Equivalently,
\begin{equation}
i\hbar\frac{d}{dt}|\psi'(t)\rangle
=
H'|\psi'(t)\rangle,
\end{equation}
where
\begin{equation}
H'=\frac{\hbar}{2}
\begin{pmatrix}
\Delta\omega&\omega_1\\
\omega_1&-\Delta\omega
\end{pmatrix},
\end{equation}
and
\begin{equation}
|\psi'(t)\rangle=
\begin{pmatrix}
b_1(t)\\
b_2(t)
\end{pmatrix}.
\end{equation}

The Hamiltonian in the rotating frame is time-independent. Consequently, its solution can be written directly in terms of the evolution operator:
\begin{equation}
\boxed{
|\psi'(t)\rangle
=
\exp\left(-\frac{i}{\hbar}H't\right)
|\psi'(0)\rangle.
}
\end{equation}

\subsection{Solution in the Rotating Frame}

We now solve the time-independent Schrödinger equation in the rotating frame by diagonalizing $H'$.

The eigenvalues of $H'$ are obtained from
\begin{equation}
\det(H'-\lambda I)=0.
\end{equation}
Substituting the matrix elements gives
\begin{equation}
\left(\frac{\hbar\Delta\omega}{2}-\lambda\right)
\left(-\frac{\hbar\Delta\omega}{2}-\lambda\right)
-\frac{\hbar^2\omega_1^2}{4}=0.
\end{equation}
Therefore,
\begin{equation}
\lambda^2
=
\frac{\hbar^2}{4}
\left[
(\Delta\omega)^2+\omega_1^2
\right].
\end{equation}
The eigenvalues are thus
\begin{equation}
\lambda_\pm=\pm\frac{\hbar\Omega}{2},
\end{equation}
where
\begin{equation}
\boxed{
\Omega=\sqrt{(\Delta\omega)^2+\omega_1^2}
}
\end{equation}
is the generalized Rabi frequency.

The corresponding normalized eigenkets of $H'$ are
\begin{equation}
|+\rangle_R
=
\cos\frac{\theta}{2}|\uparrow\rangle_z
+
\sin\frac{\theta}{2}|\downarrow\rangle_z,
\end{equation}
and
\begin{equation}
|-\rangle_R
=
-\sin\frac{\theta}{2}|\uparrow\rangle_z
+
\cos\frac{\theta}{2}|\downarrow\rangle_z,
\end{equation}
where the angle $\theta$ is defined through
\begin{equation}
\boxed{
\cos\theta=\frac{\Delta\omega}{\Omega},
\qquad
\sin\theta=\frac{\omega_1}{\Omega}.
}
\end{equation}

These eigenstates are rotated combinations of the original spin states. The angle $\theta$ depends on the relative strengths of the detuning and the driving field. In particular, the eigenstates of the rotating-frame Hamiltonian are generally different from the eigenstates of $\sigma_z$.

We now consider the system initially prepared in the state
\begin{equation}
|\psi'(0)\rangle=|\uparrow\rangle_z.
\end{equation}
Using the eigenstates above, the initial state can be expressed as
\begin{equation}
|\uparrow\rangle_z
=
\cos\frac{\theta}{2}|+\rangle_R
-
\sin\frac{\theta}{2}|-\rangle_R.
\end{equation}

Since the two eigenstates acquire phases determined by their respective eigenvalues, the state at time $t$ is
\begin{align}
|\psi'(t)\rangle
={}&
\cos\frac{\theta}{2}
e^{-i\Omega t/2}|+\rangle_R\\
&-
\sin\frac{\theta}{2}
e^{i\Omega t/2}|-\rangle_R.
\end{align}

Substituting the expressions for $|+\rangle_R$ and $|-\rangle_R$, and collecting the coefficients of $|\uparrow\rangle_z$ and $|\downarrow\rangle_z$, gives
\begin{equation}
\boxed{
\begin{aligned}
|\psi'(t)\rangle
={}&
\left[
\cos\left(\frac{\Omega t}{2}\right)
-i\cos\theta\sin\left(\frac{\Omega t}{2}\right)
\right]
|\uparrow\rangle_z\\
&-i\sin\theta\sin\left(\frac{\Omega t}{2}\right)
|\downarrow\rangle_z.
\end{aligned}
}
\end{equation}

The state in the original laboratory frame is obtained by applying the inverse transformation:
\begin{equation}
|\psi(t)\rangle=\hat{U}^{\dagger}(t)|\psi'(t)\rangle.
\end{equation}
Using
\begin{equation}
\hat{U}^{\dagger}(t)=
\begin{pmatrix}
e^{i\frac{\omega t}{2}}&0\\
0&e^{-i\frac{\omega t}{2}}
\end{pmatrix},
\end{equation}
we obtain
\begin{equation}
|\psi(t)\rangle=
\begin{pmatrix}
e^{i\frac{\omega t}{2}}
\left[
\cos\left(\frac{\Omega t}{2}\right)
-i\cos\theta\sin\left(\frac{\Omega t}{2}\right)
\right]\\[6pt]
-e^{-i\frac{\omega t}{2}}
i\sin\theta\sin\left(\frac{\Omega t}{2}\right)
\end{pmatrix}.
\end{equation}

\subsection{Implications}

The solution describes the periodic exchange of population between the two spin states due to the driving field. If the system is initially in $|\uparrow\rangle_z$, the probability of finding it in the state $|\downarrow\rangle_z$ is obtained by taking the modulus squared of the corresponding probability amplitude:
\begin{equation}
P(|\downarrow\rangle_z)(t)
=
\left|
-i\sin\theta\sin\left(\frac{\Omega t}{2}\right)
\right|^2.
\end{equation}
Using $\sin\theta=\omega_1/\Omega$, we obtain
\begin{equation}
\boxed{
P(|\downarrow\rangle_z)(t)
=
\frac{\omega_1^2}{\Omega^2}
\sin^2\left(\frac{\Omega t}{2}\right).
}
\end{equation}

This is the characteristic expression for Rabi oscillations. It shows that the population oscillates between the two states at the generalized Rabi frequency $\Omega$. The amplitude of the oscillation depends on the ratio between the driving strength and the generalized Rabi frequency.

\begin{enumerate}
    \item \textbf{Resonance condition:}

    When $\omega_0=\omega$, the driving frequency matches the transition frequency. This is the resonance condition, for which
    \begin{equation}
    \Delta\omega=0.
    \end{equation}
    The generalized Rabi frequency then becomes $\Omega=\omega_1$, and the transition probability reduces to
    \begin{equation}
    \boxed{
    P(|\downarrow\rangle_z)(t)
    =
    \sin^2\left(\frac{\omega_1t}{2}\right).
    }
    \end{equation}
    The transition probability can reach unity, corresponding to complete population transfer from $|\uparrow\rangle_z$ to $|\downarrow\rangle_z$. A pulse satisfying $\omega_1t=\pi$ is therefore called a $\pi$-pulse.

    \item \textbf{Off-resonance behaviour:}

    When $\Delta\omega\neq0$, the generalized Rabi frequency is larger than $\omega_1$. The transition probability becomes
    \begin{equation}
    P(|\downarrow\rangle_z)(t)
    =
    \frac{\omega_1^2}{(\Delta\omega)^2+\omega_1^2}
    \sin^2\left[
    \frac{t}{2}
    \sqrt{(\Delta\omega)^2+\omega_1^2}
    \right].
    \end{equation}
    The oscillation amplitude is reduced, and complete population transfer is no longer possible. Thus, the efficiency of driving a transition depends on how closely the driving frequency matches the transition frequency.
\end{enumerate}

\begin{figure}[h!]
    \centering
    \includegraphics[width=0.465\linewidth]
    {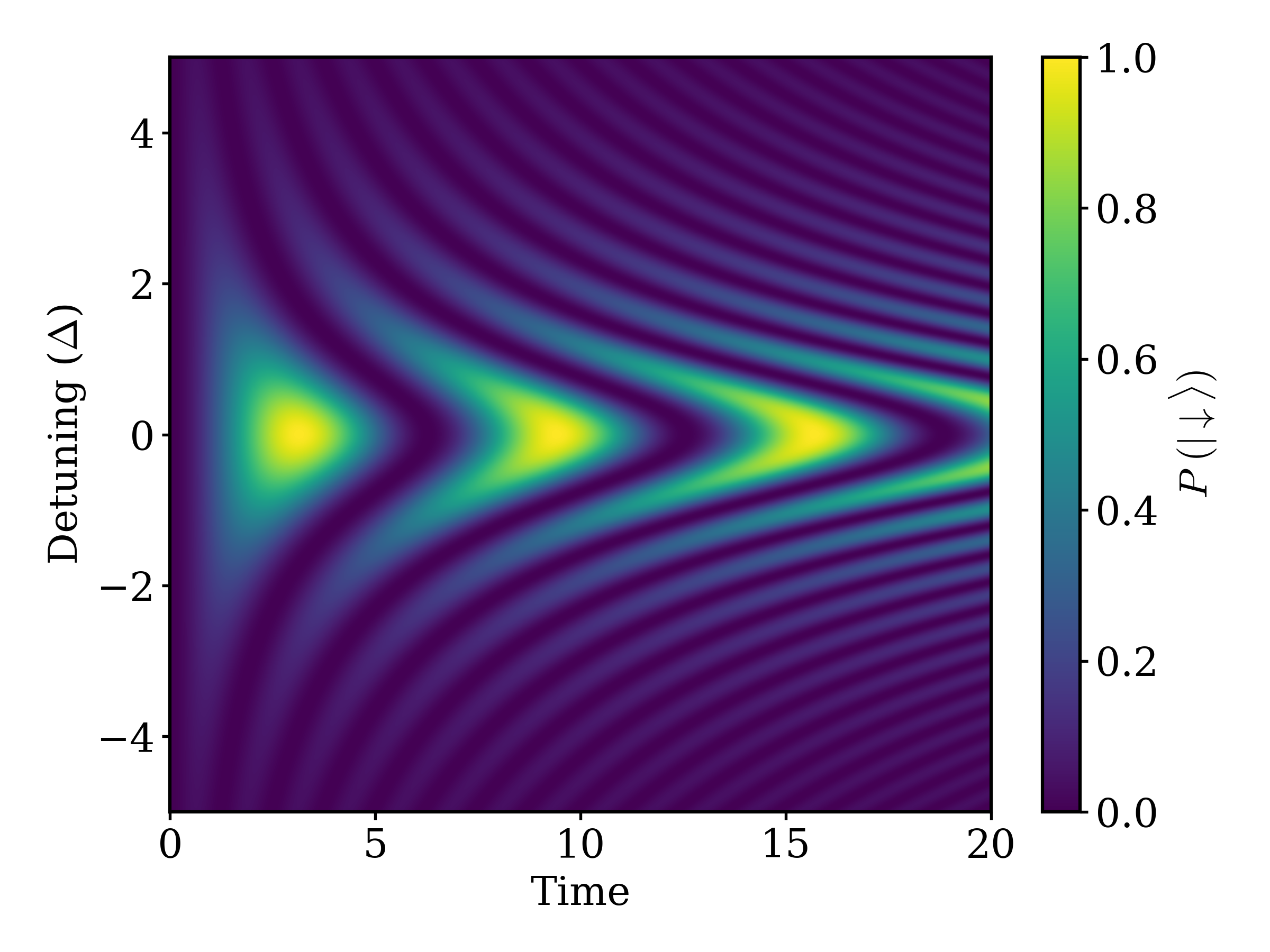}
    \includegraphics[width=0.525\linewidth]{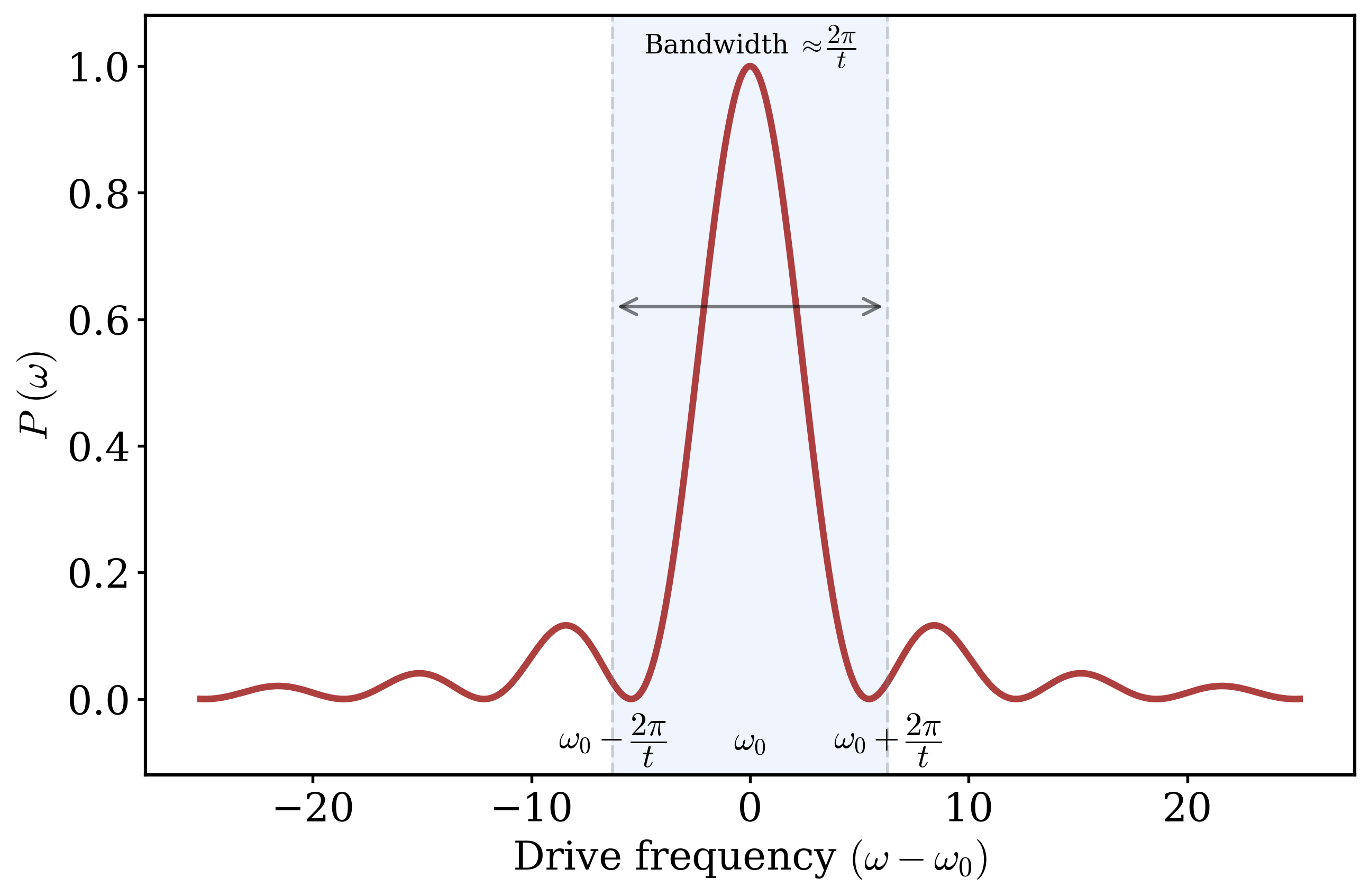}
    \caption{Transition probability as a function of detuning and pulse duration, $t$.}
    \label{fig:detuning}
\end{figure}

\subsubsection*{Pulse Bandwidth}

The transition probability also shows that a finite-duration pulse can excite transitions over a finite range of frequencies around $\omega_0$. Consequently, every pulse possesses a finite spectral bandwidth. The excitation probability reaches its maximum at resonance, $\omega=\omega_0$, and decreases as the detuning $|\omega-\omega_0|$ increases. This produces a characteristic sinc-like excitation profile, as illustrated in Fig.~\ref{fig:detuning}.

For a rectangular $\pi$-pulse, satisfying
\begin{equation}
\omega_1t=\pi,
\end{equation}
the first zeros of the excitation profile occur approximately at
\begin{equation}
\boxed{
\omega=\omega_0\pm\frac{2\pi}{t}.
}
\end{equation}
This indicates that the excitation bandwidth is inversely proportional to the pulse duration:
\begin{equation}
\boxed{
\Delta\omega_{\mathrm{BW}}\approx\frac{2\pi}{t},
\qquad
\Delta f_{\mathrm{BW}}\approx\frac{1}{t}.
}
\end{equation}

Therefore, short pulses possess a broad spectral bandwidth and can simultaneously excite a wide range of transition frequencies. In contrast, long pulses are spectrally selective and excite only spins whose resonance frequencies lie close to $\omega_0$. This trade-off between pulse duration and spectral bandwidth is important in experiments involving ensembles of spins, where different spins may have slightly different resonance frequencies. Short pulses can address a broader range of spins, whereas long pulses allow more selective excitation.

\begin{figure}[h]
    \centering
    \includegraphics[width=0.3\linewidth]{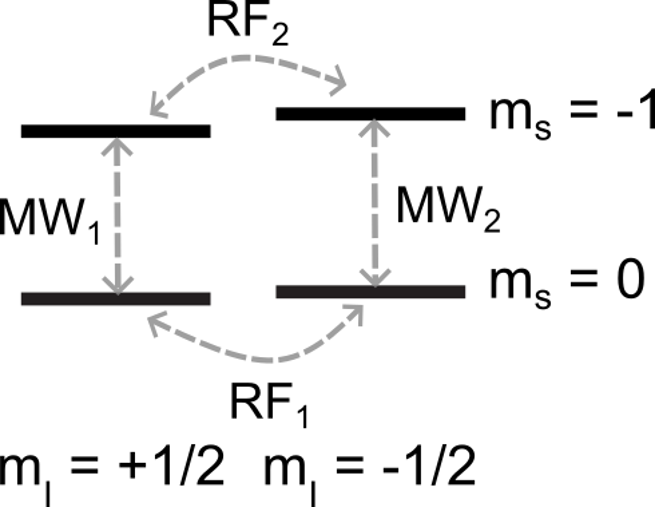}
    \caption{Schematic energy-level diagram of an NV centre coupled to a $^{15}\mathrm{N}$ nuclear spin, considering only the electronic spin manifolds $m_s=0$ and $m_s=-1$. The nuclear-spin projections are $m_I=\pm 1/2$. The microwave transitions (MW$_1$ and MW$_2$) connect the electronic spin states for the two nuclear-spin projections, while the radio-frequency transitions (RF$_1$ and RF$_2$) connect the nuclear-spin states within each electronic manifold. 
    }
    \label{fig:nv15n_levels}
\end{figure}

Spectral selectivity is particularly useful in coupled quantum systems, where the resonance frequency of one spin can depend on the state of another. Consider, for example, an NV centre coupled to a nearby $^{15}\mathrm{N}$ nuclear spin. Restricting the electronic states to the $m_s=0$ and $m_s=-1$ manifolds, the microwave transition frequencies depend on the nuclear-spin projection $m_I=\pm 1/2$, as illustrated in Fig.~\ref{fig:nv15n_levels}. If the two microwave transitions are sufficiently well separated in frequency, a narrow-bandwidth pulse can selectively excite one transition without affecting the other. In this way, the electron-spin flip can be made conditional on the nuclear-spin state, providing a means of implementing a controlled-NOT (CNOT) gate. Thus, controlling the pulse duration and bandwidth is not only important for addressing individual spins but also provides a fundamental tool for implementing quantum logic operations in coupled spin systems.

\section{Open Quantum System}

\subsection{Introduction}

In the previous sections, we considered the dynamics of quantum systems evolving under a specified Hamiltonian. Such a description assumes that the system is isolated from its surroundings and that its evolution is governed entirely by the Schrödinger equation. In practice, however, no physical quantum system is perfectly isolated. It inevitably interacts with its surroundings, which may include electromagnetic fields, lattice vibrations, neighbouring spins, or other environmental degrees of freedom.

A quantum system is considered \textit{open} when it interacts with an external \textit{environment} (or bath), leading to loss of coherence and energy exchange. This is in contrast to \textit{closed} quantum systems, which evolve unitarily under the Schrödinger equation. The density matrix formalism is essential in describing open quantum systems since pure states may evolve into mixed states due to interaction with the environment.

The environment can affect a quantum system in several ways. It can cause transitions between different energy levels, thereby changing the populations of the states. It can also disturb the relative phases between the components of a superposition, even when no energy exchange takes place. These processes are commonly referred to as \textit{relaxation} and \textit{dephasing}, respectively. Both contribute to the loss of quantum coherence, which is one of the central challenges in controlling and using quantum systems.

For a closed system, the state evolves as:
\[
\rho(t) = U(t) \rho(0) U^\dagger(t),
\]
where \( U(t) = e^{-i H t / \hbar} \) is the unitary evolution operator. However, in an open system, tracing out the environment leads to non-unitary evolution.

To understand why the density matrix is useful here, recall that a closed system initially described by a pure state remains in a pure state under unitary evolution. An open system, on the other hand, can become correlated or entangled with its environment. If we are interested only in the system and do not have access to the environmental degrees of freedom, we must describe the system using a reduced density matrix. This reduced description can represent a mixed state even when the combined system and environment are in a pure state.

Decoherence is the process by which a quantum system loses its phase coherence due to interactions with the environment, effectively transitioning from a quantum superposition to a classical probabilistic mixture. The interaction with the environment can also cause stochastic jumps or flip-flops of the quantum state.

Mathematically, decoherence occurs when the reduced density matrix of a system (obtained by tracing out the environment) evolves as:

\[
\rho_S = \text{Tr}_E (\rho_{SE}),
\]

where \(\rho_{SE}\) is the total system-environment state. Under decoherence, the off-diagonal elements in the density matrix decay to zero in the preferred basis (often the energy eigenbasis):

\[
\rho_S(t) = \begin{pmatrix} p_0 & 0 \\ 0 & p_1 \end{pmatrix}.
\]

The diagonal elements \(p_0\) and \(p_1\) represent the populations of the two states, while the off-diagonal elements describe the coherence between them. Their decay therefore indicates the loss of a well-defined relative phase between the states. The resulting density matrix describes a statistical mixture in this basis.

It is important to distinguish between the loss of coherence and the loss of energy. Dephasing can destroy the off-diagonal elements without changing the populations, whereas relaxation changes the populations through transitions between energy levels. In realistic systems, both processes can occur simultaneously.

\subsection{Lindblad Master Equation}

The Lindblad master equation offers a powerful and elegant way to describe the dynamics of open quantum systems \cite{Manzano2020Linblad}. This formalism translates the complex interplay between system and environment into a set of linear, non-Hermitian operators known as Lindblad (or Collapse) operators, which capture the essence of various noise processes such as relaxation and dephasing \cite{Haroche2013}.

The central idea is to describe the evolution of the system density matrix directly, without having to explicitly follow every degree of freedom of the environment. This is particularly useful when the environment contains a very large number of degrees of freedom, making a complete description of the combined system impractical.

\subsubsection*{Total system dynamics}

Consider a system $S$ coupled to an environment $E$.
The total Hamiltonian is
\begin{equation}
H_T = H_S \otimes \mathbb{I}_E + \mathbb{I}_S \otimes H_E + \alpha H_I,
\end{equation}
where $\alpha \ll 1$ denotes weak system--environment coupling.

Here, $H_S$ describes the isolated quantum system, while $H_E$ describes the environment. The interaction Hamiltonian $H_I$ accounts for the coupling between the two. The identity operators ensure that each of the first two terms acts only on the corresponding subsystem. The parameter $\alpha$ characterizes the strength of the interaction relative to the other terms.

The total density matrix contains information about both the system and the environment, including any correlations that may develop between them. Since the combined system is treated as closed, its evolution is governed by the von Neumann equation
\begin{equation}
\dot{\rho}_T(t) = -\frac{i}{\hbar}[H_T,\rho_T(t)].
\end{equation}

This equation is the density-matrix counterpart of the Schrödinger equation. It describes unitary evolution of the combined system and environment and is exact for the total Hamiltonian $H_T$.

\subsubsection*{Reduced dynamics}

The equation for the total density matrix is exact and unitary. However, we are not interested in the full system--environment dynamics, but only in the system density matrix
\begin{equation}
    \rho(t) = \mathrm{Tr}_E[\rho_T(t)].
\end{equation}

The operation $\mathrm{Tr}_E$ is called the partial trace over the environment. It removes the environmental degrees of freedom from the description while retaining the information accessible through measurements performed on the system alone.
At this stage, an important conceptual point arises -- the total evolution is unitary; however, the reduced evolution of the system alone is generally not.
Tracing out the environment removes information about system--environment correlations. As a result, the system dynamics can become -- irreversible, dissipative, and decohering.

\vspace{10pt}
\textit{Why does irreversibility appear?}

Even though the combined state evolves reversibly, the system becomes entangled with the environment. When we ignore (trace out) the environmental degrees of freedom, coherence stored in correlations is effectively lost. This produces decoherence and relaxation in the system.

For example, consider a system initially prepared in a superposition of two states. Its interaction with the environment can correlate the environmental state with the state of the system. As the two components become correlated with distinguishable environmental states, the coherence between them is reduced in the system's reduced density matrix. The information has not disappeared from the combined system; rather, it is no longer accessible from the system alone.

Mathematically, the reduced dynamics takes the general form
\begin{equation}
\rho(t) = \Phi_t[\rho(0)],
\end{equation}
where $\Phi_t$ is a dynamical map acting on system states.

\vspace{10pt}
\textit{Physical requirements on the dynamical map.}

Because $\rho(t)$ is a physical density matrix, the map $\Phi_t$ must:

\begin{enumerate}
\item Preserve trace: $\mathrm{Tr}[\rho(t)] = 1$,
\item Preserve positivity: $\rho(t) \ge 0$,
\item Preserve complete positivity (CP).
\end{enumerate}

Trace preservation ensures that the probabilities associated with all possible measurement outcomes continue to add up to unity. Positivity ensures that the density matrix has no negative eigenvalues and therefore cannot predict negative probabilities.
Complete positivity is a stronger requirement than positivity. It ensures that the map remains physically valid even when the system is part of a larger composite system.

\vspace{10pt}
\textit{Why Positivity Is Not Enough?}

Suppose the system $S$ is entangled with an auxiliary system $A$.
The total state lives in the Hilbert space

\begin{equation}
\mathcal{H}_S \otimes \mathcal{H}_A.
\end{equation}

If we apply a map $\Phi$ only to system $S$, physical consistency
requires that the combined state remains positive:

\begin{equation}
(\Phi \otimes \mathbb{I}_A)(\rho_{SA}) \ge 0
\end{equation}

for all possible joint states $\rho_{SA}$.

This requirement is stronger than ordinary positivity. A map that is positive when acting on the system alone need not remain positive when it acts on one part of an entangled state. Complete positivity rules out such maps and ensures that the evolution remains physically meaningful in the presence of arbitrary auxiliary systems.

\vspace{10pt}
\textit{Markov and weak-coupling assumptions}

To obtain a closed differential equation for $\rho(t)$, we typically make:

\begin{enumerate}

\item Weak coupling ($\alpha \ll 1$),
\item Born approximation: the environment remains approximately in equilibrium,
$
\rho_T(t) \approx \rho(t) \otimes \rho_E,
$
\item Markov approximation: the environment has no memory
(short correlation time).
\end{enumerate}

The weak-coupling approximation allows the interaction between the system and environment to be treated perturbatively. The Born approximation assumes that the environment is sufficiently large and weakly affected by the system that its state remains approximately unchanged. The Markov approximation assumes that environmental correlations decay rapidly compared with the characteristic timescale of the system dynamics. Consequently, the future evolution of the system does not depend explicitly on its past history.
Together, these assumptions allow the reduced dynamics to be described by a time-local master equation. The resulting description is particularly useful for modelling relaxation and decoherence in quantum systems.

\subsubsection*{The final form}

The master equation describes the time evolution of the density matrix \( \rho(t) \) of an open quantum system. Unlike a closed quantum system (described by the Schrödinger equation), an open quantum system exchanges energy and/or information with its surroundings (the environment), leading to non-unitary evolution.
The Lindblad form of the master equation is the most common form used for Markovian systems. It ensures complete positivity and trace preservation of the density matrix \( \rho(t) \). It can be written as:

\begin{equation}
\frac{d\rho}{dt} = -\frac{i}{\hbar} [H, \rho] + \sum_k \mathcal{D}[L_k]\rho,
\end{equation}

where:
\begin{enumerate}
    \item \( H \): The system's Hamiltonian, governing the coherent, unitary evolution.
    \item \( \mathcal{D}[L_k]\rho \): The dissipator term, capturing the effects of the environment on the system.
    \item \( L_k \): The \textit{collapse operators} or \textit{Lindblad operators}, which represent specific types of interactions between the system and the environment.

    The dissipator term is given by:
    \begin{equation}
    \mathcal{D}[L_k]\rho = L_k \rho L_k^\dagger - \frac{1}{2} \{L_k^\dagger L_k, \rho\},
    \end{equation}
    where \( \{A, B\} = AB + BA \) is the anticommutator.

\end{enumerate}

The first term in the master equation describes the coherent evolution generated by the system Hamiltonian. It has the same commutator structure as the von Neumann equation for a closed system. The second term describes the influence of the environment through the collapse operators. Each collapse operator represents a particular dissipative channel, and the sum accounts for all the processes included in the model.




\textbf{Examples}:
\begin{enumerate}
    \item \textit{Spontaneous emission}: For a two-level atom coupled to the electromagnetic field, the collapse operator might be \( L = \sqrt{\gamma} \, \sigma_- \), where
    
    -- \( \gamma \): Decay rate (proportional to the interaction strength with the environment),
    
   -- \( \sigma_- \): Lowering operator that takes the atom from the excited state to the ground state.

   This operator describes transitions from the excited state to the ground state. As a result, the excited-state population decreases while the ground-state population increases.

   \item \textit{Dephasing}: For pure dephasing (loss of coherence without energy exchange), \( L = \sqrt{\gamma} \, \sigma_z \), where \( \sigma_z \) is the Pauli \( z \)-matrix.

   This process suppresses the off-diagonal elements of the density matrix without changing the populations of the two energy eigenstates.

   \item \textit{Thermalization}: In a thermal environment, \( L_k \) might include operators corresponding to both excitation and relaxation processes, such as \( \sigma_+ \) (raising operator) and \( \sigma_- \) (lowering operator).

   The presence of both operators allows transitions in both directions. Their relative rates determine the balance between excitation and relaxation in the thermal environment.
\end{enumerate}



If the noise sources are weakly coupled to the qubits and have short correlation times with respect to the system dynamics, the relaxation processes are characterized by two rates, namely,

\begin{align}
&\text{Longitudinal relaxation rate:} \, \Gamma_1 = \Gamma_{1\uparrow}+\Gamma_{1\downarrow}\equiv \frac{1}{T_1} \nonumber\\
&\text{Transversal relaxation rate:} \, \Gamma_2 = \frac{\Gamma_1}{2}+\Gamma_\phi \equiv \frac{1}{T_2},
\end{align}

Here, the $T_1$ time corresponds to the energy relaxation process, while $T_\phi$ represents pure dephasing and  $\Gamma_\phi = 1/T_\phi$ is the pure dephasing rate. The total decoherence time $T_2$ reflects the loss of coherence caused by both energy relaxation and pure dephasing.
The distinction between $T_1$ and $T_2$ is important in characterizing a qubit. The $T_1$ time describes how quickly the populations relax towards their equilibrium values. The $T_2$ time describes how quickly the phase coherence between the two states is lost. Even in the absence of pure dephasing, energy relaxation contributes to the decay of coherence, which is reflected in the relation between $\Gamma_1$ and $\Gamma_2$ above.
The noisy density matrix $\rho_{\rm noisy}$ for the qubit after the impact of noise can then be written as \cite{Gupta2025Noise_Spectroscopy}

\begin{align}
    \label{density matrix}
    \rho = \begin{pmatrix}
        |\alpha|^2 & \alpha \beta^* \\ \alpha^*\beta & |\beta|^2    \end{pmatrix}\qquad\xrightarrow{\rm  noise}\qquad
        \rho_{\rm  noisy}=\begin{pmatrix}
        1+(|\alpha|^2-1)e^{-\Gamma_1 t} & \alpha \beta^*e^{-\Gamma_2 t}\\
        \alpha^*\beta e^{-\Gamma_2 t} & |\beta|^2e^{-\Gamma_1 t}
    \end{pmatrix}
\end{align}

This expression illustrates the two distinct effects of noise on a qubit. The diagonal elements describe the populations and evolve on the timescale set by $\Gamma_1$, while the off-diagonal elements describe coherence and decay on the timescale set by $\Gamma_2$. Thus, relaxation and dephasing can be studied through different elements of the density matrix.

\chapter{Solid State Quantum Systems}

\section{Energy Bands}

\subsection{Why Do We Need to Understand Solid-State Physics?}

Many quantum technologies are based on quantum systems embedded in solid materials. Unlike isolated atoms or ions, these systems are influenced by the surrounding crystal environment, which can significantly modify their electronic, optical, and spin properties. Understanding these effects is essential for designing, controlling, and improving solid-state quantum devices.
Several important quantum architectures rely on the physical properties of solids:

\begin{itemize}
    \item \textbf{Defect-based qubits:} Impurity atoms and point defects in crystals can introduce electronic states that are localized around the defect site. These systems provide several interesting possibilities for quantum information processing. Deep defects, such as nitrogen-vacancy (NV) centres in diamond, possess localized electronic states within the host material's band gap and can exhibit optically addressable spin states. In contrast, shallow hydrogen-like defects, such as phosphorus donors in silicon, bind electrons through a Coulomb potential and provide atom-like electronic states within the semiconductor band gap. Their properties are determined by the electronic structure of the defect, its interaction with the surrounding crystal, and coupling to lattice vibrations and neighbouring spins.

    \item \textbf{Semiconductor quantum dots:} Electrons and holes can be confined within nanoscale semiconductor structures, producing discrete quantum states. Such confinement can be achieved using semiconductor heterostructures, where band offsets create potential wells, or using electrostatic gates that define and control confinement potentials in a two-dimensional electron gas. The properties of these quantum states depend on the underlying electronic band structure, effective masses, confinement potentials, interfaces, and interactions with phonons and other charge carriers.

    \item \textbf{Superconducting circuits:} These devices exploit the macroscopic quantum properties of superconductors and Josephson junctions. Their operation is described using circuit quantum electrodynamics (circuit QED), which provides a framework for understanding the interaction between quantized electrical circuits and electromagnetic modes. We will devote a separate section later in this chapter to the physics and operation of superconducting quantum circuits. Nevertheless, understanding the material properties, superconducting energy gap, quasiparticles, dielectric interfaces, and thermal excitations is essential for understanding their operation and limitations.
\end{itemize}

Despite their differences, these platforms share an important feature: their quantum properties are influenced by the surrounding material. To understand and control these systems, we need to examine several fundamental aspects of solid-state physics.
First, we need to understand the \textbf{electronic structure of solids}. Electrons in a crystal experience a periodic potential due to the underlying arrangement of atoms. This leads to the formation of allowed energy bands separated by forbidden energy gaps. The band structure determines whether a material behaves as a metal, semiconductor, or insulator, and provides the foundation for understanding charge transport, optical transitions, and the formation of localized electronic states associated with defects.
Second, the atoms in a solid are not stationary. They undergo thermal and quantum mechanical vibrations about their equilibrium positions. These collective lattice vibrations, known as phonons, interact with electronic and spin degrees of freedom. Electron--phonon and spin--phonon interactions can cause energy relaxation, spectral broadening, and decoherence. They also influence optical emission and non-radiative transitions.
Finally, the properties of a solid depend strongly on temperature. Thermal excitation changes the occupation of electronic states and determines the population of phonon modes. In superconducting systems, thermal excitations can also produce quasiparticles that degrade coherence. Consequently, understanding the temperature dependence of electronic and lattice degrees of freedom is essential for operating quantum devices at their optimal conditions.

In this section, we introduce the basic concepts of electronic band formation and the electronic properties of crystalline solids. In the following section, we will examine lattice vibrations and their interaction with electronic states.

\subsection{Periodic Potential and the Nearly-Free Electron Model}

In a crystalline solid, atoms are arranged in a periodic lattice. An electron moving through the crystal experiences an electrostatic potential arising from the positively charged atomic cores and the other electrons. Because of the periodic arrangement of the lattice, this potential satisfies

\begin{equation}
    V(\mathbf{r}+\mathbf{R})=V(\mathbf{r}),
\end{equation}

where $\mathbf{R}$ is any lattice translation vector.
The periodic potential has an important consequence: electrons in a crystal cannot, in general, be described as completely free particles. Their allowed energies are organized into bands separated by energy gaps.
We begin by considering a simple one-dimensional crystal with lattice spacing $a$. The single-electron Hamiltonian is

\begin{equation}
    H=-\frac{\hbar^2}{2m}\frac{d^2}{dx^2}+V(x),
\end{equation}

where the periodic potential satisfies

\begin{equation}
    V(x+a)=V(x).
\end{equation}

A useful way to understand the formation of energy bands is to begin with the nearly-free electron model. In this approximation, the periodic potential is treated as a weak perturbation to the free-electron Hamiltonian.

\subsubsection*{Free-Electron Dispersion}

We first consider the limiting case in which the periodic potential is absent, $V(x)=0$. The Hamiltonian then becomes

\begin{equation}
    H_0=-\frac{\hbar^2}{2m}\frac{d^2}{dx^2}.
\end{equation}

The eigenstates are plane waves,

\begin{equation}
    \psi_k^{(0)}(x)=\frac{1}{\sqrt{L}}e^{ikx},
\end{equation}

where $L$ is the length of the system and $k$ is the wavevector.

The corresponding energy eigenvalues are

\begin{equation}
    E_k^{(0)}=\frac{\hbar^2 k^2}{2m}.
\end{equation}

This is the familiar parabolic dispersion relation of a free particle. Since the energy depends continuously on $k$, a free electron can, in principle, occupy any positive energy.
However, the presence of a periodic potential modifies this dispersion relation. In particular, the most significant modifications occur at specific wavevectors where free-electron states become degenerate.

\subsubsection*{Fourier Expansion of the Periodic Potential}

Since the potential is periodic, it can be expressed as a Fourier series:

\begin{equation}
    V(x)=\sum_G V_G e^{iGx},
\end{equation}

where the reciprocal lattice vectors are

\begin{equation}
    G=\frac{2\pi n}{a}, \qquad n\in\mathbb{Z}.
\end{equation}

The Fourier coefficients are given by

\begin{equation}
    V_G=\frac{1}{a}\int_0^a V(x)e^{-iGx}\,dx.
\end{equation}

The important observation is that a periodic potential couples plane-wave states whose wavevectors differ by a reciprocal lattice vector. In other words, the matrix element connecting two states with wavevectors $k$ and $k'$ is nonzero when

\begin{equation}
    k'-k=G.
\end{equation}

Thus, the periodic potential couples the states $|k\rangle$ and $|k+G\rangle$. This coupling is responsible for the modification of the free-electron dispersion and the formation of energy gaps.

\subsubsection*{Brillouin Zone Boundary and Bragg Reflection}

Consider two free-electron states with wavevectors $k$ and $k-G$. Their energies are

\begin{equation}
    E_k^{(0)}=\frac{\hbar^2 k^2}{2m},
\end{equation}

and

\begin{equation}
    E_{k-G}^{(0)}=\frac{\hbar^2(k-G)^2}{2m}.
\end{equation}

These states become degenerate when

\begin{equation}
    E_k^{(0)}=E_{k-G}^{(0)}.
\end{equation}

Substituting the expressions for the energies gives

\begin{equation}
    k^2=(k-G)^2.
\end{equation}

Apart from the trivial solution $G=0$, we obtain

\begin{equation}
    k=\frac{G}{2}.
\end{equation}

For the first reciprocal lattice vector, $G=2\pi/a$, the degeneracy occurs at

\begin{equation}
    k=\pm\frac{\pi}{a}.
\end{equation}

These points define the boundaries of the first Brillouin zone in one dimension.
At these wavevectors, the Bragg condition for reflection from the periodic lattice is satisfied:

\begin{equation}
    2k=G.
\end{equation}

Consequently, a wave propagating through the crystal is strongly reflected by the periodic potential. The counter-propagating waves become coupled, resulting in the formation of standing-wave states.

\begin{figure}[!ht]
    \centering
    \includegraphics[width=\linewidth]{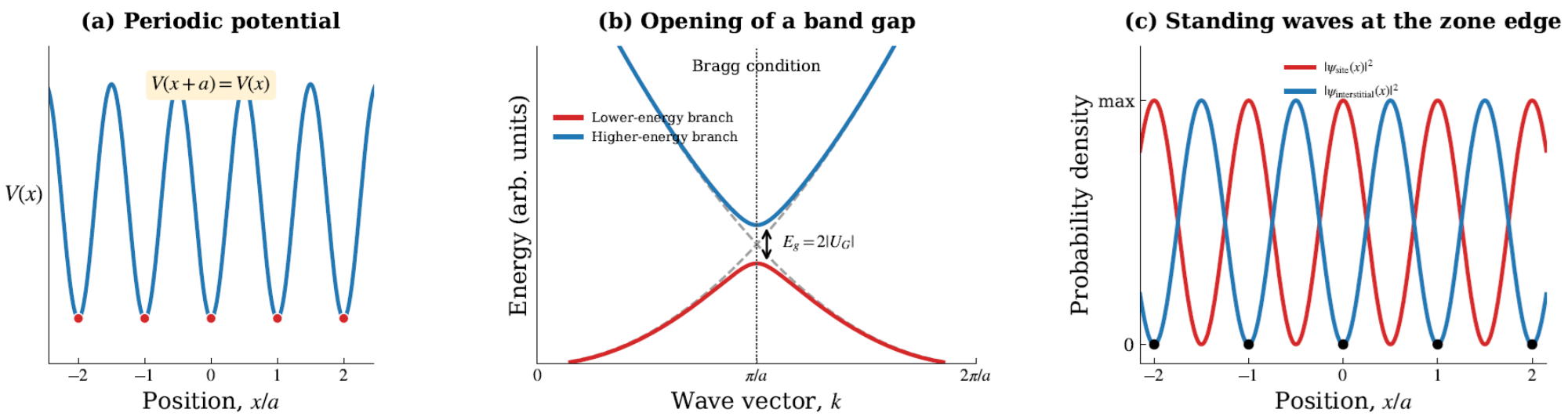}
    \caption{
    Band-gap formation in a one-dimensional periodic potential.
    (a) Periodic potential experienced by electrons in a crystal, with lattice spacing $a$.
    (b) The free-electron dispersion is modified near the Brillouin zone boundary, where the periodic potential couples degenerate states and opens an energy gap $E_g=2|V_G|$.
    (c) Probability densities of the two standing-wave states at the zone boundary. One state is concentrated at the lattice sites, whereas the other has nodes at these sites. Their different potential energies lift the degeneracy.
    }
    \label{fig:band_gap_formation}
\end{figure}

\subsubsection*{Two-Level Mixing and the Formation of a Band Gap}

To understand how the degeneracy is lifted, we consider the two plane-wave states

\begin{equation}
    |k\rangle=\frac{1}{\sqrt{L}}e^{ikx},
    \qquad
    |k-G\rangle=\frac{1}{\sqrt{L}}e^{i(k-G)x}.
\end{equation}

Near the Brillouin zone boundary, these two states form a nearly degenerate subspace. Within this subspace, the Hamiltonian can be written as

\begin{equation}
    H=
    \begin{pmatrix}
        E_k^{(0)}+V_0 & V_G \\
        V_G^* & E_{k-G}^{(0)}+V_0
    \end{pmatrix},
\end{equation}

where $V_0$ is the spatially averaged potential and $V_G$ is the Fourier component responsible for coupling the two states.
At the zone boundary, $k=G/2$, the two free-electron energies are equal. Defining their common value as $E_0$, the Hamiltonian becomes

\begin{equation}
    H=
    \begin{pmatrix}
        E_0+V_0 & V_G \\
        V_G^* & E_0+V_0
    \end{pmatrix}.
\end{equation}

Diagonalizing this Hamiltonian gives the two eigenvalues

\begin{equation}
    E_{\pm}=E_0+V_0\pm |V_G|.
\end{equation}

The degeneracy is therefore lifted, and the energy separation between the two states becomes

\begin{equation}
    \boxed{E_g=E_+-E_-=2|V_G|.}
\end{equation}

Thus, the periodic potential opens an energy gap at the Brillouin zone boundary. The magnitude of the gap is determined by the corresponding Fourier component of the periodic potential.








Figure~\ref{fig:band_gap_formation} summarizes the origin of the band gap in a one-dimensional periodic potential.
The important conclusion is that a periodic lattice potential couples electronic states whose wavevectors differ by reciprocal lattice vectors. This coupling lifts degeneracies at the Brillouin zone boundaries and produces forbidden energy intervals between allowed bands.
More generally, the same mechanism operates at higher Brillouin zone boundaries and wherever free-electron states connected by a reciprocal lattice vector become degenerate. The resulting energy spectrum consists of a sequence of allowed energy bands separated by band gaps.

\subsection{Tight-Binding Perspective}

The nearly-free electron model provides a useful description when the periodic potential is weak. However, it is not always appropriate to describe electrons as nearly free particles. In many solids, electrons are strongly localized around individual atomic sites, particularly when the relevant electronic states originate from atomic orbitals.
The tight-binding model provides an alternative description of band formation. We begin by considering an electron localized in an atomic orbital $\phi(x)$ with energy $E_0$. When many atoms are brought together to form a crystal, the electronic wavefunctions associated with neighbouring atoms begin to overlap. This allows an electron to tunnel between adjacent sites.

For a one-dimensional lattice, a Bloch state can be constructed as a coherent superposition of localized atomic orbitals:

\begin{equation}
    \psi_k(x)=\frac{1}{\sqrt{N}}
    \sum_n e^{ikna}\phi(x-na),
\end{equation}

where $N$ is the number of lattice sites and $\phi(x-na)$ is an atomic orbital centered at the site $na$.
In the simplest tight-binding approximation, we retain only the coupling between nearest-neighbour sites and neglect the overlap between different atomic orbitals. The energy dispersion then takes the form

\begin{equation}
    \boxed{E(k)=E_0-2t\cos(ka),}
\end{equation}

where $t$ is the nearest-neighbour hopping parameter, which quantifies the coupling between adjacent sites.
The bandwidth is

\begin{equation}
    W=4|t|.
\end{equation}

When the overlap between neighbouring orbitals is weak, $t$ is small and the resulting band is narrow. Stronger overlap produces a larger bandwidth.
The tight-binding model and the nearly-free electron model therefore describe two complementary limits of electronic band formation:

\begin{itemize}
    \item In the nearly-free electron model, electrons are extended throughout the crystal and the periodic potential weakly modifies their motion.
    \item In the tight-binding model, electrons are initially localized around atomic sites and acquire a finite bandwidth through hopping between neighbouring sites.
\end{itemize}

Both approaches illustrate an important general principle: the electronic states of a crystal extend over the periodic lattice and form energy bands. The appropriate description depends on the material and the electronic states of interest.
The tight-binding picture is particularly useful when discussing localized orbitals, semiconductor band structures, and defect states in crystals.

\subsection{Band Structure and Electronic Properties of Solids}

The energy of an electron in a periodic crystal is generally a function of its wavevector, $E_n(\mathbf{k})$, where $n$ labels the band. This dependence is known as the \textbf{band structure} of the material.
According to Bloch's theorem, the eigenstates of a Hamiltonian with a periodic potential can be written as

\begin{equation}
    \psi_{n\mathbf{k}}(\mathbf{r})
    =e^{i\mathbf{k}\cdot\mathbf{r}}
    u_{n\mathbf{k}}(\mathbf{r}),
\end{equation}

where $u_{n\mathbf{k}}(\mathbf{r})$ has the periodicity of the crystal lattice:

\begin{equation}
    u_{n\mathbf{k}}(\mathbf{r}+\mathbf{R})
    =u_{n\mathbf{k}}(\mathbf{r}).
\end{equation}

The wavevector $\mathbf{k}$ can be restricted to the first Brillouin zone because the energy spectrum is periodic in reciprocal space:

\begin{equation}
    E_n(\mathbf{k}+\mathbf{G})=E_n(\mathbf{k}),
\end{equation}

where $\mathbf{G}$ is a reciprocal lattice vector.
Each band contains a large number of allowed electronic states. In a macroscopic crystal, the number of atoms is typically of the order of $10^{23}$. Consequently, the allowed states within a band are extremely closely spaced, and the spectrum can be treated as continuous.

\subsubsection*{Valence Band, Conduction Band, and Band Gap}

At zero temperature, electrons occupy the available electronic states starting from the lowest energy, subject to the Pauli exclusion principle.
In a semiconductor or insulator, the highest occupied band is called the \textbf{valence band (VB)}, while the next higher band, which is empty at zero temperature, is called the \textbf{conduction band (CB)}.
The minimum energy required to excite an electron from the valence band to the conduction band is determined by the band gap:

\begin{equation}
    E_g=E_c-E_v,
\end{equation}

where

\begin{itemize}
    \item $E_c$ is the minimum energy of the conduction band (conduction band minimum, CBM).
    \item $E_v$ is the maximum energy of the valence band (valence band maximum, VBM).
\end{itemize}

When an electron is excited from the valence band into the conduction band, it leaves behind an unoccupied state in the valence band. This vacancy behaves as a positively charged quasiparticle called a \textbf{hole}.
Both electrons and holes can participate in electrical conduction and can be manipulated in semiconductor quantum devices.

\subsubsection*{Classification of Solids}

The electronic band structure provides a natural way to classify solids according to their electrical properties.

\begin{itemize}
    \item \textbf{Metals:} A metal has at least one partially occupied band or overlapping valence and conduction bands. Electrons can therefore respond to an applied electric field without requiring excitation across a band gap.

    \item \textbf{Semiconductors:} Semiconductors have a finite band gap, typically of the order of a fraction of an electronvolt to a few electronvolts. At sufficiently low temperatures, the valence band is nearly full and the conduction band is nearly empty. Thermal excitation or optical excitation can promote electrons across the gap, producing mobile electrons and holes.

    \item \textbf{Insulators:} Insulators also possess a finite band gap, but it is generally sufficiently large that thermal excitation produces a negligible population of mobile charge carriers under ordinary conditions.
\end{itemize}

The distinction between semiconductors and insulators is therefore not based on a sharp universal boundary in band-gap energy. It also depends on temperature, carrier concentration, and the application of interest.

\paragraph{Superconductors:}

Superconductors constitute another important class of materials with remarkable electrical and magnetic properties. Below a critical temperature $T_c$, certain materials undergo a transition into a superconducting state, characterized by zero DC electrical resistance and the expulsion of magnetic flux from their bulk (Meissner effect).
Unlike the classification into metals, semiconductors, and insulators, which is based primarily on the electronic band structure and occupation of electronic states, superconductivity is a collective quantum phenomenon involving the correlated behaviour of electrons. In conventional superconductors, this correlation arises through an effective attractive interaction mediated by lattice vibrations, leading to the formation of Cooper pairs.
The superconducting state is characterized by an energy gap in the electronic excitation spectrum. This gap is distinct from the band gap of a semiconductor or insulator. It separates the superconducting ground state from excited quasiparticle states.
Superconducting materials form the basis of superconducting quantum circuits, where Josephson junctions provide the nonlinearity required to construct controllable quantum two-level systems. We will examine these concepts in detail in a later section.

\subsubsection*{Thermal Occupation of Electronic States}

At finite temperatures, electrons can be thermally excited into higher-energy states. The probability that an electronic state of energy $E$ is occupied is described by the Fermi--Dirac distribution:

\begin{equation}
    f(E)=\frac{1}{\exp[(E-\mu)/(k_B T)]+1},
\end{equation}

where $\mu$ is the chemical potential, $k_B$ is the Boltzmann constant, and $T$ is the absolute temperature.
At zero temperature, the distribution becomes a step function: states below the Fermi energy are occupied, while states above it are empty. At finite temperatures, the sharp occupation boundary is smeared over an energy range of the order of $k_B T$.
For an intrinsic semiconductor, thermal excitation promotes electrons from the valence band into the conduction band, creating electron--hole pairs. The carrier concentration therefore increases with temperature.
For a semiconductor with a sufficiently large band gap, the intrinsic carrier concentration has an approximate exponential dependence on temperature:

\begin{equation}
    n_i \propto T^{3/2}
    \exp\left(-\frac{E_g}{2k_B T}\right),
\end{equation}

where $n_i$ is the intrinsic carrier concentration. The precise prefactor depends on the effective densities of states of the conduction and valence bands.
This temperature dependence is important for semiconductor quantum devices because thermally generated carriers can affect charge stability, introduce unwanted noise, and reduce the fidelity of quantum operations.

\subsubsection*{Direct and Indirect Band Gaps}

\begin{figure}[ht]
    \centering
    \includegraphics[width=0.9\linewidth]{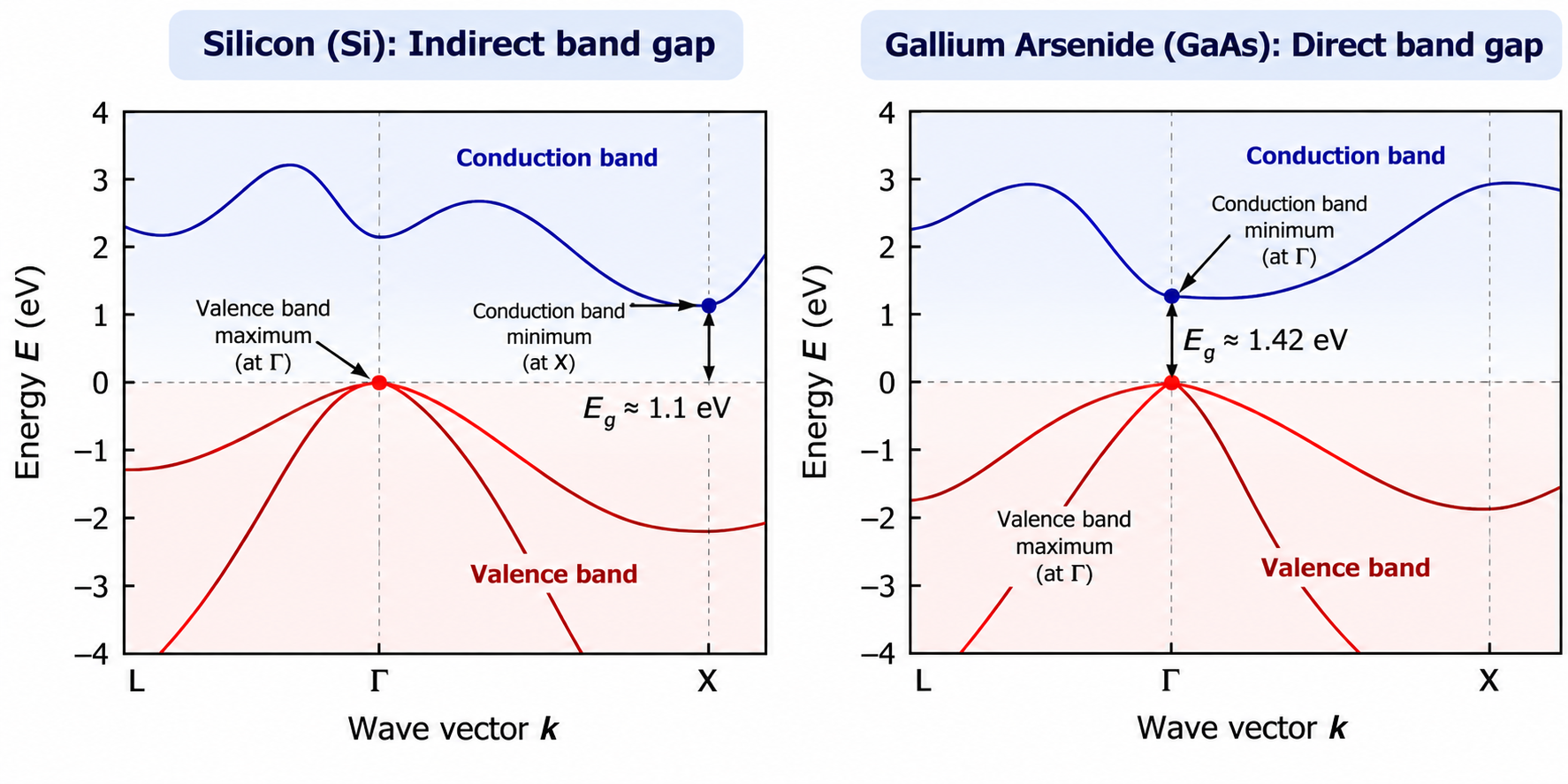}
      \caption{Schematic comparison of the electronic band structures of silicon (Si) and gallium arsenide (GaAs). In silicon, the valence-band maximum occurs at the $\Gamma$ point, whereas the conduction-band minimum lies along the $\Gamma-X$ direction, resulting in an indirect band gap. In GaAs, both extrema occur at the $\Gamma$ point, resulting in a direct band gap. The distinction has important consequences for optical absorption and emission, since transitions across an indirect band gap generally require phonon assistance.}
    \label{fig:Si_GaAs_Band}
\end{figure}

An important distinction between semiconductors concerns the relative positions of the valence band maximum and the conduction band minimum in reciprocal space as shown in Figure \ref{fig:Si_GaAs_Band}.
Let $\mathbf{k}_v$ denote the wavevector at the valence band maximum and $\mathbf{k}_c$ the wavevector at the conduction band minimum.

\paragraph{Direct Band Gap}

A semiconductor has a direct band gap when the valence band maximum and conduction band minimum occur at the same wavevector:

\begin{equation}
    \mathbf{k}_c=\mathbf{k}_v.
\end{equation}

An electron can therefore undergo an optical transition between these states without changing its crystal momentum appreciably.
This is possible because the momentum of a photon is generally negligible compared with the characteristic crystal momenta of electrons. Consequently, optical transitions can occur without the assistance of phonons.

For an absorption transition at the band edge,

\begin{equation}
    E_{\text{photon}}\approx E_g.
\end{equation}

Direct-band-gap semiconductors are therefore generally efficient light emitters, making them particularly useful for optoelectronic devices.

\paragraph{Indirect Band Gap}

In an indirect-band-gap semiconductor, the valence band maximum and conduction band minimum occur at different wavevectors:

\begin{equation}
    \mathbf{k}_c\neq\mathbf{k}_v.
\end{equation}

An optical transition must now satisfy both energy and crystal-momentum conservation. Since the photon momentum is negligible, a phonon must participate in the transition to provide the required momentum change.
The momentum conservation condition can be written as

\begin{equation}
    \mathbf{k}_c=\mathbf{k}_v\pm\mathbf{q},
\end{equation}

where $\mathbf{q}$ is the phonon wavevector.
For phonon absorption or emission, energy conservation takes the form

\begin{equation}
    E_{\text{photon}}=E_g\mp\hbar\omega_{\mathbf{q}},
\end{equation}

where the upper sign corresponds to phonon absorption and the lower sign to phonon emission.
Because an additional phonon-assisted process is required, optical transitions in indirect-band-gap semiconductors are generally less probable. Such materials are therefore typically inefficient light emitters.

\subsubsection*{Effective Mass Approximation}

Electrons moving through a crystal do not generally behave like free particles with their bare mass $m$. The periodic potential modifies their dispersion relation, and hence their response to external forces.
Near a band extremum, the energy dispersion can be approximated by a quadratic function of the wavevector. Consider a band with an extremum at $\mathbf{k}_0$. Expanding the energy in a Taylor series gives

\begin{equation}
    E(\mathbf{k})\approx E(\mathbf{k}_0)
    +\frac{1}{2}
    \sum_{ij}
    \left.
    \frac{\partial^2 E}
    {\partial k_i\partial k_j}
    \right|_{\mathbf{k}_0}
    (k_i-k_{0i})(k_j-k_{0j}),
\end{equation}

where the first-order term vanishes because the gradient of the energy is zero at an extremum.
We define the effective mass tensor through

\begin{equation}
    \boxed{
    \left(\frac{1}{m^*}\right)_{ij}
    =
    \frac{1}{\hbar^2}
    \left.
    \frac{\partial^2 E}
    {\partial k_i\partial k_j}
    \right|_{\mathbf{k}_0}.
    }
\end{equation}

For an isotropic band, this reduces to a scalar effective mass. Near the conduction band minimum, the dispersion becomes

\begin{equation}
    E(\mathbf{k})\approx E_c+
    \frac{\hbar^2|\mathbf{k}-\mathbf{k}_0|^2}{2m_e^*}.
\end{equation}

Similarly, near the valence band maximum, the electron dispersion has negative curvature:

\begin{equation}
    E(\mathbf{k})\approx E_v-
    \frac{\hbar^2|\mathbf{k}-\mathbf{k}_v|^2}{2m_h^*},
\end{equation}

where $m_h^*$ is the positive effective mass assigned to the corresponding hole.
The effective mass therefore describes how an electron or hole responds to an external force while moving through the periodic crystal potential. It incorporates the influence of the lattice into an effective particle description.
This approximation is particularly useful for understanding semiconductor quantum dots, where the confinement of electrons and holes can often be described using an effective-mass Schr\"odinger equation.


\section{Phonons and Electron--Phonon Interaction}

In a crystalline solid, atoms are arranged in an ordered lattice. Although the atoms occupy equilibrium positions, they are not stationary. They undergo oscillations about their equilibrium positions due to thermal energy and quantum fluctuations. These collective vibrations of the lattice play an important role in determining the physical properties of solids.
The quantum mechanical description of lattice vibrations introduces the concept of \textbf{phonons}, which are the quantized normal modes of vibration of a crystal.

Phonons are not merely a source of decoherence; they are an essential part of the physics of solid-state quantum systems. They influence optical transitions, energy relaxation, spin relaxation, and the temperature dependence of quantum coherence. In some systems, they even mediate the interactions responsible for the formation of the quantum state itself, as in conventional superconductors, where lattice vibrations can mediate an effective attractive interaction between electrons, leading to the formation of Cooper pairs.
For solid-state quantum devices, understanding phonons is therefore essential for two complementary reasons. First, their interaction with electronic and spin degrees of freedom determines relaxation rates, optical linewidths, and coherence times. Second, lattice vibrations can participate in useful physical processes, including optical transitions and the formation of collective quantum states.

In this section, we first develop a classical description of lattice vibrations in terms of coupled harmonic oscillators and normal modes. We then introduce their quantum mechanical description in terms of phonons and examine how they interact with electronic and spin degrees of freedom.

\subsection{Lattice Vibrations and Phonons}

To understand lattice vibrations, consider a simple one-dimensional chain of identical atoms, each of mass $M$, arranged with an equilibrium spacing $a$. The atoms are coupled to their nearest neighbours through effective restoring forces, which we approximate using springs with force constant $K$.
Let $u_n$ denote the displacement of the $n$-th atom from its equilibrium position. The instantaneous position of this atom is therefore

\begin{equation}
    x_n=na+u_n.
\end{equation}

We assume that the displacements are sufficiently small that the restoring forces can be described by Hooke's law.

\subsubsection*{Classical Description: Coupled Harmonic Oscillators}

The displacement of an atom changes the separation between it and its neighbouring atoms. Consequently, the restoring force acting on the $n$-th atom depends on the displacements of both its neighbours.
The force exerted by the atom on its right is

\begin{equation}
    F_{n,n+1}=K(u_{n+1}-u_n),
\end{equation}

while the force exerted by the atom on its left is

\begin{equation}
    F_{n,n-1}=K(u_{n-1}-u_n).
\end{equation}

The equation of motion of the $n$-th atom is therefore

\begin{equation}
    M\frac{d^2u_n}{dt^2}
    =
    K(u_{n+1}+u_{n-1}-2u_n).
    \label{eq:chain_eom}
\end{equation}

This equation describes a system of coupled harmonic oscillators. Unlike independent oscillators, the motion of any one atom depends on the motion of its neighbours.
The central idea is that the collective motion of the entire chain can be expressed as a superposition of independent normal modes of vibration.

\subsubsection*{Normal Modes of Vibration}

A normal mode is a collective pattern of oscillation in which all atoms vibrate at the same angular frequency, with fixed relative amplitudes and phases.
To identify these modes, we look for solutions of the form

\begin{equation}
    u_n(t)=A e^{i(qna-\omega t)},
    \label{eq:phonon_trial}
\end{equation}

where $A$ is the amplitude, $q$ is the wavevector, and $\omega$ is the angular frequency of the oscillation.
Substituting this expression into Eq.~\ref{eq:chain_eom}, we obtain

\begin{equation}
    -M\omega^2 A e^{i(qna-\omega t)}
    =
    KAe^{i(qna-\omega t)}
    \left(e^{iqa}+e^{-iqa}-2\right).
\end{equation}

Using the identity

\begin{equation}
    e^{iqa}+e^{-iqa}-2
    =
    -4\sin^2\left(\frac{qa}{2}\right),
\end{equation}

we obtain the dispersion relation

\begin{equation}
    \boxed{
    \omega(q)=2\sqrt{\frac{K}{M}}
    \left|\sin\left(\frac{qa}{2}\right)\right|.
    }
    \label{eq:phonon_dispersion}
\end{equation}

This relation describes how the frequency of a collective vibrational mode depends on its wavevector. It is known as the phonon dispersion relation.
The displacement pattern associated with a particular mode is

\begin{equation}
    u_n(t)=A\cos(qna-\omega t+\phi),
\end{equation}

where $\phi$ is an arbitrary phase. Thus, neighbouring atoms oscillate with phase differences determined by the wavevector $q$.
For $q=0$, all atoms move in phase with the same displacement. Since the entire chain undergoes a uniform translation, there is no restoring force and the corresponding frequency is zero.
For finite $q$, neighbouring atoms generally move with different phases, producing relative displacements and hence restoring forces.
The wavevector therefore determines the spatial variation of the vibrational mode, while the dispersion relation determines its frequency.
For a chain containing $N$ atoms with periodic boundary conditions, the allowed wavevectors are discrete:

\begin{equation}
    q=\frac{2\pi m}{Na},
\end{equation}

where $m$ is an integer. Only a finite number of independent normal modes exist, corresponding to the $N$ degrees of freedom of the system.

\subsubsection*{Energy of the Normal Modes}

The total energy of the chain consists of kinetic and potential contributions:

\begin{equation}
    H=
    \sum_n\frac{p_n^2}{2M}
    +
    \frac{K}{2}\sum_n(u_{n+1}-u_n)^2,
\end{equation}

where $p_n=M\dot{u}_n$ is the momentum of the $n$-th atom.
Although the atoms are coupled in real space, the equations of motion can be diagonalized by transforming to the normal-mode coordinates. In this representation, the total energy takes the form

\begin{equation}
    H=
    \sum_q
    \left[
    \frac{P_q^2}{2}
    +
    \frac{1}{2}\omega_q^2 Q_q^2
    \right],
    \label{eq:normal_mode_hamiltonian}
\end{equation}

where $Q_q$ and $P_q$ are the generalized displacement and momentum coordinates of the normal mode with wavevector $q$.
Equation~\ref{eq:normal_mode_hamiltonian} is an important result. It shows that a system of many coupled atoms can be transformed into a collection of independent harmonic oscillators, each with its own characteristic frequency.
The complicated collective motion of the lattice can therefore be understood by studying the individual normal modes.

\subsubsection*{Quantum Description: Phonons}

The normal modes of lattice vibration are mathematically equivalent to independent harmonic oscillators. We can therefore quantize each mode using the standard quantum mechanical description of a harmonic oscillator.
For a mode with wavevector $q$ and frequency $\omega_q$, the Hamiltonian becomes

\begin{equation}
    H_q=
    \hbar\omega_q
    \left(a_q^\dagger a_q+\frac{1}{2}\right),
\end{equation}

where $a_q^\dagger$ and $a_q$ are the creation and annihilation operators for that mode.

The complete phonon Hamiltonian is

\begin{equation}
    \boxed{
    H_{\mathrm{ph}}=
    \sum_q
    \hbar\omega_q
    \left(
    a_q^\dagger a_q+\frac{1}{2}
    \right).
    }
\end{equation}

The energy eigenstates of an individual mode are characterized by an integer occupation number $n_q$, with energy

\begin{equation}
    E_{n_q}=
    \hbar\omega_q
    \left(n_q+\frac{1}{2}\right).
\end{equation}

Each excitation of a normal mode adds an energy quantum $\hbar\omega_q$. This quantum of lattice vibrational energy is called a \textbf{phonon}.
Thus, a phonon is not the vibration of an individual atom. It represents an excitation of a collective normal mode involving the coordinated motion of many atoms in the crystal.
An important consequence of quantization is that lattice vibrations persist even at absolute zero temperature. This is known as \textbf{zero-point motion}, and its contribution to the energy is represented by the $\frac{1}{2}\hbar\omega_q$ term.

\subsubsection*{Thermal Population of Phonons}

At finite temperatures, phonon modes become thermally populated. The average occupation number of a phonon mode in thermal equilibrium is given by the Bose--Einstein distribution:

\begin{equation}
    \boxed{
    \bar{n}_q=
    \frac{1}{
    \exp(\hbar\omega_q/k_B T)-1
    }.
    }
\end{equation}

At low temperatures, high-frequency phonon modes are weakly populated, whereas lower-frequency modes can still have appreciable occupation.
This temperature dependence is particularly important for quantum devices. As the temperature increases, phonon absorption and emission processes become more probable, modifying electronic and spin relaxation rates.
In a real crystal, there are generally several distinct vibrational modes for each wavevector. Their frequencies, displacement patterns, and symmetries determine how strongly they interact with electronic states. In particular, certain modes can couple much more strongly than others to a given electronic transition. This mode-dependent interaction is central to understanding optical spectra and relaxation processes in defects and quantum dots.

\subsection{Electron--Phonon Interaction}

The lattice vibrations modify the potential experienced by electrons in a solid. To understand this interaction, consider the electronic potential as a function of the atomic positions.
When the atoms are displaced from their equilibrium positions, the electronic potential changes. For small displacements, it can be expanded as

\begin{equation}
    V(\mathbf{r},\{\mathbf{u}_i\})
    \approx
    V_0(\mathbf{r})
    +
    \sum_i
    \mathbf{u}_i\cdot
    \nabla_{\mathbf{R}_i}V_0(\mathbf{r}),
\end{equation}

where $V_0(\mathbf{r})$ is the potential for the equilibrium lattice configuration.
The first term describes the electronic structure of the undistorted crystal, while the second term represents the change in the potential due to lattice displacements.

Since the displacement operators can be expressed in terms of phonon creation and annihilation operators, the interaction between electrons and phonons can be written in second-quantized form.
A commonly used representation is

\begin{equation}
    \boxed{
    H_{e\text{-}ph}
    =
    \sum_{\mathbf{k},\mathbf{q},\nu}
    g_{\mathbf{k},\mathbf{q},\nu}
    c_{\mathbf{k}+\mathbf{q}}^\dagger
    c_{\mathbf{k}}
    \left(
    a_{\mathbf{q}\nu}
    +
    a_{-\mathbf{q}\nu}^\dagger
    \right),
    }
\end{equation}

where $c_{\mathbf{k}}^\dagger$ and $c_{\mathbf{k}}$ are electron creation and annihilation operators, respectively, and $g_{\mathbf{k},\mathbf{q},\nu}$ is the electron--phonon coupling matrix element. The expression is schematic; in a general multiband system, the coupling matrix element also carries electronic band indices.

Each term has a simple physical interpretation:

\begin{itemize}
    \item The operator $c_{\mathbf{k}+\mathbf{q}}^\dagger c_{\mathbf{k}}$ describes an electron scattering from wavevector $\mathbf{k}$ to $\mathbf{k}+\mathbf{q}$.
    \item The operator $a_{\mathbf{q}\nu}$ annihilates a phonon, corresponding to phonon absorption by the electronic system.
    \item The operator $a_{-\mathbf{q}\nu}^\dagger$ creates a phonon, corresponding to phonon emission.
    \item The coupling matrix element $g_{\mathbf{k},\mathbf{q},\nu}$ determines the strength of the interaction.
\end{itemize}

These processes obey conservation of energy and crystal momentum. In particular, the change in electronic crystal momentum is accompanied by the corresponding phonon momentum, modulo a reciprocal lattice vector.

\subsubsection*{Electron Scattering and Relaxation}

The electron--phonon interaction allows electrons to exchange energy with the lattice. An electron can absorb a phonon and move to a higher-energy state, or emit a phonon and relax to a lower-energy state.

The transition rates can be estimated using Fermi's golden rule:

\begin{equation}
    \Gamma_{i\rightarrow f}
    =
    \frac{2\pi}{\hbar}
    \left|
    \langle f|H_{e\text{-}ph}|i\rangle
    \right|^2
    \delta(E_f-E_i).
\end{equation}

Here, $|i\rangle$ and $|f\rangle$ represent the initial and final states of the combined electron--phonon system. The Dirac delta function enforces energy conservation.
For a particular phonon mode, the probability of phonon absorption is proportional to its occupation number $\bar n_{\mathbf{q}\nu}$, whereas phonon emission is proportional to $\bar n_{\mathbf{q}\nu}+1$. The additional unity accounts for spontaneous phonon emission, which can occur even when the mode is initially unoccupied.
Electron--phonon interactions are responsible for several important physical phenomena, including:

\begin{itemize}
    \item Electrical resistivity in metals and semiconductors.
    \item Energy relaxation of excited electronic states.
    \item Temperature-dependent carrier mobility.
    \item Phonon-assisted optical transitions in indirect-band-gap semiconductors.
    \item Optical spectral broadening and phonon sidebands in defects and quantum dots.
\end{itemize}

In the following subsection, we focus on how electron--phonon coupling modifies optical transitions, particularly in localized electronic systems such as defects and quantum dots.

\subsection{Effect of Electron--Phonon Interaction on Optical Transitions}

Optical transitions in solids generally involve a change in the electronic state accompanied by a modification of the equilibrium configuration of the surrounding lattice.

This can be understood using the Born--Oppenheimer approximation, in which the electronic degrees of freedom respond much faster than the nuclei. Consequently, during an optical transition, the electronic state changes while the nuclear configuration remains approximately unchanged.

This is the basis of the \textbf{Franck--Condon principle}.

\subsubsection*{Franck--Condon Picture}

\begin{figure}[!ht]
    \centering
    \includegraphics[width=0.8\linewidth]{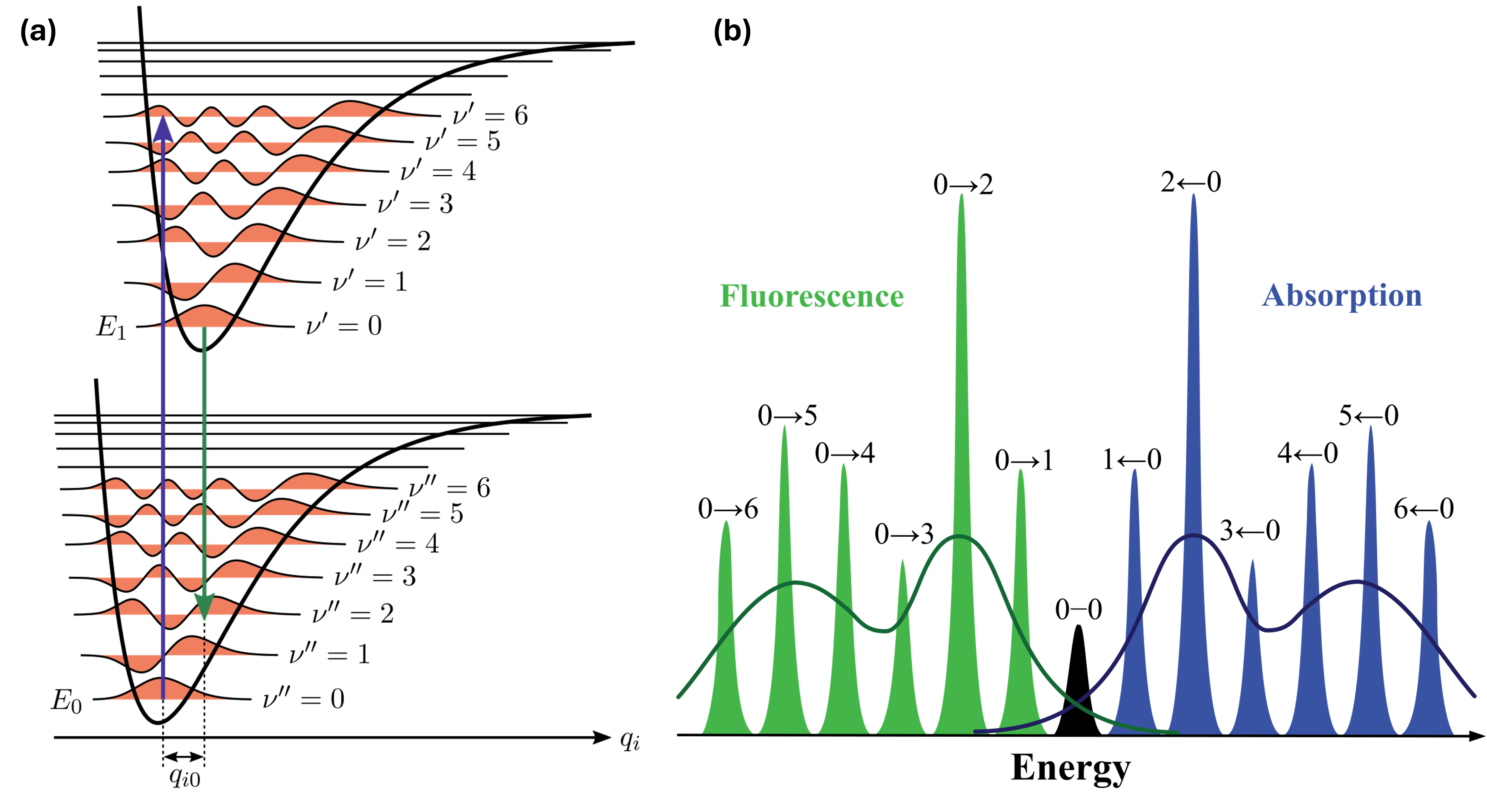}
    \caption{
    Franck--Condon principle. Optical transitions occur between vibrational states of the ground and excited electronic potential energy surfaces while the nuclear configuration remains approximately unchanged. The resulting absorption and emission spectra contain a zero-phonon line and phonon sidebands.
    }
    \label{fig:Franck-Codon}
\end{figure}

Consider a localized electronic system with a ground state $|g\rangle$ and an excited state $|e\rangle$. The corresponding lattice configurations can be described using effective vibrational potential energy surfaces.
For simplicity, consider a single vibrational mode with frequency $\omega$. The vibrational Hamiltonian associated with the ground electronic state can be written as

\begin{equation}
    H_g=
    \frac{P^2}{2}
    +\frac{1}{2}\omega^2 Q^2,
\end{equation}

where $Q$ is a mass-weighted vibrational coordinate and $P$ is its conjugate momentum.
The equilibrium configuration of the excited electronic state may be displaced relative to that of the ground state. Its vibrational Hamiltonian is then

\begin{equation}
    H_e=
    \frac{P^2}{2}
    +\frac{1}{2}\omega^2(Q-\Delta Q)^2
    +E_{\mathrm{el}},
\end{equation}

where $\Delta Q$ is the displacement between the equilibrium configurations and $E_{\mathrm{el}}$ is the electronic energy offset.
Because optical transitions occur much faster than the characteristic lattice vibrational timescale, the nuclear configuration is effectively frozen during the transition. Consequently, absorption and emission transitions occur vertically between the vibrational potential energy surfaces.
The transition probabilities depend on the overlap between the initial and final vibrational wavefunctions. These overlaps are called Franck--Condon factors.
If the vibrational potential energy surfaces have identical curvature but different equilibrium positions, the optical spectrum consists of a series of vibrational transitions with characteristic intensities.
The vibrational coordinate $Q$ represents a collective displacement of the atoms participating in the vibrational mode. For a diatomic molecule, the corresponding coordinate can be related to the change in bond length. In a solid, it represents a collective lattice displacement associated with a particular phonon mode.

\subsubsection*{Zero-Phonon Line (ZPL) and Phonon Sideband}

An optical transition in which the vibrational state remains unchanged is called a \textbf{zero-phonon transition}. The corresponding optical line is known as the zero-phonon line (ZPL).

Its energy is determined by the difference between the minima of the ground and excited electronic potential energy surfaces:

\begin{equation}
    E_{\mathrm{ZPL}}=E_e-E_g,
\end{equation}

where $E_e$ and $E_g$ denote the energies at the respective equilibrium configurations.

However, optical transitions can also involve the creation or annihilation of phonons. In these processes, the photon energy differs from the ZPL energy by the vibrational energy exchanged with the lattice.
For a single phonon mode, phonon emission gives

\begin{equation}
    E_{\mathrm{photon}}
    =
    E_{\mathrm{ZPL}}-n\hbar\omega,
\end{equation}

where $n$ is the number of emitted phonons.

Similarly, phonon absorption gives

\begin{equation}
    E_{\mathrm{photon}}
    =
    E_{\mathrm{ZPL}}+n\hbar\omega.
\end{equation}

The collection of transitions involving phonon creation and annihilation produces a broad spectral feature known as the \textbf{phonon sideband} (PSB).
Thus, an optical emission spectrum of a defect or quantum dot can contain a sharp ZPL accompanied by a broad phonon sideband. The relative strength of these contributions provides information about the coupling between the electronic transition and the lattice.

\subsubsection*{Huang--Rhys Factor}

The strength of electron--phonon coupling in an optical transition can be quantified using the Huang--Rhys factor $S$. For a single harmonic vibrational mode, it is defined as

\begin{equation}
    \boxed{
    S=\frac{\omega(\Delta Q)^2}{2\hbar},
    }
\end{equation}

where $\Delta Q$ is the displacement between the equilibrium configurations of the ground and excited electronic states, expressed in the mass-weighted coordinate.
If an ordinary displacement coordinate $x$ is used for an oscillator of mass $M$, the equivalent expression is

\begin{equation}
    S=\frac{M\omega(\Delta x)^2}{2\hbar}.
\end{equation}

Physically, $S$ measures the extent to which the electronic excitation displaces the equilibrium configuration of the lattice.
For a single harmonic mode at sufficiently low temperature, the probability of emitting $n$ phonons follows a Poisson distribution:

\begin{equation}
    P(n)=e^{-S}\frac{S^n}{n!}.
\end{equation}

The probability of a transition without phonon emission is therefore

\begin{equation}
    P(0)=e^{-S}.
\end{equation}

This quantity is the Debye--Waller factor, which gives the fraction of the optical emission associated with the ZPL in the ideal single-mode model.

The following limits are particularly important:

\begin{itemize}
    \item \textbf{Weak electron--phonon coupling ($S\ll 1$):} The ZPL carries most of the optical spectral weight, and the phonon sideband is relatively weak.

    \item \textbf{Strong electron--phonon coupling ($S\gg 1$):} A significant fraction of the optical spectral weight is transferred to phonon sidebands, and the ZPL becomes relatively weak.
\end{itemize}

For real solids, several phonon modes contribute to the optical transition. The resulting spectrum is determined by the coupling to the full phonon spectrum rather than a single oscillator. Nevertheless, the Huang--Rhys factor provides a useful measure of the overall strength of electron--phonon coupling.

\subsection{Spin--Phonon Interaction}

Phonons can also influence the spin dynamics of solid-state quantum systems. In particular, they provide mechanisms for spin relaxation, decoherence, and transitions between electronic states with different spin character.
It is important to note that ordinary electron--phonon interactions do not necessarily change the electronic spin. Spin-dependent transitions become possible through interactions that couple the spin and orbital degrees of freedom, particularly spin--orbit coupling.

\subsubsection*{Spin--Orbit Coupling and Spin Relaxation}

The spin--orbit interaction connects the orbital and spin degrees of freedom. Its Hamiltonian can be written schematically as

\begin{equation}
    H_{\mathrm{SO}}=\lambda\mathbf{L}\cdot\mathbf{S},
\end{equation}

where $\mathbf{L}$ and $\mathbf{S}$ are the orbital and spin angular momentum operators, respectively, and $\lambda$ is the spin--orbit coupling strength.
Lattice vibrations modify the local crystal environment and hence the electronic orbital states. Consequently, they also modulate the spin--orbit interaction and the effective spin Hamiltonian.


The resulting spin--phonon interaction can induce transitions between spin states. The transition rate depends on the phonon density of states, the coupling strength, and the thermal occupation of the relevant modes.
For example, a spin transition with energy splitting $\Delta E$ can occur through the emission or absorption of a phonon satisfying

\begin{equation}
    \hbar\omega_q=\Delta E.
\end{equation}

At finite temperatures, both absorption and emission contribute to the transition rate. This leads to temperature-dependent spin relaxation and ultimately limits the spin coherence time.

\subsubsection*{Intersystem Crossing in Colour Centres}

A particularly important example of spin-dependent transitions occurs in optically active defects such as the NV centre in diamond.
The NV centre possesses electronic triplet states in both its ground and excited configurations, as well as intermediate singlet states. Optical excitation promotes the system from the ground triplet to the excited triplet manifold.
While radiative transitions generally conserve spin, the excited state can also undergo a non-radiative transition into the intermediate singlet manifold. This process is known as \textbf{intersystem crossing (ISC)}.
The probability of ISC depends on the spin character of the electronic states. In particular, the $m_s=\pm1$ excited-state sublevels have a stronger tendency to undergo ISC than the $m_s=0$ sublevel.
The singlet states subsequently decay back to the ground triplet, predominantly through the $m_s=0$ state. This spin-dependent optical cycle provides a mechanism for initializing the NV electronic spin and generating spin-dependent fluorescence contrast.
Spin--orbit coupling provides the spin mixing necessary for transitions between states of different spin character, while lattice vibrations facilitate non-radiative energy transfer and can modulate the transition rates.
Thus, the interaction between electronic, spin, and vibrational degrees of freedom can be exploited to control a quantum system rather than simply acting as a source of decoherence.

\subsubsection*{Summary}

Electron--phonon and spin--phonon interactions play a central role in determining the optical and spin properties of solid-state quantum systems. Their effects include:

\begin{itemize}
    \item Modification of optical spectra through zero-phonon lines and phonon sidebands.
    \item Energy relaxation of excited electronic states.
    \item Spin relaxation and temperature-dependent decoherence.
    \item Phonon-assisted non-radiative transitions and intersystem crossing.
    \item Temperature-dependent changes in the optical and spin properties of defects and quantum dots.
\end{itemize}

Understanding these interactions is therefore essential for determining the operating conditions and performance limitations of solid-state quantum devices.


\section{Quantum Platforms}

Semiconductor quantum dots are among the most versatile solid-state platforms for quantum technologies. They are nanoscale structures in which electrons and holes are confined within a semiconductor, producing discrete energy levels that resemble those of atoms. For this reason, quantum dots are often described as \textit{artificial atoms}. Unlike natural atoms, however, their properties can be engineered by controlling the material composition, geometry, and external electric and magnetic fields.

Quantum confinement can be achieved in two principal ways. In \textbf{heterostructure quantum dots}, different semiconductor materials are combined to create potential barriers through discontinuities in their conduction- and valence-band energies. In \textbf{gate-defined quantum dots}, a two-dimensional electron gas (2DEG) is first formed in a semiconductor heterostructure, and metallic gates patterned on the surface generate an electrostatic potential that confines electrons laterally.

Both approaches provide a means of controlling the number of charge carriers, their orbital states, and their spin degrees of freedom. We begin by considering quantum dots formed through semiconductor heterostructures.

\subsection{Heterostructure Quantum Dots}

A semiconductor heterostructure is formed by combining two or more semiconductor materials with different electronic band structures. At the interface between these materials, the conduction- and valence-band edges do not generally align. The resulting discontinuities, known as \textit{band offsets}, can act as potential barriers for electrons and holes, respectively.

\begin{figure}[!ht]
    \centering
    \includegraphics[width=\linewidth]{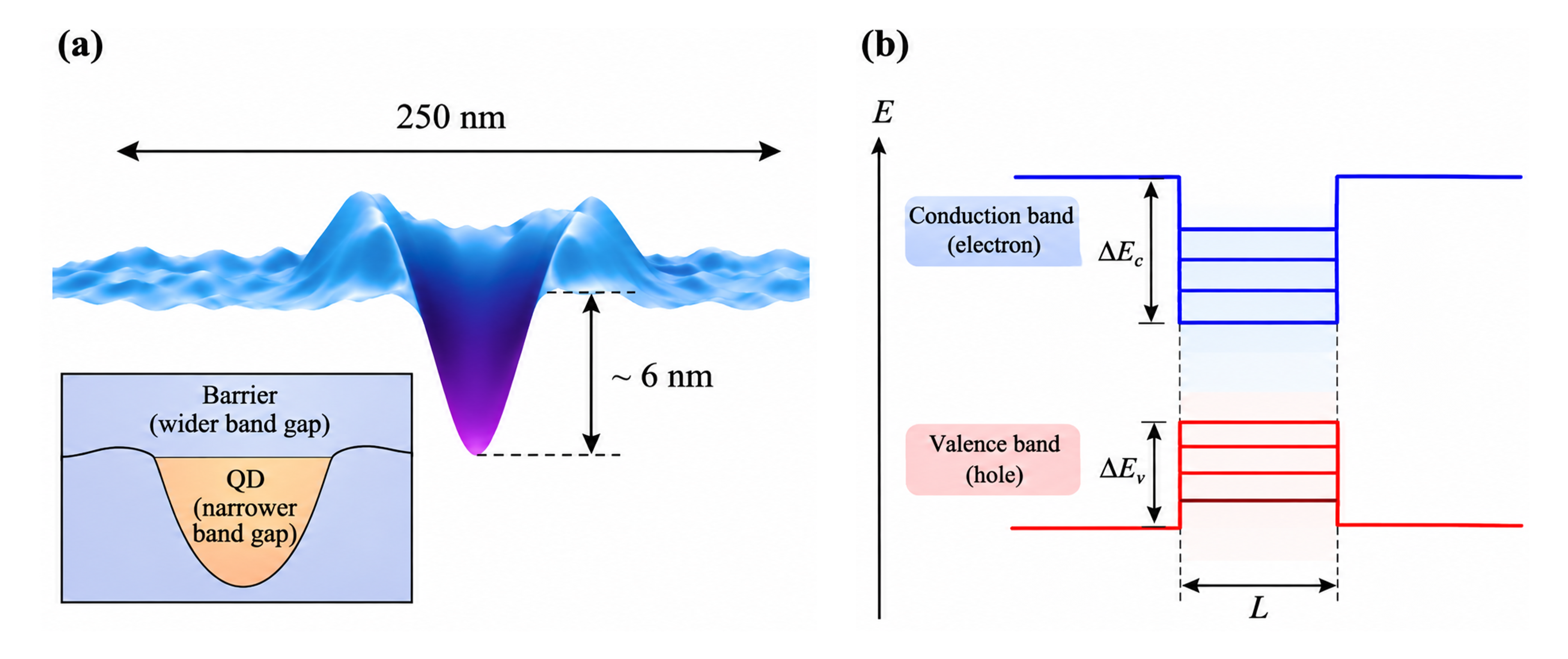}
    \caption{(a) Schematic representation of an epitaxial quantum dot, illustrating its nanoscale topography and the formation of a lower-band-gap region within a wider-band-gap semiconductor. The inset shows a representative GaAs quantum dot embedded in an AlGaAs barrier. (b) Schematic conduction- and valence-band profiles across a heterostructure, illustrating the band offsets and the resulting confined electron and hole states. The figure is inspired by the GaAs quantum-dot structures reported in Ref.~\cite{Huber2017}.}
    \label{fig:QDs}
\end{figure}

Consider a semiconductor material with a relatively smaller band gap embedded in a material with a larger band gap. The conduction-band edge of the smaller-band-gap material is typically lower, while its valence-band edge is higher, as illustrated schematically in Fig.~\ref{fig:QDs}. This creates a potential well for electrons in the conduction band and for holes in the valence band.

The GaAs/AlGaAs system shown in Fig.~\ref{fig:QDs} is one example of such a heterostructure. Here, GaAs has a smaller band gap than Al$_{x}$Ga$_{1-x}$As and therefore forms the confining region. Other semiconductor material combinations can be used to realize similar structures.

The geometry of the heterostructure determines the dimensionality of confinement. A quantum well confines carriers along one direction, while allowing them to move freely in the other two directions. Additional confinement in one in-plane direction produces a quantum wire. When carriers are confined in all three spatial directions, the allowed energy spectrum becomes discrete, forming a quantum dot.

\paragraph{Finite quantum well:}

To understand how band offsets produce discrete energy levels, let us first consider a simplified one-dimensional quantum well. Suppose that a semiconductor layer of thickness $L$ is surrounded by a material with a larger band gap. The conduction-band offset provides a potential barrier for an electron. Within the effective-mass approximation, the potential and effective mass can be written as

\begin{equation}
V(z) =
\begin{cases}
0, & |z| < L/2,\\
V_0, & |z| > L/2,
\end{cases}
\qquad
m^*(z) =
\begin{cases}
m_1^*, & |z| < L/2,\\
m_2^*, & |z| > L/2.
\end{cases}
\end{equation}

Here, $V_0$ is the conduction-band offset, and $m_1^*$ and $m_2^*$ are the electron effective masses in the well and barrier materials, respectively. The effective-mass Schr\"odinger equation is

\begin{equation}
\left[
-\frac{\hbar^2}{2}
\frac{d}{dz}
\left(
\frac{1}{m^*(z)}
\frac{d}{dz}
\right)
+V(z)
\right]\psi(z)
=
E\psi(z).
\end{equation}

For a bound state, the energy satisfies $0<E<V_0$. The wavefunction is oscillatory inside the well and decays exponentially in the barrier. We can therefore define the wavevectors

\begin{equation}
k = \frac{\sqrt{2m_1^*E}}{\hbar},
\qquad
\kappa = \frac{\sqrt{2m_2^*(V_0-E)}}{\hbar}.
\end{equation}

For an even-parity state, the wavefunction takes the form

\begin{equation}
\psi(z) =
\begin{cases}
A\cos(kz), & |z|<L/2,\\
B\exp[-\kappa(|z|-L/2)], & |z|>L/2.
\end{cases}
\end{equation}

Similarly, for an odd-parity state, the cosine inside the well is replaced by a sine. The coefficients are determined by imposing the boundary conditions at the semiconductor interfaces. For a position-dependent effective mass, these require continuity of the envelope wavefunction and its mass-weighted derivative:

\begin{equation}
\psi_{\mathrm{well}}=\psi_{\mathrm{barrier}},
\qquad
\frac{1}{m_1^*}
\frac{d\psi_{\mathrm{well}}}{dz}
=
\frac{1}{m_2^*}
\frac{d\psi_{\mathrm{barrier}}}{dz}.
\end{equation}

Applying these conditions gives the quantization equations

\begin{align}
\frac{k}{m_1^*}
\tan\left(\frac{kL}{2}\right)
&=
\frac{\kappa}{m_2^*},
\qquad \text{(even states)},\\
-\frac{k}{m_1^*}
\cot\left(\frac{kL}{2}\right)
&=
\frac{\kappa}{m_2^*},
\qquad \text{(odd states)}.
\end{align}

These transcendental equations determine the allowed bound-state energies. Unlike an infinite potential well, the wavefunction of a finite-well state penetrates into the surrounding barriers. The resulting energy spectrum contains a finite number of bound states, depending on the well width, barrier height, and effective masses.

\paragraph{From quantum wells to quantum dots:}

A quantum well confines carriers only along the growth direction. To form a quantum dot, confinement must also be introduced in the two directions parallel to the heterostructure. In epitaxial quantum dots, this can be achieved by controlling the growth of semiconductor layers and islands. Differences in lattice constants, strain, surface energy, and material composition can lead to the formation of nanoscale regions with a smaller band gap, surrounded by a wider-band-gap material.
The resulting potential confines electrons and holes in all three directions. The electronic states are therefore discrete, rather than forming the continuous subbands associated with a quantum well.

A simple model for the confined electron is

\begin{equation}
H =
-\frac{\hbar^2}{2m^*}\nabla^2
+
V(\mathbf{r}),
\end{equation}

where $V(\mathbf{r})$ is the three-dimensional confinement potential. In an idealized separable potential,

\begin{equation}
V(\mathbf{r}) =
V_x(x)+V_y(y)+V_z(z),
\end{equation}

the energy eigenstates can be labelled by three quantum numbers, corresponding to the three confined directions. Real epitaxial quantum dots generally have non-separable confinement potentials, and their electronic structure depends on the dot shape, strain, material composition, and interface properties.

\paragraph{Optical transitions and excitons:}

An important feature of semiconductor quantum dots is that they can confine both electrons and holes. When an electron is excited from the valence band into the conduction band, the resulting electron and hole attract each other through the Coulomb interaction and can form a bound electron--hole pair known as an \textit{exciton}.

The energy of an optical transition therefore depends not only on the semiconductor band gap, but also on the electron and hole confinement energies and their Coulomb interaction. Since the confined states are discrete, quantum dots can exhibit sharp optical transitions. Their emission frequencies can be tuned through the dot dimensions, material composition, and external fields.

These properties make quantum dots promising sources of single photons and entangled photon pairs. In particular, the engineering of dot symmetry and the control of exciton energy levels are important for producing highly indistinguishable and strongly entangled photons.

\subsection{Gate-Defined Quantum Dots}

An alternative approach to realizing semiconductor quantum dots is to use electrostatic confinement. In this scheme, metallic gates patterned on the surface of a semiconductor are used to create a tunable potential landscape that confines electrons (or holes) within a small region. Unlike epitaxial quantum dots, where confinement is determined primarily by the material composition and geometry, gate-defined quantum dots can be controlled dynamically by changing the voltages applied to the gates.

\paragraph{Formation of a two-dimensional electron gas:}

Gate-defined quantum dots are commonly realized using semiconductor heterostructures or metal--oxide--semiconductor (MOS) structures. In a semiconductor heterostructure, a band offset at the interface confines electrons along the growth direction. In a MOS device, an appropriate voltage applied to a metallic gate attracts electrons towards the semiconductor--oxide interface. In either case, the motion of the electrons becomes quantized along the growth direction, while remaining free in the two directions parallel to the interface. The resulting system is known as a 2DEG, or an inversion layer in a MOS structure.
At sufficiently low temperatures, only the lowest subband associated with the confinement in the growth direction is typically occupied. The electron dynamics can then be described by an effective two-dimensional Hamiltonian,

\begin{equation}
H =
-\frac{\hbar^2}{2m^*}\nabla_{xy}^2
+
V_{\mathrm{gate}}(x,y),
\end{equation}

where $m^*$ is the electron effective mass and $V_{\mathrm{gate}}(x,y)$ is the lateral potential generated by the surface gates.

\paragraph{Electrostatic confinement:}

By applying suitable voltages to the metallic gates, electrons can be depleted from selected regions, creating potential barriers that isolate a small region of the 2DEG. A central gate, often called a \textit{plunger gate}, controls the electrochemical potential and electron occupancy of the dot, while neighbouring \textit{barrier gates} control the tunnel coupling to the surrounding electron reservoir or to another quantum dot.
The resulting potential confines electrons in the plane of the semiconductor. Near the minimum of a sufficiently smooth confinement potential, it can often be approximated by a two-dimensional harmonic oscillator:

\begin{equation}
V_{\mathrm{gate}}(x,y)
\simeq
\frac{1}{2}m^*
\left(\omega_x^2 x^2+\omega_y^2 y^2\right),
\end{equation}

where $\omega_x$ and $\omega_y$ characterize the confinement strengths along the two in-plane directions. For an isotropic potential, $\omega_x=\omega_y=\omega_0$, the energy levels are

\begin{equation}
E_{n_x,n_y}
=
\hbar\omega_0(n_x+n_y+1),
\end{equation}

with $n_x,n_y=0,1,2,\ldots$. Thus, lateral confinement transforms the continuous spectrum of the 2DEG into a discrete set of orbital states, analogous to the energy levels of an atom.

\begin{figure}[!ht]
    \centering
    \includegraphics[width=\linewidth]{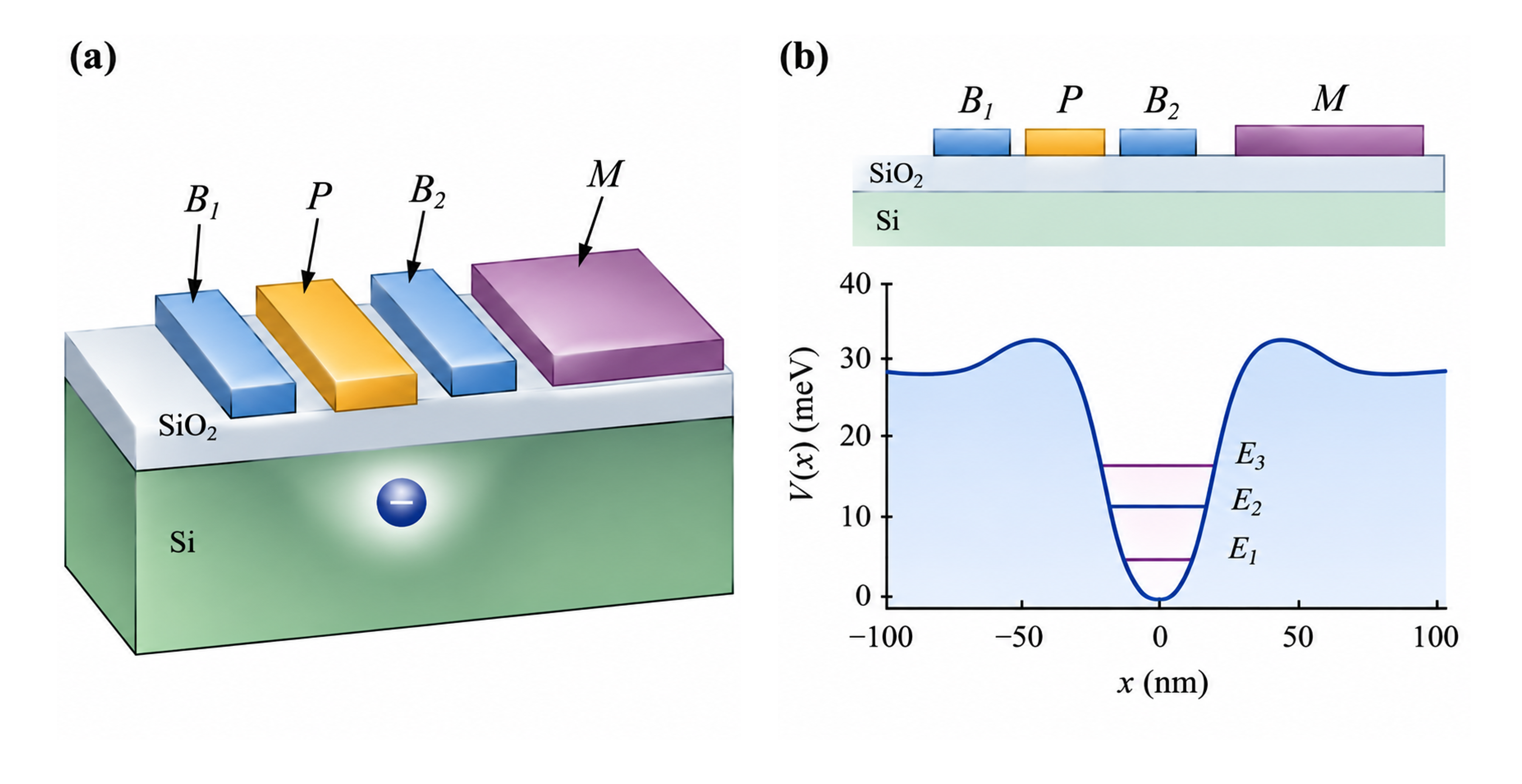}
    \caption{(a) Schematic of a silicon MOS quantum dot formed by electrostatic confinement using a plunger gate ($P$) and barrier gates ($B_1$ and $B_2$). A micromagnet ($M$) can provide a local magnetic-field gradient for spin control. (b) Illustrative lateral confinement potential and discrete orbital energy levels of the quantum dot.}
    \label{fig:gate_defined_QD}
\end{figure}

Since the dot is spatially small, adding an electron also requires electrostatic energy due to Coulomb repulsion. A simple estimate of the associated charging energy is

\begin{equation}
E_C \simeq \frac{e^2}{2C},
\end{equation}

where $C$ is the total capacitance of the dot. Consequently, the electron number can be controlled by tuning the gate voltages, and under suitable conditions, electrons enter the dot one at a time. This phenomenon is known as Coulomb blockade. The combination of discrete orbital energies and Coulomb interactions allows the occupation and electronic states of a quantum dot to be controlled with high precision.

\paragraph{Spin qubits and magnetic-field control:}

A quantum dot containing a single electron can encode a qubit in its two spin states,

\begin{equation}
|0\rangle \equiv |\uparrow\rangle,
\qquad
|1\rangle \equiv |\downarrow\rangle.
\end{equation}

In an external magnetic field $B$, the degeneracy between these states is lifted by the Zeeman interaction,

\begin{equation}
H_Z = \frac{1}{2}g^*\mu_B B\,\sigma_z,
\end{equation}

giving an energy splitting

\begin{equation}
E_Z = |g^*|\mu_B B,
\end{equation}

where $g^*$ is the effective electron $g$-factor, $\mu_B$ is the Bohr magneton, and $\sigma_z$ is the Pauli operator. Resonant microwave excitation at frequency $\omega_Z=E_Z/\hbar$ can drive transitions between the two spin states.
An alternative approach to spin manipulation uses a micromagnet placed near the quantum dot to generate a spatially varying magnetic field. When the electron is displaced by an oscillating electric field, it experiences a time-dependent magnetic field due to this gradient. This enables electrically driven spin resonance, allowing spin manipulation using electric fields rather than direct oscillating magnetic fields.
Furthermore, neighbouring quantum dots can be coupled by controlling the tunnel barriers between them. The resulting interaction between electron spins provides a mechanism for implementing two-qubit gates. The ability to control electron occupancy, orbital confinement, spin states, and inter-dot coupling makes gate-defined quantum dots a promising platform for scalable semiconductor quantum computing.

\subsection{Deep Defects}

Deep defects in semiconductors introduce localized electronic states within the band gap. Unlike shallow impurities, whose electronic wavefunctions extend over many lattice sites, deep defect states are strongly localized around the defect and its neighbouring atoms. These states can have well-defined orbital and spin degrees of freedom, making them attractive candidates for realizing solid-state quantum systems.
The electronic structure of a defect is determined by the atomic configuration, the local crystal environment, and the hybridization of its orbitals with those of neighbouring atoms. Methods such as Density Functional Theory (DFT) can be used to calculate the electronic states and their spatial distributions. In this sense, deep defects can be viewed as \textit{artificial atoms} embedded in a solid. However, unlike isolated atoms, their properties are also influenced by lattice vibrations, strain, electric fields, and interactions with surrounding spins.

\begin{figure}[!ht]
    \centering
    \includegraphics[width=\linewidth]{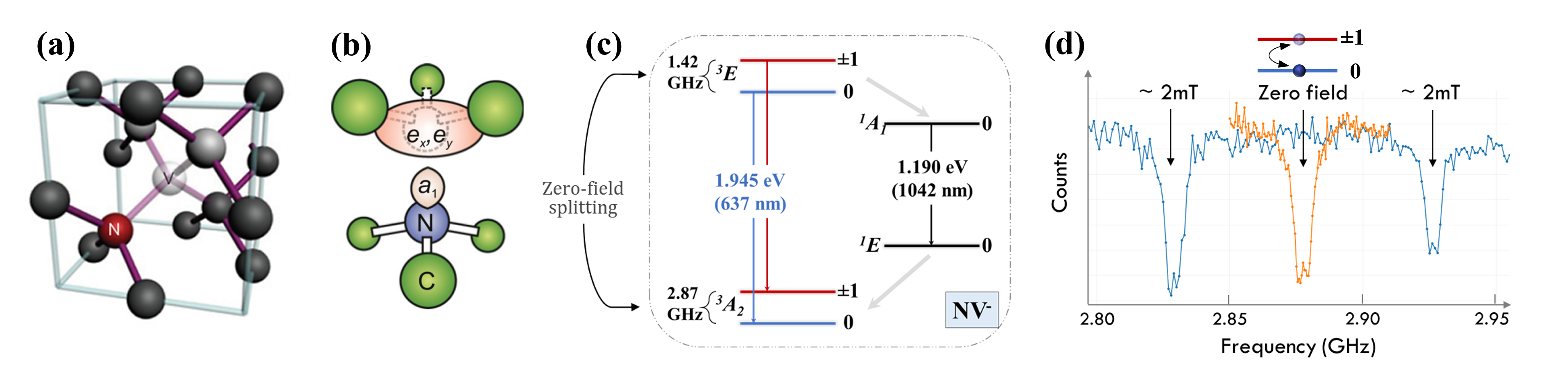}
    \caption{Electronic and spin properties of the nitrogen-vacancy centre in diamond. (a) Atomic structure of the NV centre, consisting of a substitutional nitrogen atom adjacent to a carbon vacancy. (b) Schematic representation of the defect orbitals and their symmetry. (c) Simplified optical energy-level diagram of NV$^-$, showing the triplet optical transition near 637 nm and the singlet transition near 1042 nm. (d) Optically detected magnetic resonance (ODMR) spectra at zero magnetic field and in the presence of an external magnetic field, illustrating the splitting of the $m_s=\pm1$ resonances. Adapted from Ref. \cite{wise2021could}}
    \label{fig:NV_centre}
\end{figure}

A particularly important example is the nitrogen-vacancy (NV) centre in diamond. It consists of a substitutional nitrogen atom adjacent to a vacant carbon lattice site, as illustrated in Fig.~\ref{fig:NV_centre}(a). The negatively charged NV centre, denoted NV$^-$, is especially useful for quantum technologies because it possesses an electronic spin triplet in its ground state.

\paragraph{Electronic structure and optical transitions:}

The NV centre introduces electronic orbitals localized around the nitrogen-vacancy complex. These defect orbitals arise from the hybridization of the dangling bonds associated with the vacancy and its neighbouring atoms. Their symmetry and occupation determine the electronic states of the defect. The resulting electronic structure includes a spin-triplet ground state, an optically excited spin-triplet state, and intermediate metastable singlet states.
The ground and excited triplet states are conventionally denoted by $^3A_2$ and $^3E$, respectively. The optical transition between these states has a zero-phonon-line (ZPL) energy of approximately

\begin{equation}
E_{\mathrm{ZPL}} \simeq 1.945~\mathrm{eV},
\end{equation}

corresponding to a wavelength of approximately $637$ nm. As discussed in the previous section on electron--phonon interactions, optical transitions are also accompanied by phonon-assisted processes, giving rise to a broad phonon sideband.
The NV centre additionally possesses metastable singlet states, conventionally labelled $^1E$ and $^1A_1$. Transitions between these states occur at a much lower energy, with a characteristic optical transition near $1042$ nm. These singlet states play an important role in the spin-dependent non-radiative relaxation pathways of the NV centre.

\paragraph{Spin-dependent optical transitions and intersystem crossing:}

The optical properties of the NV centre provide a particularly useful example of the spin-dependent selection rules and intersystem crossing (ISC) discussed in the previous section. Both the ground and excited electronic states are spin triplets, with spin projections $m_s=0,\pm1$ along the NV symmetry axis.
To a good approximation, the optical transitions between the ground and excited triplet states conserve the spin projection, corresponding to the selection rule

\begin{equation}
\Delta m_s = 0.
\end{equation}

Thus, optical excitation and radiative decay predominantly preserve the electronic spin state. However, the excited triplet states can also undergo non-radiative transitions to the metastable singlet states through spin-dependent intersystem crossing. Spin--orbit coupling mixes states of different spin character, while lattice vibrations facilitate the non-radiative transitions and enable energy transfer between electronic states.
The probability of undergoing ISC is substantially higher for the $m_s=\pm1$ excited states than for the $m_s=0$ state. The singlet states subsequently decay preferentially into the $m_s=0$ ground state. Consequently, continuous optical excitation tends to transfer population into the $m_s=0$ ground state, effectively polarizing the electronic spin.
This mechanism also produces spin-dependent fluorescence. The $m_s=0$ state predominantly undergoes radiative optical cycling and is therefore relatively bright. In contrast, the $m_s=\pm1$ states have a higher probability of entering the metastable singlet states, resulting in reduced fluorescence. The two spin manifolds can therefore be distinguished optically: $m_s=0$ is relatively bright, while $m_s=\pm1$ is relatively dark.

This spin-dependent optical cycle is central to the operation of the NV centre: light can be used both to initialize the electronic spin and to read out its state through the fluorescence intensity.

\paragraph{Ground-state spin Hamiltonian:}

The ground state of NV$^-$ is a spin triplet with electronic spin $S=1$. In the absence of an external magnetic field, the $m_s=0$ and $m_s=\pm1$ states are not degenerate. This splitting, known as the \textit{zero-field splitting}, originates primarily from the magnetic dipole--dipole interaction between the unpaired electrons localized around the defect.
A useful ground-state spin Hamiltonian \cite{Doherty2013}, including the interaction with the host nitrogen nucleus, is

\begin{equation}
\begin{aligned}
H_{\mathrm{gs}} ={}&
D_{\mathrm{gs}}
\left[
S_z^2-\frac{S(S+1)}{3}
\right]
+
A_{\mathrm{gs}}^{\parallel}S_z I_z
\\
&+
A_{\mathrm{gs}}^{\perp}
\left(S_x I_x+S_y I_y\right)
+
P_{\mathrm{gs}}
\left[
I_z^2-\frac{I(I+1)}{3}
\right].
\end{aligned}
\label{eq:NV_ground_hamiltonian}
\end{equation}

Here, $D_{\mathrm{gs}}$ is the zero-field splitting parameter, $A_{\mathrm{gs}}^{\parallel}$ and $A_{\mathrm{gs}}^{\perp}$ describe the axial and transverse hyperfine interactions between the electronic spin $\mathbf{S}$ and the nuclear spin $\mathbf{I}$, and $P_{\mathrm{gs}}$ is the nuclear quadrupole interaction. For the naturally abundant $^{14}$N nucleus associated with the NV centre, $I=1$.
The first term describes the intrinsic zero-field splitting. For NV$^-$,

\begin{equation}
\frac{D_{\mathrm{gs}}}{h} \simeq 2.87~\mathrm{GHz}.
\end{equation}

The hyperfine interaction couples the electronic spin to the host nitrogen nuclear spin. Microscopically, this interaction contains both a contact contribution, arising from the electron spin density at the nucleus, and a magnetic dipole--dipole contribution. The latter depends on the relative orientation of the electron and nuclear spins and their separation. The nuclear quadrupole term arises from the interaction of the nuclear quadrupole moment with the electric-field gradient at the nitrogen site.
An external magnetic field introduces the Zeeman interaction,

\begin{equation}
H_B =
\mu_B
\left[
g_{\parallel} B_z S_z
+
g_{\perp}(B_xS_x+B_yS_y)
\right]
+
g_N\mu_N\,\mathbf{B}\cdot\mathbf{I},
\end{equation}

where $\mu_B$ and $\mu_N$ are the Bohr and nuclear magnetons, respectively, and $g_{\parallel}$, $g_{\perp}$ and $g_N$ are the corresponding $g$-factors. The external magnetic field lifts the degeneracy between the $m_s=+1$ and $m_s=-1$ states, producing two distinct spin resonances.
Electric fields and strain can also modify the spin Hamiltonian by changing the local crystal environment. In particular, transverse electric fields and strain can mix the $m_s=+1$ and $m_s=-1$ states and lift their degeneracy even in the absence of an external magnetic field. Thus, the NV spin is sensitive to its local magnetic, electric, and strain environment.

\paragraph{Interaction with the surrounding spin bath:}

The Hamiltonian in Eq.~\ref{eq:NV_ground_hamiltonian} describes the NV electronic spin and its interaction with the host nitrogen nucleus. However, the NV centre is embedded in a diamond lattice containing other nuclear and electronic spins. These surrounding spins can influence the dynamics and coherence of the NV electronic spin.

One important contribution comes from nearby $^{13}$C nuclei. Although most naturally occurring carbon is $^{12}$C, which has zero nuclear spin, approximately $1.1\%$ of natural carbon is $^{13}$C, with nuclear spin $I=1/2$. These nuclear spins interact with the NV electronic spin through hyperfine coupling. A more complete Hamiltonian therefore includes terms of the form

\begin{equation}
H_{\mathrm{NV-^{13}C}}
=
\sum_j \mathbf{S}\cdot\mathbf{A}_j\cdot\mathbf{I}_j,
\end{equation}

where $\mathbf{A}_j$ is the hyperfine coupling tensor for the $j$-th $^{13}$C nucleus. For nuclei sufficiently far from the defect, the interaction is predominantly magnetic dipole--dipole in character and decreases as the inverse cube of the electron--nuclear separation. Nearby $^{13}$C nuclei can have appreciable hyperfine couplings and may produce resolved spectral features, while more distant nuclei collectively form a spin bath that can cause fluctuations in the local magnetic field and contribute to decoherence.

At higher concentrations of paramagnetic defects, interactions between electronic spins also become important. Two particularly relevant examples are interactions between NV centres and substitutional nitrogen defects, commonly called P1 centres, and interactions between different NV centres. These interactions are also predominantly magnetic dipole--dipole interactions. For two electronic spins $\mathbf{S}_i$ and $\mathbf{S}_j$, separated by a distance $r_{ij}$, the interaction takes the form

\begin{equation}
H_{\mathrm{dd}}^{(ij)}
=
\frac{\mu_0}{4\pi}
\frac{\gamma_i\gamma_j\hbar^2}{r_{ij}^3}
\left[
\mathbf{S}_i\cdot\mathbf{S}_j
-
3(\mathbf{S}_i\cdot\hat{\mathbf r}_{ij})
(\mathbf{S}_j\cdot\hat{\mathbf r}_{ij})
\right],
\end{equation}

where $\gamma_i$ and $\gamma_j$ are the gyromagnetic ratios and $\hat{\mathbf r}_{ij}$ is the unit vector joining the two spins. P1 centres contain an electron spin $S=1/2$, while NV$^-$ centres have $S=1$. Depending on the defect concentration, magnetic field, and relative spin resonance frequencies, these interactions can lead to cross-relaxation, spin diffusion, and additional decoherence.
Thus, the spin dynamics of an NV centre are determined not only by its intrinsic spin Hamiltonian but also by the surrounding nuclear- and electron-spin environment. This provides a useful example of how microscopic interactions within a solid influence the coherence of an individual quantum system.

\paragraph{Optically detected magnetic resonance:}

The spin-dependent fluorescence provides a convenient way to detect microwave-induced transitions between the ground-state spin levels. This technique is known as \textit{optically detected magnetic resonance} (ODMR).
Under continuous green illumination, the NV centre is predominantly polarized into the $m_s=0$ state and emits relatively strong fluorescence. When microwave radiation is applied, a frequency matching the energy difference between the $m_s=0$ and $m_s=\pm1$ states drives spin transitions. Population is transferred into the relatively dark $m_s=\pm1$ states, leading to a reduction in the detected fluorescence.
By sweeping the microwave frequency and recording the fluorescence, one obtains an ODMR spectrum, as illustrated in Fig.~\ref{fig:NV_centre}(d). At zero magnetic field, the two $m_s=\pm1$ states are degenerate and the resonance occurs near $2.87$ GHz. An external magnetic field lifts this degeneracy, producing two distinct resonance frequencies.
The resonance frequencies are sensitive to the local environment of the NV centre. Magnetic fields shift the spin transitions through the Zeeman interaction, while electric fields and strain modify the zero-field splitting and transverse spin interactions. The zero-field splitting itself also depends on temperature. By monitoring the ODMR spectrum, NV centres can therefore be used as sensitive probes of magnetic fields, electric fields, temperature, and strain.

The combination of optical initialization, microwave control, and fluorescence-based readout makes the NV centre one of the most widely studied solid-state quantum systems. It provides an important example of how an atomic-scale defect can function as an individually addressable spin qubit as well as a nanoscale quantum sensor.

\subsection{Shallow Donors: Hydrogenic Impurities}

In contrast to deep defects, \textbf{shallow donors} introduce energy levels very close to the conduction-band edge. A canonical example is phosphorus (P) in silicon (Si).

Phosphorus has five valence electrons, while silicon has four. When a phosphorus atom substitutes a silicon atom in the crystal lattice, four of its valence electrons form covalent bonds with the neighbouring silicon atoms. The remaining electron is weakly bound to the positively charged donor core. This situation is analogous to a hydrogen atom, with the donor ion playing the role of the proton and the additional electron occupying a hydrogen-like orbital.
Unlike an isolated hydrogen atom, however, the donor electron is embedded in a dielectric medium and moves within the conduction band of a semiconductor. The Coulomb interaction is screened by the dielectric response of the host material, while the electron mass is replaced by the effective mass associated with the conduction-band dispersion.

\paragraph{Effective mass approximation:}

Because the donor level lies close to the conduction-band minimum, the bound electron wavefunction is primarily composed of Bloch states near the band edge. Its spatial envelope can therefore be described using the effective-mass approximation.
In a simplified isotropic model, the donor electron satisfies the hydrogen-like Schr\"odinger equation,

\begin{equation}
\left[
-\frac{\hbar^2}{2m^*}\nabla^2
-
\frac{e^2}{4\pi\varepsilon_0\varepsilon_r r}
\right]\psi(\mathbf r)
=
E\psi(\mathbf r),
\end{equation}

where $m^*$ is the conduction-band effective mass, $\varepsilon_r$ is the relative dielectric constant of the semiconductor, and $r$ is the distance from the donor site.
The corresponding hydrogenic binding energy and effective Bohr radius are

\begin{equation}
E_B =
\frac{m^*}{m_e}
\frac{1}{\varepsilon_r^2}
\times 13.6~\mathrm{eV},
\end{equation}

and

\begin{equation}
a_B^* =
\varepsilon_r
\frac{m_e}{m^*}a_0,
\end{equation}

respectively, where $m_e$ and $a_0$ are the free-electron mass and Bohr radius.
For silicon, $\varepsilon_r\approx 11.7$ and a representative conduction-band effective mass is $m^*\sim 0.2$--$0.3\,m_e$. These values give a donor binding energy of the order of $45$ meV and an effective Bohr radius of a few nanometres. Thus, the donor electron is spread over many lattice constants and is only weakly bound to the phosphorus atom.
The isotropic effective-mass model provides a useful first approximation. In silicon, the conduction-band minima occur at several equivalent valleys, and the effective mass is anisotropic. A more accurate description of phosphorus donors therefore requires a multivalley treatment and corrections associated with the short-range potential near the donor nucleus.

\paragraph{Electron and nuclear spin degrees of freedom:}

An important feature of a phosphorus donor is that it provides two coupled spin degrees of freedom. The bound electron has spin $S=1/2$, while the phosphorus isotope $^{31}$P has nuclear spin $I=1/2$. The neutral donor, denoted $^{31}\mathrm{P}^{0}$, therefore forms a coupled electron--nuclear spin system.

\begin{figure}[!ht]
    \centering
    \includegraphics[width=0.85\linewidth]{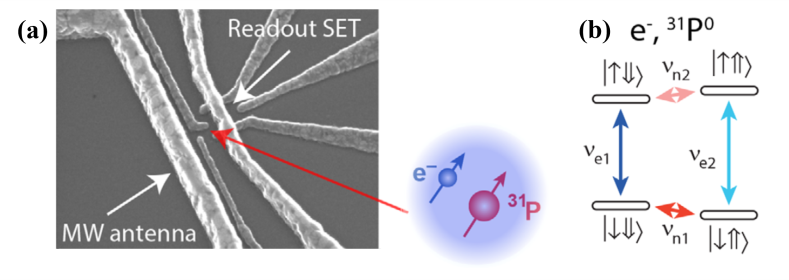}
    \caption{A phosphorus donor spin system in silicon. (a) Scanning electron micrograph of a top-gated nanoelectronic device incorporating a single $^{31}$P donor, a microwave antenna for spin control, and a single-electron transistor (SET) for electrical spin readout. The inset schematically illustrates the donor-bound electron and the $^{31}$P nuclear spin. (b) Energy-level structure of the coupled electron--nuclear spin system of neutral $^{31}\mathrm{P}^{0}$ and the nuclear spin of ionized $^{31}\mathrm{P}^{+}$. The hyperfine interaction splits the electron and nuclear spin resonance transitions, enabling their selective control. Adapted from Ref.~\cite{Muhonen2014}.}
    \label{fig:P_donor}
\end{figure}

In an external magnetic field, the dominant spin interactions are described by the Hamiltonian

\begin{equation}
H =
g_e\mu_B B_0 S_z
-
g_n\mu_N B_0 I_z
+
A\,\mathbf S\cdot\mathbf I,
\label{eq:P_donor_hamiltonian}
\end{equation}

where $g_e$ and $g_n$ are the electron and nuclear $g$-factors, $\mu_B$ and $\mu_N$ are the Bohr and nuclear magnetons, respectively, and $A$ is the hyperfine coupling constant.

The hyperfine interaction arises primarily from the Fermi contact interaction, which is proportional to the electron spin density at the phosphorus nucleus. Since the donor electron has a finite probability density at the nucleus, its spin interacts strongly with the nuclear spin. This interaction lifts the degeneracy between the four electron--nuclear spin states.

At sufficiently high magnetic fields, where the electron and nuclear Zeeman energies are large compared with the hyperfine coupling, the eigenstates are approximately product states,

\begin{equation}
|\uparrow\Uparrow\rangle,\quad
|\uparrow\Downarrow\rangle,\quad
|\downarrow\Uparrow\rangle,\quad
|\downarrow\Downarrow\rangle,
\end{equation}

where the first and second arrows denote the electron and nuclear spin projections, respectively. The resulting four-level structure is illustrated in Fig.~\ref{fig:P_donor}(b).

The electron-spin transitions correspond to electron spin resonance (ESR), while transitions between nuclear spin states correspond to nuclear magnetic resonance (NMR). Importantly, the hyperfine interaction makes the resonance frequencies conditional on the state of the other spin. In the high-field approximation, the transition frequencies are

\begin{equation}
\nu_{e1,e2}
\simeq
\gamma_e B_0 \pm \frac{A}{2h},
\end{equation}

and

\begin{equation}
\nu_{n1,n2}
\simeq
\frac{A}{2h} \pm \gamma_n B_0,
\end{equation}

where $\gamma_e$ and $\gamma_n$ are the electron and nuclear gyromagnetic ratios expressed in frequency units. Thus, the electron and nuclear spin transitions can be addressed selectively using microwave and radio-frequency fields, respectively.


The device shown in Fig.~\ref{fig:P_donor}(a) demonstrates how an individual donor can be integrated into a nanoelectronic structure for efficient control and readout\cite{Muhonen2014}. The phosphorus donor provides a particularly elegant quantum platform: the electron spin offers relatively fast control, while the nuclear spin provides a long-lived degree of freedom for storing quantum information. Their hyperfine interaction allows the two spins to be coupled and addressed selectively, illustrating how a single impurity atom can form a small, controllable quantum register


\subsection{Superconducting Qubits}

Superconducting circuits provide another important platform for realizing quantum information processors. Unlike the semiconductor and defect-based systems discussed above, where quantum states are associated with individual electrons or localized spins, superconducting qubits are implemented using electrical circuits fabricated from superconducting materials. At sufficiently low temperatures, these circuits exhibit quantum behaviour and can support coherent superpositions of distinct electrical states.
The key ingredient in a superconducting qubit is the \textit{Josephson junction}, consisting of two superconductors separated by a thin insulating barrier. Cooper pairs can tunnel coherently across this barrier, giving rise to a nonlinear relationship between the current and the superconducting phase difference. This nonlinearity is essential: an ordinary LC circuit behaves as a harmonic oscillator with equally spaced energy levels and cannot, by itself, provide an isolated two-level system. The Josephson junction makes the circuit anharmonic, allowing two energy levels to be selectively addressed and used as a qubit.
The quantum states of these circuits are manipulated using microwave signals. In most modern architectures, superconducting qubits are coupled to microwave resonators, which provide a means of controlling and measuring the qubit state. The interaction between the qubit and the resonator forms the basis of \textit{circuit quantum electrodynamics} (circuit QED), the superconducting-circuit analogue of cavity QED.

Superconducting qubits have become one of the leading platforms for quantum computing, with several large-scale processors based on this technology. To understand how these circuits acquire quantum properties and how Josephson junctions enable qubit operation, we first need to introduce the basic physics of superconductivity and the quantization of electrical circuits. These ideas, together with circuit QED, are developed in the following section.

\section {Superconducting Quantum Circuits}

\subsection{Quantization of an LC Circuit}

A simple electrical circuit consisting of an inductor $L$ and a capacitor $C$ provides a natural starting point for understanding superconducting quantum circuits. Classically, an LC circuit behaves as a harmonic oscillator, with energy continuously exchanged between the electric field stored in the capacitor and the magnetic field stored in the inductor.

To describe the circuit, we introduce the generalized flux variable

\begin{equation}
\Phi(t)=\int_{-\infty}^{t} V(t')\,dt',
\end{equation}

where $V(t)$ is the voltage across the circuit. The voltage is therefore related to the flux through

\begin{equation}
V(t)=\dot{\Phi}(t).
\end{equation}

The charge on the capacitor is $Q=C V=C\dot{\Phi}$, while the current through the inductor is related to the flux by $I=\Phi/L$. The energy stored in the capacitor and inductor is consequently

\begin{equation}
H = \frac{Q^2}{2C}+\frac{\Phi^2}{2L}.
\label{eq:LC_Hamiltonian}
\end{equation}

This expression can be obtained more formally from the circuit Lagrangian,

\begin{equation}
\mathcal{L}
=
\frac{1}{2}C\dot{\Phi}^2
-
\frac{\Phi^2}{2L}.
\end{equation}

The canonical momentum conjugate to $\Phi$ is

\begin{equation}
Q=\frac{\partial\mathcal{L}}{\partial\dot{\Phi}}
=C\dot{\Phi},
\end{equation}

which is precisely the charge on the capacitor. The corresponding Hamiltonian, obtained through a Legendre transformation, is

\begin{equation}
H=Q\dot{\Phi}-\mathcal{L}
=\frac{Q^2}{2C}+\frac{\Phi^2}{2L}.
\end{equation}

The Hamiltonian in Eq.~\ref{eq:LC_Hamiltonian} is mathematically identical to that of a classical harmonic oscillator,

\begin{equation}
H=\frac{p^2}{2m}+\frac{1}{2}m\omega_0^2 x^2,
\end{equation}

with the correspondence

\begin{equation}
x\leftrightarrow\Phi,\qquad
p\leftrightarrow Q,\qquad
m\leftrightarrow C,\qquad
\omega_0=\frac{1}{\sqrt{LC}}.
\end{equation}

\paragraph{Quantum description:}

To quantize the circuit, we promote the generalized flux and charge to operators satisfying the canonical commutation relation

\begin{equation}
[\hat{\Phi},\hat{Q}]=i\hbar.
\end{equation}

The quantum Hamiltonian is then

\begin{equation}
\hat{H}
=
\frac{\hat{Q}^2}{2C}
+
\frac{\hat{\Phi}^2}{2L}.
\end{equation}

Introducing the usual creation and annihilation operators, $\hat{a}^\dagger$ and $\hat{a}$, the Hamiltonian can be written as

\begin{equation}
\hat{H}
=
\hbar\omega_0
\left(
\hat{a}^\dagger\hat{a}+\frac{1}{2}
\right),
\qquad
\omega_0=\frac{1}{\sqrt{LC}}.
\end{equation}

The energy eigenstates are therefore the number states $|n\rangle$, with eigenvalues

\begin{equation}
E_n=\hbar\omega_0\left(n+\frac{1}{2}\right),
\qquad n=0,1,2,\ldots
\end{equation}

The energy levels are equally spaced, with adjacent transitions separated by the same energy $\hbar\omega_0$. The circuit is thus a quantum harmonic oscillator.

\paragraph{Charge and phase variables:}

In superconducting circuits, it is convenient to express the circuit variables in terms of dimensionless quantities associated with charge and superconducting phase. Unlike ordinary conductors, where electrical current is carried by individual electrons, superconductors support the collective transport of electrons bound into pairs, known as \textit{Cooper pairs}. Each such pair carries a charge of $2e$, where $e$ is the elementary charge. We will discuss the formation and physical properties of Cooper pairs in detail in the upcoming sections. For now, it is sufficient to recognise that the relevant charge variable in a superconducting circuit is naturally expressed in units of $2e$. We therefore define

\begin{equation}
\hat{n}=\frac{\hat{Q}}{2e},
\qquad
\hat{\phi}=\frac{2\pi\hat{\Phi}}{\Phi_0},
\end{equation}
where
\begin{equation}
\Phi_0=\frac{h}{2e}
\end{equation}
is the superconducting flux quantum. Here, $\hat{n}$ represents the excess number of Cooper pairs on a superconducting island, while $\hat{\phi}$ represents the superconducting phase difference across the circuit element.

Using the canonical commutation relation, we obtain

\begin{equation}
\begin{aligned}
[\hat{\phi},\hat{n}]
&=
\frac{2\pi}{\Phi_0}\frac{1}{2e}
[\hat{\Phi},\hat{Q}]\\
&=
\frac{2\pi}{\Phi_0}\frac{i\hbar}{2e}
=i.
\end{aligned}
\end{equation}

Thus, the superconducting phase and Cooper-pair number are also canonically conjugate variables.

Substituting

\begin{equation}
\hat{Q}=2en,
\qquad
\hat{\Phi}=\frac{\Phi_0}{2\pi}\phi
\end{equation}

into the circuit Hamiltonian gives

\begin{equation}
\hat{H}
=
4E_C\hat{n}^2
+
\frac{1}{2}E_L\hat{\phi}^2,
\label{eq:LC_phase_charge}
\end{equation}

where

\begin{equation}
E_C=\frac{e^2}{2C},
\qquad
E_L=\frac{(\Phi_0/2\pi)^2}{L}.
\end{equation}

Here, $E_C$ is the charging energy associated with adding an elementary charge to the capacitor, while $E_L$ characterizes the inductive energy of the circuit. Equation~\ref{eq:LC_phase_charge} is the harmonic circuit Hamiltonian expressed in terms of the conjugate charge and phase variables.

\paragraph{Why is nonlinearity required?}

Although an LC circuit has discrete quantum energy levels, their equal spacing presents a fundamental limitation for quantum information processing. A qubit requires two energy levels that can be selectively addressed without significantly exciting higher levels.
For a harmonic oscillator, the transition frequencies satisfy

\begin{equation}
\omega_{01}=\omega_{12}=\omega_{23}=\cdots=\omega_0.
\end{equation}

Consequently, a resonant drive that induces the transition $|0\rangle\rightarrow|1\rangle$ can also excite the transition $|1\rangle\rightarrow|2\rangle$. It is therefore difficult to isolate a two-level system using a purely harmonic oscillator.

To overcome this limitation, we require a nonlinear circuit element that makes the energy levels unequally spaced. In superconducting circuits, this nonlinearity is provided by the Josephson junction, which behaves as a nonlinear inductor. We introduce its physical origin and properties in the next subsection.

\subsection{Superconductivity: A Very Brief Review}

Superconductivity is a remarkable state of matter that emerges in certain materials below a critical temperature \(T_c\). It is characterized by two important properties:

\begin{itemize}
    \item \textbf{Zero electrical resistance:} A steady electrical current
    can flow without an applied voltage, with no dissipation of energy
    through ordinary resistive processes.
    
    \item \textbf{Meissner effect:} A superconductor expels magnetic flux
    from its interior when it enters the superconducting state. Thus,
    superconductivity is not merely perfect electrical conductivity;
    it is a distinct thermodynamic phase of matter.
\end{itemize}

The microscopic explanation of conventional superconductivity was developed by Bardeen, Cooper, and Schrieffer (BCS). Their theory showed that an effective attractive interaction between electrons can lead to the formation of \emph{Cooper pairs}, which collectively give rise to a superconducting state.

\subsubsection*{Cooper-pair formation}

Electrons in a metal normally experience a strong Coulomb repulsion. However, in a conventional superconductor, the interaction between electrons and lattice vibrations (phonons) can produce an effective attractive interaction between electrons near the Fermi surface.
The physical origin of this attraction can be understood as follows. An electron moving through the crystal slightly distorts the surrounding positive-ion lattice. This lattice distortion can attract another electron. In the quantum description, this interaction is mediated by phonons.
Cooper considered the problem of two electrons interacting through a weak attractive potential above an otherwise filled Fermi sea. He showed that even an arbitrarily weak attraction produces a bound state. The binding energy, measured relative to the Fermi sea, has the approximate form

\begin{equation}
E_{\text{pair}}
\sim
-2\hbar\omega_D
\exp\left(-\frac{1}{N(0)V}\right),
\end{equation}

where \(\omega_D\) is the Debye frequency, \(N(0)\) is the electronic density of states at the Fermi energy (per spin), and \(V\) is the magnitude of the effective attractive interaction. The precise numerical convention depends on how the density of states and interaction strength are defined.
This result implies that the normal Fermi sea is unstable to pair formation in the presence of an attractive interaction.
In conventional superconductors, the paired electrons typically have opposite momenta and opposite spins,

\[
(\mathbf{k}\uparrow,-\mathbf{k}\downarrow).
\]

Such a pair has zero total momentum and, in the conventional spin-singlet state, zero total spin. Since it consists of two fermions, a Cooper pair has bosonic character.
It is important, however, that superconductivity is not simply the Bose--Einstein condensation of tightly bound, independent molecules. In conventional BCS superconductors, the Cooper pairs are spatially extended and strongly overlap with one another. Superconductivity arises from the coherent pairing of electrons across the Fermi surface.

\subsubsection*{The superconducting energy gap}

Pair formation changes the low-energy excitation spectrum of the metal.
In the BCS description, the energy of an elementary quasiparticle excitation
is

\begin{equation}
E_{\mathbf{k}}
=
\sqrt{\xi_{\mathbf{k}}^2+\Delta^2},
\end{equation}

where \(\xi_{\mathbf{k}}=\epsilon_{\mathbf{k}}-E_F\) is the electron energy measured relative to the Fermi energy, and \(\Delta\) is the superconducting energy gap. The minimum excitation energy is \(\Delta\). In other words, creating a single quasiparticle requires a finite energy, even for states at the Fermi surface. Breaking a Cooper pair into two quasiparticles therefore requires an energy of at least \(2\Delta\). For a conventional weak-coupling BCS superconductor at zero temperature,

\begin{equation}
2\Delta(0) \simeq 3.52\, k_B T_c.
\end{equation}

The superconducting gap suppresses the availability of low-energy electronic excitations and plays an important role in the stability of the superconducting state. Thermal excitations can nevertheless break Cooper pairs, and superconductivity disappears when the temperature reaches the critical temperature \(T_c\).

\subsubsection*{Macroscopic quantum coherence}

A central feature of superconductivity is that the Cooper pairs form a single coherent many-body state. This state can be characterized by a complex order parameter,

\begin{equation}
\Delta(\mathbf{r})
=
|\Delta(\mathbf{r})|e^{i\phi(\mathbf{r})},
\end{equation}

where \(|\Delta|\) describes the strength of the superconducting pairing and \(\phi\) is its macroscopic phase.
The phase is particularly important: it is a collective degree of freedom shared by the superconducting condensate, rather than an independent phase associated with each electron. In a phenomenological description, one can also introduce a macroscopic condensate wavefunction,

\begin{equation}
\Psi(\mathbf{r})
=
\sqrt{n_s(\mathbf{r})}\,e^{i\phi(\mathbf{r})},
\end{equation}

where \(n_s\) is the density of Cooper pairs participating in the superconducting condensate. This notation emphasizes the analogy with a macroscopic quantum wavefunction, while the BCS order parameter \(\Delta\) describes the underlying electron pairing.

The existence of a well-defined macroscopic phase has important consequences. It allows superconductors to exhibit quantum phenomena on macroscopic length scales, including magnetic-flux quantization and Josephson tunnelling. These effects form the basis of superconducting quantum circuits, which we discuss in the following sections.

\subsubsection*{The Josephson effect}

Consider two superconductors separated by a thin insulating barrier
. Although the barrier prevents ordinary electrical conduction, Cooper pairs can tunnel through it quantum mechanically. This phenomenon is known as the \emph{Josephson effect}.

The two superconductors are described by macroscopic complex order parameters,

\begin{align}
\Psi_L &= |\Psi_L|e^{i\phi_L},\\
\Psi_R &= |\Psi_R|e^{i\phi_R},
\end{align}

where \(\phi_L\) and \(\phi_R\) are their respective macroscopic phases. The relevant variable for the junction is the phase difference

\begin{equation}
\phi = \phi_R-\phi_L.
\end{equation}

For a sufficiently thin insulating barrier, the tunnelling of Cooper pairs couples the two superconducting condensates. Remarkably, the resulting supercurrent depends on their phase difference. This is the \emph{DC Josephson effect}, described by the current--phase relation

\begin{equation}
\boxed{I = I_c\sin\phi,}
\end{equation}

where \(I_c\) is the critical current of the junction. The critical current is the maximum dissipationless current that can flow through the junction in the ideal Josephson regime.
Unlike an ordinary resistor, for which the current is proportional to the applied voltage, a Josephson junction can sustain a finite current even when the voltage across it is zero. The current is determined instead by the phase difference between the superconductors.

The second Josephson relation connects the phase difference to the voltage across the junction:

\begin{equation}
\boxed{V = \frac{\hbar}{2e}\frac{d\phi}{dt}.}
\end{equation}

This is known as the \emph{AC Josephson relation}. It shows that a constant voltage across the junction causes the phase difference to evolve linearly in time,

\begin{equation}
\phi(t)=\phi(0)+\frac{2eV}{\hbar}t.
\end{equation}

Consequently, the supercurrent oscillates with angular frequency

\begin{equation}
\omega_J = \frac{2eV}{\hbar}.
\end{equation}

Thus, a DC voltage produces an AC supercurrent. The frequency of this oscillation is directly proportional to the applied voltage.
Together, the two Josephson relations describe the essential dynamics of an ideal Josephson junction.

\subsubsection*{Josephson energy}

The current--phase relation can be understood in terms of an effective potential energy associated with the junction. The work required to change the phase difference is related to the current by

\begin{equation}
dU = \frac{\hbar}{2e}I\,d\phi.
\end{equation}

Substituting \(I=I_c\sin\phi\) and integrating gives

\begin{align}
U(\phi)
&= \frac{\hbar I_c}{2e}\int \sin\phi\,d\phi\\
&= -\frac{\hbar I_c}{2e}\cos\phi + \text{constant}.
\end{align}

Defining the Josephson energy as

\begin{equation}
\boxed{E_J = \frac{\hbar I_c}{2e},}
\end{equation}

the potential energy of the junction becomes

\begin{equation}
\boxed{U_J(\phi)=-E_J\cos\phi.}
\end{equation}

The Josephson energy sets the energy scale associated with Cooper-pair tunnelling across the junction. The energy is minimized when \(\phi=2\pi m\), where \(m\) is an integer, corresponding to a zero-current equilibrium state.

The cosine potential is particularly important because it is nonlinear.
As we shall see, this nonlinearity is what allows superconducting circuits to have non-equally spaced energy levels and hence to function as quantum bits.

\subsubsection*{Josephson junction as a nonlinear inductor}

An ordinary inductor stores energy quadratically in the current or flux.
A Josephson junction, in contrast, has a nonlinear current--phase relation and therefore behaves as a nonlinear inductive element.

To see this, recall the voltage--flux relation for an inductor,

\begin{equation}
V = \frac{d\Phi}{dt}.
\end{equation}

Comparing this with the AC Josephson relation, we can identify the flux associated with the junction as

\begin{equation}
\Phi = \frac{\hbar}{2e}\phi
     = \frac{\Phi_0}{2\pi}\phi,
\end{equation}

where

\begin{equation}
\Phi_0=\frac{h}{2e}
\end{equation}

is the superconducting flux quantum.

Using the current--phase relation, the effective Josephson inductance can be defined as the differential inductance,

\begin{equation}
L_J(\phi)
= \frac{d\Phi}{dI}
= \frac{d\Phi/d\phi}{dI/d\phi}.
\end{equation}

Substituting the Josephson relations gives

\begin{equation}
\boxed{
L_J(\phi)=
\frac{\hbar}{2e I_c\cos\phi}
=
\frac{\Phi_0}{2\pi I_c\cos\phi}.
}
\end{equation}

In particular, for small oscillations around the zero-phase equilibrium
(\(\phi\approx 0\)), the inductance is approximately constant:

\begin{equation}
\boxed{
L_J(0)=\frac{\Phi_0}{2\pi I_c}.
}
\end{equation}

For larger phase excursions, however, the inductance depends on the phase itself. This is the origin of the nonlinear inductive behaviour of the Josephson junction.
The Josephson junction is therefore a central element of superconducting quantum circuits: it provides a nonlinear, nearly dissipationless inductance that can be combined with capacitors to construct quantum electrical circuits with anharmonic energy spectra.

\subsection{Cooper Pair Box and Transmon}
\label{sec:CPB_transmon}

A Josephson junction provides a nonlinear inductive element, but a superconducting qubit requires an additional element that stores electrical energy. One of the simplest circuits that achieves this is the \emph{Cooper pair box} (CPB). It consists of a small superconducting island connected to a larger superconducting reservoir through a Josephson junction and coupled to a voltage source through a gate capacitor.

The Josephson junction allows Cooper pairs to tunnel between the island and the reservoir, while the gate voltage controls the electrostatic energy associated with the charge on the island. The competition between these two processes determines the quantum states of the circuit.

\subsubsection*{Circuit and Hamiltonian}

The circuit can be described by two conjugate variables: the number of excess Cooper pairs on the island, \(\hat n\), and the superconducting phase difference across the Josephson junction, \(\hat\phi\). They satisfy the commutation relation

\begin{equation}
[\hat\phi,\hat n]=i.
\end{equation}

The Hamiltonian of the Cooper pair box is

\begin{equation}
\boxed{
H_{\mathrm{CPB}}=
4E_C(\hat n-n_g)^2-E_J\cos\hat\phi,
}
\label{eq:CPB_Hamiltonian}
\end{equation}

where the charging energy is

\begin{equation}
E_C=\frac{e^2}{2C_\Sigma},
\end{equation}

and \(C_\Sigma\) is the total capacitance of the superconducting island. The Josephson energy is

\begin{equation}
E_J=\frac{\hbar I_c}{2e},
\end{equation}

where \(I_c\) is the critical current of the junction. The dimensionless offset charge is

\begin{equation}
n_g=\frac{C_g V_g}{2e},
\end{equation}

with \(C_g\) and \(V_g\) denoting the gate capacitance and applied gate voltage, respectively. More generally, \(n_g\) can also include background charges induced by the environment.
The first term in Eq.~\eqref{eq:CPB_Hamiltonian} represents the electrostatic charging energy of the island. It favours states with a well-defined number of excess Cooper pairs. The second term describes Cooper-pair tunnelling through the Josephson junction, which couples states with different Cooper-pair numbers.

To see this coupling explicitly, consider the charge basis,

\begin{equation}
\hat n|n\rangle=n|n\rangle.
\end{equation}

Since the phase and number operators are conjugate variables, the operators \(e^{\pm i\hat\phi}\) change the Cooper-pair number by one:

\begin{equation}
e^{\pm i\hat\phi}|n\rangle=|n\pm1\rangle.
\end{equation}

Using

\begin{equation}
\cos\hat\phi=
\frac{1}{2}\left(e^{i\hat\phi}+e^{-i\hat\phi}\right),
\end{equation}

the Hamiltonian can be expressed in the charge basis as

\begin{align}
H_{\mathrm{CPB}}
={}&
\sum_n 4E_C(n-n_g)^2|n\rangle\langle n|
\nonumber\\
&-\frac{E_J}{2}\sum_n
\left(
|n+1\rangle\langle n|
+
|n\rangle\langle n+1|
\right).
\label{eq:CPB_charge_basis}
\end{align}

This expression makes the physical roles of the two terms clear: the charging energy determines the energies of individual charge states, while Josephson tunnelling hybridises neighbouring charge states.

\subsubsection*{Cooper pair box: charge-sensitive regime}

When \(E_J\) is comparable to or smaller than \(E_C\), the charging energy plays an important role in determining the eigenstates.
In this regime, the circuit is commonly referred to as a Cooper pair box.
A particularly interesting situation occurs at the charge degeneracy point \(n_g=1/2\). At this point, the charging energies of the two states \(|0\rangle\) and \(|1\rangle\) are equal:

\begin{equation}
4E_C(0-n_g)^2
=
4E_C(1-n_g)^2
=
E_C.
\end{equation}

Restricting the Hamiltonian to these two charge states gives

\begin{equation}
H_{\mathrm{2-level}}=
\begin{pmatrix}
E_C & -E_J/2\\
-E_J/2 & E_C
\end{pmatrix}.
\end{equation}

The Josephson coupling lifts the degeneracy, producing the eigenstates

\begin{align}
|0\rangle_{\mathrm{q}}
&=
\frac{|0\rangle+|1\rangle}{\sqrt{2}},
\\
|1\rangle_{\mathrm{q}}
&=
\frac{|0\rangle-|1\rangle}{\sqrt{2}},
\end{align}

with an energy splitting \(E_J\) in this two-state approximation. The eigenstates are therefore coherent superpositions of different Cooper-pair number states.
The energy levels of the CPB depend strongly on the offset charge \(n_g\). Consequently, fluctuations in the gate voltage or background charges can shift the qubit transition frequency. This sensitivity to charge noise is a major limitation of the Cooper pair box.

\subsubsection*{Transmon: charge-insensitive regime}

The transmon is obtained by operating the same circuit in a different parameter regime,

\begin{equation}
\boxed{E_J\gg E_C.}
\end{equation}

The Hamiltonian remains the same as that of the Cooper pair box. What changes is the relative importance of its two terms. In the transmon regime, the Josephson potential strongly confines the superconducting phase around one of its minima. The phase becomes relatively well defined, while the charge wavefunction spreads over a larger number of charge states.
To understand the energy spectrum in this regime, we expand the Josephson potential around \(\phi=0\):

\begin{equation}
-E_J\cos\phi
\approx
-E_J+\frac{E_J}{2}\phi^2
-\frac{E_J}{24}\phi^4+\cdots.
\end{equation}

Keeping only the quadratic term, the Hamiltonian becomes

\begin{equation}
H\approx
4E_C(\hat n-n_g)^2
+\frac{E_J}{2}\hat\phi^2-E_J.
\end{equation}

This is the Hamiltonian of a harmonic oscillator, with an energy
spacing

\begin{equation}
\hbar\omega_p=\sqrt{8E_JE_C},
\end{equation}

where \(\omega_p\) is the plasma frequency of the circuit.
However, the Josephson potential is not exactly quadratic. The higher-order terms, beginning with the quartic term, introduce anharmonicity into the energy spectrum. This is essential for selectively addressing the lowest two energy levels as a qubit.

\begin{figure}[!ht]
    \centering
    \includegraphics[width=0.99\linewidth]{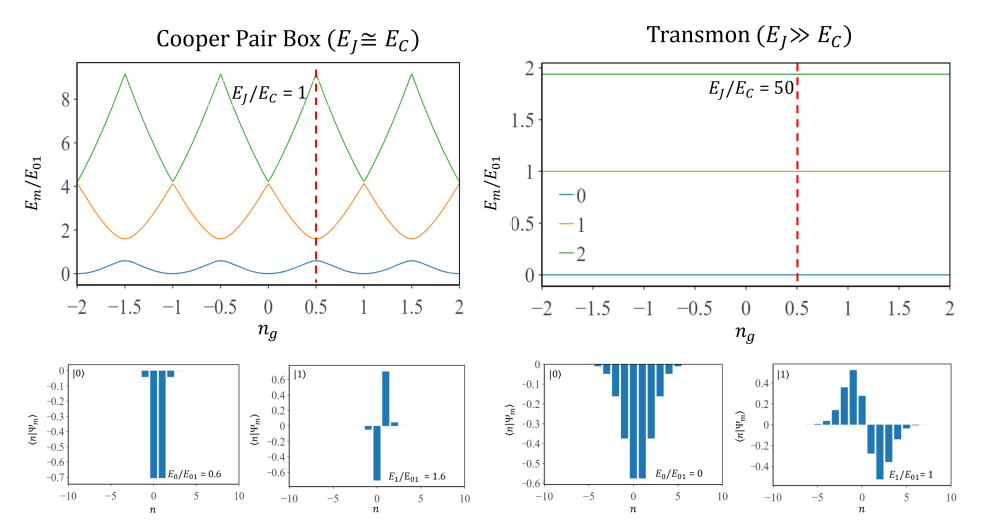}
    \caption{
    Comparison of the Cooper pair box and transmon regimes. The upper panels show the first three energy levels as a function of the offset charge \(n_g\), for \(E_J/E_C=1\) (left) and
    \(E_J/E_C=50\) (right). The dashed vertical line indicates the charge degeneracy point \(n_g=1/2\).
    The lower panels show the charge-basis amplitudes
    \(\langle n|\psi_m\rangle\) of the ground and first excited states at this point. In the Cooper pair box regime, the eigenstates
    have significant weight on a small number of charge states, whereas in the transmon regime they extend over many charge states. This spreading of the charge wavefunctions is associated with the reduced sensitivity of the transmon energy levels to offset-charge fluctuations.
    }
    \label{fig:CPB_transmon}
\end{figure}

For \(E_J/E_C\gg1\), the approximate energy levels are

\begin{equation}
E_m \approx
-E_J+\sqrt{8E_JE_C}\left(m+\frac{1}{2}\right)
-\frac{E_C}{12}(6m^2+6m+3),
\label{eq:transmon_energy_levels}
\end{equation}

where \(m=0,1,2,\ldots\) labels the energy levels. The transition frequency between the two lowest levels is therefore approximately

\begin{equation}
\hbar\omega_{01}
\approx \sqrt{8E_JE_C}-E_C,
\end{equation}

while the anharmonicity is

\begin{equation}
\alpha
=
(E_2-E_1)-(E_1-E_0)
\approx -E_C.
\end{equation}

Figure~\ref{fig:CPB_transmon} illustrates the transition from the charge-sensitive Cooper pair box regime to the transmon regime.
For \(E_J/E_C=1\), the energy levels depend strongly on the offset charge, and the eigenstates are concentrated over a relatively small
number of charge states. Increasing \(E_J/E_C\) to 50 makes the energy levels nearly independent of the offset charge, while the charge-basis wavefunctions spread over a much larger range of charge states.
Thus, the transmon design exploits an important trade-off. Increasing \(E_J/E_C\) suppresses the dependence of the energy levels on the offset charge exponentially, making the qubit much less sensitive to charge noise. At the same time, the anharmonicity decreases only algebraically and remains sufficiently large for selective qubit control. This is the central idea behind the transmon design \cite{Koch2007,Krantz2019}.

\subsubsection*{From the transmon to circuit QED}

The transmon is typically coupled to a microwave resonator, which provides a means to control and measure the qubit. The resonator can be understood as an electromagnetic harmonic oscillator, with quantised excitations known as photons. The transmon and resonator then form a coupled quantum system.
This architecture is known as \emph{circuit quantum electrodynamics}(circuit QED). The resonator is used to deliver microwave signals to the qubit and to measure its state through the response of the resonator. In a typical implementation, separate microwave connections provide qubit drive and resonator readout, while an additional flux-bias line can be used to tune the qubit frequency in designs employing a SQUID-based junction.
The transmon is particularly suitable for circuit QED because it combines reduced sensitivity to charge noise with appreciable electrical coupling to the resonator. The coupling between the
transmon and the quantised resonator mode provides the foundation for the Jaynes--Cummings description introduced in the next
section \cite{Koch2007,Ciani2025}.

\begin{figure}[!ht]
    \centering
    \includegraphics[width=\linewidth]{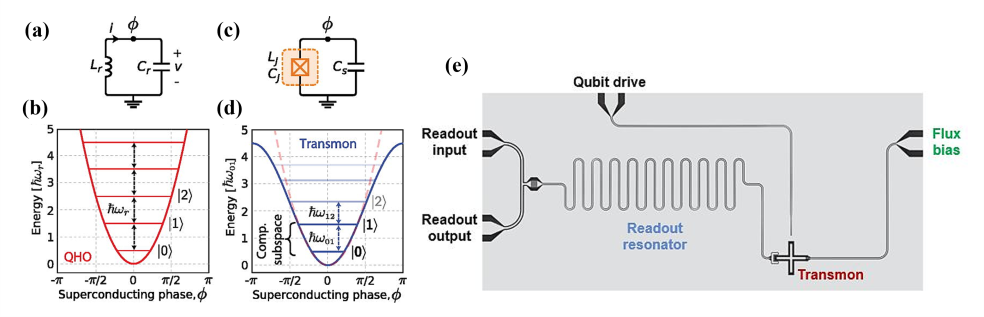}
    \caption{
    Circuit elements and energy-level structure of superconducting quantum circuits. (a) A linear LC oscillator, consisting of an inductance \(L_r\) and capacitance \(C_r\), with its flux
    coordinate \(\phi\) and voltage \(V\). (b) The corresponding harmonic-oscillator potential and equally spaced energy levels.
    (c) A Josephson junction, represented by its Josephson inductance \(L_J\) and junction capacitance \(C_J\), shunted by a
    capacitance \(C_s\). (d) The cosine potential of the Josephson junction and the resulting anharmonic energy spectrum. The
    lowest two levels define the computational subspace of the transmon. (e) Schematic of a circuit-QED architecture, showing a transmon coupled to a microwave readout resonator, together
    with the readout input/output, qubit-drive and flux-bias connections. 
    Adapted from Refs.~\cite{IEEE9789946,Krantz2019}.
    }
    \label{fig:transmon_circuit_qed}
\end{figure}

Figure~\ref{fig:transmon_circuit_qed}(a)--(d) highlights the essential role of the Josephson junction in superconducting quantum circuits. A linear LC circuit has equally spaced energy levels and therefore cannot, by itself, serve as a qubit. Replacing the linear inductance with a Josephson junction introduces a nonlinear cosine potential and makes the energy spectrum anharmonic. The lowest two levels can then be used as the computational states, while the higher levels remain accessible but are separated by different transition frequencies.
Figure~\ref{fig:transmon_circuit_qed}(e) illustrates how a transmon is incorporated into a circuit-QED architecture. The resonator provides a controllable electromagnetic mode coupled to the qubit. The interaction between these two quantum systems is the subject of the next section.

\subsection{Jaynes--Cummings Model}
\label{sec:Jaynes_Cummings}

Most modern superconducting quantum processors use transmon qubits. A transmon is typically coupled to a microwave resonator, which provides a quantised electromagnetic mode that can interact with the qubit. This architecture forms the basis of \emph{circuit quantum electrodynamics} (circuit QED). To understand the interaction between a transmon and a resonator, we first approximate the transmon as a two-level system, retaining only its ground state \(|g\rangle\) and first excited state \(|e\rangle\). The resonator, on the other hand, is described as a harmonic oscillator with equally spaced energy levels. Its annihilation and creation operators, \(a\) and \(a^\dagger\), satisfy
\begin{equation}
[a,a^\dagger]=1.
\end{equation}
The uncoupled qubit and resonator are described by the Hamiltonian
\begin{equation}
H_0 = \frac{\hbar\omega_a}{2}\sigma_z + \hbar\omega_c a^\dagger a,
\end{equation}
where \(\omega_a\) and \(\omega_c\) are the qubit and resonator angular frequencies, respectively. The Pauli operator \(\sigma_z\) distinguishes the two qubit states, while \(\sigma_+=|e\rangle\langle g|\) and \(\sigma_-=|g\rangle\langle e|\) are the qubit raising and lowering operators.

\subsubsection*{Qubit--resonator interaction}

In a typical circuit-QED implementation, the transmon is capacitively coupled to the microwave resonator. The interaction arises because the charge degree of freedom of the transmon couples to the voltage fluctuations of the resonator. When the transmon is restricted to its two lowest energy levels, the interaction can be expressed in the form
\begin{equation}
H_{\mathrm{int}} = \hbar g(a+a^\dagger)(\sigma_++\sigma_-),
\end{equation}
where \(g\) is the qubit--resonator coupling strength. Expanding this expression gives
\begin{equation}
H_{\mathrm{int}} = \hbar g\left(a\sigma_+ + a^\dagger\sigma_- + a\sigma_- + a^\dagger\sigma_+\right).
\end{equation}
The first two terms describe the exchange of excitations between the qubit and the resonator. For example, \(a\sigma_+\) annihilates a photon in the resonator while exciting the qubit, whereas \(a^\dagger\sigma_-\) creates a photon while de-exciting the qubit. The remaining two terms simultaneously create or annihilate a qubit excitation and a resonator photon. When the coupling is weak compared with the bare frequencies of the qubit and resonator, these terms oscillate rapidly and have a negligible effect on the dynamics. Neglecting them is known as the \emph{rotating-wave approximation} (RWA).

The resulting Hamiltonian is the Jaynes--Cummings Hamiltonian,
\begin{equation}
\boxed{
H_{\mathrm{JC}} = \frac{\hbar\omega_a}{2}\sigma_z + \hbar\omega_c a^\dagger a + \hbar g(a\sigma_+ + a^\dagger\sigma_-).
}
\label{eq:JC_Hamiltonian}
\end{equation}
This model describes coherent exchange of excitations between a two-level system and a quantised harmonic oscillator.

An important property of the Jaynes--Cummings Hamiltonian is that the total number of excitations is conserved. The excitation number operator is
\begin{equation}
\hat N = a^\dagger a+\sigma_+\sigma_-,
\end{equation}
and satisfies
\begin{equation}
[H_{\mathrm{JC}},\hat N]=0.
\end{equation}
Thus, an excitation can be transferred between the qubit and the resonator, but the total number of excitations remains unchanged.

\subsubsection*{Dressed states and vacuum Rabi splitting}

In the absence of coupling, the eigenstates of the combined system are product states of the form \(|g,n\rangle\) and \(|e,n\rangle\), where \(n\) denotes the number of photons in the resonator. The interaction couples the states \(|e,n\rangle\) and \(|g,n+1\rangle\), which belong to the same excitation manifold. In the basis \(\{|e,n\rangle,|g,n+1\rangle\}\), the Hamiltonian takes the matrix form
\begin{equation}
H_n = \hbar
\begin{pmatrix}
\omega_a/2+n\omega_c & g\sqrt{n+1}\\
g\sqrt{n+1} & -\omega_a/2+(n+1)\omega_c
\end{pmatrix}.
\end{equation}
Defining the detuning between the qubit and resonator as
\begin{equation}
\Delta=\omega_a-\omega_c,
\end{equation}
the eigenvalues of this matrix are
\begin{equation}
\boxed{
E_{n,\pm} = \hbar\omega_c\left(n+\frac{1}{2}\right) \pm \frac{\hbar}{2}\sqrt{\Delta^2+4g^2(n+1)}.
}
\label{eq:JC_eigenvalues}
\end{equation}
The corresponding eigenstates are coherent superpositions of the bare qubit and resonator states. These are called \emph{dressed states}.

At resonance, where \(\omega_a=\omega_c\) and hence \(\Delta=0\), the eigenstates become
\begin{equation}
|\pm,n\rangle = \frac{1}{\sqrt{2}}\left(|e,n\rangle \pm |g,n+1\rangle\right),
\end{equation}
with an energy splitting
\begin{equation}
\Delta E_n=2\hbar g\sqrt{n+1}.
\end{equation}
Even when the resonator is initially in its vacuum state, \(n=0\), the qubit and resonator interact and the two states \(|e,0\rangle\) and \(|g,1\rangle\) are split by \(2\hbar g\). This splitting is known as the \emph{vacuum Rabi splitting}. It demonstrates that the qubit interacts with the quantum fluctuations of the resonator even in the absence of real photons.

The Jaynes--Cummings model therefore provides a simple but powerful description of the interaction between a superconducting qubit and a microwave resonator. It explains coherent excitation exchange near resonance and the formation of dressed states, providing a foundation for understanding the dynamics of coupled qubit--resonator systems in circuit QED.

\section{Coupling Between Qubits}

A quantum processor requires more than individually controllable qubits. To perform quantum algorithms, the qubits must also interact with one another so that quantum information can be transferred between them and entangled states can be generated. The physical mechanism responsible for this interaction depends strongly on the quantum platform. In solid-state systems, common coupling mechanisms include exchange interaction, capacitive coupling, magnetic dipole--dipole interaction, and photon-mediated interaction.

In this section, we introduce the basic physical principles underlying these mechanisms and discuss how they are implemented in the different solid-state quantum platforms considered in this chapter.

\subsection{Exchange Interaction}

The exchange interaction arises from the overlap between the wavefunctions of two indistinguishable particles. For electrons, this interaction is fundamentally associated with the requirement that the total wavefunction must be antisymmetric under the exchange of the two particles, as required by the Pauli exclusion principle.

Consider two electrons localized in neighbouring quantum dots or donor sites. When the electrons are sufficiently close, their wavefunctions overlap, allowing them to tunnel between the two sites. The resulting electronic states depend on the relative orientation of their spins. The energy difference between the spin singlet and triplet states can be described using an effective spin Hamiltonian of the form

\begin{equation}
    \boxed{
    H_{\mathrm{ex}}=J\,\mathbf{S}_1\cdot\mathbf{S}_2,
    }
    \label{eq:exchange_hamiltonian}
\end{equation}

where $\mathbf{S}_1$ and $\mathbf{S}_2$ are the spin operators of the two electrons and $J$ is the exchange coupling strength. The sign and magnitude of $J$ depend on the details of the electronic wavefunctions and the underlying microscopic interactions.

For two spin-$1/2$ particles, the combined spin states consist of a singlet state,

\begin{equation}
    |S\rangle=\frac{1}{\sqrt{2}}
    \left(
    |\uparrow\downarrow\rangle-
    |\downarrow\uparrow\rangle
    \right),
\end{equation}

and three triplet states,

\begin{equation}
    \begin{aligned}
    |T_+\rangle&=|\uparrow\uparrow\rangle,\\
    |T_0\rangle&=\frac{1}{\sqrt{2}}
    \left(
    |\uparrow\downarrow\rangle+
    |\downarrow\uparrow\rangle
    \right),\\
    |T_-\rangle&=|\downarrow\downarrow\rangle.
    \end{aligned}
\end{equation}

The exchange Hamiltonian has different energies for the singlet and triplet states. Using

\begin{equation}
    \mathbf{S}_1\cdot\mathbf{S}_2
    =
    \frac{1}{2}
    \left[
    \mathbf{S}_{\mathrm{tot}}^2
    -
    \mathbf{S}_1^2
    -
    \mathbf{S}_2^2
    \right],
\end{equation}

we find

\begin{equation}
    E_S=-\frac{3J}{4},
    \qquad
    E_T=\frac{J}{4}.
\end{equation}

Thus, the exchange interaction lifts the degeneracy between the singlet and triplet states, producing an energy splitting of $J$. The exchange interaction can therefore be used to generate entanglement between two spins and forms the basis of two-qubit gate operations in many semiconductor spin-qubit architectures.

The coupling strength is strongly dependent on the spatial overlap between the electronic wavefunctions. Consequently, exchange coupling can be controlled by modifying the distance between neighbouring quantum dots, the tunnel barrier separating them, or the electrostatic potential that determines the electron wavefunctions. This provides an electrically controllable mechanism for coupling spin qubits.

\subsection{Capacitive Coupling}

Capacitive coupling arises from the electrostatic interaction between charges in two nearby circuits or quantum systems. Unlike exchange interaction, it does not require the electronic wavefunctions of the two systems to overlap. Instead, a change in the charge configuration of one system modifies the electrostatic potential experienced by the other.

Consider two electrical circuits containing capacitors with charges $Q_1$ and $Q_2$. When the circuits are coupled capacitively, the electrostatic energy depends on the charge configuration of both circuits. In general, the energy can be expressed using a capacitance matrix,

\begin{equation}
    U=\frac{1}{2}
    \begin{pmatrix}
    Q_1 & Q_2
    \end{pmatrix}
    \mathbf{C}^{-1}
    \begin{pmatrix}
    Q_1\\
    Q_2
    \end{pmatrix},
\end{equation}

where $\mathbf{C}$ is the capacitance matrix describing the coupled circuit. The off-diagonal elements of $\mathbf{C}^{-1}$ give rise to an interaction term involving both charges.

In superconducting quantum circuits, it is convenient to express the charge on each circuit element in terms of the number of Cooper pairs, $n_i=Q_i/(2e)$. The interaction Hamiltonian can then be written in the form

\begin{equation}
    \boxed{
    H_{\mathrm{cap}}=4E_{C,12}\hat{n}_1\hat{n}_2,
    }
    \label{eq:capacitive_coupling_hamiltonian}
\end{equation}

where $\hat{n}_1$ and $\hat{n}_2$ are the Cooper-pair number operators of the two circuits and $E_{C,12}$ is the effective coupling energy determined by the circuit capacitances.

Capacitive coupling is particularly useful because it can be engineered through the geometry of the circuit. Increasing the coupling capacitance or reducing the separation between the coupled conductors generally increases the interaction strength. In superconducting circuits, capacitive coupling can be used to transfer excitations between qubits and to implement entangling quantum gates.

A similar physical mechanism operates in semiconductor quantum dots. The charge distribution of an electron confined in one quantum dot modifies the electrostatic potential of a neighbouring dot. This produces an interaction between the two dots, which can be used to couple their quantum states. In spin-based quantum dots, the interaction is often mediated through the charge degree of freedom, with the spin states coupled to charge configurations through spin-dependent processes.

\subsection{Coupling Mechanisms in Different Quantum Platforms}

\paragraph{Deep defects: NV centres in diamond.}

The electronic spins of two NV centres can interact through the magnetic dipole--dipole interaction. For two spins separated by a distance $r$, the interaction strength decreases approximately as $r^{-3}$. Direct magnetic coupling can therefore be significant when the NV centres are sufficiently close to one another.

However, precise placement of multiple NV centres with high yield and with sufficiently good spin properties remains experimentally challenging. For quantum information processing involving spatially separated NV centres, photon-mediated coupling is therefore particularly attractive.

The spin state of an NV centre can be correlated with the properties of an emitted photon. Photons emitted from two spatially separated NV centres can be made to interfere, and detection of the photons can herald entanglement between the two electron spins. Such schemes provide a route to connecting distant NV centres through optical channels and form an important basis for quantum-network architectures.

\paragraph{Shallow donors.}

For shallow donor spins, such as phosphorus donors in silicon, exchange interaction provides a natural mechanism for coupling neighbouring electron spins. When donor electrons are sufficiently close, their wavefunctions overlap and the exchange coupling can become appreciable. The interaction strength is highly sensitive to the donor separation and can, in principle, be controlled by electrostatic gates that modify the electronic wavefunctions.

Magnetic dipole--dipole interaction also couples donor electron spins. Although generally weaker than exchange coupling at short distances, it acts over longer distances and does not require wavefunction overlap. These interactions can influence the dynamics of donor-spin ensembles and can also be relevant for coupling individual spins.

\paragraph{Quantum dots.}

In semiconductor quantum dots, exchange interaction is one of the principal mechanisms used to couple electron-spin qubits. In gate-defined quantum dots, the coupling can be controlled electrically by modifying the tunnel barrier between neighbouring dots. This allows the exchange interaction to be switched or tuned during quantum gate operations.

Capacitive coupling provides another important mechanism. The electrostatic interaction between neighbouring quantum dots can be used to couple their charge states. In spin-qubit architectures, this interaction can be combined with spin-dependent charge configurations to implement two-qubit operations. The ability to control both tunnelling and electrostatic interactions using gate voltages makes quantum dots particularly attractive for electrically controlled quantum processors.

\paragraph{Superconducting transmons.}

In superconducting quantum circuits, transmons are commonly coupled through capacitors or microwave resonators. Direct capacitive coupling produces an interaction between the charge degrees of freedom of neighbouring transmons. In an appropriate regime, this interaction enables the exchange of excitations between the qubits and can be used to implement entangling gates.

Alternatively, two transmons can be coupled through a common microwave resonator. In this architecture, the resonator mediates an effective interaction between the qubits, even when they are not directly connected. The interaction can arise through virtual photon exchange and is an important feature of circuit quantum electrodynamics.

Modern superconducting processors also employ tunable couplers, which are additional circuit elements designed to control the effective interaction between qubits. These allow the coupling to be increased during a gate operation and reduced when the qubits are idle, helping suppress unwanted interactions.

\section{Challenges in Solid-State Quantum Platforms}
Although solid-state qubits offer the possibility of compact, scalable, and highly controllable quantum devices, each platform presents its own set of challenges. These arise from the difficulty of fabricating identical qubits, maintaining quantum coherence, controlling interactions between qubits, and scaling up the hardware without compromising performance.

\subsection*{Defect-Based Qubits: Deep and Shallow Defects}
Defect-based qubits, such as NV centres in diamond and shallow donors in silicon, offer excellent coherence properties and the possibility of coupling electronic spins to long-lived nuclear spins. However, several challenges remain.

\begin{itemize}
    \item \textbf{Controlled placement and coupling:} The position of a defect within a host material plays an important role in determining its properties and interactions with other spins. For example, the depth of a near-surface NV centre determines its distance from external spins or magnetic sources, thereby influencing the spatial resolution and sensitivity of a quantum sensor. Similarly, the spatial separation between defects determines the strength of their mutual interactions. Magnetic dipole-dipole interactions decrease rapidly with distance, while exchange interactions, which require wavefunction overlap, are even more sensitive to the relative positions of the defects. Consequently, precise and reproducible control over the depth and lateral placement of individual defects is essential, but remains experimentally challenging. Engineering sufficiently strong and controllable interactions between spatially separated defects is therefore a major challenge for scaling up defect-based quantum processors.

    \item \textbf{Nuclear spins in the host material:} Nuclear spins can be both beneficial and detrimental. They can serve as long-lived quantum memories and ancillae for quantum information processing. However, the surrounding nuclear spin bath can also cause fluctuations in the local magnetic field, resulting in decoherence of the electronic spin. Isotopic purification can reduce these interactions, but achieving sufficiently pure materials is technically demanding and may not be feasible for all host materials or fabrication processes.

    \item \textbf{Surface-related effects:} Shallow defects are particularly sensitive to surface imperfections, dangling bonds, charge fluctuations, and paramagnetic impurities. These can reduce spin coherence and stability. Surface treatment and passivation are therefore important for improving the performance of near-surface defects.
\end{itemize}

For optically active defects, such as NV centres, photon-mediated interactions provide an alternative to direct spin-spin coupling. This approach is particularly attractive for coupling defects located in different regions of a device or even in separate quantum processors. However, photon collection efficiency, optical indistinguishability, and the probabilistic nature of remote entanglement generation remain important limitations.

\subsection*{Quantum Dots}
Quantum dots provide a promising platform for quantum information processing because their electronic and spin states can be controlled using gate voltages and microwave fields. However, scaling these devices presents several challenges.

\begin{itemize}
    \item \textbf{Fabrication and reproducibility:} Fabricating large arrays of quantum dots with sufficiently uniform properties is difficult. Variations in dot size, confinement potential, disorder, and interface quality can lead to differences in qubit frequencies and coupling strengths. Silicon-based quantum dots have an advantage in this regard because of the compatibility of silicon processing with established semiconductor fabrication technologies. Nevertheless, scaling up fabrication while maintaining the required device quality remains challenging.

    \item \textbf{Control and connectivity:} Quantum-dot devices require electrostatic gates to define the dots, control their occupation, tune tunnel barriers, and manipulate interactions between neighbouring qubits. As the number of qubits increases, the number of control electrodes and associated wiring also increases. Individual microwave control may require additional transmission lines, while magnetic-field gradients are often employed to distinguish and selectively address neighbouring spins.

    \item \textbf{Charge noise and coherence:} Fluctuations in the electrostatic environment can modify the energy levels of quantum dots and affect their exchange coupling. This charge noise can lead to fluctuations in qubit frequencies and interaction strengths, thereby limiting coherence and gate fidelity.

\end{itemize}

Thus, although quantum dots offer excellent compatibility with semiconductor technology, the development of large arrays with uniform properties, reliable connectivity, and individual control remains a major engineering challenge.

\subsection*{Superconducting Qubits}
Superconducting circuits are among the most advanced platforms for quantum information processing, with high-fidelity gates and sophisticated control techniques. However, their scalability is limited by several materials and engineering challenges.

\begin{itemize}
    \item \textbf{Material defects and decoherence:} Defects in dielectric materials, particularly two-level systems (TLSs) associated with amorphous oxides and interfaces, can interact with the qubit and absorb energy from the circuit. These interactions lead to energy relaxation and dephasing. Improving material quality, reducing dielectric losses, and developing alternative fabrication techniques are therefore important research directions. Materials such as tantalum have attracted considerable interest because of their potential to reduce losses and improve coherence.

    \item \textbf{Device size and wiring:} Superconducting qubits are relatively large compared with atomic-scale spin qubits. In addition, each qubit requires control and readout circuitry, including microwave lines, flux-control lines, and resonators. The available space inside a dilution refrigerator and the heat generated by control electronics and wiring impose significant constraints on the number of qubits that can be accommodated and operated simultaneously.

    \item \textbf{Scaling connectivity:} Large quantum processors require controllable interactions between qubits while avoiding unwanted coupling. Direct coupling, resonator-mediated coupling, and tunable couplers provide different approaches to achieving this, but designing increasingly complex circuits while maintaining high gate fidelities is challenging.

    \item \textbf{Interconnecting quantum processors:} An alternative to placing all qubits within a single dilution refrigerator is to connect multiple quantum processors. This requires transferring quantum information between different physical systems, often through microwave-to-optical quantum transducers. However, such interfaces are still under development, and losses and imperfect conversion can significantly reduce the fidelity of quantum information transfer.
\end{itemize}

The development of superconducting quantum processors therefore requires simultaneous advances in materials, circuit design, fabrication, control electronics, cryogenic engineering, and quantum interconnects.

\chapter{Protocols \& Algorithms}

\section{Readout \& Spectroscopy}
An essential aspect of quantum technologies is the ability to prepare, manipulate and measure quantum states. While control protocols allow us to manipulate quantum systems, readout techniques provide access to their internal states and dynamical properties through measurable physical quantities. Depending on the system, this may involve detecting emitted photons, measuring electrical currents, monitoring charge configurations or probing microwave transmission through a resonator. Spectroscopic techniques further allow us to investigate energy-level structures, identify transitions and characterise interactions within quantum systems. In this section, we discuss several widely used approaches to quantum measurement and spectroscopy, highlighting their underlying physical principles and applications.

\subsection{Photon Counting and Single-Photon Purity}
Fluorescence is one of the most widely used techniques for detecting and probing individual quantum systems. When a quantum emitter is optically excited, it can relax to a lower-energy state by emitting a photon. Detecting these photons provides information about the emitter, including its spatial location, internal quantum state and dynamical properties. Photon-counting techniques allow individual detection events to be registered and the statistical properties of emitted light to be investigated.
A typical photon-counting experiment employs a single-photon detector, such as an avalanche photodiode (APD), which generates an electrical pulse whenever a photon is detected. Recording the arrival times of these pulses allows one to measure the photon count rate and correlations between successive detection events.
An important example is optically detected magnetic resonance (ODMR) of nitrogen-vacancy (NV) centres in diamond. The fluorescence intensity of an NV centre depends on its electronic spin state. By sweeping the frequency of an applied microwave field while monitoring the fluorescence, one can identify resonant spin transitions as changes in the photon count rate. This provides a means of probing spin states through optical measurements.
\begin{figure}[h!]
    \centering
    \includegraphics[width=0.75\linewidth]{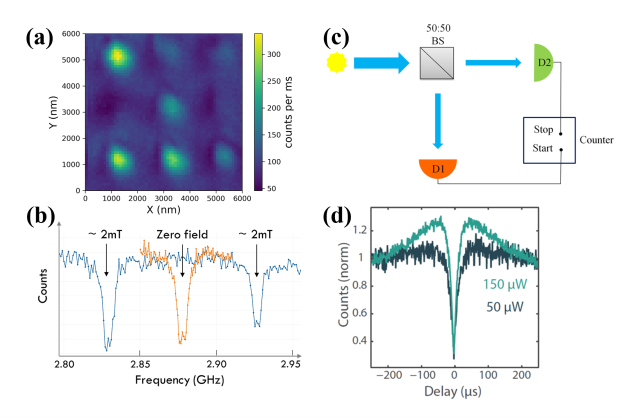}
    \caption{(a) Fluorescence image of individual near-surface NV centres in a patterned diamond substrate. (b) Optically detected magnetic resonance (ODMR) spectrum of a single NV centre. (c) Schematic of a Hanbury Brown and Twiss (HBT) interferometer used to measure photon correlations. (d) Second-order correlation function $g^{(2)}(\tau)$ measured from a single NV centre at two different laser excitation powers. Adapted from Refs.~\cite{wise2021could,donaldson2024nuclear}.}
    \label{fig:photon_counting}
\end{figure}
\subsubsection{Photon Antibunching and Autocorrelation}
The statistical properties of emitted light can be studied by measuring correlations between photon detection events. The second-order intensity autocorrelation function is defined as
\[
g^{(2)}(\tau)=
\frac{\langle I(t)I(t+\tau)\rangle}
{\langle I(t)\rangle^2},
\]
where $I(t)$ is the instantaneous intensity and $\tau$ is the time delay between two measurements. For stationary light, the correlation function depends only on the time difference $\tau$.
The function $g^{(2)}(\tau)$ can be measured using a Hanbury Brown and Twiss (HBT) interferometer. In this arrangement, the emitted light is divided equally between two single-photon detectors using a 50:50 beam splitter. The arrival times of photons at the two detectors are recorded, and a histogram of the time differences between detection events is constructed. After normalisation, this histogram gives the second-order correlation function.
The value of the correlation function at zero delay provides important information about the photon statistics. For classical light, $g^{(2)}(0)\geq 1$. A coherent laser field exhibits Poissonian photon statistics, for which $g^{(2)}(0)=1$, whereas thermal light exhibits photon bunching, with $g^{(2)}(0)=2$. In contrast, a single-photon emitter exhibits photon antibunching, characterised by
\[
g^{(2)}(0)<1.
\]
The physical origin of antibunching can be understood by considering an ideal two-level emitter. After emitting a photon, the emitter returns to its ground state and must be excited again before it can emit another photon. Consequently, the probability of detecting another photon immediately after an emission event is suppressed. For an ideal single-photon emitter, this results in
\[
g^{(2)}(0)=0.
\]
In practice, the commonly used criterion for identifying a single-photon emitter is $g^{(2)}(0)<0.5$. This criterion is particularly useful for distinguishing a single emitter from multiple independent emitters, although background fluorescence and the relative brightness of different emitters must be taken into account~\cite{fishman2023photon}.

Single-photon emitters are important not only for quantum sensing but also for quantum communication and quantum information processing. In quantum communication, photons provide an attractive means of transmitting quantum information over optical channels, while solid-state quantum emitters can act as stationary quantum nodes that generate photons entangled with their internal quantum states. Such spin--photon interfaces enable the generation of remote entanglement between spatially separated quantum systems, providing an essential building block for quantum networks. Nitrogen-vacancy centres in diamond, for example, have been used to demonstrate entanglement between distant electron spins through the interference and detection of photons emitted by the two centres.

Single-photon emitters can also play a role in quantum computation. Photons are particularly suitable for carrying quantum information between different quantum processors, enabling distributed quantum computing architectures in which separate processors are connected through photonic channels. Furthermore, photons themselves can serve as qubits in photonic quantum computing, where quantum operations are implemented using optical elements, photon interference, and photon detection. The generation of photons with high purity, indistinguishability, and collection efficiency is therefore an important requirement for many quantum communication and photonic quantum information protocols. Although these applications are beyond the scope of this course, they illustrate the broader significance of single-photon emitters in quantum technologies.

\paragraph{Two-level emitter model.}
The temporal evolution of the autocorrelation function can also provide information about the excitation and emission dynamics of an emitter. Consider an ideal two-level system with a ground state $|g\rangle$ and an excited state $|e\rangle$. Let $r$ denote the optical excitation rate from $|g\rangle$ to $|e\rangle$, and let $\gamma$ denote the spontaneous emission rate from $|e\rangle$ to $|g\rangle$.
If $P_e(t)$ is the excited-state population, its evolution under continuous excitation is described by the rate equation
\[
\frac{dP_e}{dt}=r(1-P_e)-\gamma P_e.
\]
The steady-state excited-state population is therefore
\[
P_e^{\mathrm{ss}}=\frac{r}{r+\gamma}.
\]
Immediately after a photon emission event, the emitter is known to be in its ground state, so that $P_e(0)=0$. Solving the rate equation with this initial condition gives
\[
P_e(\tau)=\frac{r}{r+\gamma}
\left[1-e^{-(r+\gamma)\tau}\right].
\]
Since the fluorescence intensity is proportional to the excited-state population, the normalized autocorrelation function is
\[
\boxed{
g^{(2)}(\tau)=1-e^{-(r+\gamma)|\tau|}
}.
\]
This expression describes the recovery of the photon correlation function following an emission event. At zero delay, $g^{(2)}(0)=0$, indicating perfect antibunching, while at long delays, $g^{(2)}(\tau)\rightarrow 1$, indicating that successive photon detection events become uncorrelated. The characteristic recovery time is
\[
\tau_c=\frac{1}{r+\gamma}.
\]
Thus, increasing the excitation rate makes the antibunching dip narrower. Measuring the autocorrelation function at different excitation powers can therefore provide information about the excitation and spontaneous emission rates of the emitter.
The two-level model provides a useful starting point for understanding photon correlations. Real quantum emitters, however, may possess additional metastable or shelving states, leading to more complicated correlation functions containing multiple characteristic timescales. Such measurements can therefore reveal information about the internal level structure and optical dynamics that may not be accessible through conventional fluorescence spectroscopy~\cite{fishman2023photon}.

\subsection{Resonant Excitation and Photocurrent Detection}
Resonant optical excitation provides a means of selectively addressing transitions between quantum states. When the frequency of incident light is tuned to an optical transition, the excitation probability depends not only on the frequency but also on the polarization of the light. This dependence arises from the dipole selection rules, which are determined by the symmetry and angular-momentum properties of the initial and final states. Maintaining a well-defined polarization at the sample is therefore essential for selectively exciting particular transitions.
An interesting example is provided by donor-bound excitons ($D^0X$) in silicon. A donor-bound exciton consists of a donor-bound electron and an electron-hole pair bound to the donor through Coulomb interactions. Optical excitation of a phosphorus donor can create such an excited state. The exciton can subsequently decay through an Auger process, in which its recombination energy ionises the donor. This process changes the electrical conductivity of the device and provides a means of detecting the optical transition through photocurrent measurements.
The optical transitions of donor-bound excitons involve different angular-momentum states, including heavy-hole and light-hole states. Consequently, the transition strengths depend on the polarization of the incident light. By rotating the linear polarization with respect to the device axes, different transitions can be selectively enhanced or suppressed. This provides a way to investigate the optical selection rules through electrical measurements rather than fluorescence detection.
\begin{figure}[h!]
    \centering
    \includegraphics[width=0.95\linewidth]{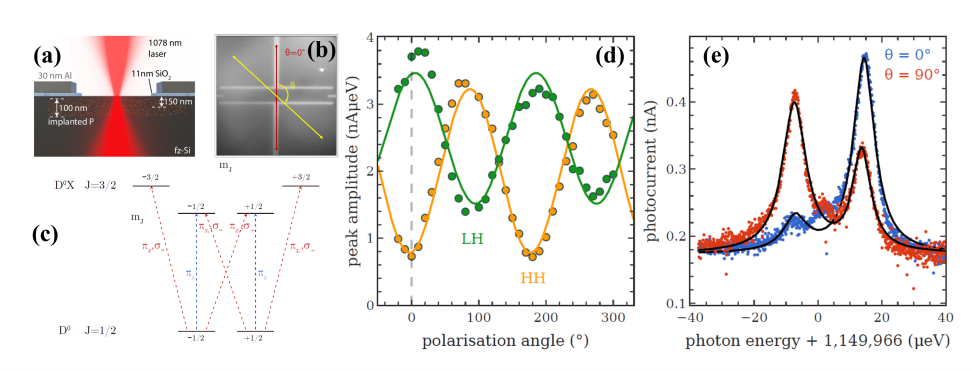}
    \caption{(a) Schematic illustration of the device geometry and material composition. (b) Rotation of the linear polarization with respect to the device axes, with $\theta=0^\circ$ corresponding to $\pi_z$ and $\theta=90^\circ$ to $\pi_y$. (c) Energy-level diagram of the donor-bound exciton ($D^0X$), illustrating the polarization-dependent optical selection rules for light propagating along the $\hat{x}$ direction. (d) Polarization dependence of the heavy-hole (HH) and light-hole (LH) photocurrent amplitudes. (e) Photocurrent spectra measured at the two orthogonal polarization angles, $\theta=0^\circ$ and $90^\circ$. Adapted from Refs.~\cite{conti2024donorbound,conti2024photoconductive}.}
    \label{fig:photocurrent}
\end{figure}
Figure~\ref{fig:photocurrent} illustrates how polarization-dependent optical selection rules can be investigated using direct photocurrent measurements. In particular, the relative amplitudes of the heavy-hole and light-hole transitions vary with the polarization angle, while the corresponding spectral features can be resolved in the photocurrent spectrum. Such measurements provide a useful approach to investigating optical transitions and their dependence on the local environment, including strain in semiconductor devices. They also demonstrate how optical excitation can be combined with electrical detection to probe quantum systems.

\subsection{Lock-in Detection and I-Q Plane}
Photocurrent signals in semiconductor devices can be very small and are often accompanied by background currents, electrical noise and slow fluctuations in the measurement system. Lock-in detection provides an effective means of improving the signal-to-noise ratio by selectively measuring the component of the signal that oscillates at a known reference frequency.
In a typical measurement, the intensity of the incident laser is periodically modulated, for example, using an optical chopper or an amplitude-modulated laser source. The resulting photocurrent is therefore modulated at the same frequency. The current is converted into a voltage using a current preamplifier and supplied to a lock-in amplifier, which compares the measured signal with a reference signal at the modulation frequency. By extracting the component of the signal that is oscillating synchronously with the reference, contributions from noise at other frequencies and slowly varying background signals can be strongly suppressed.

To understand the principle, consider a photocurrent of the form
\[
I(t)=I_0\cos(\omega_m t+\phi)+n(t),
\]
where $I_0$ is the photocurrent amplitude, $\omega_m$ is the modulation frequency, $\phi$ is the phase relative to the reference signal, and $n(t)$ represents noise and unwanted background contributions. The lock-in amplifier compares the measured signal with two reference signals at the modulation frequency, one proportional to $\cos(\omega_m t)$ and the other to $\sin(\omega_m t)$. These two references are mutually orthogonal, differing in phase by $90^\circ$. Multiplication by each reference followed by low-pass filtering removes the rapidly oscillating components, leaving the in-phase and quadrature outputs:
\[
V_I=\frac{I_0}{2}\cos\phi,
\qquad
V_Q=\frac{I_0}{2}\sin\phi,
\]
assuming unit reference amplitudes and a sinusoidal signal. The factors of $1/2$ arise from averaging the product of two sinusoidal signals over many cycles. The two outputs can be combined to recover the signal amplitude and phase:
\[
I_0=2\sqrt{V_I^2+V_Q^2},
\qquad
\phi=\tan^{-1}\left(\frac{V_Q}{V_I}\right).
\]
In practice, the phase is evaluated using the two-argument arctangent to obtain the correct quadrant.
The physical meaning of these two components becomes clearer through a geometrical representation. Consider a two-dimensional plane with $V_I$ and $V_Q$ as its Cartesian axes. The measured signal can then be represented by a vector whose projections along the two axes are the in-phase and quadrature components, respectively. The length of this vector determines the signal amplitude, while its angular position determines the phase relative to the reference signal. Thus, even if the signal amplitude remains unchanged, a change in phase causes the vector to rotate in this plane. Similarly, an amplitude change modifies its length. This representation is commonly referred to as the \textbf{I-Q plane} or \textbf{quadrature plane}.
The same principle is used in radio-frequency (RF) and microwave measurements, where an IQ mixer compares an incoming signal with a local oscillator (LO) to extract its in-phase and quadrature components. The two outputs together provide a complete description of the amplitude and phase of the signal within the measurement bandwidth. The averaging process rejects contributions that are not correlated with the reference frequency, thereby improving the signal-to-noise ratio. The measurement bandwidth is determined by the lock-in time constant and the choice of low-pass filter. A longer integration time provides stronger noise suppression but reduces the measurement bandwidth. Lock-in detection is therefore widely used in optical spectroscopy and photocurrent measurements, particularly when weak signals need to be resolved in the presence of substantial background noise.

\subsubsection*{Connection to Quantum Phase Space}

The two-quadrature representation also has a direct connection to the quantum description of electromagnetic fields. A single mode of the electromagnetic field can be treated as a quantum harmonic oscillator, described by the annihilation and creation operators $\hat a$ and $\hat a^\dagger$. We define two dimensionless quadrature operators as
\begin{equation}
\hat X=\frac{1}{\sqrt{2}}(\hat a+\hat a^\dagger),\qquad
\hat P=\frac{1}{i\sqrt{2}}(\hat a-\hat a^\dagger).
\end{equation}
These operators satisfy the commutation relation
\begin{equation}
[\hat X,\hat P]=i,
\end{equation}
and therefore obey the uncertainty relation
\begin{equation}
\Delta X\Delta P\geq\frac{1}{2}.
\end{equation}
The two quadratures play roles analogous to position and momentum in classical phase space. A quantum state can consequently be represented in a two-dimensional phase-space picture, with its two axes corresponding to the expectation values of $\hat X$ and $\hat P$.

\begin{figure}[ht]
    \centering
    \includegraphics[width=0.75\textwidth]{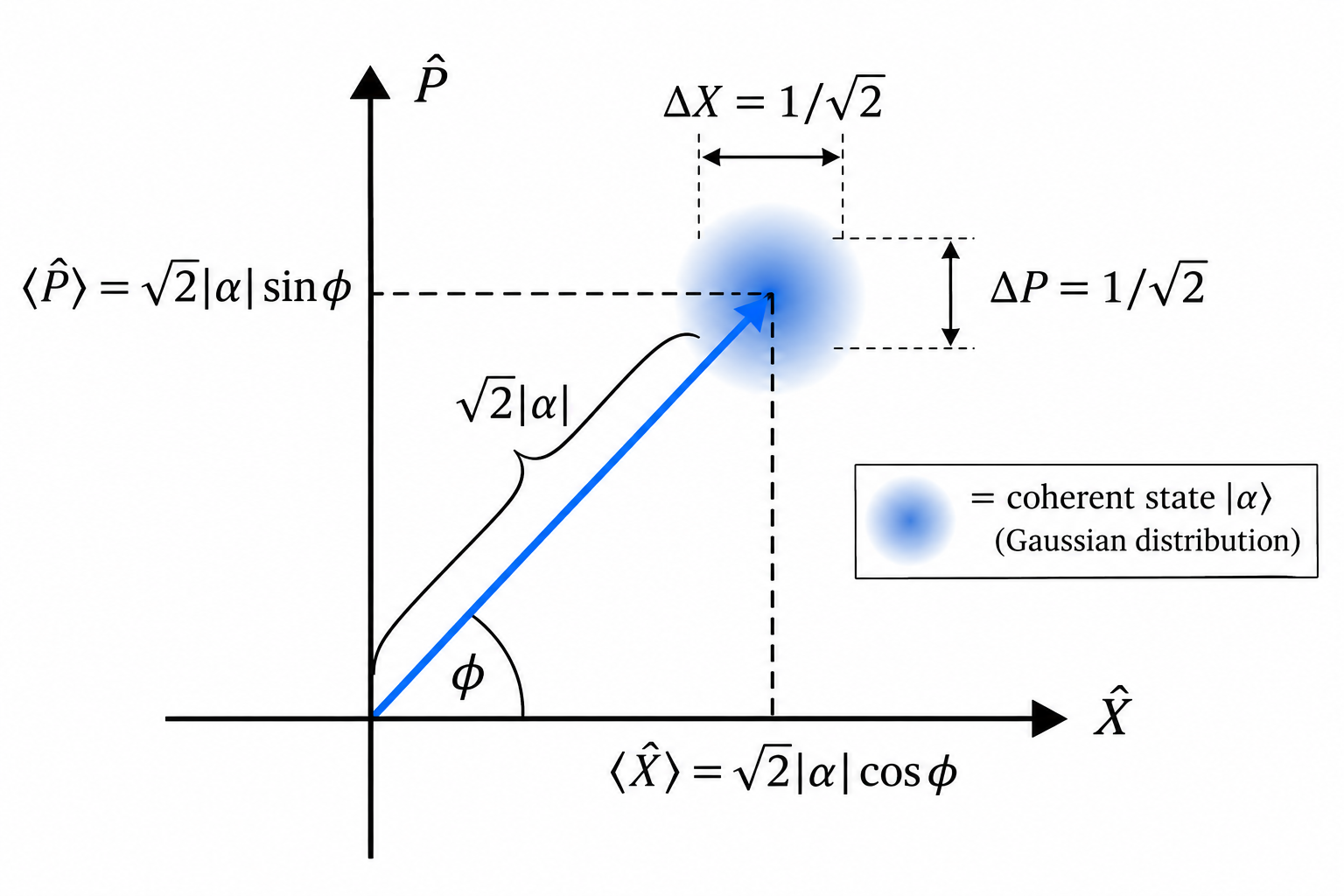}
    \caption{Phase-space representation of a coherent state $|\alpha\rangle$, where $\alpha=|\alpha|e^{i\phi}$. The blue vector represents the complex amplitude in the two-quadrature plane, with length $\sqrt{2}|\alpha|$ and phase $\phi$. Its projections onto the $\hat X$ and $\hat P$ axes give the expectation values $\langle\hat X\rangle=\sqrt{2}|\alpha|\cos\phi$ and $\langle\hat P\rangle=\sqrt{2}|\alpha|\sin\phi$. The shaded circular region schematically represents the Gaussian quantum fluctuations of the coherent state, with equal uncertainties $\Delta X=\Delta P=1/\sqrt{2}$.}
    \label{fig:coherent_state_phase_space}
\end{figure}

An especially important class of quantum states in this representation is the family of coherent states. These states provide the closest quantum-mechanical analogue of a classical oscillating field and are therefore particularly useful for describing electromagnetic radiation generated by conventional microwave sources and lasers. A coherent state $|\alpha\rangle$ is defined as an eigenstate of the annihilation operator:
\begin{equation}
\hat a|\alpha\rangle=\alpha|\alpha\rangle,
\end{equation}
where $\alpha$ is a complex number. The real and imaginary parts of $\alpha$ determine the expectation values of the two quadratures:
\begin{equation}
\langle\hat X\rangle=\sqrt{2}\,\mathrm{Re}(\alpha),\qquad
\langle\hat P\rangle=\sqrt{2}\,\mathrm{Im}(\alpha).
\end{equation}
Writing $\alpha=|\alpha|e^{i\phi}$, these expressions become
\begin{equation}
\langle\hat X\rangle=\sqrt{2}|\alpha|\cos\phi,\qquad
\langle\hat P\rangle=\sqrt{2}|\alpha|\sin\phi.
\end{equation}
Thus, a coherent state can be represented in phase space by a point whose coordinates are determined by the amplitude $|\alpha|$ and phase $\phi$ of the corresponding classical field. This is illustrated in Fig.~\ref{fig:coherent_state_phase_space}, where the blue vector represents the complex amplitude in the two-quadrature plane. Its projections onto the $\hat X$ and $\hat P$ axes give the corresponding expectation values.

Unlike a classical field, however, a coherent state also exhibits quantum fluctuations. These fluctuations are equally distributed between the two quadratures, with
\begin{equation}
\Delta X=\Delta P=\frac{1}{\sqrt{2}},
\end{equation}
corresponding to the minimum uncertainty allowed by quantum mechanics. In phase space, the coherent state is therefore represented by a Gaussian distribution centred at $(\langle\hat X\rangle,\langle\hat P\rangle)$, as indicated schematically by the shaded circular region in Fig.~\ref{fig:coherent_state_phase_space}. The circular shape reflects the equal uncertainties in the two quadratures.

The relevance of this connection to experimental measurements is that the classical $I$ and $Q$ components are closely related to the two quadratures of a quantum electromagnetic field. In conventional microwave measurements, the measured $I$ and $Q$ signals describe the amplitude and phase of the applied or reflected field. When the field is treated quantum mechanically, these quantities are associated with the expectation values of the corresponding quadrature operators. Quantum mechanics, however, also accounts for fluctuations around these mean values, which become important when dealing with weak microwave fields and quantum-limited measurements. This connection forms the basis of several quantum-optical measurement techniques, including homodyne and heterodyne detection.

\subsection{Single-Electron Transistor (SET)}
A single-electron transistor (SET) is an extremely sensitive charge detector that can be used to measure the occupation of small electronic systems. It is particularly useful in semiconductor quantum devices, where the charge state of a quantum dot or a localized electron can provide information about the state of the system.
An SET consists of a small conducting island connected to source and drain electrodes through two tunnel junctions. A nearby gate electrode is capacitively coupled to the island and controls its electrostatic potential. Since the island has a very small capacitance, adding a single electron requires a finite charging energy,
\[
E_C=\frac{e^2}{2C_\Sigma},
\]
where $C_\Sigma$ is the total capacitance of the island. When the charging energy is sufficiently large compared with the thermal energy, $E_C\gg k_BT$, electron transport can be suppressed at low bias due to Coulomb blockade. By tuning the gate voltage, successive charge states can be brought into degeneracy, allowing electrons to tunnel through the island. Consequently, the source-drain current becomes strongly dependent on the gate voltage.
An important application of an SET is charge sensing. When an electron is added to a nearby quantum dot or electronic system, its electrostatic field changes the potential of the SET island through capacitive coupling. This shifts the SET conductance, allowing individual electron charging events to be detected without requiring electrons to tunnel directly into the SET. Such measurements provide a powerful means of resolving discrete charge states and monitoring the occupation of electronic energy levels.
\begin{figure}[h!]
    \centering
    \includegraphics[width=0.7\linewidth]{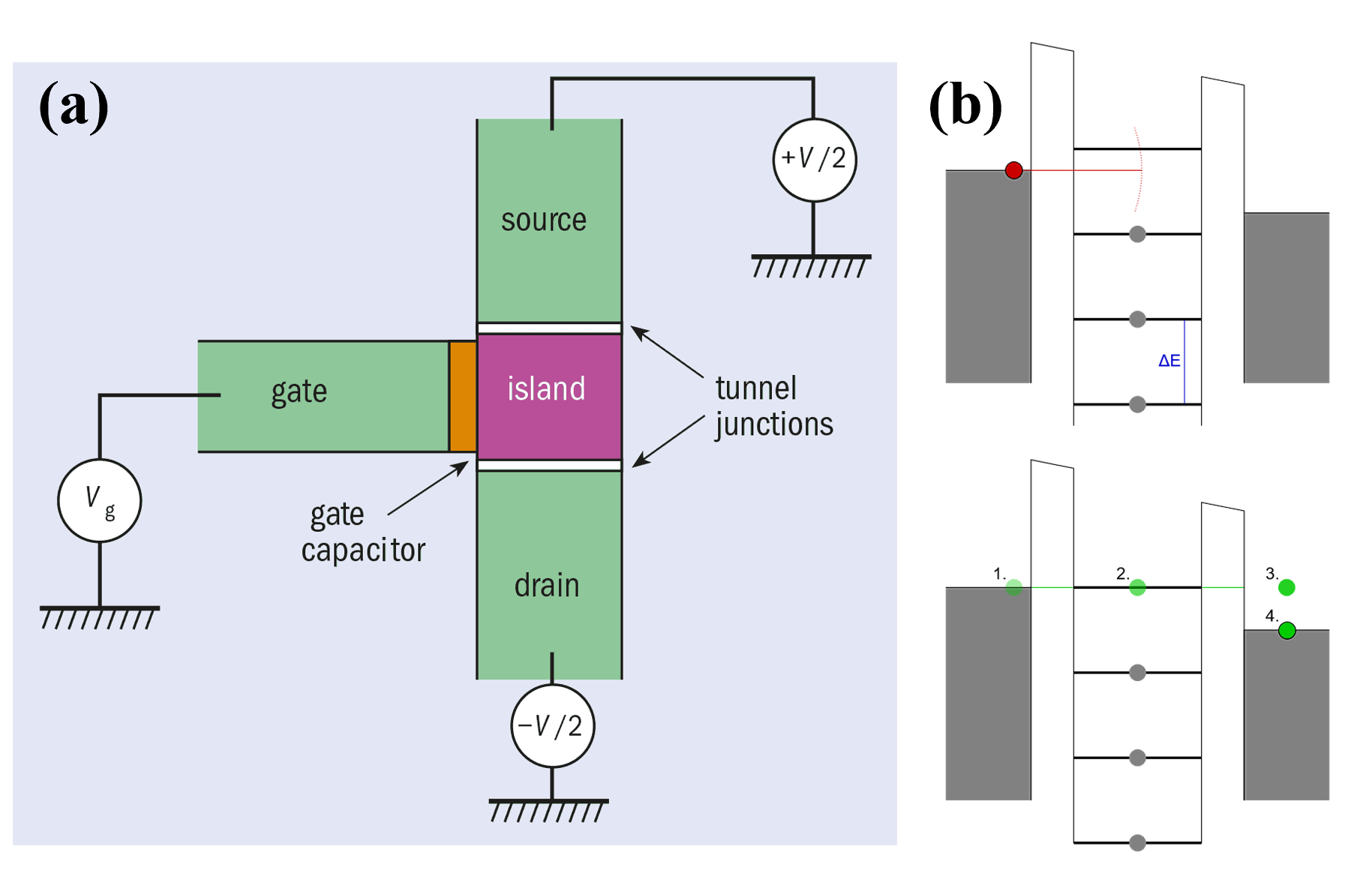}
    \caption{(a) Schematic of a single-electron transistor showing the source, drain, conducting island, tunnel junctions and capacitive gate coupling. (b) Illustration of the use of an SET for detecting the occupation of discrete electronic levels.}
    \label{fig:set}
\end{figure}
The high charge sensitivity of SETs makes them useful for readout of semiconductor quantum dots, charge qubits and other nanoscale electronic systems. In particular, they provide a means of converting changes in the occupation of a quantum system into measurable changes in electrical current.

Interestingly, an SET can serve not only as a sensitive charge detector but also as a qubit itself. In this case, two charge configurations of the conducting island, differing by a single electron, form the logical states $|0\rangle$ and $|1\rangle$. Quantum tunnelling between these charge states provides the coupling required to manipulate the qubit, while the SET conductance can be used to read out its state. Such charge qubits provide an interesting example in which the same device can perform both quantum information processing and measurement. Recent solid-state demonstrations illustrate the versatility of SET-based sensing: twin radio-frequency SETs have been used to improve single-shot charge readout of silicon spin qubits by more than an order of magnitude in readout infidelity, while an atomic SET has enabled direct imaging of the electrostatic potential in a graphene--hexagonal-boron-nitride moir\'e interface with approximately 1\,nm spatial resolution \cite{Serrano2024,Klein2026}.

\subsection{RF Reflectometry}
RF reflectometry is a sensitive electrical readout technique that allows changes in the impedance of a quantum device to be detected through measurements of reflected microwave signals. It is particularly useful for semiconductor quantum dots, where changes in charge occupation can be detected without requiring a direct measurement of the current flowing through the device.
The basic principle involves connecting the quantum device to an LC resonant circuit and probing it with a RF signal. The impedance of the device influences the effective impedance of the resonant circuit, thereby modifying its resonance characteristics. Consequently, changes in the charge occupation of the quantum device produce measurable changes in the amplitude and phase of the reflected RF signal.

\begin{figure}[h!]
    \centering
    \includegraphics[width=0.9\linewidth]{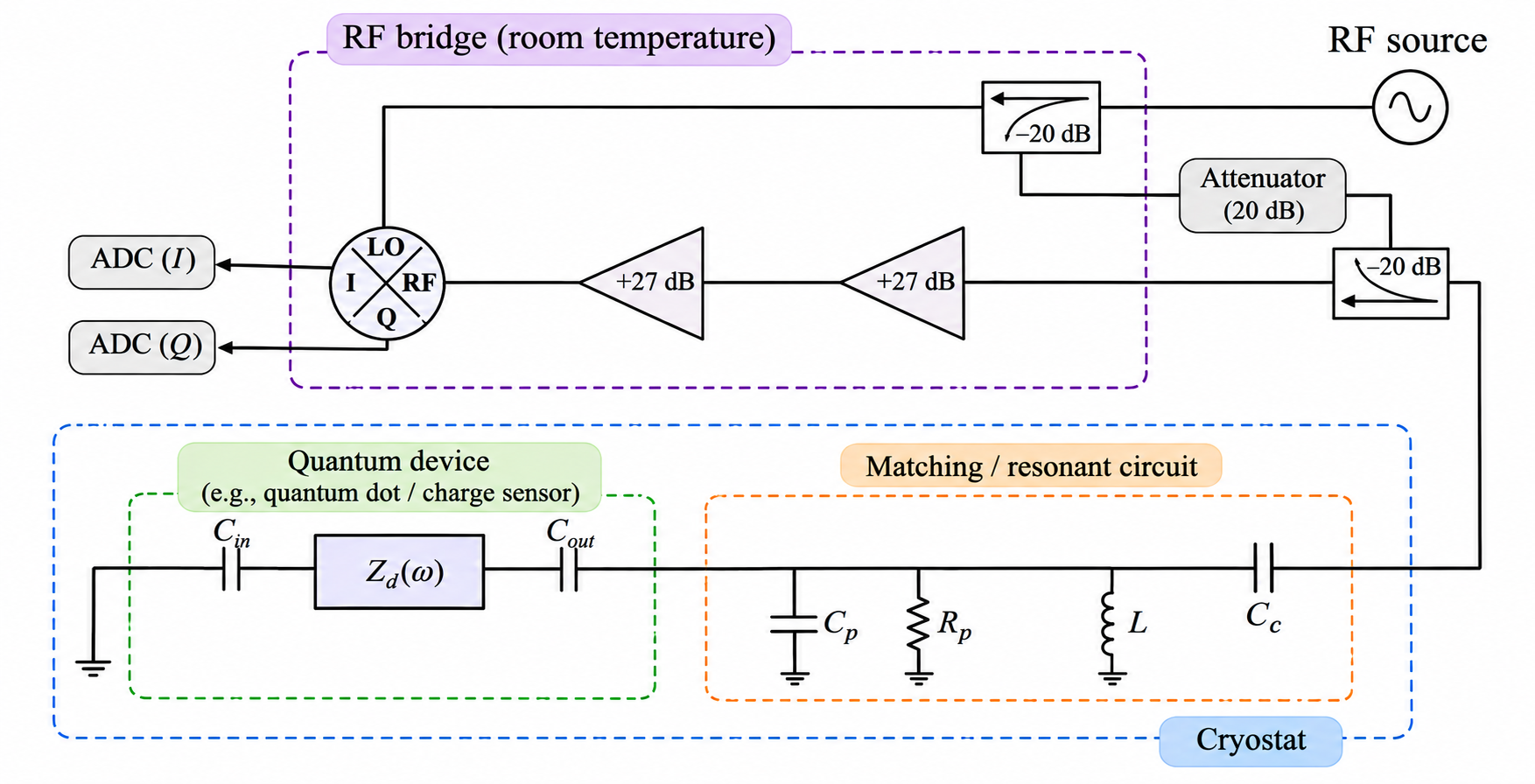}
    \caption{Schematic of an RF reflectometry measurement setup. The RF bridge at room temperature consists of an RF source, directional couplers, an attenuator, amplification stages and an IQ mixer for measuring the in-phase and quadrature components of the reflected signal. Inside the cryostat, the quantum device is connected to an LC resonant circuit through a matching network. \cite{conti2024photoconductive}}
    \label{fig:rf_reflectometry}
\end{figure}

Figure~\ref{fig:rf_reflectometry} illustrates a typical RF reflectometry measurement setup. The RF signal generated at room temperature is directed towards the quantum device through a measurement line. An impedance-matching network, comprising an inductance and parasitic capacitances, forms a resonant circuit that enhances the sensitivity to changes in the device impedance. The reflected signal is routed back through the RF bridge, amplified and mixed with an LO signal using an IQ mixer. The resulting in-phase ($I$) and quadrature ($Q$) components are digitised using analog-to-digital converters (ADCs). 
The reflection coefficient is described by the scattering parameter
\[
S_{11}(\omega)=
\frac{Z_{\mathrm{in}}(\omega)-Z_0}
{Z_{\mathrm{in}}(\omega)+Z_0},
\]
where $Z_{\mathrm{in}}(\omega)$ is the effective input impedance of the resonant circuit, as seen from the measurement line, and $Z_0$ is the characteristic impedance of the line. A change in the quantum-device impedance modifies $Z_{\mathrm{in}}$ and consequently changes both the magnitude and phase of $S_{11}$. 

The geometrical interpretation of the I and Q components is particularly useful in RF reflectometry. The reflected microwave signal can be represented by a complex quantity
\begin{equation}
S_{11}=I+iQ,
\end{equation}
The magnitude and phase of the reflection coefficient are then given by
\begin{equation}
|S_{11}|=\sqrt{I^2+Q^2},
\qquad
\arg(S_{11})=\tan^{-1}\left(\frac{Q}{I}\right).
\end{equation}
Consequently, each measurement corresponds to a point in the I-Q plane. 
By monitoring these changes, small variations in the charge configuration of a quantum dot can be detected. In particular, when the probe frequency is close to the resonant frequency of the LC circuit, changes in the device impedance can produce appreciable changes in the reflected signal, making RF reflectometry a highly sensitive charge-readout technique.

An important application of RF reflectometry is the readout of semiconductor spin qubits. Since the spin state of an electron does not directly produce a measurable electrical signal, a spin-to-charge conversion mechanism is required. One approach is spin-dependent tunnelling, in which the tunnelling probability between a quantum dot and an electron reservoir depends on the electron spin state. This produces a change in the charge occupation of the quantum dot, which can subsequently be detected through its effect on the reflected RF signal. Alternatively, a nearby charge sensor can be used to detect changes in the electrostatic environment of the qubit.
RF reflectometry has become an important technique for semiconductor quantum-dot architectures because it combines sensitive charge detection with fast electrical measurements. Its application to CMOS-compatible silicon quantum dots, including spin readout through spin-dependent tunnelling, has been demonstrated by Ciriano-Tejel \textit{et al.}~\cite{ciriano2021spin}.

\subsection{Dispersive Readout}
Dispersive readout is one of the most widely used techniques for measuring superconducting qubits. The underlying principle is that a quantum system coupled to a resonator modifies its effective resonance frequency. Importantly, this frequency shift depends on the state of the quantum system. By probing the resonator with a microwave signal and measuring its transmission, one can therefore distinguish between different quantum states without directly measuring the system itself.
Consider a two-level quantum system coupled to a single electromagnetic mode of a resonator. The interaction is described by the Jaynes--Cummings Hamiltonian,
\[
H=\hbar\omega_r a^\dagger a+
\frac{\hbar\omega_q}{2}\sigma_z+
\hbar g(a^\dagger\sigma_-+a\sigma_+),
\]
where $\omega_r$ and $\omega_q$ are the resonator and qubit frequencies, respectively, $g$ is their coupling strength, and $a^\dagger$ and $a$ are the resonator creation and annihilation operators.
\begin{figure}[h!]
    \centering
    \includegraphics[width=0.9\linewidth]{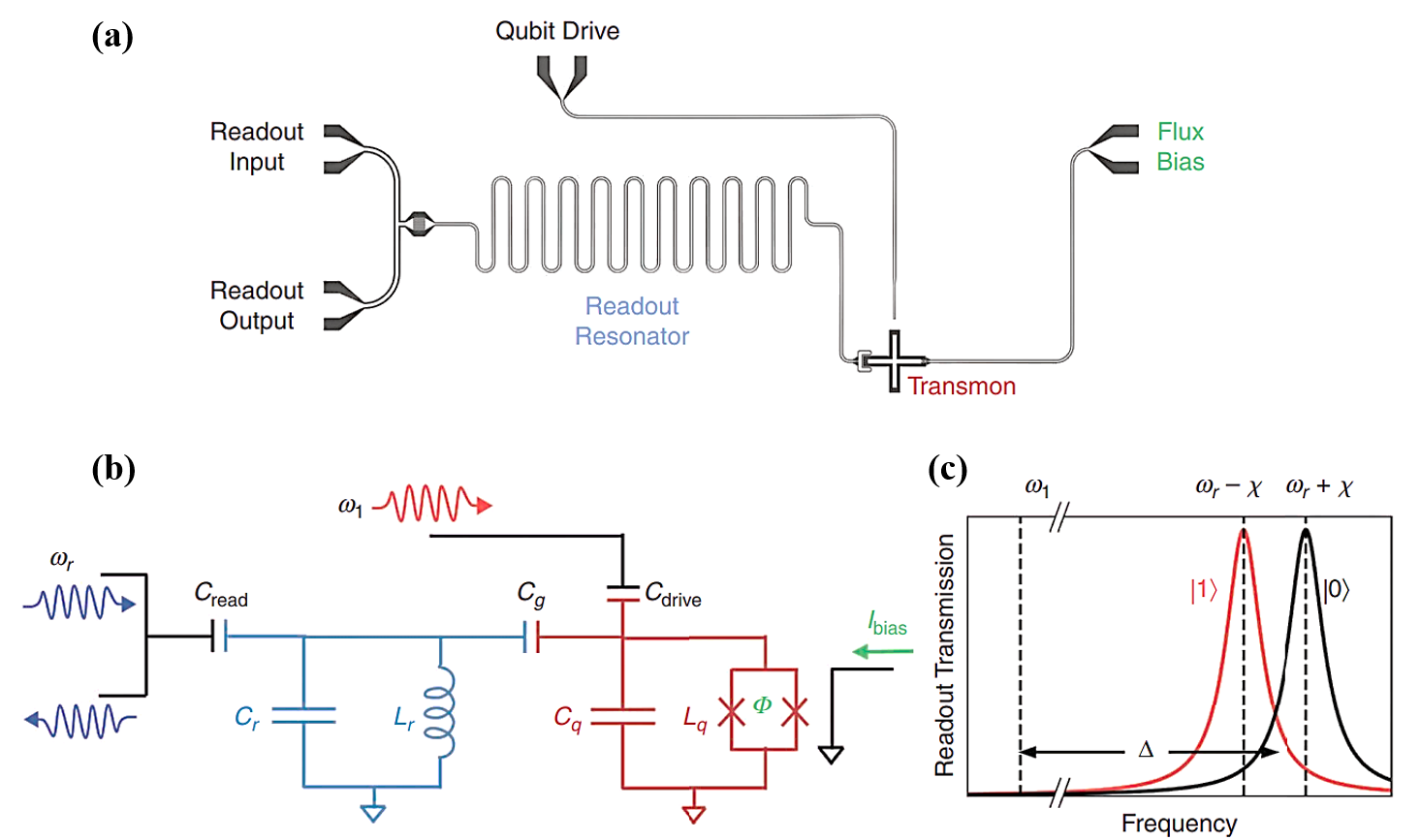}
    \caption{(a) Schematic of a typical transmon device coupled to a microwave readout resonator. Microwave pulses applied through the qubit drive line control the transmon state, while the flux bias line allows its operating frequency to be tuned. The qubit state is monitored through microwave transmission measurements between the readout ports. (b) Equivalent lumped-element circuit model of the device. (c) State-dependent transmission spectra of the readout resonator, illustrating the frequency shift associated with the ground and excited states of the transmon. Adapted from Ref.~\cite{IEEE9789946}.}
    \label{fig:dispersive_readout}
\end{figure}

In the dispersive regime, where the detuning
\[
\Delta=\omega_q-\omega_r
\]
satisfies $|\Delta|\gg g\sqrt{n+1}$, direct exchange of excitations between the qubit and resonator is strongly suppressed. Instead, their interaction produces a state-dependent shift in the resonator frequency. To leading order, the effective Hamiltonian can be written as
\[
H_{\mathrm{eff}}=
\hbar(\omega_r+\chi\sigma_z)a^\dagger a+
\frac{\hbar\widetilde{\omega}_q}{2}\sigma_z,
\]
where
\[
\chi=\frac{g^2}{\Delta}
\]
is the dispersive shift for an ideal two-level system, and $\widetilde{\omega}_q$ includes the corresponding qubit frequency correction.
The resonator frequency is consequently shifted depending on the qubit state:
\[
\omega_r^{(g)}=\omega_r-\chi,
\qquad
\omega_r^{(e)}=\omega_r+\chi.
\]
A microwave signal sent through the resonator therefore experiences different transmission characteristics depending on whether the qubit is in its ground or excited state. By measuring the amplitude and phase of the transmitted signal, the qubit state can be inferred. This measurement technique is known as dispersive readout.

Figure~\ref{fig:dispersive_readout} illustrates the principle of dispersive readout in a transmon-resonator system. The two qubit states produce distinct resonance frequencies, allowing the state of the transmon to be determined from the measured transmission spectrum. In practice, the microwave drive and readout signals are applied through separate control lines, while the transmitted signal is amplified and measured to determine the qubit state. Dispersive readout provides an important interface between quantum information stored in superconducting circuits and experimentally accessible microwave signals.

\section{DC Magnetometry}
\label{sec:dc_magnetometry}

Quantum sensors can be used to measure static magnetic fields by exploiting the dependence of their energy levels on an external magnetic field. This is commonly referred to as DC magnetometry. One of the most widely studied examples is magnetometry using nitrogen-vacancy (NV) centres in diamond, where the spin-dependent optical properties of the defect allow its magnetic resonance frequencies to be measured with high sensitivity. Similar principles are employed in other quantum sensors, including optically pumped magnetometers (OPMs), which use atomic spin ensembles to detect magnetic fields. Although these platforms offer complementary advantages and have important applications in areas such as biomedical imaging, their detailed operation is beyond the scope of these notes~\cite{aslam2023quantumsensors}.

\subsection{NV Centre as a DC Magnetometer}

The negatively charged nitrogen-vacancy (NV$^-$) centre in diamond consists of a substitutional nitrogen atom adjacent to a vacancy in the diamond lattice. Its electronic ground state is a spin-triplet system with total spin $S=1$. Even in the absence of an external magnetic field, the $m_s=0$ state is separated from the degenerate $m_s=\pm1$ states by a zero-field splitting $D$, corresponding to approximately $2.87$ GHz at room temperature.

In the presence of an external magnetic field, the spin Hamiltonian can be written as
\begin{equation}
 H=D S_z^2+\gamma_e\mathbf{B}_0\cdot\mathbf{S},
 \label{eq:nv_dc_hamiltonian}
\end{equation}
where we express the Hamiltonian in frequency units ($\hbar=1$), $D$ is the zero-field splitting, $\gamma_e$ is the magnitude of the electron gyromagnetic ratio, $\mathbf{B}_0$ is the applied magnetic field, and $\mathbf{S}=(S_x,S_y,S_z)$ denotes the dimensionless spin-1 operators. The $z$-axis is defined along the NV symmetry axis.

For a magnetic field applied along the NV axis, $\mathbf{B}_0=B_0\hat{z}$, the Hamiltonian becomes
\begin{equation}
 H=D S_z^2+\gamma_e B_0 S_z.
\end{equation}
The three eigenstates $|m_s=0\rangle$ and $|m_s=\pm1\rangle$ have energies
\begin{equation}
 E_{0}=0,
 \qquad
 E_{\pm1}=D\pm\gamma_e B_0.
\end{equation}
Consequently, the transition frequencies between the $m_s=0$ and $m_s=\pm1$ states are
\begin{equation}
 f_{\pm}=D\pm\gamma_e B_0.
 \label{eq:nv_odmr_frequencies}
\end{equation}
Thus, an external magnetic field lifts the degeneracy between the $m_s=+1$ and $m_s=-1$ states through the Zeeman interaction. By measuring the resulting resonance frequencies, the magnetic field along the NV axis can be determined.

The NV centre can be initialised and read out optically. Under green laser illumination, the system is preferentially prepared in the $m_s=0$ state, which also exhibits a higher fluorescence intensity than the $m_s=\pm1$ states. When a microwave field is applied at a frequency matching one of the spin transitions, population is transferred from $m_s=0$ to $m_s=\pm1$, resulting in a reduction in fluorescence. By sweeping the microwave frequency and recording the fluorescence, one obtains an optically detected magnetic resonance (ODMR) spectrum. The resonance positions provide a measurement of the magnetic field.

\begin{figure}[h!]
    \centering
    \includegraphics[width=0.65\linewidth]{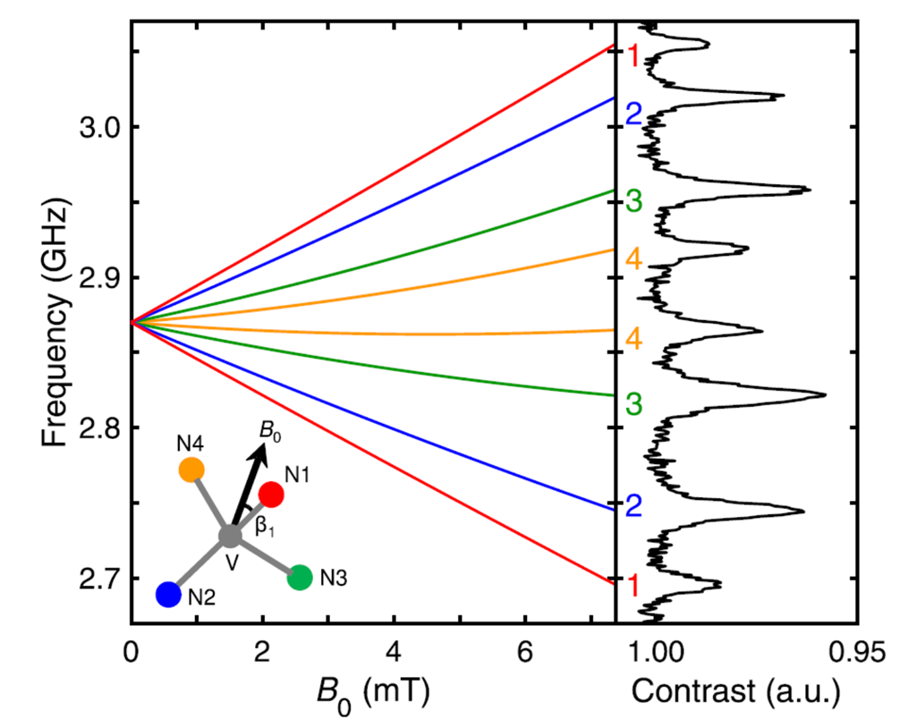}
    \caption{DC magnetometry using an NV centre in diamond. The left panel illustrates the magnetic-field dependence of the spin-transition frequencies for the four crystallographic NV orientations. The inset shows the four possible NV axes and their orientations relative to the applied magnetic field $\mathbf{B}_0$. The right panel shows the corresponding ODMR spectrum, in which the resonance dips provide information about the magnetic field projections along the different NV axes. Adapted from Ref.~\cite{abe2018nv}.}
    \label{fig:nv_dc_magnetometry}
\end{figure}

Figure~\ref{fig:nv_dc_magnetometry} illustrates the principle of DC magnetometry using an NV centre. The resonance frequencies shift with the applied magnetic field due to the Zeeman interaction. The corresponding ODMR spectrum exhibits resonance dips whose positions can be used to determine the magnetic field. In practice, the magnetic field can be calibrated by tracking the resonance frequencies as the field is varied.

\subsection{Vector Magnetometry}

An interesting feature of NV-centre-based magnetometry is that a single diamond sample can be used to measure not only the magnitude but also the direction of an external magnetic field. This is possible because NV centres can occur along four different crystallographic orientations within the diamond lattice. These orientations are tetrahedrally distributed and are described by four unit vectors, $\mathbf{n}_i$, where $i=1,2,3,4$.

For a general magnetic field $\mathbf{B}_0$, the component along the $i$-th NV axis is
\begin{equation}
 B_{\parallel}^{(i)}=\mathbf{B}_0\cdot\mathbf{n}_i.
\end{equation}
In the regime where the transverse magnetic field has a negligible effect on the spin eigenstates, the corresponding resonance frequencies are approximately
\begin{equation}
 f_{\pm}^{(i)}=D\pm\gamma_e B_{\parallel}^{(i)}.
 \label{eq:nv_vector_resonance}
\end{equation}
Thus, each crystallographic orientation provides information about a different projection of the magnetic field. By measuring the resonance frequencies associated with the four NV orientations, the magnetic-field vector can be reconstructed.

For example, choosing the four NV axes as
\begin{equation}
\begin{aligned}
\mathbf{n}_1&=\frac{1}{\sqrt{3}}(1,1,1),\\
\mathbf{n}_2&=\frac{1}{\sqrt{3}}(1,-1,-1),\\
\mathbf{n}_3&=\frac{1}{\sqrt{3}}(-1,1,-1),\\
\mathbf{n}_4&=\frac{1}{\sqrt{3}}(-1,-1,1),
\end{aligned}
\end{equation}
the four measured field projections provide an overdetermined set of equations for the three components of $\mathbf{B}_0$. In the ideal case, they satisfy
\begin{equation}
 \sum_{i=1}^{4}\mathbf{n}_i\mathbf{n}_i^{\mathrm T}
 =\frac{4}{3}\mathbb{I},
\end{equation}
where $\mathbb{I}$ is the three-dimensional identity matrix. Consequently, the magnetic-field vector can be reconstructed as
\begin{equation}
 \boxed{
 \mathbf{B}_0=\frac{3}{4}
 \sum_{i=1}^{4}B_{\parallel}^{(i)}\mathbf{n}_i.
 }
\end{equation}
In an actual measurement, the field projections are extracted from the ODMR resonance frequencies. The signs of the projections must also be determined, for example by tracking the two Zeeman-split transitions or using a known bias field.

Vector magnetometry is particularly useful when the direction of the magnetic field is not known in advance. It also provides a means of mapping spatially varying magnetic fields and reconstructing their vector components. NV-centre-based vector magnetometry therefore offers a versatile approach to measuring both the magnitude and direction of magnetic fields~\cite{abe2018nv}.

The principles discussed here provide a simple introduction to DC quantum magnetometry. In the following section, we will consider how interferometric techniques can be used to measure magnetic fields through the phase accumulated by a quantum sensor. Unlike the frequency-shift measurement discussed here, interferometry provides a direct means of detecting phase accumulation and forms the basis of Ramsey magnetometry and more advanced AC sensing protocols.

\subsection{SQUID-Based Magnetometry}
\begin{figure}[ht]
\centering
\includegraphics[width=0.55\linewidth]{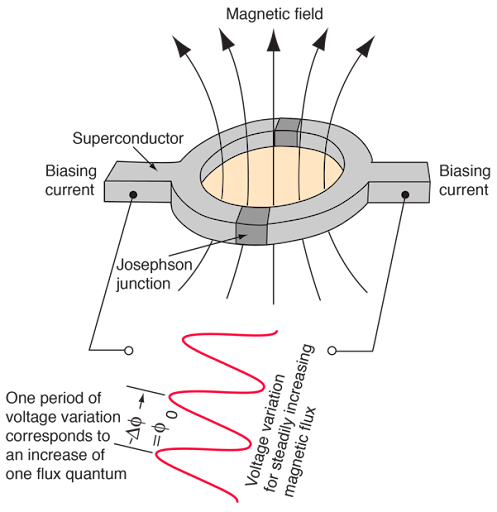}
\caption{Schematic illustration of a DC SQUID consisting of a superconducting loop interrupted by Josephson junctions. A bias current drives the device into its voltage state, where the output voltage varies periodically with the magnetic flux threading the loop. One complete period corresponds to a change in flux equal to the superconducting flux quantum $\Phi_0=h/2e$.}
\label{fig:squid_principle}
\end{figure}

A superconducting quantum interference device (SQUID) is an extremely sensitive detector of magnetic flux, widely used for measuring the magnetic properties of weakly magnetic samples. Its operation relies on the quantum mechanical properties of superconductors and the Josephson effect. A typical DC SQUID consists of a superconducting loop interrupted by two Josephson junctions. When a bias current is applied across the device, the supercurrents through the two junctions interfere with one another. The interference depends on the magnetic flux $\Phi$ threading the loop, leading to a periodic modulation of the maximum supercurrent that the device can support. When the bias current exceeds this critical current, a voltage develops across the SQUID. Consequently, the voltage is a periodic function of the applied magnetic flux, with a characteristic period given by the superconducting flux quantum,
\begin{equation}
\Phi_0=\frac{h}{2e}\approx 2.07\times10^{-15}\,\mathrm{Wb},
\end{equation}
where $h$ is Planck's constant and $e$ is the elementary charge. Thus, a change in magnetic flux through the SQUID loop can be detected through the corresponding change in its output voltage. The basic operating principle is illustrated in Fig.~\ref{fig:squid_principle}.
In a commercial SQUID magnetometer, the magnetic moment of a sample is measured using a superconducting pickup coil coupled to the SQUID. The sample is typically moved through the pickup coil, producing a change in the magnetic flux linked to it. This flux change is detected by the SQUID and converted into a voltage signal. The pickup coil is commonly configured as a second-order gradiometer, which suppresses contributions from spatially uniform background magnetic fields while retaining the signal generated by the moving sample. The measured voltage as a function of sample position is then fitted to the expected response of a magnetic dipole, allowing the magnetic moment of the sample to be extracted. The magnetometer can consequently be used to record magnetisation as a function of applied magnetic field, $M(H)$, or temperature, $M(T)$, providing information about magnetic ordering, susceptibility, coercivity and remanence \cite{Buchner2018}.
Despite their remarkable sensitivity, SQUIDs are limited due to the requirement of low temperatures, and their measurements require careful attention to experimental backgrounds and systematic errors. 
As emphasised by Buchner \textit{et al.} \cite{Buchner2018}, the quoted detection sensitivity alone is not sufficient to establish the reliability of a measurement: reproducibility, field calibration, sample positioning and the treatment of background signals are equally important when working close to the detection limit.

\section{Interferometry}
Interferometry is a powerful technique for measuring small changes in phase by exploiting the interference between two or more coherent paths. It finds applications in optical sensing, precision measurements, gravitational-wave detection and quantum metrology. At the heart of an interferometer is the ability to convert a relative phase difference into a measurable change in the output intensity or population of a quantum system.
A useful way to understand the Mach--Zehnder interferometer (MZI) is to treat the two possible paths of a single photon as the two states of a quantum bit (qubit):
\[
|0\rangle \equiv \text{upper path},
\qquad
|1\rangle \equiv \text{lower path}.
\]
The interferometer can then be understood as a sequence of quantum operations acting on this path qubit. The first beam splitter creates a coherent superposition of the two paths, a phase shift is introduced in one arm, and the second beam splitter recombines the two paths. The resulting interference is observed by measuring the photon detection probabilities at the output ports.
\begin{figure}[h!]
    \centering
    \includegraphics[width=0.5\linewidth]{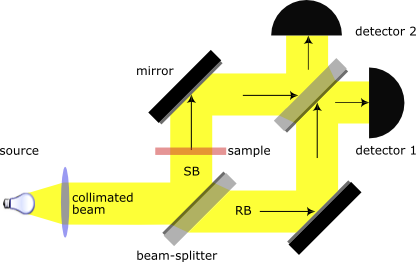}
    \caption{Schematic of a Mach--Zehnder interferometer (MZI), consisting of two beam splitters and two mirrors. A relative phase shift is introduced between the two optical paths before they are recombined at the second beam splitter.}
    \label{fig:MZI}
\end{figure}
\subsection{Beam Splitter as a Hadamard Gate}
An ideal 50:50 beam splitter transforms the two path states as
\[
|0\rangle \longrightarrow \frac{1}{\sqrt{2}}(|0\rangle+|1\rangle),
\qquad
|1\rangle \longrightarrow \frac{1}{\sqrt{2}}(|0\rangle-|1\rangle).
\]
This transformation is mathematically equivalent to the Hadamard gate,
\[
H=\frac{1}{\sqrt{2}}
\begin{pmatrix}
1 & 1\\
1 & -1
\end{pmatrix}.
\]
A phase shift $\phi$ introduced in the lower arm of the interferometer is described by the unitary operator
\[
U_\phi=
\begin{pmatrix}
1 & 0\\
0 & e^{i\phi}
\end{pmatrix}.
\]
The complete MZI therefore implements the sequence
\[
\boxed{U_{\mathrm{MZI}}=H U_\phi H}.
\]
The first Hadamard gate creates a superposition of the two paths, while the second Hadamard gate recombines them. The phase shift acquired during propagation determines the interference observed at the output ports.
\subsection{Single-Photon Evolution}
Consider a single photon entering the interferometer through the upper input port. The initial state is
\[
|\psi_{\mathrm{in}}\rangle=|0\rangle.
\]
After passing through the first beam splitter, the photon occupies a coherent superposition of the two paths:
\[
|\psi_1\rangle=
\frac{1}{\sqrt{2}}(|0\rangle+|1\rangle).
\]
As the photon propagates through the interferometer, a relative phase $\phi$ is accumulated between the two paths. The state becomes
\[
|\psi_2\rangle=
\frac{1}{\sqrt{2}}(|0\rangle+e^{i\phi}|1\rangle).
\]
The second beam splitter recombines the two probability amplitudes, giving
\[
\begin{aligned}
|\psi_{\mathrm{out}}\rangle
&=H|\psi_2\rangle\\
&=\frac{1}{2}\left[(1+e^{i\phi})|0\rangle
+(1-e^{i\phi})|1\rangle\right].
\end{aligned}
\]
Ignoring an overall global phase, this can be written as
\[
|\psi_{\mathrm{out}}\rangle=
\cos\left(\frac{\phi}{2}\right)|0\rangle
-i\sin\left(\frac{\phi}{2}\right)|1\rangle.
\]
The probabilities of detecting the photon at the two output ports are therefore
\[
\boxed{
P_0=\cos^2\left(\frac{\phi}{2}\right),
\qquad
P_1=\sin^2\left(\frac{\phi}{2}\right).
}
\]
The output probabilities depend periodically on the relative phase accumulated between the two paths. When $\phi=0$, the photon exits through port 0 with unit probability, whereas for $\phi=\pi$, it exits through port 1. This dependence of the output probabilities on the relative phase is the essence of interferometry.
\subsection{Phase Sensitivity}
An important application of an interferometer is the measurement of small changes in phase. The phase information is encoded in the output probabilities, which can be inferred by counting the photons detected at the two output ports.
For an input containing $N$ photons, the mean number of photons detected at output port 0 is
\[
\langle n_0\rangle
=N P_0
=N\cos^2\left(\frac{\phi}{2}\right).
\]
The sensitivity of the measurement depends on how rapidly the output signal changes with phase. Differentiating the mean photon number gives
\[
\frac{d\langle n_0\rangle}{d\phi}
=-\frac{N}{2}\sin\phi.
\]
The magnitude of this slope is maximum at
\[
\phi=\frac{\pi}{2},
\]
which is therefore the optimal operating point for phase measurements based on the photon count at a single output port.
\subsubsection{Shot-Noise Limit (Standard Quantum Limit)}
Consider $N$ independent photons entering the interferometer. Each photon has a probability
\[
p=\cos^2\left(\frac{\phi}{2}\right)
\]
of being detected at output port 0. The photon counts therefore follow binomial statistics, with mean
\[
\langle n_0\rangle=Np
\]
and variance
\[
(\Delta n_0)^2=Np(1-p).
\]
At the optimal operating point, $\phi=\pi/2$, we have $p=1/2$, giving
\[
(\Delta n_0)^2=\frac{N}{4},
\qquad
\Delta n_0=\frac{\sqrt{N}}{2}.
\]
The uncertainty in the measured phase can be estimated using error propagation:
\[
\Delta\phi=
\frac{\Delta n_0}
{\left|\dfrac{d\langle n_0\rangle}{d\phi}\right|}.
\]
At $\phi=\pi/2$,
\[
\left|\frac{d\langle n_0\rangle}{d\phi}\right|
=\frac{N}{2}.
\]
Consequently, the phase uncertainty is
\[
\boxed{
\Delta\phi_{\mathrm{SQL}}=\frac{1}{\sqrt{N}}.
}
\]
This scaling is known as the Standard Quantum Limit (SQL), or shot-noise limit. It describes the phase sensitivity achievable using $N$ independent photons. Increasing the number of photons improves the precision, but only as the inverse square root of the photon number.
\subsubsection{NOON States and the Heisenberg Limit}
Quantum entanglement offers a way to improve phase sensitivity beyond the standard quantum limit. An important example is the NOON state, a maximally path-entangled state of $N$ photons:
\[
|\mathrm{NOON}\rangle=
\frac{1}{\sqrt{2}}
\left(
|N,0\rangle+|0,N\rangle
\right),
\]
where $|N,0\rangle$ represents $N$ photons in the upper path and none in the lower path, while $|0,N\rangle$ represents the opposite configuration.
When a relative phase $\phi$ is introduced between the two paths, the state evolves to
\[
|\mathrm{NOON}(\phi)\rangle=
\frac{1}{\sqrt{2}}
\left(
|N,0\rangle+e^{iN\phi}|0,N\rangle
\right).
\]
Unlike the case of independent photons, the relative phase is now amplified by a factor of $N$. The phase information is therefore encoded through $N\phi$ rather than $\phi$, resulting in an improved phase sensitivity.
In the ideal case, the phase uncertainty can reach
\[
\boxed{
\Delta\phi_{\mathrm{HL}}\sim\frac{1}{N},
}
\]
which is known as the Heisenberg Limit (HL). Thus, quantum entanglement can improve the scaling of phase sensitivity from $1/\sqrt{N}$ to $1/N$.
\paragraph{Connection to GHZ states.}
The NOON state has a close analogy with the Greenberger--Horne--Zeilinger (GHZ) state used in quantum information processing. A GHZ state of three qubits is written as
\[
|\mathrm{GHZ}_3\rangle=
\frac{1}{\sqrt{2}}(|000\rangle+|111\rangle).
\]
Its density matrix is
\[
\rho_{\mathrm{GHZ}}=
\frac{1}{2}
\begin{pmatrix}
1&0&0&0&0&0&0&1\\
0&0&0&0&0&0&0&0\\
0&0&0&0&0&0&0&0\\
0&0&0&0&0&0&0&0\\
0&0&0&0&0&0&0&0\\
0&0&0&0&0&0&0&0\\
0&0&0&0&0&0&0&0\\
1&0&0&0&0&0&0&1
\end{pmatrix}.
\]
The non-zero off-diagonal elements represent the coherence between the two components of the superposition. If each qubit accumulates a phase $\phi$ between its two basis states, the GHZ state evolves as
\[
|\mathrm{GHZ}_3(\phi)\rangle=
\frac{1}{\sqrt{2}}
\left(|000\rangle+e^{i3\phi}|111\rangle\right).
\]
The accumulated phase is therefore three times that acquired by an individual qubit. More generally, an $N$-qubit GHZ state accumulates a relative phase $N\phi$, providing the same $1/N$ phase sensitivity scaling as an ideal $N$-photon NOON state.
A three-qubit GHZ state can be generated using the following quantum circuit:
\[
\begin{quantikz}
\lstick{$\ket{0}$} & \gate{H} & \ctrl{1} & \qw & \qw\\
\lstick{$\ket{0}$} & \qw & \targ{} & \ctrl{1} & \qw\\
\lstick{$\ket{0}$} & \qw & \qw & \targ{} & \qw
\end{quantikz}
\]
The circuit first creates a superposition using a Hadamard gate and then entangles the three qubits through two controlled-NOT (CNOT) gates. This illustrates how entangled states used in quantum information processing can also serve as resources for precision measurements.
The two phase sensitivity limits can be summarised as
\[
\boxed{
\begin{aligned}
\text{SQL:}\quad &\Delta\phi\sim\frac{1}{\sqrt{N}},\\
\text{HL:}\quad &\Delta\phi\sim\frac{1}{N}.
\end{aligned}
}
\]
It is important to note that the Heisenberg scaling assumes ideal state preparation, phase accumulation and measurement. In practical interferometers, photon loss and decoherence can significantly reduce the advantage offered by entanglement.
\subsection{Ramsey Spectroscopy}
The principles of interferometry are not restricted to optical systems. A closely related technique, known as Ramsey spectroscopy, is widely used to measure the transition frequencies of atoms, ions and solid-state spin systems. In this case, the two internal states of a quantum system play the role of the two paths in an optical interferometer.
Consider a two-level system with ground state $|g\rangle$ and excited state $|e\rangle$. The Ramsey sequence consists of two $\pi/2$ pulses separated by a period of free evolution:
\begin{enumerate}
\item The system is initially prepared in the ground state $|g\rangle$.
\item The first $\pi/2$ pulse creates a coherent superposition:
\[
|\psi_1\rangle=
\frac{1}{\sqrt{2}}(|g\rangle+|e\rangle).
\]
\item During free evolution, the system accumulates a relative phase $\phi$:
\[
|\psi_2\rangle=
\frac{1}{\sqrt{2}}(|g\rangle+e^{i\phi}|e\rangle).
\]
\item A second $\pi/2$ pulse recombines the two probability amplitudes.
\item The final state populations are measured, giving an oscillatory dependence on the accumulated phase. With an appropriate pulse-phase convention,
\[
P_e=\sin^2\left(\frac{\phi}{2}\right).
\]
\end{enumerate}
The phase accumulated during free evolution is determined by the detuning between the system's transition frequency and the frequency of the applied control field. By measuring the final state population as a function of the free-evolution time or the applied frequency, the transition frequency can be determined with high precision.
The mathematical equivalence between the Mach--Zehnder interferometer and Ramsey spectroscopy is evident from their respective operations:
\[
\boxed{
\text{MZI:}\quad H U_\phi H
\qquad
\text{Ramsey:}\quad R_{\pi/2} U_\phi R_{\pi/2}.
}
\]
In both cases, the first operation creates a coherent superposition, free evolution introduces a relative phase, and the final operation converts that phase into a measurable population difference. This common principle forms the basis of a wide range of precision measurement techniques in quantum physics.

\section{$T_1$ Relaxometry and Nanoscale Thermometry}

Quantum sensors can also probe their environment by monitoring changes in their relaxation dynamics or through shifts in resonance frequencies. Two examples of this approach are $T_1$ relaxometry, which is sensitive to fluctuating magnetic fields, and nanoscale thermometry, which exploits the temperature dependence of the energy levels of a quantum system. Both techniques have been demonstrated using NV centres in diamond.

\subsection{$T_1$ Relaxometry}

The longitudinal relaxation time $T_1$ characterises the timescale over which a spin system returns to thermal equilibrium through interactions with its environment. For an NV centre, optical excitation preferentially prepares the electronic spin in the $m_s=0$ state. After this initialisation, the system is allowed to evolve in the dark for a variable time $\tau$, during which the spin populations relax towards their equilibrium values. A second optical pulse is then used to read out the spin state through its fluorescence. By repeating this measurement for different values of $\tau$, the relaxation time $T_1$ can be extracted from the decay of the spin-state population.

The important feature of this technique is that the relaxation rate is sensitive to magnetic-field fluctuations at frequencies close to the spin-transition frequency. In particular, transverse magnetic noise can induce transitions between the $m_s=0$ and $m_s=\pm1$ states. The resulting relaxation rate can be expressed in terms of the spectral density of the transverse magnetic-field fluctuations as
\begin{equation}
\frac{1}{T_1}=
\frac{1}{T_1^{\mathrm{bulk}}}
+\frac{\gamma_e^2}{2}
\left[
S_{B_x}(\omega_0)+S_{B_y}(\omega_0)
\right],
\end{equation}
where $T_1^{\mathrm{bulk}}$ represents the intrinsic relaxation time of the NV centre, $\gamma_e$ is the electron gyromagnetic ratio, $\omega_0$ is the spin-transition angular frequency, and $S_{B_x}(\omega)$ and $S_{B_y}(\omega)$ are the spectral densities of the transverse magnetic-field fluctuations. Thus, the relaxation rate provides information about the magnetic noise generated by nearby spins and other fluctuating magnetic sources.

This makes $T_1$ relaxometry a useful technique for detecting paramagnetic species in the vicinity of an NV centre. For example, Tetienne \textit{et al.} demonstrated that the $T_1$ time of NV centres hosted in nanodiamonds decreases significantly as the nanodiamond size is reduced, owing to interactions with paramagnetic centres located near the diamond surface. They further demonstrated controlled modification of the local magnetic environment by decorating the nanodiamond surface with paramagnetic Gd$^{3+}$ ions, resulting in a substantial reduction of $T_1$~\cite{Tetienne2013}. Their results illustrate the possibility of detecting small numbers of electron spins using a single NV centre.

An important practical advantage of $T_1$ relaxometry is that it does not require coherent microwave manipulation of the NV spin during the sensing interval. The measurement relies primarily on optical initialisation, free relaxation, and optical readout. This makes it particularly attractive for sensing fluctuating magnetic environments, including those encountered in biological systems.

\subsection{Nanoscale Thermometry}

In an NV centre, the temperature dependence of the zero-field splitting $D$ provides a convenient mechanism for measuring local temperature variations. The ground-state spin Hamiltonian, in the absence of an external magnetic field, is
\begin{equation}
H=D(T)S_z^2,
\end{equation}
where the temperature-dependent zero-field splitting separates the $m_s=0$ state from the $m_s=\pm1$ states. A change in temperature therefore produces a shift in the spin-transition frequency. Around room temperature, the temperature coefficient is approximately
\begin{equation}
\frac{dD}{dT}\approx -74~\mathrm{kHz/K}.
\end{equation}
Consequently, even a small temperature change can produce a measurable shift in the spin-transition frequency.

A straightforward approach would be to measure this frequency shift using ODMR. However, the resonance frequency is also sensitive to magnetic fields, electric fields, and strain. Fluctuations in these quantities can therefore mimic a temperature induced frequency shift and limit the measurement precision. To overcome this limitation, Neumann \textit{et al.} introduced a coherent control protocol known as \textit{D-Ramsey interferometry}, which suppresses the magnetic-field contribution while retaining sensitivity to changes in the zero-field splitting~\cite{Neumann2013}.
The underlying principle is to prepare a superposition of the $m_s=0$ and $m_s=-1$ states and allow it to accumulate a relative phase during a free-evolution interval. A sequence of microwave pulses then transfers the coherence to the $m_s=0$ and $m_s=+1$ states, which accumulate an additional phase during a second free-evolution interval. Since the two $m_s=\pm1$ states acquire opposite Zeeman shifts, the magnetic-field-dependent phases accumulated during the two intervals cancel. In contrast, the phase arising from the zero-field splitting adds during both intervals. The resulting accumulated phase is therefore primarily sensitive to changes in $D$ and hence to temperature.

The accumulated phase can be written as
\begin{equation}
\Delta\phi=2\pi\Delta D\,\tau,
\end{equation}
where $\Delta D$ is the shift in the zero-field splitting relative to its initial value and $\tau$ is the total free-evolution time. By measuring the resulting fluorescence oscillations as a function of $\tau$, the frequency shift $\Delta D$ and hence the temperature change can be determined.
Neumann \textit{et al.} demonstrated this approach using both bulk diamond and nanodiamonds containing individual NV centres. They reported a temperature noise floor of approximately $5~\mathrm{mK}/\sqrt{\mathrm{Hz}}$ for bulk diamond and $130~\mathrm{mK}/\sqrt{\mathrm{Hz}}$ for nanodiamond sensors, with temperature accuracies reaching approximately $1~\mathrm{mK}$ under their measurement conditions~\cite{Neumann2013}. The use of nanodiamonds as distributed probes offers the possibility of measuring local temperature variations with spatial resolution on the scale of a few tens of nanometres.


\section{Quantum Dots in Precision Measurement}

Semiconductor quantum dots are not only promising building blocks for quantum information processing but also versatile devices for precision measurement. Their discrete energy levels, controllable electron occupation, and strong coupling to electrical circuits make them useful for detecting small changes in charge, measuring local electronic temperature, and generating accurately quantised electrical currents. We consider three representative applications.

\subsection{Charge Sensing and Electrometry}

The discrete charge states of a quantum dot make it particularly sensitive to small changes in its electrostatic environment. When a quantum dot is coupled to source and drain reservoirs, its occupation changes as the electrochemical potential is tuned through a charge degeneracy point. A nearby gate or quantum dot can detect these changes through the resulting variation in its conductance or effective capacitance. This provides a sensitive means of detecting individual electron tunnelling events and measuring small variations in charge.

An important development is \textit{gate-based sensing}, in which the gate electrode controlling the quantum dot is also used for detection. When connected to an RF resonator, changes in the quantum capacitance or effective impedance of the device modify the amplitude and phase of the reflected signal. As discussed earlier in this chapter, in RF reflectometry, the reflected signal can be characterised through its in-phase ($I$) and quadrature ($Q$) components that allows charge detection without requiring a separate nearby electrometer. 
Gonzalez-Zalba \textit{et al.} demonstrated a charge sensitivity of $37\,\mu e/\sqrt{\mathrm{Hz}}$ using a gate sensor strongly coupled to a double quantum dot in a silicon nanowire transistor. Their experiment illustrates how RF reflectometry can provide highly sensitive charge detection using the same gate electrode that controls the quantum dot \cite{GonzalezZalba2015}.

Such charge sensors are also essential for quantum information processing. In semiconductor spin qubits, the spin state is often converted into a charge configuration through spin-to-charge conversion, which can then be detected electrically. Thus, the same technology used for precision electrometry provides a practical route to reading out individual spin qubits.

\subsection{Quantum-Dot Thermometry}

The energy levels and occupation probabilities of a quantum dot depend on the temperature of the surrounding electron reservoir. This dependence can be exploited to construct a nanoscale thermometer. Consider a quantum dot with a single relevant energy level $\epsilon$ tunnel-coupled to an electron reservoir with chemical potential $\mu$. In thermal equilibrium, the probability that the level is occupied follows the Fermi--Dirac distribution,
\begin{equation}
f(\epsilon)=\frac{1}{1+\exp[(\epsilon-\mu)/(k_BT)]},
\end{equation}
where $T$ is the reservoir temperature and $k_B$ is Boltzmann's constant. The width of the transition between occupied and unoccupied states therefore provides a direct measure of temperature. In particular, the full width at half maximum of the derivative of the Fermi function is proportional to $k_BT$.

Ahmed \textit{et al.} demonstrated a primary electron thermometer based on cyclic electron tunnelling between a silicon quantum dot and a single electron reservoir \cite{Ahmed2018}. When the dot is driven close to a charge degeneracy point, its occupation changes periodically as electrons tunnel into and out of the dot. The resulting response is equivalent to a temperature-dependent capacitance, which can be measured using RF reflectometry. The width of the measured response provides a measure of temperature through the thermal broadening of the electron occupation. Importantly, the technique does not require a continuous current flowing between source and drain, allowing the temperature of an individual electron reservoir to be measured locally. This demonstration establishes quantum dots as promising primary thermometers for studying heat transport and thermal dynamics in nanoscale electronic devices.

\subsection{Quantum-Dot Electron Pumps and Current Metrology}

A particularly striking application of quantum dots is the generation of accurately quantised electrical current. By periodically modulating the electrostatic potential and tunnel barriers of a quantum dot, individual electrons can be transferred sequentially from a source reservoir to a drain reservoir. If exactly $n$ electrons are transferred during each cycle at a repetition frequency $f$, the resulting average current is
\begin{equation}
\boxed{
I=nef,
}
\end{equation}
where $e$ is the elementary charge. The current is therefore determined by two quantities: the number of electrons transferred per cycle and the frequency of operation. Since both can, in principle, be controlled and measured with high accuracy, such devices provide a route towards a quantum standard of electrical current.

The accuracy of an electron pump depends critically on suppressing errors such as missed loading, unwanted tunnelling, and the transfer of more than one electron during a cycle. These errors can be reduced through careful control of the gate voltages and the shape of the driving waveforms. In a notable demonstration, Giblin \textit{et al.} used specially designed gate-drive waveforms to operate a semiconductor quantum-dot pump at currents up to $150\,\mathrm{pA}$, corresponding to nearly one billion electrons per second \cite{Giblin2012}. Unlike the charge-sensing and thermometry experiments discussed above, this work did not employ RF reflectometry. Instead, the pump current was measured directly using a precision current-comparison technique. A reference current was generated by applying a voltage across a calibrated $1\,\mathrm{G\Omega}$ resistor, and a low-noise current preamplifier measured the small difference between the pump and reference currents. The reference voltage and resistance were calibrated against the Josephson voltage and quantum Hall resistance standards, respectively. This approach enabled the authors to demonstrate a current accuracy better than 1.2 parts per million, establishing an important milestone towards the realisation of a quantum current standard.

More recently, silicon quantum-dot pumps have also been investigated as candidates for accurate current standards, benefiting from their compatibility with semiconductor fabrication technology \cite{Rossi2014}. The possibility of operating multiple pumps in parallel offers a route towards increasing the output current while retaining the accuracy associated with single-electron transport.

These examples illustrate the versatility of quantum dots in precision measurement. Their ability to detect individual charge transitions, probe the thermal properties of electron reservoirs, and transfer electrons in a controlled manner connects quantum-scale phenomena directly to practical metrology.

\section{Dynamical Decoupling and AC Magnetometry}
\label{sec:dd_ac_magnetometry}

A spin sensor \cite{Degen2017} accumulates phase in response to an external magnetic field. Ramsey interferometry is commonly used to detect static or slowly varying fields. However, when the field oscillates in time, the phase accumulated during different portions of the measurement can partially cancel, reducing the sensitivity of the sensor. Dynamical decoupling provides a way to overcome this limitation by applying a sequence of control pulses that periodically reverses the sign of the spin's response to the external field. By choosing the timing of these pulses appropriately, the sensor can be made selectively sensitive to fields within a desired frequency range. This principle forms the basis of AC magnetometry.

\subsection{Phase accumulation in an AC field}

Consider a two-level spin system subjected to a time-dependent magnetic field along its quantisation axis. The interaction Hamiltonian can be written as
\begin{equation}
 H(t)=\frac{\hbar\gamma_e B_{\mathrm{ac}}(t)}{2}\sigma_z,
 \label{eq:ac_hamiltonian}
\end{equation}
where $\gamma_e$ is the gyromagnetic ratio and $\sigma_z$ is the Pauli operator. The two eigenstates of $\sigma_z$ acquire different phases during free evolution. The relative phase accumulated over a time interval $T$ is therefore
\begin{equation}
 \phi(T)=\gamma_e\int_0^T B_{\mathrm{ac}}(t)\,\mathrm{d}t.
 \label{eq:ac_phase_general}
\end{equation}

Consider an oscillating magnetic field of the form
\begin{equation}
 B_{\mathrm{ac}}(t)=B_{\mathrm{pk}}\cos(\omega_{\mathrm{ac}}t+\alpha),
 \label{eq:ac_field}
\end{equation}
where $B_{\mathrm{pk}}$ is the peak field amplitude, $\omega_{\mathrm{ac}}$ is the angular frequency, and $\alpha$ is the phase of the field at the beginning of the measurement. Substituting Eq.~\eqref{eq:ac_field} into Eq.~\eqref{eq:ac_phase_general}, we obtain
\begin{equation}
 \phi(T)=\gamma_e B_{\mathrm{pk}}
 \int_0^T\cos(\omega_{\mathrm{ac}}t+\alpha)\,\mathrm{d}t.
\end{equation}
Using the integral
\[
\int\cos(\omega_{\mathrm{ac}}t+\alpha)\,\mathrm{d}t
=\frac{1}{\omega_{\mathrm{ac}}}
\sin(\omega_{\mathrm{ac}}t+\alpha),
\]
the accumulated phase becomes
\begin{equation}
 \begin{aligned}
 \phi(T)
 &=\frac{\gamma_e B_{\mathrm{pk}}}{\omega_{\mathrm{ac}}}
 \left[\sin(\omega_{\mathrm{ac}}t+\alpha)\right]_0^T\\
 &=\frac{\gamma_e B_{\mathrm{pk}}}{\omega_{\mathrm{ac}}}
 \left[\sin(\omega_{\mathrm{ac}}T+\alpha)-\sin\alpha\right].
 \end{aligned}
 \label{eq:ac_free_phase}
\end{equation}
The accumulated phase depends on the initial phase $\alpha$ of the oscillating field. Depending on the duration of the measurement, contributions from different portions of the oscillation can partially cancel. Consequently, simply increasing the interrogation time does not necessarily increase the accumulated phase. A suitable sequence of control pulses can modify the phase accumulation and make the sensor selectively sensitive to the oscillating field.

\subsection{Hahn echo and dynamical decoupling}

The simplest example of dynamical decoupling is the Hahn-echo sequence, which consists of an initial $\pi/2$ pulse, a free-evolution period, a $\pi$ pulse and a second free-evolution period, followed by a final $\pi/2$ pulse for readout. The central $\pi$ pulse reverses the spin's response to subsequent field evolution. As a result, a static frequency offset accumulated during the first half of the sequence is cancelled by the phase accumulated during the second half.
To understand this cancellation, consider a constant magnetic field $B_0$. For a total free-evolution time $T$, with a $\pi$ pulse applied at $T/2$, the accumulated phase is
\begin{equation}
 \begin{aligned}
 \phi(T)
 &=\gamma_e\int_0^{T/2}B_0\,\mathrm{d}t
 -\gamma_e\int_{T/2}^{T}B_0\,\mathrm{d}t\\
 &=\gamma_e B_0\frac{T}{2}
 -\gamma_e B_0\frac{T}{2}\\
 &=0.
 \end{aligned}
\end{equation}
Thus, the Hahn-echo sequence cancels the phase arising from a static field. This also explains why the sequence can suppress the effects of slowly varying environmental fluctuations, provided they remain sufficiently correlated over the duration of the measurement.

For an oscillating field, however, the two contributions need not cancel. In fact, when the frequency of the AC field is appropriately matched to the pulse separation, the phase contributions from the two halves of the sequence add constructively. This makes the Hahn-echo sequence useful for detecting oscillating magnetic fields.
Dynamical decoupling generalises this idea by applying multiple $\pi$ pulses during the free-evolution period. The timing of these pulses determines the frequency range to which the sensor responds most strongly.

\subsection{Dynamical decoupling and the modulation function}

An ideal $\pi$ pulse reverses the sign of the spin's response to subsequent field evolution. The effect of a sequence of such pulses can be represented by a modulation function $y(t)$, which alternates between $+1$ and $-1$ at the pulse times:
\begin{equation}
 y(t)=
 \begin{cases}
 +1, & 0\leq t<t_1,\\
 -1, & t_1\leq t<t_2,\\
 +1, & t_2\leq t<t_3,\\
 \vdots & \vdots\\
 (-1)^N, & t_N\leq t\leq T.
 \end{cases}
\end{equation}
The accumulated phase is then written as
\begin{equation}
 \phi(T)=\gamma_e\int_0^T y(t)B_{\mathrm{ac}}(t)\,\mathrm{d}t.
 \label{eq:dd_phase_integral}
\end{equation}

The modulation function effectively changes the sign of the field contribution seen by the spin whenever a $\pi$ pulse is applied. Thus, the relevant quantity governing phase accumulation is the product $y(t)B_{\mathrm{ac}}(t)$.

\begin{figure}[h!]
    \centering
    \includegraphics[width=0.85\linewidth]{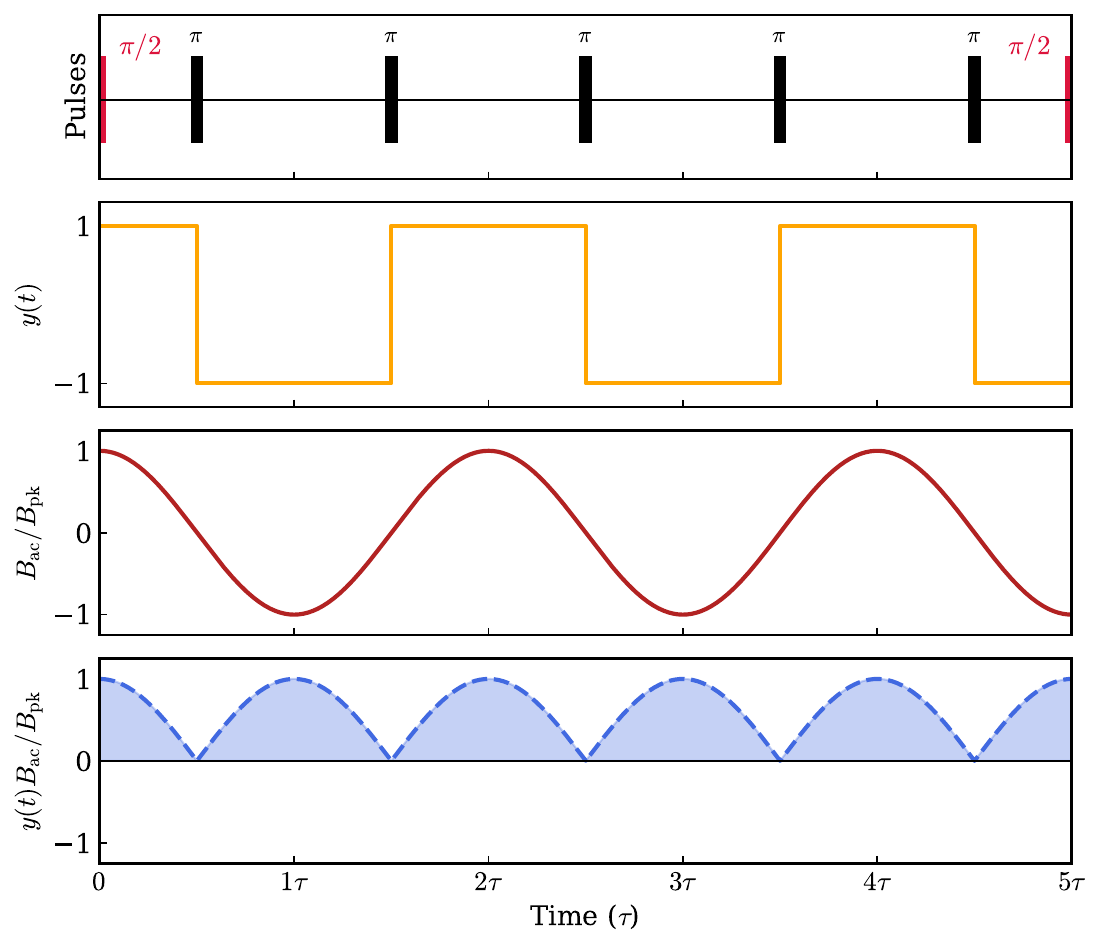}
    \caption{Dynamical-decoupling pulse sequence and the corresponding modulation of an AC magnetic field. The upper panel shows a five-pulse Carr--Purcell sequence, with $\pi$ pulses separated by a time interval $\tau$. The second panel shows the modulation function $y(t)$, which alternates between $+1$ and $-1$ at each $\pi$ pulse. The third panel shows the applied AC magnetic field $B_{\mathrm{ac}}(t)$, while the bottom panel illustrates the effective field $y(t)B_{\mathrm{ac}}(t)$ responsible for phase accumulation. When the pulse sequence is appropriately matched to the AC-field frequency, the effective field contributions add constructively.}
    \label{fig:dd_modulation_field}
\end{figure}

Figure~\ref{fig:dd_modulation_field} illustrates this principle for a five-pulse Carr--Purcell sequence. The upper panel shows the pulse sequence, consisting of an initial $\pi/2$ pulse, five equally spaced $\pi$ pulses and a final $\pi/2$ pulse. The second panel shows the corresponding modulation function, which changes sign at every $\pi$ pulse. The third panel represents the oscillating magnetic field, while the bottom panel shows the effective field $y(t)B_{\mathrm{ac}}(t)$ experienced by the spin. When the pulse timing is matched to the frequency of the AC field, the effective field contributions add constructively, leading to a larger accumulated phase.

\subsection{Frequency response and filter function}

Substituting Eq.~\eqref{eq:ac_field} into Eq.~\eqref{eq:dd_phase_integral} gives
\begin{equation}
 \phi(T)=\gamma_e B_{\mathrm{pk}}\int_0^T
 y(t)\cos(\omega_{\mathrm{ac}}t+\alpha)\,\mathrm{d}t.
 \label{eq:dd_phase_ac}
\end{equation}
Using the trigonometric identity
\[
\cos(\omega_{\mathrm{ac}}t+\alpha)
=\operatorname{Re}\left[e^{i(\omega_{\mathrm{ac}}t+\alpha)}\right],
\]
we can rewrite the phase as
\begin{equation}
 \phi(T)=\gamma_e B_{\mathrm{pk}}
 \operatorname{Re}\left[
 e^{i\alpha}\int_0^T
 y(t)e^{i\omega_{\mathrm{ac}}t}\,\mathrm{d}t
 \right].
\end{equation}
This motivates the definition of a complex response function
\begin{equation}
 Y(\omega)=\int_0^T y(t)e^{i\omega t}\,\mathrm{d}t.
 \label{eq:dd_complex_response}
\end{equation}
The accumulated phase can consequently be expressed as
\begin{equation}
 \phi(T)=\gamma_e B_{\mathrm{pk}}
 \operatorname{Re}\left[e^{i\alpha}Y(\omega_{\mathrm{ac}})\right].
 \label{eq:dd_phase_complex}
\end{equation}

The complex response function can be written in terms of its magnitude and phase:
\[
Y(\omega)=|Y(\omega)|e^{i\vartheta(\omega)}.
\]
Substituting this expression into Eq.~\eqref{eq:dd_phase_complex}, we obtain
\begin{equation}
 \phi(T)=\gamma_e B_{\mathrm{pk}}|Y(\omega_{\mathrm{ac}})|
 \cos\left[\alpha+\vartheta(\omega_{\mathrm{ac}})\right].
\end{equation}
Thus, the magnitude $|Y(\omega)|$ determines the amplitude of the response, while the argument of $Y(\omega)$ determines its phase offset. The response of a given pulse sequence to an oscillating magnetic field can therefore be understood in terms of its frequency-dependent response function.

For convenience, we define the normalized response as
\begin{equation}
 W(\omega)=\frac{|Y(\omega)|}{T}.
 \label{eq:dd_normalized_response}
\end{equation}
The square of this quantity,
\begin{equation}
 F(\omega)=W^2(\omega)=\frac{|Y(\omega)|^2}{T^2},
 \label{eq:dd_filter_function}
\end{equation}
is commonly used to represent the normalized filter function. It describes the relative sensitivity of the pulse sequence to different field frequencies. The response exhibits distinct passbands at frequencies for which the modulation function is synchronized with the oscillating field.

\subsection{Carr--Purcell sequence}

An important example of a dynamical-decoupling protocol is the Carr--Purcell (CP) sequence, in which a train of equally spaced $\pi$ pulses is applied during the free-evolution period. For a sequence containing $N$ ideal $\pi$ pulses, the pulse times are
\begin{equation}
 t_j=\left(j-\frac{1}{2}\right)\tau,
 \qquad j=1,2,\ldots,N,
 \label{eq:cp_pulse_times}
\end{equation}
where $\tau$ is the interval between successive sign changes of the modulation function. The total free-evolution time is
\begin{equation}
 T=N\tau.
\end{equation}

To calculate the frequency response, we evaluate the integral in Eq.~\eqref{eq:dd_complex_response} separately over the intervals between successive $\pi$ pulses. Since the modulation function alternates between $+1$ and $-1$, we have
\begin{equation}
 Y(\omega)=
 \sum_{j=0}^{N}(-1)^j
 \int_{t_j}^{t_{j+1}}e^{i\omega t}\,\mathrm{d}t,
\end{equation}
where we have introduced $t_0=0$ and $t_{N+1}=T$. Evaluating each integral gives
\begin{equation}
 Y(\omega)=\frac{1}{i\omega}
 \sum_{j=0}^{N}(-1)^j
 \left(e^{i\omega t_{j+1}}-e^{i\omega t_j}\right).
\end{equation}
Collecting the contributions from the pulse boundaries, we obtain
\begin{equation}
 Y(\omega)=\frac{(-1)^N e^{i\omega T}-1+
 2\displaystyle\sum_{j=1}^{N}(-1)^{j-1}e^{i\omega t_j}}{i\omega},
 \qquad \omega\ne0.
 \label{eq:cp_response_general}
\end{equation}

\begin{figure}[h!]
    \centering
    \includegraphics[width=0.85\linewidth]{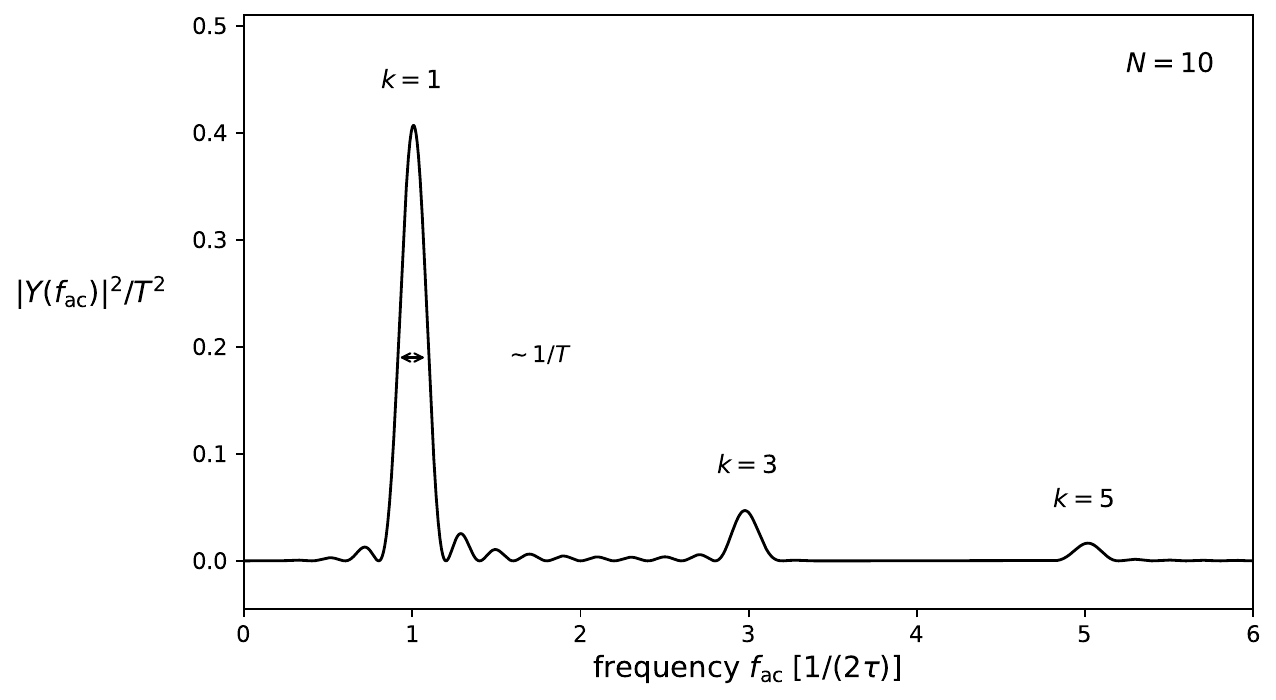}
    \caption{Normalized filter function $F(f_{\mathrm{ac}})=|Y(2\pi f_{\mathrm{ac}})|^2/T^2$ for a ten-pulse Carr--Purcell sequence. The horizontal axis is expressed in units of the fundamental frequency $1/(2\tau)$. The principal peak occurs at $k=1$, with additional peaks at the third and fifth harmonics ($k=3$ and $k=5$). The width of the principal peak scales approximately as $1/T$, where $T=N\tau$ is the total evolution time.}
    \label{fig:cp_filter_response}
\end{figure}

The resulting frequency response exhibits distinct passbands. The principal response occurs near
\begin{equation}
 f_{\mathrm{ac}}=\frac{1}{2\tau},
\end{equation}
with additional peaks at odd harmonics,
\begin{equation}
 f_{\mathrm{ac}}=\frac{k}{2\tau},
 \qquad k=1,3,5,\ldots,
\end{equation}
where $f_{\mathrm{ac}}=\omega_{\mathrm{ac}}/(2\pi)$. The finite interrogation time gives each passband a finite width, determining the frequency selectivity of the measurement.

Figure~\ref{fig:cp_filter_response} shows the normalized filter function for a ten-pulse Carr--Purcell sequence. The horizontal axis is expressed in units of the fundamental frequency $1/(2\tau)$. The strongest response occurs at the fundamental frequency ($k=1$), while smaller peaks appear at the third and fifth harmonics. The width of the principal peak is approximately proportional to $1/T$, illustrating the relationship between interrogation time and frequency selectivity.

\subsection{Readout probability and random field phase}

The accumulated phase is converted into a measurable population difference through a final analysis pulse. For a suitable preparation and readout basis, the transition probability can be written as
\begin{equation}
 P(T)=\frac{1}{2}\left[1-\cos\phi(T)\right]
 =\sin^2\left(\frac{\phi(T)}{2}\right).
 \label{eq:dd_readout_probability}
\end{equation}
The precise sign depends on the choice of final analysis pulse and the state assigned to the measured probability. Reversing this convention changes $1-\cos\phi$ to $1+\cos\phi$ without changing the frequency response.

In many experiments, the phase $\alpha$ of the oscillating field is not controlled and may vary randomly between successive measurements. In this case, the measured probability must be averaged over the possible field phases. Defining the accumulated phase amplitude as
\begin{equation}
 A=\gamma_e B_{\mathrm{pk}}|Y(\omega_{\mathrm{ac}})|,
 \label{eq:dd_phase_amplitude}
\end{equation}
we can write the phase as
\begin{equation}
 \phi(T)=A\cos\left[\alpha+\vartheta(\omega_{\mathrm{ac}})\right].
\end{equation}
For a uniformly distributed phase, the average transition probability is
\begin{equation}
 \begin{aligned}
 \langle P(T)\rangle
 &=\frac{1}{2\pi}\int_0^{2\pi}
 \frac{1-\cos(A\cos\alpha)}{2}\,\mathrm{d}\alpha\\
 &=\frac{1}{2}\left[
 1-\frac{1}{2\pi}\int_0^{2\pi}
 \cos(A\cos\alpha)\,\mathrm{d}\alpha
 \right].
 \end{aligned}
\end{equation}
Using the integral representation of the Bessel function,
\[
 J_0(A)=\frac{1}{2\pi}\int_0^{2\pi}
 \cos(A\cos\alpha)\,\mathrm{d}\alpha,
\]
we obtain
\begin{equation}
 \langle P(T)\rangle=\frac{1}{2}\left[1-J_0(A)\right],
 \label{eq:dd_random_phase_probability}
\end{equation}
where $J_0$ is the Bessel function of the first kind of order zero.

The peak and root-mean-square (RMS) amplitudes of a sinusoidal field are related by
\begin{equation}
 B_{\mathrm{pk}}=\sqrt{2}B_{\mathrm{rms}}.
\end{equation}
The phase amplitude can therefore also be expressed as
\begin{equation}
 A=\sqrt{2}\gamma_e B_{\mathrm{rms}}|Y(\omega_{\mathrm{ac}})|.
\end{equation}
This expression is particularly useful when reporting experimentally measured magnetic-field amplitudes.

\begin{figure}[h!]
    \centering
    \includegraphics[width=0.78\linewidth]{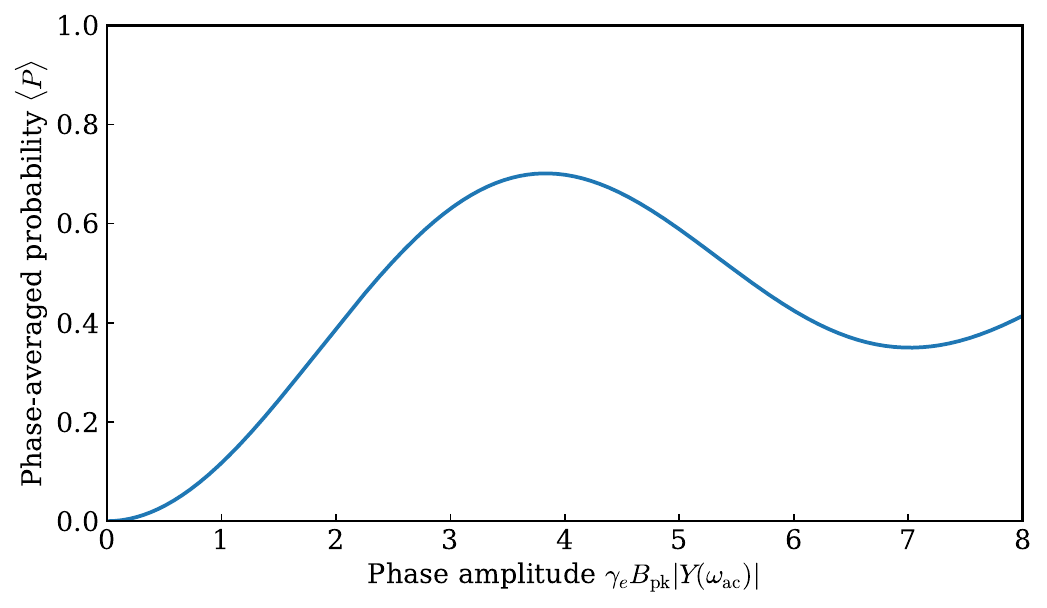}
    \caption{Readout probability averaged over a uniformly distributed phase of the AC magnetic field, plotted as a function of the accumulated phase amplitude $A$.}
    \label{fig:dd_phase_averaged_probability}
\end{figure}

\subsection{Frequency resolution}

The frequency response of a finite dynamical-decoupling sequence has a finite bandwidth, determined primarily by its total evolution time. Increasing the interrogation time generally narrows the response peaks and improves frequency selectivity. The characteristic frequency resolution is of the order
\begin{equation}
 \delta f_{\mathrm{ac}}\sim\frac{1}{T}.
\end{equation}
Thus, longer pulse sequences can distinguish more closely spaced frequencies. This can also be understood from the filter-function picture: a longer observation time produces a narrower frequency-domain response, allowing the sensor to distinguish signals with smaller frequency differences.
In practice, the achievable resolution is also limited by the coherence time of the sensor, pulse imperfections and other experimental constraints. Techniques such as continuous correlation spectroscopy can extend the effective observation time and further improve frequency resolution.

\section{Measurement Performance}
\label{sec:measurement_performance}

An important aspect of any quantum experiment is the ability to extract reliable information from measurements. Even when a quantum state can be prepared and manipulated with high precision, imperfections in the measurement process can limit the overall performance of the experiment. It is therefore useful to introduce a few quantities that characterize measurement performance. In particular, the signal-to-noise ratio (SNR), measurement fidelity, and sensitivity describe different aspects of the measurement process and are relevant in different experimental scenarios. Although these quantities are closely related, they are not interchangeable. We will introduce them in a general setting and use the NV centre in diamond as an illustrative example~\cite{hopper2018spinreadout}.

\subsection{Signal-to-Noise Ratio}

The signal-to-noise ratio (SNR) quantifies how clearly a measurement signal can be distinguished from its statistical fluctuations. Consider a measurement that produces a random variable $S$, with mean $\langle S\rangle$ and standard deviation $\sigma_S$. For a measurement of a single signal, the SNR is commonly defined as
\begin{equation}
\mathrm{SNR}=\frac{|\langle S\rangle|}{\sigma_S}.
\end{equation}
A large SNR indicates that the signal is much larger than its fluctuations, whereas a small SNR implies that the measurement is dominated by noise.

In quantum experiments, the objective is often to distinguish between two possible states, $|0\rangle$ and $|1\rangle$. In this case, it is more useful to define a differential SNR, which quantifies the separation between the two measurement outcomes relative to their statistical fluctuations:
\begin{equation}
\boxed{
\mathrm{SNR}=
\frac{|\langle S_0\rangle-\langle S_1\rangle|}
{\sqrt{\sigma_0^2+\sigma_1^2}}.
}
\label{eq:differential_snr}
\end{equation}
Here, $\langle S_i\rangle$ and $\sigma_i$ are the mean and standard deviation of the measurement signal when the system is prepared in state $|i\rangle$. This definition is particularly useful for comparing different measurement protocols.

As an example, consider optical readout of an NV centre in diamond. The two electronic spin states $m_s=0$ and $m_s=\pm1$ produce different fluorescence intensities under optical illumination. If the average number of detected photons is $\alpha_0$ for $m_s=0$ and $\alpha_1$ for $m_s=\pm1$, the differential SNR becomes
\begin{equation}
\mathrm{SNR}=
\frac{|\alpha_0-\alpha_1|}
{\sqrt{\sigma_0^2+\sigma_1^2}}.
\end{equation}
If photon shot noise is the dominant source of fluctuations, the photon counts follow Poisson statistics, such that $\sigma_i^2=\alpha_i$. Assuming $\alpha_0>\alpha_1$, we obtain
\begin{equation}
\boxed{
\mathrm{SNR}=
\frac{\alpha_0-\alpha_1}
{\sqrt{\alpha_0+\alpha_1}}.
}
\label{eq:photon_snr}
\end{equation}

It is useful to introduce the fluorescence contrast,
\begin{equation}
C=1-\frac{\alpha_1}{\alpha_0},
\end{equation}
which describes the relative difference between the two fluorescence signals. The SNR can then be expressed as
\begin{equation}
\mathrm{SNR}=
\sqrt{\alpha_0}\frac{C}{\sqrt{2-C}}.
\label{eq:snr_contrast}
\end{equation}
This expression separates the dependence of the SNR on photon collection efficiency and spin-dependent fluorescence contrast. Increasing the number of detected photons improves the SNR, even if the relative contrast remains unchanged.

A measurement can also be repeated multiple times to improve the statistical confidence. For $N$ statistically independent measurements, the mean signal difference remains unchanged, whereas the standard deviation of the averaged signal decreases as $1/\sqrt{N}$. Consequently,
\begin{equation}
\boxed{
\mathrm{SNR}_N=\sqrt{N}\,\mathrm{SNR}_1,
}
\label{eq:snr_averaging}
\end{equation}
where $\mathrm{SNR}_1$ is the SNR of a single measurement. This square-root scaling is a consequence of statistical averaging and is encountered in a wide variety of classical and quantum experiments.

\subsection{Measurement Fidelity}

While SNR quantifies the statistical separation between measurement outcomes, fidelity provides a more direct measure of how reliably a measurement identifies the state of a quantum system.

Consider a measurement designed to distinguish between two states, $|0\rangle$ and $|1\rangle$. Ideally, a measurement performed on $|0\rangle$ should always return the outcome $0$, and similarly, a measurement performed on $|1\rangle$ should always return the outcome $1$. In practice, however, measurement errors can occur. Let $e_0$ denote the probability of incorrectly identifying $|0\rangle$ as $|1\rangle$, and $e_1$ the probability of incorrectly identifying $|1\rangle$ as $|0\rangle$. Assuming that the two input states are equally likely, the average measurement fidelity is defined as
\begin{equation}
\boxed{
F=1-\frac{e_0+e_1}{2}.
}
\label{eq:measurement_fidelity}
\end{equation}
An ideal measurement has $F=1$, whereas a completely random assignment of the two outcomes gives $F=1/2$.

In practice, measurement outcomes can be assigned using a threshold. For example, in optical readout, if the number of detected photons exceeds a chosen threshold, the measurement is assigned to state $|0\rangle$; otherwise, it is assigned to state $|1\rangle$. The threshold is selected to minimize the probability of incorrect assignments.

Let $p_{0|0}$ denote the probability of obtaining outcome $0$ when the system is prepared in state $|0\rangle$, and $p_{0|1}$ the probability of obtaining outcome $0$ when the system is prepared in state $|1\rangle$. The two error probabilities are then
\begin{equation}
e_0=1-p_{0|0},
\qquad
e_1=p_{0|1}.
\end{equation}
The measurement fidelity becomes
\begin{equation}
F=\frac{1}{2}\left(p_{0|0}+1-p_{0|1}\right).
\label{eq:fidelity_probabilities}
\end{equation}

For this threshold-based measurement, the differential SNR is
\begin{equation}
\mathrm{SNR}=
\frac{p_{0|0}-p_{0|1}}
{\sqrt{
p_{0|0}(1-p_{0|0})+
p_{0|1}(1-p_{0|1})
}}.
\end{equation}
If the measurement errors are symmetric, $e_0=e_1$, the SNR and fidelity are related through
\begin{equation}
\boxed{
\mathrm{SNR}=
\frac{2F-1}{\sqrt{2F(1-F)}}.
}
\label{eq:snr_fidelity}
\end{equation}
Thus, a higher SNR generally corresponds to a higher measurement fidelity. For this particular binary measurement model, a fidelity greater than approximately $79\%$ corresponds to $\mathrm{SNR}>1$, which is commonly used as a criterion for single-shot readout.

It is important to note that measurement fidelity and SNR emphasize different aspects of the measurement. SNR is particularly useful when measurements are repeated and averaged to extract a weak signal, whereas fidelity is especially important when the outcome of an individual measurement must be identified reliably. This distinction becomes important when comparing quantum sensing and quantum information processing applications.

\subsection{Spin-Readout Noise}

For quantum sensing, the SNR alone does not completely characterize the measurement performance. The reason is that even an ideal measurement is subject to intrinsic quantum fluctuations arising from the probabilistic nature of quantum measurement. These fluctuations, known as quantum projection noise, establish the SQL for a single measurement.

Consider a quantum sensor in which an external parameter is mapped onto a rotation angle $\theta$ of a spin state. The measurement signal depends on this angle, and its mean value can be expressed as
\begin{equation}
\langle S\rangle=
\cos^2\left(\frac{\theta}{2}\right)\langle S_0\rangle+
\sin^2\left(\frac{\theta}{2}\right)\langle S_1\rangle,
\label{eq:spin_signal}
\end{equation}
where $\langle S_0\rangle$ and $\langle S_1\rangle$ are the mean signals corresponding to the two measurement basis states.

A small change in $\theta$ produces a corresponding change in the average signal. The minimum resolvable angular change is determined by the condition that this change becomes comparable to the measurement uncertainty:
\begin{equation}
\delta\theta=
\frac{\sigma_S}
{\left|\partial\langle S\rangle/\partial\theta\right|},
\label{eq:angular_resolution}
\end{equation}
where $\sigma_S$ is the standard deviation of the measured signal.

Even for an ideal projective measurement, the outcome is probabilistic. For an ideal binary measurement, the probability of obtaining outcome $0$ is
\begin{equation}
p_0(\theta)=\cos^2\left(\frac{\theta}{2}\right).
\end{equation}
The corresponding projection noise is binomial:
\begin{equation}
\sigma_{\mathrm{SQL}}=
\sqrt{p_0(1-p_0)}
=\frac{1}{2}|\sin\theta|.
\end{equation}
The derivative of the mean signal is
\begin{equation}
\left|\frac{\partial\langle S_{\mathrm{SQL}}\rangle}
{\partial\theta}\right|
=\frac{1}{2}|\sin\theta|.
\end{equation}
Consequently, the minimum resolvable angular change for an ideal measurement is
\begin{equation}
\delta\theta_{\mathrm{SQL}}=1.
\end{equation}
Here, the angle is expressed in radians, and the result assumes the normalization of the binary measurement described above.

Real measurements introduce additional noise due to imperfect state preparation, detection inefficiencies and other experimental imperfections. To quantify the effect of these imperfections relative to the SQL, we define the dimensionless spin-readout noise as
\begin{equation}
\boxed{
\sigma_R=
\left.
\frac{\sigma_S}
{\left|\partial\langle S\rangle/\partial\theta\right|}
\right|_{\theta=\theta_0}.
}
\label{eq:spin_readout_noise}
\end{equation}
With the normalization used here, $\sigma_R\geq1$, and $\sigma_R=1$ corresponds to an ideal measurement at the SQL. The experimentally resolvable angular change can therefore be expressed as
\begin{equation}
\boxed{
\delta\theta=\sigma_R\,\delta\theta_{\mathrm{SQL}}
=\sigma_R.
}
\end{equation}

The spin-readout noise is directly related to the differential SNR introduced earlier:
\begin{equation}
\boxed{
\sigma_R=\sqrt{1+\frac{2}{\mathrm{SNR}^2}}.
}
\label{eq:spin_readout_snr}
\end{equation}
In the limit of a large SNR, $\sigma_R$ approaches unity, indicating that the measurement approaches the SQL. Conversely, poor readout (small SNR) leads to a substantial increase in the effective measurement noise.

It is worth distinguishing spin-readout noise from quantum projection noise. Projection noise is intrinsic to the probabilistic measurement of a quantum state, whereas $\sigma_R$ quantifies the additional degradation introduced by an imperfect measurement process. The latter is particularly useful in quantum sensing because it allows different readout techniques to be compared in terms of their effect on the achievable sensitivity.

\subsection{Sensitivity and Measurement Overhead}

The sensitivity quantifies the smallest change in an external physical parameter that can be resolved for a given measurement time. It is commonly expressed as the minimum resolvable field multiplied by the square root of the total integration time. Thus, magnetic-field sensitivity is expressed in units of $\mathrm{T}/\sqrt{\mathrm{Hz}}$.

Consider a measurement cycle consisting of initialization, coherent evolution and readout. If the coherent evolution time is $T_{\mathrm{coh}}$, and the initialization and readout times are $t_I$ and $t_R$, respectively, the total duration of one measurement cycle is
\begin{equation}
\tau=T_{\mathrm{coh}}+t_I+t_R.
\label{eq:measurement_cycle}
\end{equation}
For statistically independent measurement cycles, the SNR increases as $\sqrt{N}$. Since the number of measurements performed in a total integration time $T_{\mathrm{int}}$ is approximately $N=T_{\mathrm{int}}/\tau$, the minimum resolvable change in the external parameter decreases as $1/\sqrt{T_{\mathrm{int}}}$. The sensitivity can therefore be written in the general form
\begin{equation}
\boxed{
\eta_x=f_x(\theta_0)\,\sigma_R\sqrt{\tau},
}
\label{eq:general_sensitivity}
\end{equation}
where $f_x(\theta_0)$ describes the conversion between the SQL-limited angular uncertainty and the physical parameter $x$, evaluated at the chosen operating point $\theta_0$. A smaller value of $\eta_x$ corresponds to a more sensitive measurement.

The role of coherence time and measurement overhead can be illustrated by considering DC and AC magnetic-field sensing. For DC magnetometry, the magnetic field is mapped onto a phase difference using a Ramsey sequence. The relevant coherence time is the inhomogeneous dephasing time $T_2^*$. The SQL-limited magnetic-field resolution is
\begin{equation}
f_{B_{\mathrm{dc}}}(\theta_0)=
\frac{\hbar}{g\mu_B T_2^*}\theta_0,
\end{equation}
where $g$ is the electronic $g$-factor and $\mu_B$ is the Bohr magneton. Taking $\theta_0=1$ rad, the corresponding sensitivity is
\begin{equation}
\boxed{
\eta_{B_{\mathrm{dc}}}=
\frac{\hbar}{g\mu_B}
\frac{\sqrt{T_2^*+t_I+t_R}}{T_2^*}
\sigma_R.
}
\label{eq:dc_magnetic_sensitivity}
\end{equation}

For AC magnetometry, a Hahn-echo or dynamical-decoupling sequence is used to accumulate phase from the oscillating magnetic field. The relevant coherence time is now $T_2$, which characterizes the decay of coherence under the refocusing sequence. For the commonly used Hahn-echo convention, the SQL-limited field resolution is
\begin{equation}
f_{B_{\mathrm{ac}}}(\theta_0)=
\frac{\pi\hbar}{2g\mu_B T_2}\theta_0.
\end{equation}
Taking $\theta_0=1$ rad, the corresponding sensitivity becomes
\begin{equation}
\boxed{
\eta_{B_{\mathrm{ac}}}=
\frac{\pi\hbar}{2g\mu_B}
\frac{\sqrt{T_2+t_I+t_R}}{T_2}
\sigma_R.
}
\label{eq:ac_magnetic_sensitivity}
\end{equation}

These expressions illustrate the importance of considering both the coherence properties of the quantum system and the quality of its measurement. A longer coherence time allows the spin to accumulate a larger phase from the external field, thereby improving sensitivity. However, initialization and readout overheads reduce the fraction of the experimental cycle available for coherent evolution. Similarly, an imperfect readout increases the effective measurement noise through the factor $\sigma_R$.

Two limiting cases are particularly instructive. When the measurement overhead is negligible compared with the coherence time, $t_I+t_R\ll T_{\mathrm{coh}}$, the sensitivity scales as
\begin{equation}
\eta_x\propto\frac{1}{\sqrt{T_{\mathrm{coh}}}}.
\end{equation}
On the other hand, when the measurement overhead dominates, $t_I+t_R\gg T_{\mathrm{coh}}$, the sensitivity scales as
\begin{equation}
\eta_x\propto
\frac{\sqrt{t_I+t_R}}{T_{\mathrm{coh}}}.
\end{equation}
Thus, improving the coherence time and reducing measurement overhead are both important for achieving high sensitivity. Furthermore, improving the readout SNR can compensate for some of the limitations imposed by an imperfect measurement process.

These considerations are particularly relevant for solid-state spin sensors such as NV centres in diamond. Several techniques have been developed to improve their readout performance, including resonant fluorescence, nuclear-spin-assisted readout and spin-to-charge conversion. However, improvements in readout quality can involve additional control operations or longer measurement durations. The appropriate measurement protocol must therefore be selected by considering both the improvement in readout performance and the additional experimental overhead~\cite{hopper2018spinreadout}.

\subsection{Quantum-State Fidelity}

So far, we have used fidelity to quantify the reliability of assigning a measurement outcome to a quantum state. In quantum information processing, fidelity has a broader meaning: it quantifies the similarity between two quantum states, for example, an experimentally prepared state and an ideal target state.

For two pure states $|\psi\rangle$ and $|\phi\rangle$, the quantum-state fidelity is defined as
\begin{equation}
\boxed{
F(|\psi\rangle,|\phi\rangle)
=|\langle\psi|\phi\rangle|^2.
}
\label{eq:pure_state_fidelity}
\end{equation}
The fidelity ranges from zero to one. Identical states have unit fidelity, whereas orthogonal states have zero fidelity.

For general mixed states described by density matrices $\rho$ and $\sigma$, the fidelity is given by the squared Uhlmann fidelity,
\begin{equation}
\boxed{
F(\rho,\sigma)=
\left[
\mathrm{Tr}\sqrt{\sqrt{\rho}\,\sigma\sqrt{\rho}}
\right]^2.
}
\label{eq:mixed_state_fidelity}
\end{equation}
This definition reduces to the pure-state expression when both states are pure.

Quantum-state fidelity is an important metric for quantifying the accuracy of quantum-state preparation, quantum gates and quantum information processing protocols. For example, if an experimental procedure is intended to prepare a target state $|\psi_{\mathrm{target}}\rangle$, its performance can be quantified by comparing the experimentally reconstructed density matrix $\rho_{\mathrm{exp}}$ with the ideal target state:
\begin{equation}
F=
\langle\psi_{\mathrm{target}}|
\rho_{\mathrm{exp}}
|\psi_{\mathrm{target}}\rangle.
\end{equation}
A high fidelity indicates that the prepared state is close to the intended state.

It is important to distinguish quantum-state fidelity from measurement fidelity. The former quantifies the similarity between quantum states, whereas the latter quantifies the probability of correctly identifying a state through a measurement. Both are essential for quantum information processing: high state and gate fidelities are required to preserve quantum information during computation, while high measurement fidelity is required to reliably extract the computational results.

\subsection*{Choosing the Appropriate Performance Metric}

The quantities discussed above describe different aspects of a measurement and are useful in different contexts. The SNR provides a general measure of how well measurement signals can be distinguished and is particularly useful when comparing different detection schemes. Spin-readout noise quantifies the degradation of measurement performance relative to the SQL and is especially useful for evaluating quantum sensors. Similarly, sensitivity is the relevant figure of merit when the objective is to resolve small changes in an external physical parameter. Finally, measurement fidelity is important when the objective is to reliably identify the state of a quantum system in an individual measurement. 

For example, quantum sensing experiments often rely on repeated measurements and time averaging to detect weak external fields. In this case, spin-readout noise and sensitivity are particularly useful metrics. In quantum information processing, however, the outcome of an individual measurement may determine the subsequent operation of a quantum circuit. High measurement fidelity is therefore essential. Similarly, high quantum-state and gate fidelities are required to ensure that quantum operations preserve the intended quantum states.


\section{Quantum Information Processing}

Having established the physical principles of qubit manipulation, gate operations, and measurement in the preceding sections, we now turn to a few representative examples of quantum information processing. This section is intentionally kept relatively brief, as a wealth of excellent resources is already available on quantum algorithms and their implementation. Once an algorithm has been specified as a quantum circuit, its implementation on a given hardware platform involves decomposing the circuit into the available native gates and incorporating the required measurements and feed-forward operations. Since we have already discussed the physical implementation of quantum gates and readout protocols, the basic circuit compilation process should be relatively straightforward at this level. In practice, however, making a quantum algorithm executable on real hardware requires considerable expertise in quantum computation and algorithm design. In particular, optimising the circuit to minimise its depth, gate count, and accumulated errors is essential for making the computation practical. A detailed discussion of quantum algorithms and circuit optimisation is beyond the scope of these notes; instead, we focus on a few protocols that illustrate the underlying principles and their experimental implementation.

\subsection{Quantum Memory Using SWAP Operations}

An important application of coupled quantum systems is the storage and retrieval of quantum information. In many physical platforms, different degrees of freedom offer complementary advantages. For example, an electronic spin can be manipulated and measured efficiently, whereas a nearby nuclear spin may exhibit a substantially longer coherence time. By transferring quantum information between these two degrees of freedom, one can use the electronic spin for fast quantum operations and the nuclear spin as a quantum memory.

A particularly useful example is provided by the nitrogen-vacancy (NV) centre in diamond. The electronic spin of the NV centre can be coupled to nearby nuclear spins, such as the intrinsic $^{14}$N or $^{15}$N nuclear spin, or neighbouring $^{13}$C nuclear spins, through the hyperfine interaction. This interaction allows quantum information to be transferred between the electronic and nuclear spins.

Consider two coupled qubits, labelled $e$ and $n$, representing an electronic spin and a nuclear spin, respectively. An arbitrary electronic spin state can be written as
\begin{equation}
|\psi\rangle_e=\alpha|0\rangle_e+\beta|1\rangle_e,
\end{equation}
where $|\alpha|^2+|\beta|^2=1$. Suppose that the nuclear spin is initially prepared in the state $|0\rangle_n$. The combined state is then
\begin{equation}
|\Psi_{\mathrm{initial}}\rangle
=(\alpha|0\rangle_e+\beta|1\rangle_e)
\otimes |0\rangle_n.
\end{equation}
Our objective is to transfer the electronic spin state to the nuclear spin, leaving the electronic spin in a known state. This operation is achieved using a SWAP gate.

The SWAP gate exchanges the states of two qubits according to
\begin{equation}
\mathrm{SWAP}|a\rangle_e|b\rangle_n
=|b\rangle_e|a\rangle_n,
\end{equation}
where $a,b\in\{0,1\}$. In the computational basis
$\{|00\rangle,|01\rangle,|10\rangle,|11\rangle\}$, its matrix representation is
\begin{equation}
\mathrm{SWAP}=
\begin{pmatrix}
1&0&0&0\\
0&0&1&0\\
0&1&0&0\\
0&0&0&1
\end{pmatrix}.
\end{equation}
Applying this operation to the initial state gives
\begin{equation}
\begin{aligned}
|\Psi_{\mathrm{final}}\rangle
&=\mathrm{SWAP}|\Psi_{\mathrm{initial}}\rangle\\
&=|0\rangle_e\otimes
(\alpha|0\rangle_n+\beta|1\rangle_n).
\end{aligned}
\end{equation}
The electronic spin is now in the state $|0\rangle_e$, while the nuclear spin contains the original quantum state. The quantum information has therefore been transferred from the electronic spin to the nuclear spin without measuring or otherwise disturbing the encoded superposition.

\paragraph{Implementation using CNOT gates.}

An interesting feature of the SWAP operation is that it can be decomposed into three controlled-NOT (CNOT) gates:
\begin{equation}
\boxed{
\mathrm{SWAP}_{en}
=
\mathrm{CNOT}_{e\rightarrow n}
\mathrm{CNOT}_{n\rightarrow e}
\mathrm{CNOT}_{e\rightarrow n}.
}
\label{eq:swap_decomposition}
\end{equation}
Here, the first subscript denotes the control qubit and the second denotes the target qubit. A CNOT gate flips the target qubit whenever the control qubit is in state $|1\rangle$:
\begin{equation}
\begin{aligned}
|0\rangle|b\rangle&\longrightarrow |0\rangle|b\rangle,\\
|1\rangle|b\rangle&\longrightarrow |1\rangle|b\oplus1\rangle.
\end{aligned}
\end{equation}
The action of the three gates on the initial state can be followed explicitly:
\begin{align}
(\alpha|0\rangle+\beta|1\rangle)|0\rangle
&\xrightarrow{\mathrm{CNOT}_{e\rightarrow n}}
\alpha|00\rangle+\beta|11\rangle\\
&\xrightarrow{\mathrm{CNOT}_{n\rightarrow e}}
\alpha|00\rangle+\beta|01\rangle\\
&\xrightarrow{\mathrm{CNOT}_{e\rightarrow n}}
\alpha|00\rangle+\beta|01\rangle.
\end{align}
Thus, the final state is
\begin{equation}
|\Psi_{\mathrm{final}}\rangle
=|0\rangle_e\otimes
(\alpha|0\rangle_n+\beta|1\rangle_n),
\end{equation}
as expected.

\begin{figure}[h!]
    \centering
    \begin{quantikz}
    \lstick{$|\psi\rangle_e$} & \ctrl{1} & \targ{} & \ctrl{1} & \rstick{$|0\rangle_e$}\\
    \lstick{$|0\rangle_n$} & \targ{} & \ctrl{-1} & \targ{} & \rstick{$|\psi\rangle_n$}
    \end{quantikz}
    \caption{Quantum state transfer from an electronic spin to a nuclear spin using a SWAP operation, decomposed into three CNOT gates. The electronic spin is initially prepared in an arbitrary state $|\psi\rangle$, while the nuclear spin is initialized in $|0\rangle$. After the operation, the electronic spin is in $|0\rangle$ and the nuclear spin contains the original quantum state.}
    \label{fig:swap_quantum_memory}
\end{figure}
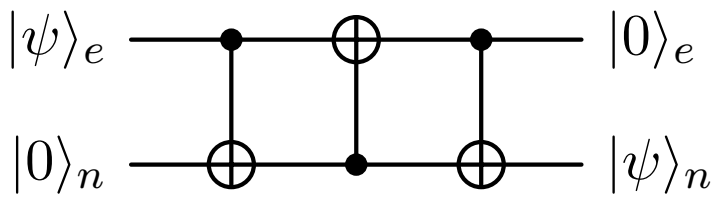

In an NV centre, the controlled operations can be implemented using the hyperfine interaction between the electronic and nuclear spins, together with appropriate microwave and radio-frequency control pulses. The hyperfine interaction makes the nuclear-spin transition frequencies depend on the electronic spin state, allowing conditional nuclear-spin operations. Conversely, microwave transitions can be selectively addressed depending on the nuclear-spin state. These conditional operations provide the building blocks required for implementing two-qubit gates.

\paragraph{Storage and retrieval of quantum information.}

Once the quantum state has been transferred to the nuclear spin, the electronic spin can be used for other operations or measurements while the nuclear spin stores the information. After a suitable storage interval, the state can be retrieved by applying another SWAP operation. Since the SWAP gate is its own inverse,
\begin{equation}
\mathrm{SWAP}^2=\mathbb{I},
\end{equation}
the original electronic spin state is recovered:
\begin{equation}
|0\rangle_e\otimes|\psi\rangle_n
\xrightarrow{\mathrm{SWAP}}
|\psi\rangle_e\otimes|0\rangle_n.
\end{equation}

The quality of the memory can be quantified using quantum-state fidelity. If the initial electronic state is $|\psi\rangle$ and the retrieved electronic state is described by the density matrix $\rho_e$, the state-transfer fidelity is
\begin{equation}
F=\langle\psi|\rho_e|\psi\rangle.
\end{equation}
An ideal memory has $F=1$, whereas decoherence during storage and imperfect gate operations reduce the fidelity.

For example, if the nuclear spin undergoes pure dephasing during a storage time $t$, its density matrix evolves as
\begin{equation}
\rho_n(t)=
\begin{pmatrix}
|\alpha|^2 & \alpha\beta^*e^{-t/T_{2,n}}\\
\alpha^*\beta e^{-t/T_{2,n}} & |\beta|^2
\end{pmatrix},
\end{equation}
where $T_{2,n}$ is the nuclear-spin coherence time. After retrieving the state, the fidelity relative to the original state is
\begin{equation}
F(t)=|\alpha|^4+|\beta|^4+
2|\alpha\beta|^2e^{-t/T_{2,n}}.
\end{equation}
For an equal superposition, $\alpha=\beta=1/\sqrt{2}$, this reduces to
\begin{equation}
F(t)=\frac{1}{2}\left(1+e^{-t/T_{2,n}}\right).
\end{equation}
This illustrates how a longer nuclear-spin coherence time enables more faithful storage of quantum information.

The example demonstrates an important principle of quantum information processing: different physical degrees of freedom can be used for different tasks, and quantum gates allow information to be transferred between them. This approach has been demonstrated experimentally in a GaAs quantum dot, where SWAP operations were used to transfer quantum information between an electron spin and a collective nuclear-spin register comprising approximately 13,000 nuclei, followed by storage and retrieval of the state \cite{Appel2025}.

\subsection{Quantum Teleportation}

Quantum teleportation is a protocol that allows an arbitrary quantum state to be transferred from one location to another using a shared entangled state and classical communication. The protocol does not involve the physical transfer of the quantum system itself. Instead, the quantum information is reconstructed at the receiving end using the correlations provided by entanglement.

Consider three qubits labelled 1, 2, and 3. Alice possesses qubits 1 and 2, while Bob possesses qubit 3. The objective is to transfer an unknown quantum state
\begin{equation}
    |\psi\rangle_1=\alpha|0\rangle_1+\beta|1\rangle_1,
\end{equation}
where $|\alpha|^2+|\beta|^2=1$, from Alice to Bob. Initially, qubits 2 and 3 are prepared in the state $|00\rangle_{23}$. Alice and Bob then generate a maximally entangled Bell pair by applying a Hadamard gate to qubit 2, followed by a CNOT gate with qubit 2 as the control and qubit 3 as the target. The resulting state is
\begin{align}
    |\Phi^+\rangle_{23}
    &=\mathrm{CNOT}_{2\rightarrow3}
    (H_2|00\rangle_{23})\\
    &=\frac{1}{\sqrt{2}}
    \left(|00\rangle_{23}+|11\rangle_{23}\right).
\end{align}
This is one of the four maximally entangled Bell states.

The initial three-qubit state, after preparing the Bell pair, is therefore
\begin{equation}
    |\Psi_0\rangle
    =|\psi\rangle_1\otimes|\Phi^+\rangle_{23}
    =\frac{1}{\sqrt{2}}
    (\alpha|0\rangle_1+\beta|1\rangle_1)
    (|00\rangle_{23}+|11\rangle_{23}).
    \label{eq:teleportation_initial}
\end{equation}
Expanding this expression in the computational basis gives
\begin{equation}
    |\Psi_0\rangle
    =\frac{1}{\sqrt{2}}\left[
    \alpha(|000\rangle+|011\rangle)
    +\beta(|100\rangle+|111\rangle)
    \right].
\end{equation}
Here and in the following, the order of the qubits in the three-qubit basis states is $1,2,3$.

Alice now performs a Bell-state measurement on qubits 1 and 2. This measurement is implemented using a CNOT gate with qubit 1 as the control and qubit 2 as the target, followed by a Hadamard gate on qubit 1. We can follow the evolution of the state through these two operations.

First, applying the CNOT gate gives
\begin{align}
    |\Psi_1\rangle
    &=\mathrm{CNOT}_{1\rightarrow2}|\Psi_0\rangle\\
    &=\frac{1}{\sqrt{2}}\left[
    \alpha(|000\rangle+|011\rangle)
    +\beta(|110\rangle+|101\rangle)
    \right].
    \label{eq:teleportation_after_cnot}
\end{align}
Next, applying a Hadamard gate to qubit 1, using
$H|0\rangle=(|0\rangle+|1\rangle)/\sqrt{2}$ and
$H|1\rangle=(|0\rangle-|1\rangle)/\sqrt{2}$, gives
\begin{align}
    |\Psi_2\rangle
    &=H_1|\Psi_1\rangle\\
    &=\frac{1}{2}\big[
    \alpha(|000\rangle+|100\rangle
          +|011\rangle+|111\rangle)
    \nonumber\\
    &\qquad+\beta(|010\rangle-|110\rangle
          +|001\rangle-|101\rangle)
    \big].
    \label{eq:teleportation_after_hadamard}
\end{align}
Regrouping the terms according to the states of qubits 1 and 2, we obtain
\begin{align}
    |\Psi_2\rangle=\frac{1}{2}\big[
    &|00\rangle_{12}(\alpha|0\rangle+\beta|1\rangle)_3
    \nonumber\\
    +&|01\rangle_{12}(\beta|0\rangle+\alpha|1\rangle)_3
    \nonumber\\
    +&|10\rangle_{12}(\alpha|0\rangle-\beta|1\rangle)_3
    \nonumber\\
    +&|11\rangle_{12}(\beta|0\rangle-\alpha|1\rangle)_3
    \big].
    \label{eq:teleportation_expansion}
\end{align}
This expression shows explicitly how the state of Bob's qubit is correlated with the measurement outcomes of Alice's two qubits.

Alice now measures qubits 1 and 2 in the computational basis. Let the corresponding measurement outcomes be $m_0$ and $m_1$, respectively, with each taking the value 0 or 1. Depending on these outcomes, Bob's qubit is projected into one of four possible states. The required corrections are summarized below:
\begin{equation}
\begin{array}{c|c|c}
\text{Measurement outcome}
&\text{State of qubit 3}
&\text{Correction}\\
\hline
(m_0,m_1)=(0,0)
&\alpha|0\rangle+\beta|1\rangle
&I\\
(m_0,m_1)=(0,1)
&\beta|0\rangle+\alpha|1\rangle
&X\\
(m_0,m_1)=(1,0)
&\alpha|0\rangle-\beta|1\rangle
&Z\\
(m_0,m_1)=(1,1)
&\beta|0\rangle-\alpha|1\rangle
&ZX
\end{array}
\end{equation}
Thus, Bob can recover the original state by applying the conditional operations
\begin{equation}
    U_{\mathrm{corr}}=Z^{m_0}X^{m_1}.
    \label{eq:teleportation_correction}
\end{equation}
The order of operations in the circuit is $X^{m_1}$ followed by $Z^{m_0}$, corresponding to the operator $Z^{m_0}X^{m_1}$. For the outcome $(m_0,m_1)=(1,1)$, this correction recovers the original state up to an overall phase of $-1$, which has no physical consequence.

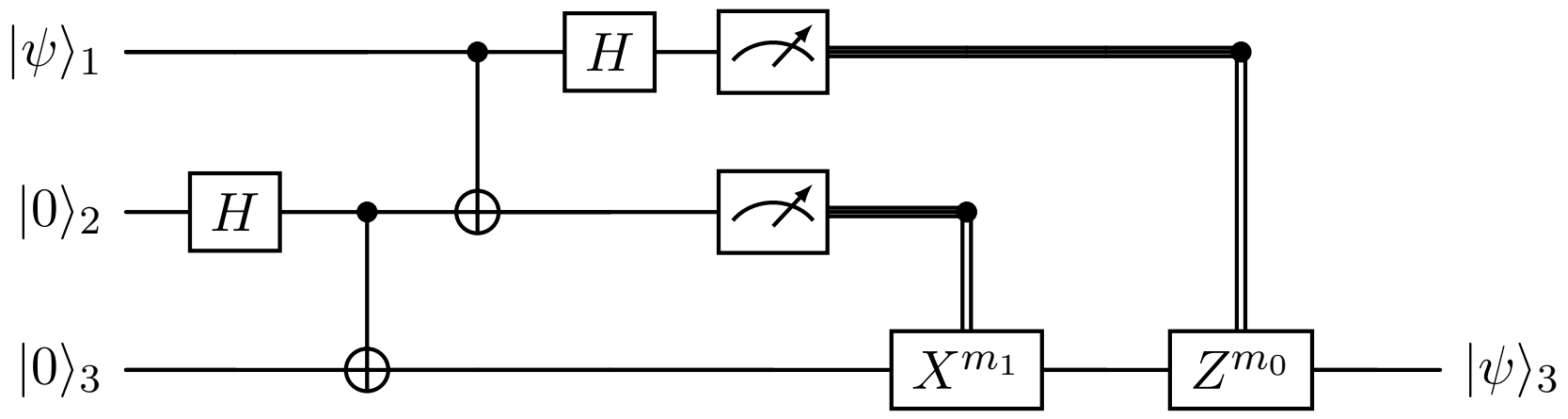
\begin{figure}[h!]
    \centering
    \begin{quantikz}[row sep=0.55cm,column sep=0.45cm]
    \lstick{$|\psi\rangle_1$}
        & \qw
        & \qw
        & \ctrl{1}
        & \gate{H}
        & \meter{}
        & \cw
        & \cw
        & \cwbend{2}
    \\
    \lstick{$|0\rangle_2$}
        & \gate{H}
        & \ctrl{1}
        & \targ{}
        & \qw
        & \meter{}
        & \cwbend{1}
    \\
    \lstick{$|0\rangle_3$}
        & \qw
        & \targ{}
        & \qw
        & \qw
        & \qw
        & \gate{X^{m_1}}
        & \qw
        & \gate{Z^{m_0}}
        & \qw
        & \rstick{$|\psi\rangle_3$}
    \end{quantikz}
    \caption{Quantum teleportation circuit. A Bell pair
    $|\Phi^+\rangle_{23}$ is first prepared using a Hadamard and a
    CNOT gate. Alice then performs a Bell-state measurement on qubits
    1 and 2. The resulting classical bits $m_0$ and $m_1$ control the
    conditional $Z$ and $X$ operations, respectively, on Bob's qubit 3.}
    \label{fig:quantum_teleportation}
\end{figure}

The complete teleportation protocol is illustrated in Fig.~\ref{fig:quantum_teleportation}. The first two gates prepare the entangled pair $|\Phi^+\rangle_{23}$, while the subsequent CNOT and Hadamard gates implement Alice's Bell-state measurement. The measurement outcomes are transmitted to Bob through classical communication channels and control the corresponding Pauli operations on his qubit. After these conditional operations, qubit 3 is in the state $|\psi\rangle$, completing the teleportation protocol.

An important feature of quantum teleportation is that Alice does not need to know the amplitudes $\alpha$ and $\beta$ to transfer the state. Furthermore, the original state is destroyed by the measurement, consistent with the no-cloning theorem. The protocol therefore transfers quantum information rather than creating a copy of the initial state. Since Alice must communicate two classical bits to Bob, the protocol does not allow faster-than-light transmission of information. A solid-state implementation of quantum-state teleportation has recently been demonstrated between mobile electron-spin qubits in a silicon quantum-dot device, with the qubits transported towards one another before the teleportation operation \cite{Matsumoto2026}.

\subsection{The Deutsch Algorithm}

The Deutsch algorithm is one of the simplest examples demonstrating how a quantum computer can outperform a classical computer in a computational task. It illustrates how quantum superposition and interference can be used to extract global information about a function with fewer evaluations than would be required classically.

Consider a Boolean function
\begin{equation}
    f:\{0,1\}\rightarrow\{0,1\},
\end{equation}
which takes a single binary input and produces a binary output. We are promised that the function is either \textit{constant}, meaning that it returns the same output for both possible inputs, or \textit{balanced}, meaning that it returns different outputs. There are four possible functions satisfying this promise:
\begin{align}
    f_1(0)=0,\quad &f_1(1)=0,\\
    f_2(0)=1,\quad &f_2(1)=1,\\
    f_3(0)=0,\quad &f_3(1)=1,\\
    f_4(0)=1,\quad &f_4(1)=0.
\end{align}
The first two functions are constant, while the last two are balanced. The task is to determine whether the function is constant or balanced.

A classical deterministic computer must evaluate the function at both possible inputs to distinguish these two cases. A single evaluation is insufficient because the output at the other input remains unknown. A quantum computer, however, can solve this problem using a single evaluation of the function through a quantum oracle.

\textbf{Quantum oracle and initial state}

The function is encoded in a two-qubit unitary operation, known as the oracle, defined by
\begin{equation}
    U_f|x,y\rangle=|x,y\oplus f(x)\rangle,
    \label{eq:deutsch_oracle}
\end{equation}
where $\oplus$ denotes addition modulo 2. The first qubit contains the input to the function, while the second qubit acts as an auxiliary register that stores the function output through a controlled bit flip.

We initialize the two qubits in the state
\begin{equation}
    |\Psi_0\rangle=|0\rangle\otimes|1\rangle.
\end{equation}
Applying a Hadamard gate to each qubit produces
\begin{align}
    |\Psi_1\rangle
    &=(H\otimes H)|0\rangle|1\rangle\\
    &=\frac{1}{2}(|0\rangle+|1\rangle)
    (|0\rangle-|1\rangle)\\
    &=\frac{1}{\sqrt{2}}(|0\rangle+|1\rangle)
    \otimes|-\rangle,
    \label{eq:deutsch_initial}
\end{align}
where $|-\rangle=(|0\rangle-|1\rangle)/\sqrt{2}$.

\textbf{Phase kickback}

The next step is to apply the oracle $U_f$ to the two-qubit state. To understand its action, consider its effect on a general state of the form $|x\rangle|-\rangle$:
\begin{align}
    U_f|x\rangle|-\rangle
    &=\frac{1}{\sqrt{2}}
    U_f\left(|x,0\rangle-|x,1\rangle\right)\\
    &=\frac{1}{\sqrt{2}}
    \left(|x,f(x)\rangle-|x,1\oplus f(x)\rangle\right)\\
    &=(-1)^{f(x)}|x\rangle|-\rangle.
    \label{eq:deutsch_phase_kickback}
\end{align}
Thus, the action of the oracle is to introduce a phase factor $(-1)^{f(x)}$ on the first qubit, while the auxiliary qubit remains in the state $|-\rangle$. This phenomenon is known as \textit{phase kickback}.

Applying the oracle to the state in Eq.~\eqref{eq:deutsch_initial}, we obtain
\begin{equation}
    |\Psi_2\rangle
    =\frac{1}{\sqrt{2}}
    \left[(-1)^{f(0)}|0\rangle
    +(-1)^{f(1)}|1\rangle\right]
    \otimes|-\rangle.
    \label{eq:deutsch_after_oracle}
\end{equation}
The information about both function values is now encoded in the relative phase of the first qubit.

\textbf{Interference and measurement}

Finally, we apply a Hadamard gate to the first qubit. Using
\begin{equation}
    H|0\rangle=\frac{|0\rangle+|1\rangle}{\sqrt{2}},
    \qquad
    H|1\rangle=\frac{|0\rangle-|1\rangle}{\sqrt{2}},
\end{equation}
the resulting state becomes
\begin{align}
    |\Psi_3\rangle
    &=\frac{1}{2}\big[
    (-1)^{f(0)}(|0\rangle+|1\rangle)
    \nonumber\\
    &\qquad\qquad+
    (-1)^{f(1)}(|0\rangle-|1\rangle)
    \big]\otimes|-\rangle\\
    &=\left[
    \frac{(-1)^{f(0)}+(-1)^{f(1)}}{2}|0\rangle
    \right.\nonumber\\
    &\qquad\left.+
    \frac{(-1)^{f(0)}-(-1)^{f(1)}}{2}|1\rangle
    \right]\otimes|-\rangle.
    \label{eq:deutsch_final_state}
\end{align}
The final Hadamard gate converts the relative phase information into a measurable population difference. Measuring the first qubit in the computational basis therefore gives
\begin{equation}
    \boxed{
    \begin{aligned}
        P(0)&=1,\quad &&\text{if }f\text{ is constant},\\
        P(1)&=1,\quad &&\text{if }f\text{ is balanced}.
    \end{aligned}}
    \label{eq:deutsch_result}
\end{equation}
Thus, a measurement outcome of $0$ identifies a constant function, while an outcome of $1$ identifies a balanced function.

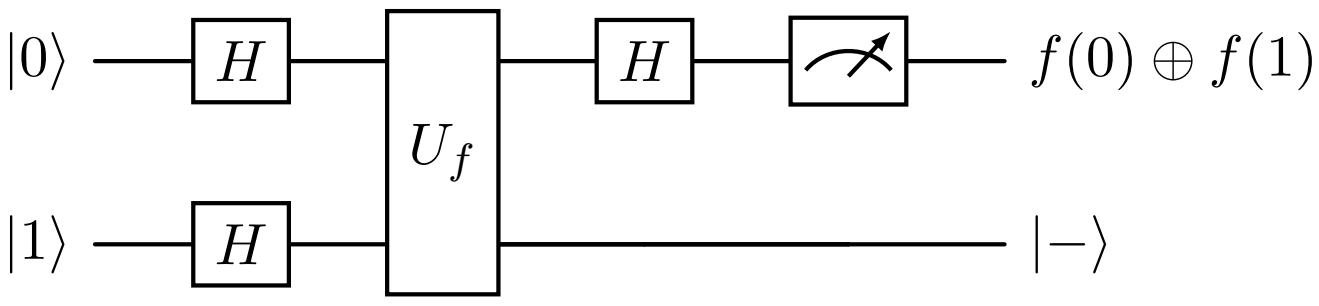
\begin{figure}[h!]
    \centering
    \begin{quantikz}[row sep=0.55cm,column sep=0.65cm]
    \lstick{$|0\rangle$}
        & \gate{H}
        & \gate[wires=2]{U_f}
        & \gate{H}
        & \meter{}
        & \rstick{$f(0)\oplus f(1)$}
    \\
    \lstick{$|1\rangle$}
        & \gate{H}
        & 
        & \qw
        & \qw
        & \rstick{$|-\rangle$}
    \end{quantikz}
    \caption{Quantum circuit implementing the Deutsch algorithm. The
    two Hadamard gates prepare the initial superposition, the oracle
    encodes the function values into a relative phase, and the final
    Hadamard gate converts this phase information into a measurable
    outcome.}
    \label{fig:deutsch_circuit}
\end{figure}

The complete circuit is shown in Fig.~\ref{fig:deutsch_circuit}. The oracle is queried only once, yet the final measurement determines whether the function is constant or balanced. This is in contrast to the classical deterministic approach, which requires two function evaluations in the worst case. The advantage arises not simply from evaluating the function on a superposition of inputs, but from encoding the function values as relative phases and using interference to extract the desired information.

The Deutsch algorithm is a simple demonstration of how quantum interference can be exploited for computation. Although the example involves only two possible inputs, the same underlying principle can be extended to functions with many inputs, leading to more general quantum algorithms. The algorithm has been experimentally implemented at room temperature using the electronic spin of a single nitrogen-vacancy centre in diamond, with the spin-$1$ manifold providing the computational and auxiliary states required for the protocol \cite{Shi2010}.

\subsection{Quantum Error Detection and Correction}

Quantum information is inherently susceptible to errors arising from interactions with the surrounding environment and imperfections in control and measurement operations. Such errors can alter the state of a qubit and compromise the outcome of a quantum computation. Quantum error detection and correction provide a framework for identifying and correcting these errors without directly measuring the quantum information being processed.

Unlike classical information, an unknown quantum state cannot simply be copied to create redundant copies for protection, owing to the no-cloning theorem. Instead, quantum error detection and correction encode the information of a logical qubit into a larger Hilbert space using multiple physical qubits. Measurements of suitably chosen observables can then reveal information about errors without revealing the logical state itself.

We begin with a simple two-qubit encoding to illustrate the principle of quantum error detection, before considering a three-qubit repetition code that can also identify and correct certain errors.

\textbf{Dual-rail encoding and error detection}

Consider encoding a logical qubit using two physical qubits, with the logical basis states defined as
\begin{equation}
    |0_L\rangle=|01\rangle,\qquad
    |1_L\rangle=|10\rangle.
\end{equation}
An arbitrary logical state is therefore represented as
\begin{equation}
    |\psi_L\rangle
    =\alpha|01\rangle+\beta|10\rangle,
    \label{eq:dual_rail_state}
\end{equation}
where $|\alpha|^2+|\beta|^2=1$. This encoding is known as dual-rail encoding because the logical information is stored in which of the two physical qubits is in the state $|1\rangle$. Equivalently, the logical subspace contains exactly one excitation.

To detect a bit-flip error, we measure the parity operator
\begin{equation}
    S=Z_1Z_2.
    \label{eq:dual_rail_stabilizer}
\end{equation}
Both logical basis states are eigenstates of this operator with eigenvalue $-1$:
\begin{align}
    S|0_L\rangle&=-|0_L\rangle,\\
    S|1_L\rangle&=-|1_L\rangle.
\end{align}
Consequently, the encoded state satisfies
\begin{equation}
    S|\psi_L\rangle=-|\psi_L\rangle.
\end{equation}
A measurement of $S$ therefore gives the outcome $-1$ whenever the state remains in the logical subspace.

Now suppose that the first physical qubit undergoes a bit-flip error, represented by the Pauli-$X$ operator. The resulting state is
\begin{equation}
    X_1|\psi_L\rangle
    =\alpha|11\rangle+\beta|00\rangle.
\end{equation}
This state has even parity, and hence
\begin{equation}
    S X_1|\psi_L\rangle
    =+X_1|\psi_L\rangle.
\end{equation}
A bit flip on the second qubit produces the same parity change. Thus, a measurement of $Z_1Z_2$ distinguishes the original logical subspace from the subspace reached after a single bit-flip error.

Importantly, the parity measurement does not reveal the amplitudes $\alpha$ and $\beta$. It only determines whether the two physical qubits have even or odd parity. The quantum information encoded in their relative amplitudes is therefore preserved.

However, this is an example of error detection rather than error correction. The parity measurement reveals that a bit-flip error has occurred, but it does not distinguish between an error on the first and second qubits. Furthermore, a phase-flip error is not detected. For example,
\begin{equation}
    Z_1|\psi_L\rangle
    =\alpha|01\rangle-\beta|10\rangle,
\end{equation}
which remains in the logical subspace and retains the same parity eigenvalue.

Dual-rail encoding is also widely used in photonic quantum information, where the two logical states can be represented by a single photon occupying one of two optical modes. The mathematical structure is the same: the logical information is encoded in the occupation of one of two available modes. In a solid-state implementation, a logical qubit was encoded in the microwave-photon states of two superconducting cavities, and projective logical measurements were demonstrated together with integrated detection of photon-loss events as erasures \cite{Chou2024}.

\vspace{15pt}

\textbf{Three-qubit repetition code}

We now consider a simple code that can not only detect but also identify and correct a single bit-flip error. In the three-qubit repetition code, an arbitrary single-qubit state
\begin{equation}
    |\psi\rangle=\alpha|0\rangle+\beta|1\rangle
\end{equation}
is encoded into the logical state
\begin{equation}
    |\psi_L\rangle
    =\alpha|0_L\rangle+\beta|1_L\rangle,
\end{equation}
where
\begin{equation}
    |0_L\rangle=|000\rangle,\qquad
    |1_L\rangle=|111\rangle.
\end{equation}
The encoded state is therefore
\begin{equation}
    |\psi_L\rangle
    =\alpha|000\rangle+\beta|111\rangle.
    \label{eq:repetition_encoded_state}
\end{equation}

The encoding can be implemented using two CNOT gates. Starting with the state $|\psi\rangle|00\rangle$, the first qubit acts as the control for two CNOT gates targeting the second and third qubits:
\begin{align}
    |\psi\rangle|00\rangle
    &=(\alpha|0\rangle+\beta|1\rangle)|00\rangle\\
    &\xrightarrow{\mathrm{CNOT}_{1\rightarrow2}}
    \alpha|000\rangle+\beta|110\rangle\\
    &\xrightarrow{\mathrm{CNOT}_{1\rightarrow3}}
    \alpha|000\rangle+\beta|111\rangle.
\end{align}
Thus, the information initially stored in one qubit is distributed across three physical qubits.

Suppose that one of the physical qubits undergoes an unintended bit-flip error. For example, an error on the first qubit transforms the encoded state into
\begin{equation}
    |\psi_L^{(1)}\rangle
    =\alpha|100\rangle+\beta|011\rangle.
\end{equation}
If we can identify which qubit has undergone the bit flip, the original state can be recovered by applying another Pauli-$X$ operation to that qubit. The challenge is to identify the location of the error without measuring the logical state itself.

\textbf{Parity measurements and error syndromes}

To identify a bit-flip error, we measure the parity of pairs of physical qubits. The two parity operators are
\begin{equation}
    S_1=Z_1Z_2,\qquad S_2=Z_2Z_3.
    \label{eq:repetition_stabilizers}
\end{equation}
These operators are known as stabilizers of the repetition code. Both encoded basis states, and hence any superposition of them, have eigenvalue $+1$ under these operators:
\begin{equation}
    S_1|\psi_L\rangle=|\psi_L\rangle,\qquad
    S_2|\psi_L\rangle=|\psi_L\rangle.
\end{equation}

A measurement of these operators therefore gives the outcomes $(+1,+1)$ when no error has occurred. A bit flip on one of the physical qubits changes the eigenvalues of the parity operators. The resulting pair of measurement outcomes is called the error syndrome.

The possible syndromes are summarized below:
\begin{equation}
\begin{array}{c|c|c}
\text{Error} & S_1 & S_2\\
\hline
I   & +1 & +1\\
X_1 & -1 & +1\\
X_2 & -1 & -1\\
X_3 & +1 & -1
\end{array}
\label{eq:repetition_syndrome_table}
\end{equation}
Thus, the two parity measurements provide enough information to distinguish between no error and a bit flip on any one of the three physical qubits.

Importantly, these measurements do not reveal the amplitudes $\alpha$ and $\beta$. For example, if the first qubit undergoes a bit flip, the state becomes
\begin{equation}
    |\psi_L^{(1)}\rangle
    =\alpha|100\rangle+\beta|011\rangle.
\end{equation}
The two parity operators have definite eigenvalues $(-1,+1)$ for this entire state. Measuring them therefore identifies the error without distinguishing between the two components of the superposition or destroying their relative coherence.

\textbf{Ancilla-assisted parity measurements}

The parity operators can be measured using auxiliary qubits, or ancillas. To measure the parity of two data qubits, we initialize an ancilla in $|0\rangle$ and apply two CNOT gates, using the data qubits as controls and the ancilla as the target. Measuring the ancilla in the computational basis then reveals the parity of the two data qubits.

For example, consider an arbitrary two-qubit state
\begin{equation}
    |\phi\rangle
    =c_{00}|00\rangle+c_{01}|01\rangle
    +c_{10}|10\rangle+c_{11}|11\rangle.
\end{equation}
After coupling the two data qubits to an ancilla initially in $|0\rangle_a$, the state becomes
\begin{align}
    |\phi'\rangle
    ={}&c_{00}|00\rangle|0\rangle_a
    +c_{01}|01\rangle|1\rangle_a
    \nonumber\\
    &+c_{10}|10\rangle|1\rangle_a
    +c_{11}|11\rangle|0\rangle_a.
\end{align}
The ancilla therefore records whether the two data qubits have even or odd parity. An outcome of $0$ corresponds to even parity, while an outcome of $1$ corresponds to odd parity.

For the three-qubit repetition code, two ancillas can be used to measure $Z_1Z_2$ and $Z_2Z_3$, respectively. The first ancilla couples to data qubits 1 and 2, while the second couples to data qubits 2 and 3. Measuring the ancillas gives the two parity outcomes and hence the error syndrome.

Once the syndrome has been identified, a conditional Pauli-$X$ operation is applied to the corresponding physical qubit:
\begin{equation}
\begin{array}{c|c}
\text{Syndrome} & \text{Correction}\\
\hline
(+1,+1) & I\\
(-1,+1) & X_1\\
(-1,-1) & X_2\\
(+1,-1) & X_3
\end{array}
\end{equation}
This restores the encoded state, provided that at most one physical qubit has undergone a bit-flip error. Three-qubit repetition codes have been demonstrated using nuclear-spin registers associated with diamond colour centres, where repeated syndrome measurements and real-time feedback were used to correct bit-flip errors over as many as 12 rounds; a distance-five repetition code has also been implemented in a silicon quantum-dot processor using seven exchange-only spin qubits \cite{Chang2025,HRL2026}.

\textbf{Limitations and outlook}

The three-qubit repetition code illustrates the basic principle of quantum error correction, but it protects only against bit-flip errors. It does not correct phase-flip errors, represented by the Pauli-$Z$ operator. For example,
\begin{equation}
    Z_1|\psi_L\rangle
    =\alpha|000\rangle-\beta|111\rangle,
\end{equation}
which changes the relative phase between the logical basis states. The two parity operators $Z_1Z_2$ and $Z_2Z_3$ cannot detect this error because the resulting state remains a simultaneous eigenstate with eigenvalues $(+1,+1)$.

A complementary repetition code can be constructed to protect against phase flips. The key observation is that applying Hadamard gates converts a phase-flip operation into a bit-flip operation:
\begin{equation}
    HZH=X.
\end{equation}
More sophisticated quantum error-correcting codes combine protection against both types of errors, enabling the correction of arbitrary single-qubit errors.

The dual-rail code and the three-qubit repetition code illustrate two important stages in protecting quantum information. The former demonstrates how an error can be detected without revealing the encoded state, while the latter shows how additional redundancy and parity measurements can identify and correct the location of an error. These ideas form the foundation of more advanced quantum error-correcting codes and fault-tolerant quantum computation. More sophisticated implementations have combined bosonic cat qubits encoded in superconducting microwave cavities with an outer distance-five repetition code, demonstrating repeated syndrome extraction and suppression of logical errors in a hardware-efficient quantum memory \cite{Putterman2025}.

\begin{appendices}

\chapter{Magnetic Resonance}
\section{Electron Spin Resonance (ESR)}
Electron spin resonance (ESR), also known as electron paramagnetic resonance (EPR), is a spectroscopic technique used to investigate systems containing unpaired electrons. These include paramagnetic defects in solids, transition-metal ions, free radicals, and colour centres in crystals. The technique relies on the resonant absorption of microwave radiation by electron spins placed in an external magnetic field.

\subsection*{Principle of ESR}
Consider an electron with spin quantum number $S=1/2$ placed in a static magnetic field $\mathbf{B}_0=B_0\hat{z}$. The interaction between the electron magnetic moment and the magnetic field gives rise to Zeeman splitting. The corresponding spin Hamiltonian is
\begin{equation}
    H_0 = g\mu_B B_0 S_z,
\end{equation}
where $g$ is the electron $g$-factor, $\mu_B$ is the Bohr magneton, and $S_z$ is expressed in units of $\hbar$. The two eigenstates, corresponding to $m_s=\pm 1/2$, have energies
\begin{equation}
    E_{\pm 1/2} = \pm \frac{g\mu_B B_0}{2}.
\end{equation}
The energy separation between these states is therefore
\begin{equation}
    \Delta E = g\mu_B B_0.
\end{equation}
When the system is exposed to an oscillating magnetic field of frequency $\nu$, transitions between the two spin states occur when the photon energy matches the Zeeman splitting:
\begin{equation}
    h\nu = g\mu_B B_0.
    \label{eq:esr_resonance}
\end{equation}
This is the resonance condition for ESR. Equivalently, the resonance frequency is
\begin{equation}
    \nu_0 = \frac{g\mu_B B_0}{h}.
\end{equation}
For a free electron, $g\simeq 2.0023$. At a magnetic field of $B_0=0.34$ T, the resonance frequency is approximately $9.5$ GHz, corresponding to the commonly used X-band of ESR spectroscopy.

In an actual experiment, the static magnetic field is accompanied by a much weaker oscillating magnetic field $\mathbf{B}_1(t)$, applied perpendicular to $\mathbf{B}_0$. The transverse field drives transitions between the spin states. Its amplitude and duration determine the rate and extent of spin rotation, as discussed in the section on Rabi oscillations in the main text.

For systems with more complicated electronic structures, the $g$-factor may be anisotropic and is described by a $g$-tensor. Furthermore, interactions with neighbouring nuclear spins, crystal fields, and other electrons can modify the energy-level structure. These effects give rise to hyperfine and fine structures in ESR spectra, making the technique a powerful probe of the local environment of paramagnetic centres.

\subsection*{An ESR Spectrometer}
\begin{figure}[htbp]
    \centering
    \includegraphics[width=0.7\textwidth]{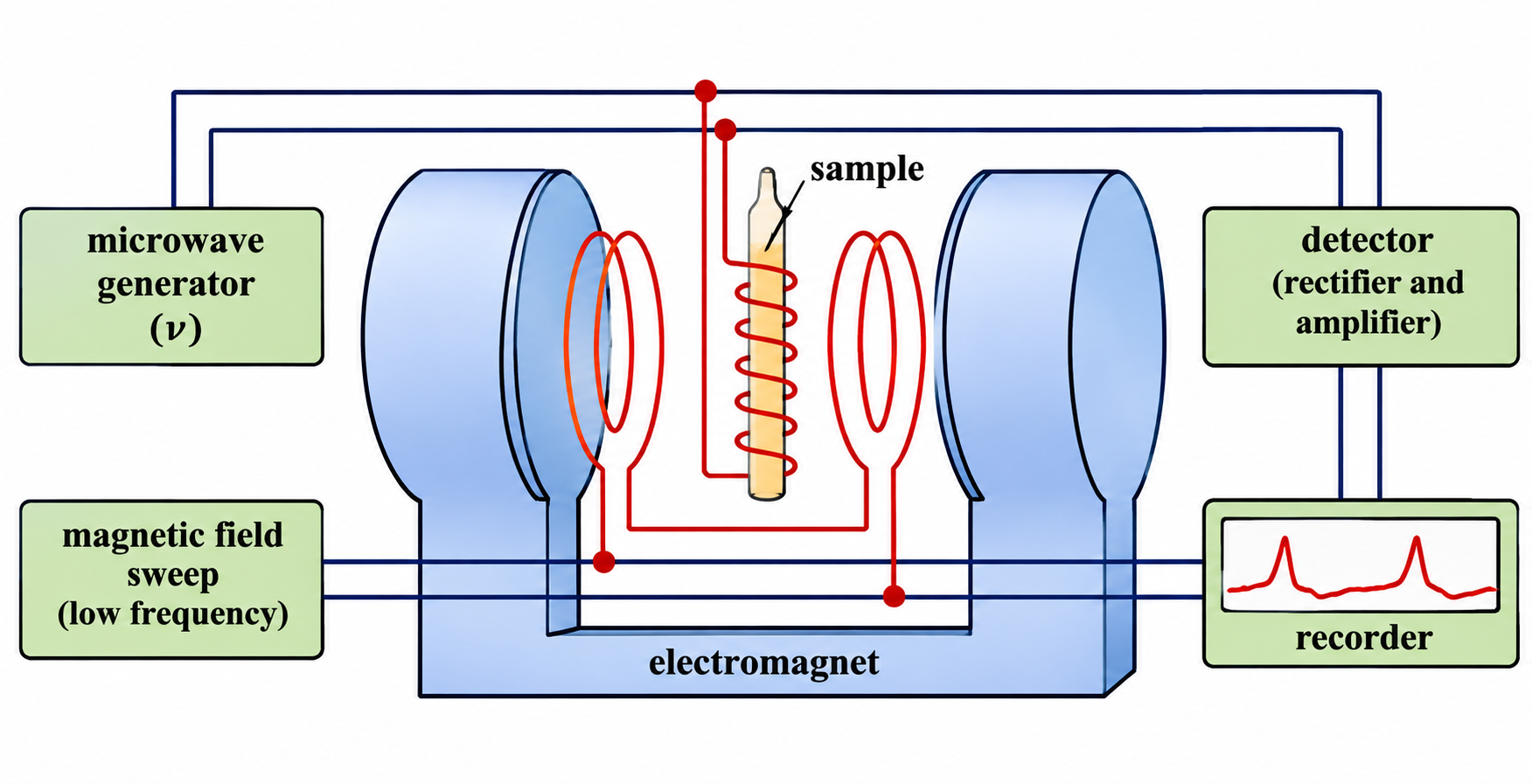}
    \caption{Schematic representation of an ESR spectrometer. The sample is placed inside a microwave resonator located between the poles of an electromagnet. The static magnetic field $B_0$ produces Zeeman splitting, while the transverse microwave magnetic field $B_1$ drives spin transitions. The detected microwave signal is processed and recorded to obtain the ESR spectrum.}
    \label{fig:esr_instrumentation}
\end{figure}

A conventional ESR spectrometer consists of a microwave source, a resonant cavity, an electromagnet, a microwave detector, and signal-processing electronics. Figure~\ref{fig:esr_instrumentation} illustrates the basic arrangement.

The principal components are described below.

\begin{itemize}
    \item \textbf{Microwave source:} A microwave generator provides radiation at a frequency close to the expected spin resonance. The microwave power is delivered to the sample through a waveguide or coaxial transmission line.

    \item \textbf{Resonant cavity:} The sample is placed inside a microwave resonator designed to enhance the oscillating magnetic field at the sample position. The cavity improves the interaction between the microwave radiation and the spins.

    \item \textbf{Electromagnet:} A pair of magnet poles produces a strong and approximately uniform static magnetic field $B_0$. The field can be varied by controlling the current through the electromagnet.

    \item \textbf{Microwave detector:} The microwave signal transmitted through or reflected from the resonator is detected using a suitable microwave detector. The change in microwave power associated with resonant absorption provides the ESR signal.

    \item \textbf{Signal processing and data acquisition:} The detected signal is amplified, processed, and recorded as a function of the applied magnetic field or microwave frequency.
\end{itemize}

\subsection*{Continuous-Wave and Pulsed ESR}
There are two commonly used approaches to ESR spectroscopy: continuous-wave (CW) ESR and pulsed ESR.

In a conventional CW experiment, the microwave frequency is kept fixed while the magnetic field is swept over a suitable range. Whenever the resonance condition in Eq.~\eqref{eq:esr_resonance} is satisfied, the spins absorb microwave power. The resulting change in the microwave signal is recorded as a function of the magnetic field.

To improve the signal-to-noise ratio, a small oscillating magnetic field is often superimposed on the static field. This field modulation is typically applied at a frequency in the kilohertz range. A phase-sensitive detector, commonly called a lock-in amplifier, measures the component of the detected signal oscillating at the modulation frequency. For sufficiently small modulation amplitudes, the resulting signal is proportional to the first derivative of the microwave absorption with respect to the magnetic field:
\begin{equation}
    S(B_0) \propto \frac{dP_{\rm abs}}{dB_0}.
\end{equation}
Consequently, CW ESR spectra are often displayed as derivative absorption curves rather than direct absorption spectra.

In pulsed ESR, short microwave pulses are applied to manipulate the spin state coherently. The microwave pulse duration, amplitude, and phase are controlled to implement specific spin rotations. Following the pulse sequence, the spin response is measured either through the microwave signal or through an appropriate spin-dependent detection mechanism. Techniques such as free induction decay, spin echo, and dynamical decoupling allow the measurement of coherence and relaxation properties.

Unlike CW ESR, pulsed experiments require precise timing and phase control of the microwave pulses. This is particularly important in quantum technology experiments, where the microwave pulses implement quantum gates and coherent control protocols.

\section{Nuclear Magnetic Resonance (NMR)}
Nuclear magnetic resonance (NMR) is based on the same fundamental principle as ESR, except that it probes the magnetic moments of atomic nuclei rather than those of electrons.

For a nucleus with spin quantum number $I=1/2$, the Zeeman Hamiltonian is
\begin{equation}
    H_{\rm NMR} = -\boldsymbol{\mu}_n\cdot\mathbf{B}_0,
\end{equation}
where the nuclear magnetic moment is related to the nuclear spin through
\begin{equation}
    \boldsymbol{\mu}_n = \gamma_n\hbar\mathbf{I}.
\end{equation}
Here, $\gamma_n$ is the nuclear gyromagnetic ratio. For a magnetic field applied along the $z$ direction, the resonance frequency is
\begin{equation}
    \omega_0 = |\gamma_n|B_0,
    \qquad
    \nu_0 = \frac{|\gamma_n|B_0}{2\pi}.
\end{equation}

Since nuclear magnetic moments are typically much smaller than electronic magnetic moments, NMR experiments generally operate at lower frequencies than ESR for comparable magnetic fields. For example, proton NMR at a magnetic field of $1$ T operates at approximately $42.58$ MHz, whereas electron spin resonance occurs in the microwave frequency range.

In an NMR experiment, a radiofrequency (RF) field perpendicular to the static magnetic field drives transitions between nuclear spin states. The resulting transverse nuclear magnetization induces a voltage in a nearby detection coil through electromagnetic induction. The time-dependent voltage, known as the free induction decay (FID), contains information about the nuclear spin dynamics and its local environment. Fourier transformation of the acquired signal provides the NMR spectrum.

Both ESR and NMR are important tools for studying magnetic interactions and spin dynamics. In solid-state quantum technology, they are particularly useful for investigating electron and nuclear spins, their interactions, and their coherence properties.

\section{Arbitrary Waveform Generators and FPGA-Based Control}
Modern quantum experiments require precise control over the amplitude, frequency, phase, and timing of microwave and RF signals. Conventional signal generators are well suited for producing continuous sinusoidal signals, but quantum control experiments often require sequences of shaped pulses with accurately controlled temporal profiles.

An arbitrary waveform generator (AWG) is an electronic instrument that generates user-defined voltage waveforms by converting digitally stored waveform samples into analog signals. If the desired waveform is $V(t)$, the AWG stores discrete samples
\begin{equation}
    V[n] = V(n\Delta t),
\end{equation}
where $\Delta t=1/f_s$ and $f_s$ is the sampling frequency. A digital-to-analog converter (DAC) converts these samples into a continuous electrical waveform. The sampling frequency and voltage resolution determine the temporal and amplitude precision of the generated signal.

In a typical quantum-control experiment, the AWG generates microwave pulse envelopes that are combined with a continuous microwave carrier using an IQ mixer. The two input channels, conventionally called the in-phase ($I$) and quadrature ($Q$) components, allow independent control over the amplitude and phase of the microwave signal. A simplified representation of the output is
\begin{equation}
    V_{\rm MW}(t) =
    I(t)\cos(\omega_c t)-Q(t)\sin(\omega_c t),
\end{equation}
where $\omega_c$ is the carrier frequency. By appropriately choosing $I(t)$ and $Q(t)$, one can generate microwave pulses with arbitrary envelopes and controlled phases.

Field-programmable gate arrays (FPGAs) are reconfigurable digital electronic devices that can implement custom logic circuits and execute multiple operations in parallel. They are increasingly used in quantum instrumentation because they provide precise timing, rapid signal processing, and low-latency feedback. An FPGA-based control system can coordinate AWGs, digital pulse generators, and analog-to-digital converters (ADCs) to generate control sequences and acquire experimental signals.

A typical FPGA-based instrument can perform several functions:
\begin{itemize}
    \item Generate accurately timed digital trigger and synchronization signals.
    \item Control the timing and sequencing of microwave and RF pulses.
    \item Perform real-time digital signal processing and averaging.
    \item Acquire and process detector signals using high-speed ADCs.
    \item Implement feedback protocols in which measurement outcomes determine subsequent control operations.
\end{itemize}

The combination of AWGs and FPGA-based electronics provides a flexible platform for implementing sophisticated quantum-control protocols. For example, pulse sequences used in Ramsey interferometry, Hahn echo, and dynamical decoupling can be programmed and executed with high temporal precision. In more advanced systems, the FPGA can process measurement outcomes and modify subsequent control pulses without requiring communication with an external computer.

\section{Microwave Antennas and Pick-up Coils}
The generation and detection of oscillating magnetic fields are essential aspects of magnetic resonance experiments. Depending on the frequency range, sample geometry, and experimental requirements, different structures are employed to couple electromagnetic fields to spin systems. These include conventional pick-up coils, coplanar waveguides (CPWs), and microwave antennas.

\paragraph{Pick-up coils}
In conventional magnetic resonance experiments, particularly NMR, pick-up coils are commonly used to detect the time-dependent magnetization of a spin ensemble. The precessing transverse magnetization produces a time-varying magnetic flux through the coil, thereby inducing an electromotive force according to Faraday's law:
\begin{equation}
    V_{\rm ind}=-N\frac{d\Phi_B}{dt},
\end{equation}
where $N$ is the number of turns and $\Phi_B$ is the magnetic flux through each turn. The same coil can also be used to generate the oscillating magnetic field required to excite the spins. Although inductive detection is widely employed in NMR, conventional pick-up coils are less suitable for many solid-state quantum experiments involving microscopic samples or individual spins, where efficient local microwave excitation and detection are required.

\begin{figure}[htbp]
    \centering
    \includegraphics[width=0.65\textwidth]{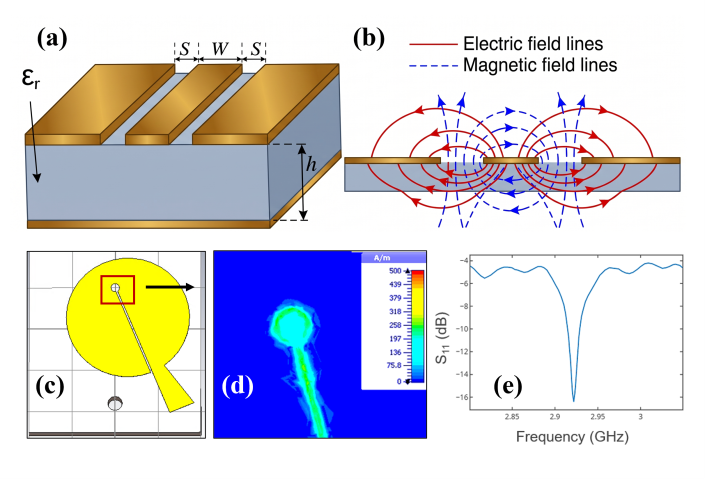}
    \caption{Coplanar waveguides and microwave antennas used for controlling solid-state spin systems. (a) Schematic of a coplanar waveguide consisting of a central signal conductor of width \(W\), separated from two ground conductors by gaps of width \(S\), fabricated on a dielectric substrate of thickness \(h\) and relative permittivity \(\epsilon_r\). (b) Schematic representation of the electric and magnetic field distributions around the CPW conductors. (c) Planar geometry of a microwave antenna designed to provide a uniform and concentrated field at a precise location. (d) Simulated spatial distribution of the magnetic field amplitude in the vicinity of the quantum device. (e) Representative microwave reflection spectrum, \(S_{11}\), showing the resonant response of the antenna. Adapted from Ref. \cite{donaldson2024nuclear}}
    \label{fig:cpw_antenna}
\end{figure}

\paragraph{Coplanar waveguides}
A coplanar waveguide (CPW) is a planar microwave transmission line consisting of a central conducting strip separated from two ground conductors by narrow gaps. All three conductors are patterned on the same surface of a dielectric substrate. The central conductor has width $W$, while the gaps on either side have width $S$, as illustrated in Fig.~\ref{fig:cpw_antenna}(a).

The geometry of a CPW determines its characteristic impedance and electromagnetic field distribution. The electric field is concentrated predominantly in the gaps between the central conductor and the ground planes, while the microwave current flowing through the conductors generates an oscillating magnetic field around the central strip. The corresponding electric and magnetic field distributions are illustrated in Fig.~\ref{fig:cpw_antenna}(b).

One of the principal advantages of CPWs is their broadband operation. They can be used to deliver signals over a wide frequency range, extending from DC and low-frequency bias signals to microwave frequencies of several tens of gigahertz, depending on the device geometry and fabrication. Since the signal and ground conductors are located on the same surface, CPWs are relatively straightforward to fabricate and integrate with solid-state quantum devices. They also provide convenient electrical connections to microwave sources and measurement instruments through coaxial transmission lines.

However, a conventional CPW is primarily designed to transport microwave signals rather than to create a strongly localized magnetic field. Although the magnetic field is largest in the vicinity of the central conductor and its edges, the field distribution is not necessarily optimized for coupling to a small, spatially localized spin ensemble. Consequently, the microwave field experienced by the quantum device may be relatively weak, particularly when the device is positioned away from the CPW.

\paragraph{Microwave antennas and resonators}
Microwave antennas provide an alternative approach when efficient excitation of spins in a localized region is required. Their geometry can be designed to concentrate the oscillating magnetic field in the vicinity of the quantum device, thereby enhancing the coupling between the microwave field and the spins. Depending on the application, antennas may take the form of loops, narrow conducting strips, or other planar structures integrated directly with the device.

The electromagnetic response of an antenna is strongly influenced by its geometry. In particular, the conducting structure contributes an effective inductance $L$, while the separation between conducting elements and the surrounding dielectric environment contribute an effective capacitance $C$. Together, these determine the characteristic resonance frequency of the structure. In a simple lumped-element approximation, the resonance frequency is
\begin{equation}
    f_0=\frac{1}{2\pi\sqrt{LC}}.
    \label{eq:antenna_resonance}
\end{equation}
The actual resonant frequency also depends on parasitic capacitances, distributed electromagnetic effects, and the dielectric properties of the surrounding materials.

An important parameter characterizing a resonant antenna is its quality factor, or $Q$-factor. It quantifies the energy stored in the resonator relative to the energy dissipated during one oscillation cycle. More precisely,
\begin{equation}
    Q=2\pi\frac{\text{Energy stored}}{\text{Energy dissipated per cycle}}
    =\omega_0\frac{U}{P_{\rm loss}},
    \label{eq:antenna_quality_factor}
\end{equation}
where $U$ is the average stored energy, $P_{\rm loss}$ is the average power dissipated, and $\omega_0=2\pi f_0$ is the resonance angular frequency.

For a simple series RLC resonator, the quality factor can be expressed as
\begin{equation}
    Q=\frac{\omega_0 L}{R}
    =\frac{1}{\omega_0 RC},
\end{equation}
where $R$ represents the effective resistance associated with energy dissipation. Thus, the quality factor depends not only on the inductance and capacitance but also on losses arising from the finite conductivity of the metal, dielectric losses, radiation, and coupling to external circuits.

The quality factor is directly related to the resonance linewidth. For a weakly damped resonator, the full width at half maximum (FWHM) of the resonance is approximately
\begin{equation}
    \Delta f=\frac{f_0}{Q}.
    \label{eq:resonator_linewidth}
\end{equation}
A high-$Q$ resonator therefore exhibits a narrow resonance and a stronger field enhancement near its resonance frequency, whereas a low-$Q$ resonator has a broader frequency response. This introduces an important design trade-off: a high-$Q$ antenna can provide efficient microwave coupling at a particular frequency, but its operating bandwidth is relatively narrow. A broadband structure, on the other hand, offers greater flexibility in frequency tuning and pulse shaping.

In practical microwave experiments, the resonator response is often characterized using a vector network analyzer (VNA), which measures the scattering parameters of the device. In particular, the reflection coefficient $S_{11}$ describes the fraction of the incident microwave signal reflected back from the device. It is commonly expressed in decibels as
\begin{equation}
    S_{11}({\rm dB})=20\log_{10}|S_{11}|.
\end{equation}
A resonance is typically identified by a dip in the measured $S_{11}$ spectrum, as illustrated in Fig.~\ref{fig:cpw_antenna}(e). The position and linewidth of this resonance provide information about the resonant frequency and quality factor of the antenna.

The choice between a CPW and a resonant antenna therefore depends on the experimental requirements. CPWs are particularly useful when broadband microwave delivery and flexible frequency control are important, while resonant antennas are advantageous when a strong, localized microwave magnetic field is required to efficiently manipulate a small spin ensemble or an individual quantum device.

\chapter{Confocal Fluorescence Microscopy}

Confocal fluorescence microscopy is a widely used optical imaging technique for investigating fluorescent materials, colour centres, and other optically active defects in solids. It is particularly useful for studying individual quantum emitters, such as nitrogen-vacancy (NV) centres in diamond, because it allows spatially resolved excitation and detection of fluorescence from microscopic regions of a sample. Unlike conventional wide-field fluorescence microscopy, confocal microscopy uses a spatial filter to reject light originating outside the focal plane, thereby improving image contrast and enabling optical sectioning.

\section{Operating Principle}

A confocal fluorescence microscope consists of a laser source, a dichroic mirror, an objective lens, a confocal pinhole, and a photodetector. The laser beam is directed towards the objective through the dichroic mirror, which reflects the excitation wavelength while transmitting the longer-wavelength fluorescence emitted by the sample. The objective focuses the excitation beam onto a small region of the sample, thereby exciting fluorescent centres within the focal volume.

The emitted fluorescence is collected by the same objective and directed towards the detection optics through the dichroic mirror. A focusing lens forms an image of the sample onto a small aperture known as the confocal pinhole. The pinhole is positioned at a plane optically conjugate to the focal plane of the objective. Consequently, fluorescence originating from the focal plane is focused onto the pinhole and efficiently reaches the detector. In contrast, fluorescence originating from regions above or below the focal plane produces a defocused image at the pinhole plane. Most of this light is blocked by the aperture and does not contribute to the detected signal.

This spatial filtering is the defining feature of confocal microscopy. By rejecting out-of-focus fluorescence, the technique provides improved image contrast and allows different depths within a sample to be investigated independently. The sample can be scanned laterally by moving the sample or the excitation beam, while varying the focal position allows three-dimensional imaging.

\begin{figure}[htbp]
    \centering
    \includegraphics[width=0.85\textwidth]{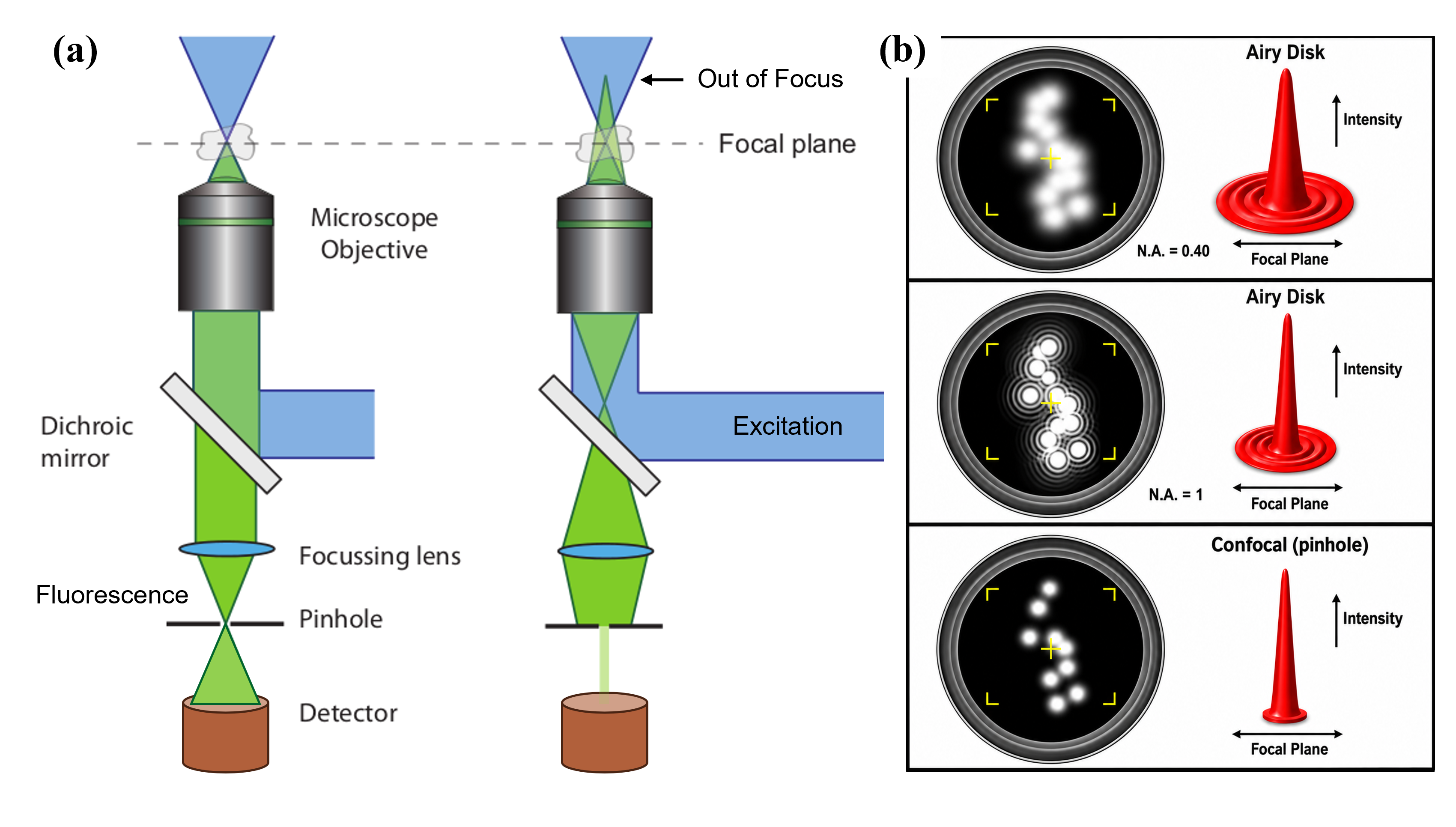}
    \caption{Principle of confocal fluorescence microscopy and the effect of numerical aperture on spatial resolution. (a) Optical arrangement illustrating the excitation and fluorescence collection paths. Fluorescence originating from the focal plane is focused through the confocal pinhole and detected, whereas light from out-of-focus regions is rejected. (b) Illustrative comparison of image formation for numerical apertures (NA) of 0.40 and 1. A higher NA produces a narrower diffraction-limited spot and improves spatial resolution. The bottom panel illustrates confocal detection, in which the pinhole selects the central maximum of the diffraction pattern, suppressing contributions from the surrounding regions and improving image contrast.}
    \label{fig:confocal_microscopy}
\end{figure}

\section{Diffraction Limit and Numerical Aperture}

The spatial resolution of an optical microscope is fundamentally limited by diffraction. Even an ideal objective lens cannot focus light into an infinitesimally small point. Instead, the image of a point source forms a finite intensity distribution known as the point spread function (PSF).

For an ideal circular aperture, the intensity distribution in the focal plane has the form of an Airy pattern. Its central bright region, known as the Airy disk, is surrounded by concentric rings of decreasing intensity. The radius of the first dark ring, measured from the centre of the Airy disk, is given by
\begin{equation}
    r_{\rm Airy} = 0.61\frac{\lambda}{\mathrm{NA}},
\end{equation}
where $\lambda$ is the wavelength of light and $\mathrm{NA}$ is the numerical aperture of the objective.

The numerical aperture characterizes the light-gathering and focusing capability of an objective lens and is defined as
\begin{equation}
    \mathrm{NA}=n\sin\theta,
\end{equation}
where $n$ is the refractive index of the medium between the objective and the sample, and $\theta$ is the half-angle of the maximum cone of light collected by the objective. A larger numerical aperture corresponds to a wider collection angle and a smaller diffraction-limited focal spot.

The diffraction limit places a fundamental restriction on the ability to distinguish two closely spaced point sources. According to the Rayleigh criterion, two equally bright point sources are considered just resolvable when the central maximum of one Airy pattern coincides with the first minimum of the other. The corresponding minimum lateral separation is
\begin{equation}
    d_{\rm R}=0.61\frac{\lambda}{\mathrm{NA}}.
    \label{eq:rayleigh_criterion}
\end{equation}
An alternative expression, commonly referred to as the Abbe diffraction limit, is
\begin{equation}
    d_{\rm A}=\frac{\lambda}{2\mathrm{NA}}.
\end{equation}
The two expressions differ because they use different definitions of resolution, but both illustrate the importance of wavelength and numerical aperture in determining the spatial resolution of an optical microscope.

For example, consider fluorescence imaging at a wavelength of $\lambda=700$ nm using objectives with numerical apertures of 0.40 and 1.0. The corresponding Rayleigh resolutions are approximately
\begin{align}
    d_{\rm R}(\mathrm{NA}=0.40) &\approx 1.07~\mu\mathrm{m},\\
    d_{\rm R}(\mathrm{NA}=1.0) &\approx 0.43~\mu\mathrm{m}.
\end{align}
Thus, increasing the numerical aperture significantly improves the ability to distinguish closely spaced fluorescent sources. This is illustrated in Fig.~\ref{fig:confocal_microscopy}(b), where the diffraction pattern becomes narrower as the numerical aperture increases.

\section{Improved Resolution through Confocal Detection}

Although increasing the numerical aperture reduces the size of the diffraction-limited focal spot, it does not eliminate the surrounding diffraction rings or the fluorescence originating from regions outside the focal plane. Confocal microscopy addresses the latter problem through spatial filtering using the pinhole.

The pinhole is placed at a plane conjugate to the sample focal plane. When a fluorescent source lies within the focal plane, its image is sharply focused at the pinhole, allowing most of the emitted light to pass through. If the source lies outside the focal plane, its image becomes spatially extended at the pinhole, and only a small fraction of its fluorescence reaches the detector.

The pinhole therefore acts as a spatial filter that selectively detects fluorescence from the focal volume. In addition to rejecting out-of-focus light, it also reduces the contribution of the outer regions of the diffraction pattern. As illustrated in the bottom panel of Fig.~\ref{fig:confocal_microscopy}(b), the detection process preferentially selects the central maximum rather than collecting the entire Airy pattern.

The improvement in spatial resolution can be understood by considering the point spread function of a confocal microscope. In conventional fluorescence microscopy, the detected intensity distribution is determined by the excitation and detection optics. In an ideal scanning confocal microscope with a sufficiently small pinhole, the effective point spread function is approximately the product of the excitation and detection point spread functions:
\begin{equation}
    \mathrm{PSF}_{\rm conf}(\mathbf{r})
    \propto
    \mathrm{PSF}_{\rm exc}(\mathbf{r})
    \mathrm{PSF}_{\rm det}(\mathbf{r}),
\end{equation}
where $\mathbf{r}$ denotes the position relative to the focal point. Since both functions are largest near the focal position, their product is more sharply localized than either function individually. This results in improved lateral resolution and, particularly importantly, enhanced axial resolution.

The pinhole diameter determines the extent of spatial filtering. A large pinhole allows more fluorescence to reach the detector but also admits a greater contribution from out-of-focus regions. A smaller pinhole provides stronger spatial filtering and improved optical sectioning, although the detected photon count decreases. In practice, the pinhole diameter is often expressed in units of the Airy disk diameter, with a value close to one Airy unit providing a useful compromise between signal collection and spatial resolution.

Confocal fluorescence microscopy is therefore particularly valuable for studying optically active defects in solid-state systems. By combining tightly focused excitation with spatially selective fluorescence detection, it enables individual emitters to be addressed and their optical properties to be investigated with high spatial resolution.

\section{Photonic Enhancement and Efficient Photon Collection}

The efficiency of fluorescence microscopy is not determined solely by the numerical aperture of the objective lens. The refractive index of the sample, the geometry of the emitter, and the optical environment can strongly influence how efficiently emitted photons escape the material and are collected by the microscope. Photonic structures can therefore be used to enhance the fluorescence signal and improve the performance of optical measurements on individual quantum emitters.

A particularly useful approach is the use of a solid immersion lens (SIL). A SIL is a specially shaped structure fabricated directly in the material containing the emitter. For example, hemispherical or super-hemispherical lenses can be fabricated in diamond around an NV centre. The high refractive index of diamond causes a substantial fraction of the emitted light to undergo total internal reflection at a planar diamond-air interface. A SIL modifies the geometry of this interface, reducing the losses associated with total internal reflection and increasing the effective numerical aperture of the collection system. Consequently, a significantly larger fraction of the fluorescence can be collected by the objective lens.

Photonic enhancement is particularly important in scanning-probe microscopy using single NV centres. In such experiments, an NV centre is incorporated into a diamond nanopillar or scanning probe, which is brought close to a sample surface to measure local magnetic fields. Since the detected fluorescence signal is often weak, improving photon collection efficiency directly enhances the signal-to-noise ratio and reduces the measurement time. Nanopillars can additionally act as optical waveguides, directing the emitted photons towards the collection optics.

Efficient photon collection is also essential for quantum communication and quantum networking applications. The NV centre is an attractive spin-photon interface because its electronic spin can be entangled with an emitted photon. However, only a small fraction of its fluorescence is emitted into the zero-phonon line (ZPL), with the majority of the emission occurring in the phonon sideband. Since the ZPL photons are particularly useful for generating indistinguishable photons and remote entanglement, efficient collection of these photons is important for quantum networking experiments. Solid immersion lenses have played an important role in experiments involving spin-photon entanglement, including loophole-free Bell tests using NV centres in diamond.

More advanced photonic structures, such as optical cavities and nanophotonic resonators, can provide additional enhancement by modifying the electromagnetic density of states at the emitter's transition frequency. This can increase the spontaneous emission rate into a selected optical mode, an effect known as Purcell enhancement. The enhancement depends on the quality factor of the optical resonator, its mode volume, and the spatial and spectral overlap between the emitter and the cavity mode. Such structures can be designed to preferentially enhance emission into the ZPL, thereby improving the efficiency of single-photon sources and spin-photon interfaces.

Photonic engineering therefore provides an important route towards improving the collection efficiency, emission rate, and spectral properties of quantum emitters. These techniques are particularly valuable when the optical signal from an individual emitter is weak or when efficient generation and collection of indistinguishable photons are required.

\chapter{Cryostat and Dilution Refrigerator}

Low-temperature environments are essential for many solid-state quantum technologies. Thermal fluctuations can populate excited states of quantum systems, reduce spin polarization, and provide a source of decoherence through interactions with the surrounding environment. Cooling the system suppresses these thermal effects and allows quantum states to be prepared, manipulated, and measured with greater fidelity.

\section*{Why Low Temperatures?}

The thermal occupation of energy levels is governed by the Boltzmann distribution. For a system with energy levels $E_i$, the probability of occupying the $i$-th level at thermal equilibrium is
\begin{equation}
    p_i=\frac{e^{-E_i/k_{\mathrm B}T}}{Z},
\end{equation}
where $k_{\mathrm B}$ is the Boltzmann constant, $T$ is the temperature, and
\begin{equation}
    Z=\sum_i e^{-E_i/k_{\mathrm B}T}
\end{equation}
is the partition function. When the temperature is reduced, the probability of occupying higher-energy states decreases exponentially. This is particularly important for quantum systems whose energy-level separations are comparable to or smaller than the thermal energy $k_{\mathrm B}T$.

For a two-level system with energy splitting $\Delta E$, the ratio of the excited-state and ground-state populations is
\begin{equation}
    \frac{p_{\mathrm e}}{p_{\mathrm g}}
    =e^{-\Delta E/k_{\mathrm B}T}.
\end{equation}
Thus, sufficiently low temperatures favour occupation of the ground state, providing a well-defined initial state for quantum experiments.

Thermal fluctuations also arise from the vibrational modes of a solid, which are quantized as phonons. The mean occupation number of a phonon mode of angular frequency $\omega$ is given by the Bose--Einstein distribution,
\begin{equation}
    \bar{n}(\omega)=
    \frac{1}{e^{\hbar\omega/k_{\mathrm B}T}-1}.
\end{equation}
Reducing the temperature suppresses the thermal population of phonons, particularly at frequencies for which $\hbar\omega\gg k_{\mathrm B}T$. Since phonons can couple to electronic and nuclear spins, their reduced population can suppress spin relaxation and other decoherence processes. Low temperatures are therefore particularly important for experiments involving long coherence times, quantum sensing, and quantum information processing.

\section*{Closed-Cycle Cryostats}

A closed-cycle cryostat provides a low-temperature environment without requiring continuous replenishment of liquid cryogens. In a typical system, a compressor supplies high-pressure helium gas to a cryocooler, where cyclic compression and expansion of the working gas produce cooling. The cooled gas returns to the compressor, completing the refrigeration cycle.

The cryostat shown in Fig.~\ref{fig:cryostats}(a) employs a two-stage cryocooler. The first stage typically reaches temperatures of approximately 40 K and is used to cool the radiation shield, thereby reducing the radiative heat load on the colder stages. The second stage reaches temperatures of approximately 4 K and provides the thermal environment for the experimental sample. The sample is mounted on a cold stage connected to the second-stage heat station, while the surrounding vacuum enclosure reduces heat transfer through conduction and convection.

A high vacuum is maintained inside the cryostat to minimise heat transfer from the surroundings. The radiation shield, typically attached to the first-stage heat station, further reduces the radiative heat load on the colder sample stage. Temperature sensors and heaters, controlled using a temperature controller, allow the sample temperature to be stabilised and varied over a desired range.

Closed-cycle cryostats are widely used for experiments requiring temperatures of a few kelvin. However, reaching temperatures in the millikelvin regime requires a different refrigeration mechanism, provided by a dilution refrigerator.

\section*{Dilution Refrigerators}

A dilution refrigerator exploits the thermodynamic properties of a mixture of the helium isotopes $^3\mathrm{He}$ and $^4\mathrm{He}$ to achieve temperatures in the millikelvin regime. Below approximately 0.87 K, the liquid mixture separates into two phases: a concentrated phase that is nearly pure $^3\mathrm{He}$ and a dilute phase consisting predominantly of $^4\mathrm{He}$, with approximately 6\% $^3\mathrm{He}$.

The refrigeration mechanism is associated with the continuous transfer of $^3\mathrm{He}$ atoms from the concentrated phase into the dilute phase. This process requires energy, which is supplied by the thermal energy of the mixing chamber, thereby producing cooling.

In a dilution refrigerator, the helium mixture is continuously circulated. The mixture is first precooled and condensed, and the concentrated $^3\mathrm{He}$ is directed towards the mixing chamber through a series of heat exchangers. At the mixing chamber, $^3\mathrm{He}$ crosses the phase boundary and enters the dilute phase. The resulting cooling is used to maintain the sample at millikelvin temperatures.

The dilute mixture flows towards the still, which is maintained at a temperature typically around 0.6--0.8 K. At this temperature, $^3\mathrm{He}$ evaporates preferentially from the mixture. Pumping on the still removes the vapour and drives continuous circulation of $^3\mathrm{He}$ through the refrigerator. The outgoing dilute mixture passes through counterflow heat exchangers, cooling the incoming concentrated mixture before it reaches the mixing chamber. This regenerative heat exchange is essential for achieving very low temperatures.

\begin{figure}[htbp]
    \centering
    \includegraphics[width=\textwidth]{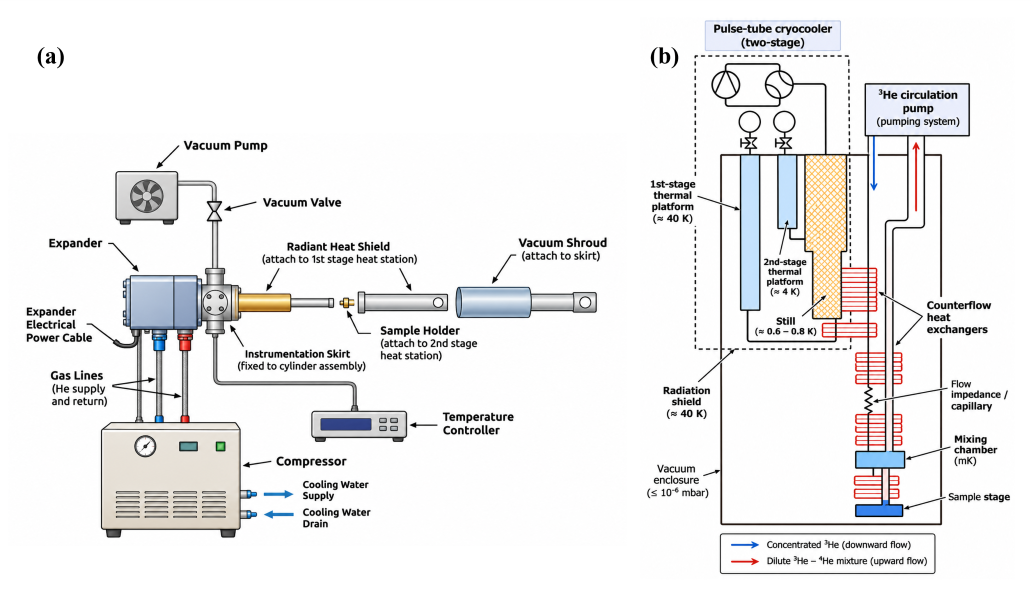}
    \caption{Cryogenic systems used in solid-state quantum experiments. (a) Closed-cycle cryostat employing a two-stage cryocooler. The first-stage heat station cools the radiation shield, while the second-stage heat station provides cooling for the sample holder. The compressor, helium gas lines, vacuum pump, temperature controller, and cooling-water connections are also indicated. (b) Schematic of a dry dilution refrigerator. A two-stage pulse-tube cryocooler provides precooling, while the $^3\mathrm{He}$ circulation system, still, counterflow heat exchangers, and mixing chamber enable cooling to millikelvin temperatures. The concentrated $^3\mathrm{He}$ flows towards the mixing chamber, while the dilute $^3\mathrm{He}$--$^4\mathrm{He}$ mixture returns towards the still.}
    \label{fig:cryostats}
\end{figure}

\paragraph{Dry dilution refrigerators.}
Modern dilution refrigerators are often precooled using a closed-cycle pulse-tube cryocooler instead of a liquid-helium bath. Such systems are referred to as dry or cryogen-free dilution refrigerators. The pulse-tube cryocooler provides the initial cooling to approximately 40 K and 4 K, while the dilution unit subsequently achieves temperatures in the millikelvin regime. The arrangement is illustrated in Fig.~\ref{fig:cryostats}(b).

Dry dilution refrigerators offer the advantage of operation without the regular replenishment of liquid cryogens. They are widely used in experiments involving superconducting quantum circuits, spin-based quantum devices, low-temperature spectroscopy, and quantum sensing. Since the pulse-tube cryocooler can introduce mechanical vibrations, vibration isolation and careful thermal anchoring are important considerations in the design of these systems.

\chapter{Device Fabrication}

Solid-state quantum devices rely on carefully engineered structures in which the electronic, optical, and spin properties of materials can be controlled. Fabrication techniques are therefore essential for defining quantum systems, controlling their interactions with the surrounding environment, and integrating them with the electrical and optical components required for experiments.
Although the fabrication processes vary considerably across different quantum platforms, many of them employ a common set of techniques, including lithography, thin-film deposition, etching, doping, and metallisation. The following sections provide a brief introduction to these methods and their applications in solid-state quantum devices.

\section*{Lithography}

Lithography is used to transfer a desired pattern onto a substrate. In optical lithography, a photosensitive material known as a photoresist is deposited on the substrate and exposed to light through a patterned mask. The exposed or unexposed regions of the resist are subsequently removed during development, depending on whether a positive or negative resist is used. This produces a patterned resist layer that can be used as a mask for further processing.
Electron-beam lithography provides a higher spatial resolution and is particularly useful for fabricating nanoscale devices. Instead of exposing the resist through a mask, a focused electron beam is used to write the desired pattern directly. Although electron-beam lithography is generally slower than optical lithography, it is widely used in research laboratories for the fabrication of quantum devices requiring precise nanoscale structures.

Lithography is used to define gate electrodes in semiconductor quantum dots, Josephson junctions in superconducting circuits, nanoscale contacts, and other structures required for quantum device operation.

\section*{Thin-Film Deposition}

Thin-film deposition is used to form conducting, insulating, and semiconducting layers on a substrate. Two commonly used techniques are physical vapour deposition (PVD) and chemical vapour deposition (CVD).
In physical vapour deposition, material is transferred from a source to the substrate through a vapour phase. Evaporation and sputtering are common PVD techniques. In evaporation, a material is heated until it vaporises and subsequently condenses on the substrate. In sputtering, energetic ions bombard a target material, ejecting atoms that deposit on the substrate.
Chemical vapour deposition involves chemical reactions of gaseous precursors at or near the substrate surface, resulting in the formation of a solid film. CVD is widely used for the growth of semiconductor materials, dielectric layers, and other films requiring controlled thickness and composition.
The quality of deposited films, including their thickness, uniformity, purity, and interface properties, can significantly influence the performance of quantum devices.

\section*{Etching}

Etching is used to selectively remove material from a substrate to create the desired device geometry. The patterned photoresist or another protective layer acts as a mask, allowing material to be removed only from selected regions.
Wet etching uses chemical solutions to dissolve the exposed material. It is often simple and inexpensive but may result in isotropic etching, where material is removed in multiple directions. Dry etching, typically performed using reactive gases or plasmas, provides greater control over the etch profile and is particularly useful for fabricating nanoscale structures.

Reactive-ion etching (RIE) combines chemical reactions with energetic ion bombardment to remove material. It is widely used in semiconductor processing to define structures with controlled dimensions and vertical sidewalls.

Etching is important for defining quantum dot geometries, mesa structures, nanowires, superconducting circuit elements, and optical structures.

\section*{Doping and Ion Implantation}

The electrical properties of semiconductors can be controlled by introducing impurity atoms, a process known as doping. Donor impurities introduce additional electrons, while acceptor impurities introduce holes. The concentration and spatial distribution of dopants determine the carrier density and electrical properties of the semiconductor.

Ion implantation provides a method of introducing dopants with precise control over their concentration and spatial distribution. In this technique, ions are accelerated towards the substrate and implanted into the material. Subsequent annealing may be required to repair implantation-induced damage and electrically activate the dopants.
Ion implantation is particularly important for the fabrication of donor-based quantum devices, where individual impurity atoms, such as phosphorus in silicon, can act as quantum systems. Implantation can also be used to introduce optically active defects into materials, including colour centres in diamond. Moreover, the defect concentration can significantly influence spin dynamics because dipolar interactions are highly sensitive to inter-spin distances, particularly at relatively high defect concentrations.

\section*{Metallisation and Electrical Contacts}

Metallisation involves the deposition and patterning of metallic layers to form electrical contacts, electrodes, interconnects, and gate structures. The choice of metal and the interface between the metal and the substrate are important for determining the electrical properties of the device.

Ohmic contacts provide a low-resistance connection between a metal and a semiconductor, allowing current to flow efficiently in both directions. Schottky contacts, on the other hand, form a rectifying junction and may be useful in particular device architectures.

In gate-defined quantum dots, metallic electrodes are deposited on the semiconductor structure to create electrostatic potentials that confine electrons. In superconducting quantum circuits, metallic films are patterned to form resonators, transmission lines, and other circuit elements. The formation of Josephson junctions, which are essential components of superconducting qubits, requires the fabrication of a thin insulating barrier between two superconducting electrodes.

\section*{Fabrication of Solid-State Quantum Devices}

The fabrication requirements depend strongly on the quantum platform. In gate-defined semiconductor quantum dots, lithography and metallisation are used to define gates that control the confinement potential and electron occupation. High-quality semiconductor heterostructures and carefully designed gate geometries are essential for achieving stable quantum dots and long spin coherence times.

\begin{figure}[htbp]
    \centering
    \includegraphics[width=\textwidth]{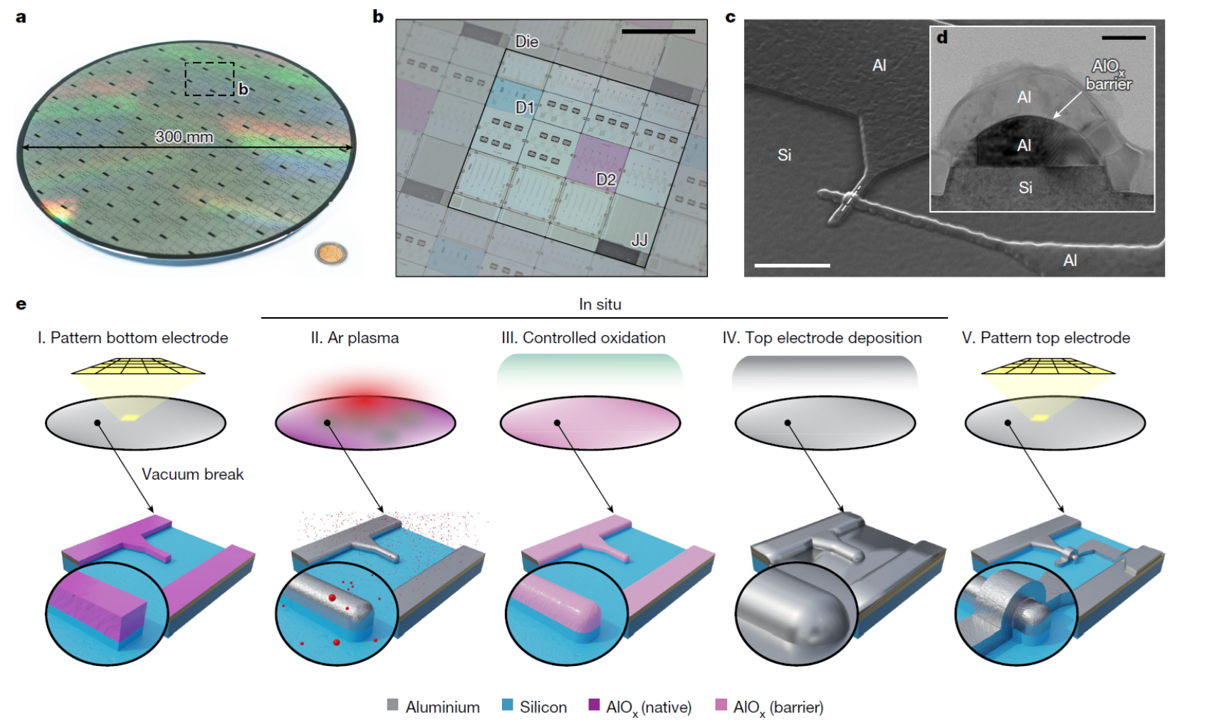}
    \caption{Fabrication of an overlap Josephson-junction qubit. (a) Photograph of the 300\,mm wafer. (b) Photograph of one die, with subdie designs D1 and D2 highlighted. (c) Scanning electron microscopy (SEM) image of an overlap Josephson junction. (d) Transmission electron microscopy (TEM) image of a cross-section of the junction (dashed line in (c)). (e) Schematic representation of the key fabrication steps for an overlap Josephson junction. Scale bars: 10\,mm in (b), 1\,$\mu$m in (c), and 50\,nm in (d). Adapted from Ref. \cite{VanDamme2024}}
    \label{fig:sc_qubit_fab}
\end{figure}

Superconducting quantum circuits require the fabrication of superconducting films, microwave circuit structures, and Josephson junctions. The quality of the superconducting materials and interfaces, as well as the control of dielectric losses and unwanted defects, plays a critical role in determining the coherence properties of these devices. Figure \ref{fig:sc_qubit_fab} depicts a typical wafer-scale fabrication protocol for superconducting qubits.

Defect-based quantum devices, such as nitrogen-vacancy centres in diamond, may require the creation of defects through ion implantation or irradiation, followed by annealing to form optically active centres. Additional fabrication steps can be used to create optical structures, electrodes, and nanoscale features that improve optical collection or enable electrical control.

The fabrication of quantum devices therefore involves a combination of materials science, semiconductor processing, nanofabrication, and precision engineering. The ability to control material properties and device geometry at nanometre scales is fundamental to the development of reliable and scalable solid-state quantum technologies.

\chapter{Quantum Simulation Using QuTiP}
\label{chap:qutip}

Numerical simulation is an important tool for studying quantum systems, particularly when analytical solutions are unavailable or when the dynamics involve multiple interacting degrees of freedom, time-dependent driving, or environmental effects. QuTiP (Quantum Toolbox in Python) is an open-source software package designed for the numerical simulation of quantum systems \cite{Johansson2012,Johansson2013,Lambert2026}. It provides a convenient framework for constructing quantum states, operators, and Hamiltonians, and for solving the equations governing quantum dynamics.

QuTiP is built upon the scientific Python ecosystem and provides tools for studying a wide range of systems, including quantum optics, atomic physics, trapped ions, superconducting circuits, and solid-state quantum devices.

\section*{Quantum States, Operators, and Composite Systems}

QuTiP provides a unified representation of quantum states and operators through its quantum object class, \texttt{Qobj}. State vectors, density matrices, spin operators, creation and annihilation operators, and other quantum mechanical quantities can be constructed and manipulated using a common interface.

The package also provides convenient tools for constructing composite quantum systems using tensor products. For example, the combined Hilbert space of two subsystems is given by
\begin{equation}
    \mathcal{H}=\mathcal{H}_1\otimes\mathcal{H}_2.
\end{equation}
Composite states and operators can be constructed directly, while partial traces can be used to obtain the reduced density matrix of a subsystem. These capabilities are particularly useful for studying coupled spins, spin-photon systems, and multi-qubit devices.

\section*{Quantum Dynamics}

QuTiP provides numerical solvers for the time evolution of quantum systems. For a closed system, the dynamics are governed by the Schr\"odinger equation,
\begin{equation}
    i\hbar\frac{d}{dt}|\psi(t)\rangle
    =H(t)|\psi(t)\rangle.
\end{equation}
The solver \texttt{sesolve} can be used to calculate the evolution of a quantum state under a time-independent or time-dependent Hamiltonian.

For open quantum systems, QuTiP can solve the Lindblad master equation,
\begin{equation}
    \frac{d\rho}{dt}
    =-\frac{i}{\hbar}[H,\rho]
    +\sum_k\left(
    C_k\rho C_k^\dagger
    -\frac{1}{2}\{C_k^\dagger C_k,\rho\}
    \right),
\end{equation}
where $C_k$ are collapse operators describing processes such as energy relaxation and dephasing. The solver \texttt{mesolve} can be used to calculate the evolution of the density matrix and expectation values of observables.

The package also supports time-dependent Hamiltonians, making it possible to simulate driven quantum systems and protocols such as Rabi oscillations, Ramsey interferometry, spin echoes, and dynamical decoupling. Additional methods are available for studying open quantum systems using quantum trajectories, stochastic equations, and other approaches \cite{Johansson2012,Johansson2013,Lambert2026}.

\section*{Applications and Further Capabilities}

QuTiP provides tools for analysing quantum information processes, including quantum gates, quantum channels, measurements, and entanglement. It can also be used for quantum circuit simulation and quantum optimal control, where control fields are numerically optimized to implement desired quantum operations.

The capabilities of QuTiP make it particularly useful for modelling solid-state quantum systems discussed in this course. Applications include simulating spin dynamics under magnetic and microwave fields, hyperfine interactions, spin-spin coupling, decoherence, quantum sensing protocols, quantum dots, and superconducting circuits.

QuTiP is therefore a versatile computational tool that allows theoretical models to be explored numerically and provides a means of investigating quantum dynamics beyond analytically tractable cases. Further information, tutorials, and examples are available in the official QuTiP documentation:

\begin{center}
    \url{https://qutip.readthedocs.io/en/stable/}
\end{center}

\end{appendices}

\bibliographystyle{plain}
\addcontentsline{toc}{chapter}{Bibliography}
\bibliography{references}

\end{document}